\documentclass[a4paper,UKenglish,cleveref, autoref, thm-restate, numberwithinsect]{lipics-v2021} 

\hideLIPIcs  

\title{DFAs with Exponential Width} 

\author{Daniel Alexander Spenner}{TU Dortmund University, Germany}{daniel.spenner@tu-dortmund.de}{https://orcid.org/0009-0001-2784-5914}{}
\authorrunning{D. A. Spenner}
\Copyright{Daniel Alexander Spenner}


\category{} 

\relatedversion{} 

\nolinenumbers 

\EventEditors{John Q. Open and Joan R. Access}
\EventNoEds{2}
\EventLongTitle{42nd Conference on Very Important Topics (CVIT 2016)}
\EventShortTitle{CVIT 2016}
\EventAcronym{CVIT}
\EventYear{2016}
\EventDate{December 24--27, 2016}
\EventLocation{Little Whinging, United Kingdom}
\EventLogo{}
\SeriesVolume{42}
\ArticleNo{23}

\newcommand{\symADFA}{\text{ADFA}} 
\newcommand{\symADFAp}{\text{ADFA}^+} 

\newcommand{\symBinRepLen}{\theta} 
\newcommand{\symBinRepLet}{c} 
\newcommand{\symCEPLong}{compression-extension-property}
\newcommand{\symCEPShort}{ce-prop}

\newcommand{\symCVar}{\mu} 
\newcommand{\symDiffWords}{\mathcal{K}} 

\newcommand{\symInd}{\text{ind}} 
\newcommand{\symLinLenVar}{\lambda} 
\newcommand{\symNatNum}{\mathbb{N}} 
\newcommand{\symNatNumGeq}[1]{\mathbb{N}_{\geq #1}} 
\newcommand{\symAbrStr}{selection string} 
\newcommand{\symPPLong}{max-pumping-property} 
\newcommand{\symPPShort}{mp-prop} 
\newcommand{\symRun}{\chi} 
\newcommand{\symRunIdent}{state-identical}

\newcommand{\opBigO}[1]{\mathcal{O}(#1)} 
\newcommand{\opBreveInd}[2]{\breve{#1}_{#2}} 
\newcommand{\opComplement}[1]{\overline{#1}} 
\newcommand{\opDecompSet}[1]{\alpha(#1)} 
\newcommand{\opDecompSetSS}[1]{\beta(#1)} 
\newcommand{\opDiffWords}[1]{\symDiffWords(#1)} 
\newcommand{\opInd}[1]{\symInd{}(#1)} 
\newcommand{\opIndex}[1]{\text{\#}(#1)} 
\newcommand{\opLang}[1]{\mathcal{L}(#1)} 
\newcommand{\opLinLen}[1]{\text{len}(#1)} 

\newcommand{\opPump}[2]{{#1}[#2]} 
\newcommand{\opSize}[1]{|#1|} 
\newcommand{\opWidth}[1]{\text{width}(#1)} 

\newcommand{\highlightDef}[1]{\textit{#1}} 

\newcommand{\fontComplexityClass}[1]{\textsc{#1}} 
\newcommand{\fontProblem}[1]{\textsc{#1}} 

\newcommand{\probPrimeDFA}[1]{\fontProblem{#1Prime-DFA}}

\usepackage{tikz}
\usetikzlibrary{automata, positioning, arrows}
\tikzset{
	node distance=3cm,	
	->,	
	initial text=$ $, 
}

\crefname{paragraph}{Section}{Sections}

\makeatletter
\newcommand\IfRestateTF{%
  \ifx\label\thmt@gobble@label 
    \expandafter\@firstoftwo
  \else
    \expandafter\@secondoftwo
  \fi
}
\makeatother
\newcommand{\RestateRemark}{\IfRestateTF{{\normalfont\bfseries (Restated) }}{}}

\theoremstyle{definition}
\newtheorem{definitionRoman}[theorem]{Definition}
\theoremstyle{claimstyle}
\newtheorem{claimWithinProof}{Claim}
\AtBeginEnvironment{proof}{\setcounter{claimWithinProof}{0}}

\newenvironment{proofsketch}{
	\renewcommand{\proofname}{Sketch}\proof
}{\endproof}

\begin{document}
	
\maketitle

\begin{abstract}
	A DFA $\mathcal{A}$ is \highlightDef{composite} if there exist DFAs $\mathcal{A}_1,\dots,\mathcal{A}_t$ with $\opLang{\mathcal{A}} = \bigcap_{i=1}^{t} \opLang{\mathcal{A}_i}$ such that each $\mathcal{A}_i$ has strictly fewer states than the minimal DFA deciding $\opLang{\mathcal{A}}$. Else, it is \highlightDef{prime}.
	The \highlightDef{width} of a composite DFA is the minimum number of DFAs necessary to decompose it.
	\probPrimeDFA{} is the problem of deciding primality for a given DFA.
	
	The notion of DFA compositionality was introduced by Kupferman and Mosheiff in 2015, who proved that \probPrimeDFA{} is in \fontComplexityClass{ExpSpace}.
	A long-standing conjecture is that the width of composite DFAs can be bounded polynomially, which would imply a \fontComplexityClass{PSpace}-algorithm for \probPrimeDFA{}.
	
	This paper proves the existence of a family of composite DFAs with exponential width, thereby refuting the conjecture. Before, only DFAs with sublinear width were known.
	
	Further, the paper establishes an $\opBigO{\opSize{\mathcal{A}}^2 \log(\opSize{\mathcal{A}})}$ upper bound for the width of composite DFAs $\mathcal{A}$ deciding finite languages, thereby proving that such DFAs can be decomposed into polynomially many DFAs.
	So far, the decompositions known for such DFAs used exponentially many DFAs.
	
	Lastly, the paper establishes a linear lower bound for the width of DFAs deciding finite languages by presenting a family of such DFAs with linear width.
\end{abstract}

\newpage 
\section{Introduction}
\label{sec:introduction}
We study the compositionality of deterministic finite automata (DFA).
Intuitively, the basic question is: Given a DFA $\mathcal{A}$, is there a number of DFAs strictly smaller than $\mathcal{A}$ that combined decide the language of $\mathcal{A}$?
In particular, we consider the width of DFAs by asking:
\emph{How many} DFAs are needed to decompose a given DFA?
More precisely, a DFA $\mathcal{A}$ is \highlightDef{composite} if there exist DFAs $\mathcal{A}_1,\dots,\mathcal{A}_t$ with $\opLang{\mathcal{A}} = \bigcap_{i=1}^{t} \opLang{\mathcal{A}_i}$ such that every $\mathcal{A}_i$ is smaller than the smallest DFA deciding $\opLang{\mathcal{A}}$. Otherwise, $\mathcal{A}$ is \highlightDef{prime}.
The \highlightDef{width} of a composite DFA $\mathcal{A}$ is the smallest $t$ for which a decomposition of $\mathcal{A}$ exists.
The problem of deciding primality for a given DFA is denoted by \probPrimeDFA{}.

The notion of compositionality of finite automata was introduced in \cite{kupferman2015prime}.
\probPrimeDFA{} was only recently proven to be \fontComplexityClass{NP}-hard \cite[Theorem 3.1]{spenner2026deciding}, and is in \fontComplexityClass{ExpSpace} \cite[Theorem 2.4]{kupferman2015prime}.
So far, an improvement of this over 10 years old upper bound has proven elusive.
In \cite[Section 4]{kupferman2015prime}, it was conjectured that the width of composite DFAs can be bounded polynomially, which would immediately deliver a \fontComplexityClass{PSpace}-algorithm for \probPrimeDFA{}.
This paper refutes this longstanding conjecture by proving the existence of composite DFAs with exponential width.
To our knowledge, only DFAs with a sublinear lower bound for the width have been known so far \cite[Theorem 10]{jecker2021decomposing}.

Both compositionality \cite{roever1998compositionality} and finite automata are key concepts in theoretical computer science, and the question of DFA compositionality seems natural and worth studying.
In principle, DFA compositionality also has practical relevance, as it offers an improvement beyond the minimal DFA.
For example, it might be of interest in automata-based LTL model checking, which entails translating a given LTL-formula into a finite automaton \cite{vardi1986automata}. The LTL model checking problem is \fontComplexityClass{PSpace}-complete in the size of the LTL-formula \cite[Theorem 5.48]{baier2008principles}, and it is therefore desirable to decompose the given LTL-formula, which can also be understood as decomposing the generated finite automata.
But clearly, in practice, the size of the DFAs used in decompositions is relevant, as is their overall number (that is, the width):
Presumably, practical applications call for decompositions into "a few significantly smaller" DFAs, while the standard notion of compositionality allows DFAs only slightly smaller, and does not restrict their number.
Our results show that, even for DFAs with a fairly simple structure, practical decompositions can not be guaranteed.

\subparagraph*{Contributions}
We prove the existence of composite DFAs with exponential width.
More precisely, we establish a family of composite DFAs $(\mathcal{A}_r)_{r \in \symNatNumGeq{1}}$ over an alphabet of size four so that every $\mathcal{A}_r$ requires exponentially many DFAs of the maximum possible size (that is, only one state smaller than $\mathcal{A}_r$).
In the proof, we use "almost-acyclic" DFAs ($\symADFAp$), already used in \cite{spenner2026deciding} to prove the \fontComplexityClass{NP}-hardness of \probPrimeDFA{}. Essentially, $\symADFAp$s are acyclic DFAs (\symADFA) with an additional accepting sink.

Given the existence of composite DFAs with exponential width, it is natural to ask for which DFA classes the width can be bounded polynomially.
We add to the list of DFA classes for which this is known (see below) by proving that the width of every composite \symADFA{}, and thereby of every composite finite language, is at most polynomial.
To this end, we improve the decompositions of \symADFA{}s from \cite{spenner2023decomposing}, which require exponentially many DFAs.
Interestingly, this result shows that the simple addition of an accepting sink increases the width from polynomial (\symADFA{}s) to exponential ($\symADFAp$s).

Further, we rule out that the polynomial upper bound for the width of \symADFA{}s can be improved to sublinear by establishing a family of composite \symADFA{}s, over an alphabet of size two, with linear width.

The result concerning the exponential width is presented in \cref{sec:widthExponential}, the upper and lower bound for the width of \symADFA{}s in \cref{sec:widthFiniteLanguages}.
The proofs of both lower bounds rely on the construction of automata with very specific properties.
As mentioned, the upper bound is shown by improving the decompositions of \symADFA{}s from \cite{spenner2023decomposing}.
In all cases, the technical constructions are quite complicated and lengthy.
We attempted to explain the ideas underlying the lower bounds in the body of the paper and moved the detailed technical constructions as well as the proofs that the automata indeed have the desired properties in the appendix.
Due to space restrictions, the discussion of the improved upper bound is largely contained in the appendix.
With \cref{sec:overviewOverProofs}, we provide an overview over the content of the appendix.

Finally, we stress that we arrived at the results of this paper entirely without the assistance of artificial intelligence. This holds, in particular, for the at times fairly involved proof for the upper bound, but also for every other part of the paper.
The proof for the upper bound is, in fact, a simplification of \cite{spenner2023decomposing}: Besides the reduction of the width, the number of different DFA constructions used is reduced from twelve to "just" nine.

\subparagraph*{Related Work}
As mentioned, the notion of compositionality was introduced in \cite{kupferman2015prime}.
In particular, this work already considered the width of DFAs and conjectured a polynomial bound for the width.
Subsequently, research focused on restricted DFA classes. Regarding the width, the following results are notable:
A tight sublogarithmic upper bound for the width of unary DFAs \cite{jecker2020unary};
a linear upper and a sublinear lower bound for the width of commutative permutation DFAs \cite{jecker2021decomposing};
an upper bound linear in the alphabet size for the width of DFAs recognizing ideals \cite{berry2026decomposition}.
These seem to be the only DFA classes for which a polynomial upper bound for the width exists. Up till now, the sublinear lower bound from \cite{jecker2021decomposing} appears to have been the best overall lower bound.

The class of $\symADFAp$s was introduced in \cite{spenner2026deciding} to prove the \fontComplexityClass{NP}-hardness of \probPrimeDFA{}.
More precisely, \cite{spenner2026deciding} considered a certain type of $\symADFAp$, characterized its compositionality, and exploited this characterization in the \fontComplexityClass{NP}-hardness proof.
Here, we exploit this characterization to prove the exponential width.

The compositionality of \symADFA{}s, and thereby of finite languages, was characterized in \cite{spenner2023decomposing}. However, the width of \symADFA{}s was not considered: The outlined decompositions use exponentially many DFAs, which means that only an exponential upper bound for the width was established, while no lower bound was presented.

\subparagraph*{Version Info}
This paper has been submitted to a conference and is currently under review. In light of recently published and forthcoming papers, we felt obliged to make the results public. We gratefully acknowledge suggestions by the reviewers of said conference. Some of these suggestions are already incorporated in this version, but the majority of them will be integrated in the next version of this paper.

\section{Preliminaries}
\label{sec:preliminaries}
A \highlightDef{deterministic finite automaton} (DFA) is a $5$-tuple $\mathcal{A} = (Q,\Sigma,q_I,\delta,F)$ where $Q$ is a finite set of states, $\Sigma$ is a finite non-empty alphabet, $q_I \in Q$ is an initial state, $\delta: Q \times \Sigma \rightarrow Q$ is a transition function, and $F \subseteq Q$ is a set of accepting states. As usual, we extend $\delta$ to words: $\delta: Q \times \Sigma^* \rightarrow Q$ with $\delta(q,\varepsilon) = q$ and $\delta(q,\sigma_1\dots\sigma_n) = \delta(\delta(q,\sigma_1\dots\sigma_{n-1}),\sigma_n)$.

The \highlightDef{run} of $\mathcal{A}$ on a word $w = \sigma_1\dots\sigma_n$ starting in state $q$ is the sequence $q_0,\sigma_1,q_1,\dots,\sigma_n,q_n$ with $q_0 = q$ and $q_i = \delta(q_{i-1},\sigma_i)$ for each $i \in \{1,\dots,n\}$. The \highlightDef{initial run} of $\mathcal{A}$ on $w$ is the run of $\mathcal{A}$ on $w$ starting in $q_I$. 
The run of $\mathcal{A}$ on $w$ starting in $q$ is \highlightDef{accepting} if $q_n \in F$. Otherwise, it is \highlightDef{rejecting}.
The DFA $\mathcal{A}$ \highlightDef{accepts} $w$ if the initial run of $\mathcal{A}$ on $w$ is accepting. Otherwise, it \highlightDef{rejects} $w$.
The \highlightDef{language} $\opLang{\mathcal{A}}$ of $\mathcal{A}$ is the set of words accepted by $\mathcal{A}$. We say that $\mathcal{A}$ \highlightDef{decides} $\opLang{\mathcal{A}}$. A language is \highlightDef{regular} if there exists a DFA deciding it. Since we only consider regular languages, we use the terms language and regular language interchangeably.

The \highlightDef{size} $\opSize{\mathcal{A}}$ of $\mathcal{A}$ is the number of states in $Q$. A DFA $\mathcal{A}$ is \highlightDef{minimal} if $\opLang{\mathcal{A}} \neq \opLang{\mathcal{B}}$ holds for every DFA $\mathcal{B}$ with $\opSize{\mathcal{B}} < \opSize{\mathcal{A}}$. It is well known that, for every regular language $L$, there exists a canonical minimal DFA deciding $L$. The \highlightDef{index} $\opInd{L}$ of $L$ is the size of this canonical minimal DFA. The index of $\mathcal{A}$ is the index of the language decided by $\mathcal{A}$, thus $\opInd{\mathcal{A}} = \opInd{\opLang{\mathcal{A}}}$. Note that $\mathcal{A}$ is minimal if and only if $\opSize{\mathcal{A}} = \opInd{\mathcal{A}}$.

We borrow a few terms from graph theory. Let $q_0,\sigma_1,q_1,\dots,\sigma_n,q_n$ be the run of $\mathcal{A}$ on $w = \sigma_1\dots\sigma_n$ starting in $q_0$. Then $q_0,\dots,q_n$ is a \highlightDef{path} in $\mathcal{A}$ from $q_0$ to $q_n$.
Thus, for two states $q,q'$, there exists a path from $q$ to $q'$ in $\mathcal{A}$ if and only if there exists a $w \in \Sigma^*$ with $\delta(q,w) = q'$. State $q'$ is \highlightDef{reachable from} $q$ if there exists a path from $q$ to $q'$. Otherwise, $q'$ is \highlightDef{unreachable from} $q$.
We say that $q'$ is \highlightDef{reachable} if it is reachable from $q_I$. Otherwise, it is \highlightDef{unreachable}. A \highlightDef{cycle} in $\mathcal{A}$ is a path $q_0,\dots,q_n$ in $\mathcal{A}$ where $q_0 = q_n$ and $n \in \symNatNumGeq{1}$.
We call a state $q$ a \highlightDef{sink} if $\delta(q,\sigma) = q$ for all $\sigma$, that is,
if all out-$q$-transitions are self-loops.

Let $q_0,\sigma_1,q_1,\dots,\sigma_n,q_n$ be the run of $\mathcal{A}$ on $\sigma_1\dots\sigma_n$ starting in $q_0$.
Further, let $q_0',\sigma_1',q_1',\dots,\sigma_n',q_n'$ be the run of $\mathcal{A}$ on $\sigma_1'\dots\sigma_n'$ starting in $q_0'$.
We say that the two runs are \highlightDef{\symRunIdent} if the they induce the same path, that is,
if $q_0,\dots,q_n = q_0',\dots,q_n'$.

Consider a word $w = \sigma_1 \dots \sigma_n \in \Sigma^n$.
A word $wv$ with $v \in \Sigma^+$ is an \highlightDef{extension} of $w$.
For $i, j \in \{1,\dots,n+1\}, i < j, l \in \symNatNum$, we define $\opPump{w}{i,j;l} = \sigma_1\dots\sigma_{i-1}(\sigma_i\dots\sigma_{j-1})^l\sigma_{j}\dots\sigma_n$.
Such a word $\opPump{w}{i,j;l}$ is a \highlightDef{pumping} of $w$.

\paragraph*{Compositionality, Primality and Width}
Following the definitions in \cite[Section 2]{kupferman2015prime}, we introduce the notions of compositionality and primality of DFAs and languages:
\begin{restatable}{definitionRoman}{defcompositionality}
	\label{def:compositionality}\RestateRemark
	For $k \in \symNatNumGeq{1}$, a DFA $\mathcal{A}$ is \highlightDef{$k$-decomposable} if there exist DFAs $\mathcal{A}_1,\dots,\mathcal{A}_t$ with $\opLang{\mathcal{A}} = \bigcap_{i=1}^{t} \opLang{\mathcal{A}_i}$ and $\opSize{\mathcal{A}_i} \leq k$ for each $i \in \{1,\dots,t\}$, where $t \in \symNatNumGeq{1}$. We call such DFAs $\mathcal{A}_1,\dots,\mathcal{A}_t$ a \highlightDef{$k$-decomposition} of $\mathcal{A}$.
	We call $\mathcal{A}$ \highlightDef{composite} if $\mathcal{A}$ is $k$-decomposable for a $k < \opInd{\mathcal{A}}$, that is, if it is $(\opInd{\mathcal{A}}-1)$-decomposable. Otherwise, we call $\mathcal{A}$ \highlightDef{prime}. \lipicsEnd
\end{restatable}

As we only consider $(\opInd{\mathcal{A}}-1)$-decompositions throughout the paper, we refer to an $(\opInd{\mathcal{A}}-1)$-decomposition also simply by \highlightDef{decomposition}.

When analyzing the compositionality of a given DFA $\mathcal{A}$, it is sufficient to consider minimal DFAs $\mathcal{B}$ strictly smaller than the minimal DFA of $\mathcal{A}$ with $\opLang{\mathcal{A}} \subseteq \opLang{\mathcal{B}}$. Thus, we define $\opDecompSet{\mathcal{A}} = \{\mathcal{B} \mid \mathcal{B} \text{ is a minimal DFA with } \opSize{\mathcal{B}}<\opInd{\mathcal{A}} \text{ and } \opLang{\mathcal{A}} \subseteq \opLang{\mathcal{B}}\}$. Obviously, $\mathcal{A}$ is composite if and only if $\opLang{\mathcal{A}} = \bigcap_{\mathcal{B} \in \opDecompSet{\mathcal{A}}} \opLang{\mathcal{B}}$. We call a word $w \in (\bigcap_{\mathcal{B} \in \opDecompSet{\mathcal{A}}} \opLang{\mathcal{B}}) \setminus \opLang{\mathcal{A}}$ a \highlightDef{primality witness} of $\mathcal{A}$. Clearly, $\mathcal{A}$ is composite if and only if it has no primality witness.

We say that a regular language is prime (composite) if its minimal automaton is prime (composite).

We denote the problem of deciding primality for a given DFA by \probPrimeDFA{}.
\probPrimeDFA{} is in \fontComplexityClass{ExpSpace} \cite[Theorem 2.4]{kupferman2015prime}, and it was recently shown to be \fontComplexityClass{NP}-hard \cite[Theorem 3.1]{spenner2026deciding}.

Following the definitions in \cite[Section 4]{kupferman2015prime}, we further introduce the notion of width:

\begin{restatable}{definitionRoman}{def:width}
	\label{def:width}\RestateRemark
	For $t \in \symNatNumGeq{1}$, we call a DFA $\mathcal{A}$ \highlightDef{$t$-factors composite}
	if there is an $(\opInd{\mathcal{A}}-1)$-decomposition of $\mathcal{A}$ into $t' \in \symNatNumGeq{1}, t' \leq t$ DFAs,
	that is, if there exist DFAs $\mathcal{A}_1,\dots,\mathcal{A}_{t'} \in \opDecompSet{\mathcal{A}}$ with $\opLang{\mathcal{A}} = \bigcap_{i=1}^{t'} \opLang{\mathcal{A}_i}$, where $t' \in \symNatNumGeq{1}, t' \leq t$.
	Otherwise, we call $\mathcal{A}$ \highlightDef{$t$-factors prime}.
	If a DFA $\mathcal{A}$ is composite, then the \highlightDef{width} of $\mathcal{A}$ is the minimum $t \in \symNatNumGeq{1}$ for which $\mathcal{A}$ is $t$-factors composite.
	We denote the width of $\mathcal{A}$ by $\opWidth{\mathcal{A}}$. \lipicsEnd
\end{restatable}

The width of a composite regular language $L$, denoted by $\opWidth{L}$, is the width of the minimal DFA deciding $L$.

\paragraph*{Definitions: ADFAs, $\symADFAp$s, Linear DFAs, Safety DFAs}
Following convention, a DFA $\mathcal{A}$ is \highlightDef{acyclic} ($\symADFA$) if
there are no cycles in $\mathcal{A}$ besides those of the rejecting sinks.
Building on that, a DFA $\mathcal{A}$ is an \highlightDef{$\symADFA$-plus} ($\symADFAp$) if
$\mathcal{A}$ possesses both a rejecting and an accepting sink and
there are no cycles in $\mathcal{A}$ besides those of the sinks.
Thus, an $\symADFAp$ is "almost" an $\symADFA$ but additionally has an accepting sink.

We call a DFA \highlightDef{trivial} if it has only one reachable state (which then has to be both its initial state and a sink).
Note that every minimal $\symADFAp$ has at least three states: two sinks, one accepting and one rejecting, and at least one non-sink as its initial state.
Thus, every minimal $\symADFAp$ is non-trivial.
However, a minimal $\symADFA$ can be trivial because it can consist only of a rejecting sink.

For a non-trivial minimal $\symADFA$ or a minimal $\symADFAp$ $\mathcal{A} = (Q,\Sigma,q_I,\delta,F)$, we denote by $\opLinLen{\mathcal{A}}$ the length of the longest word $w \in \Sigma^*$ such that $\delta(q_I,w)$ is not a sink. Clearly, such a word always exists.

We call a DFA $\mathcal{A} = (Q,\Sigma,q_I,\delta,F)$ \highlightDef{linear} if, for every $q,q' \in Q$ with $q \neq q'$, exactly one of the following holds: (i) $q'$ is reachable from $q$; (ii) $q$ is reachable from $q'$; (iii) $q$ and $q'$ are unreachable from each other, and $q$ or $q'$ or both are sinks.

Finally, we introduce a type of DFA already inspected in \cite{kupferman2015prime}.
A regular language $L \subseteq \Sigma^*$ is a \highlightDef{safety language} if, for every $w \in \Sigma^*$, it holds that $w \notin L$ implies $wy \notin L$ for every $y \in \Sigma^*$.
A DFA $\mathcal{A}$ is a \highlightDef{safety DFA} if $\opLang{\mathcal{A}}$ is a safety language.
Clearly, every non-trivial minimal safety DFA has exactly one rejecting state, and this state is a sink.
\section{DFAs with Exponential Width}
\label{sec:widthExponential}
We show the existence of DFAs with exponential width by proving:

\begin{restatable}{theorem}{thewidthExponential}
	\label{the:widthExponential}\RestateRemark
	There is a family of composite DFAs $(\mathcal{A}_r)_{r \in \symNatNumGeq{1}}$ over an alphabet of size four such that $\opInd{\mathcal{A}_r} = 5r+6$ and $\opWidth{\mathcal{A}_r} \geq 2^r$ hold for every $r \in \symNatNumGeq{1}$.
	And further, for every $r \in \symNatNumGeq{1}$, every decomposition of $\mathcal{A}_r$ has to use $2^r$ DFAs of size $\opSize{\mathcal{A}_r}-1$, that is, of the maximum possible size. \lipicsEnd
\end{restatable}

\paragraph*{Proof Idea}
To prove the existence of DFAs with exponential width (\cref{the:widthExponential}), we first specify a suitable family of composite DFAs $(\mathcal{A}_r)_{r \in \symNatNumGeq{1}}$ (\cref{def:ar,fig:ar}). Then we define, for every $r \in \symNatNumGeq{1}$, a set $\symDiffWords_r'$ of exponentially many words rejected by the respective $\mathcal{A}_r$ (\cref{def:arRelevantWords}). We prove that every DFA in $\opDecompSet{\mathcal{A}_r}$ rejects at most one of the words in $\symDiffWords_r'$ (\cref{lem:arDecompDifferentWords}). This directly implies that every decomposition of $\mathcal{A}_r$ has to consist of at least $|\symDiffWords_r'|$ (and therefore of exponentially many) DFAs. Crucial for the proof, the form of $\mathcal{A}_r$ allows us to make very precise statements about the initial runs of the DFAs in $\opDecompSet{\mathcal{A}_r}$ on the words in $\symDiffWords_r'$ (\cref{lem:arDecompStateRepetition,lem:arDecompDifferentRuns}).

The DFAs of the DFA family $(\mathcal{A}_r)_{r \in \symNatNumGeq{1}}$ belong to a specific class. Namely, they are minimal linear safety $\symADFAp$s (\cref{lem:arIsMLSADFAp}).
The compositionality of the DFAs of this class was characterized in \cite{spenner2026deciding}.
The benefit of the DFAs of this class is that their compositionality hinges on a clear characteristic, which \cite{spenner2026deciding} exploited to prove the \fontComplexityClass{NP}-hardness of \probPrimeDFA{}, and which we exploit to prove the exponential width.

In particular, for a given minimal linear safety $\symADFAp$ $\mathcal{A}$, only the words on which $\mathcal{A}$ visits each of its non-sinks before entering its rejecting sink are relevant for its compositionality. We call these the max-visiting words of $\mathcal{A}$ (\cref{def:difficultWords}). It turns out that $\mathcal{A}$ is composite if and only if every max-visiting word of $\mathcal{A}$ is rejected by some DFA in $\opDecompSet{\mathcal{A}}$ (\cref{def:pP,the:pmADFAMinLinSafeCompositionality}).

Every $\mathcal{A}_r$ is designed so that there is an exponentially large set $\symDiffWords_r'$ of max-visiting words adhering to a highly restricted form (\cref{def:arRelevantWords}).
Every word in $\symDiffWords_r'$, as well as every other max-visiting word of $\mathcal{A}_r$, is rejected by some DFA in $\opDecompSet{\mathcal{A}}$, meaning that $\mathcal{A}_r$ is composite (\cref{lem:arComposite}).
However, due to the restricted form of the max-visiting words in $\symDiffWords_r'$, we are able to prove that if a DFA $\mathcal{B} \in \opDecompSet{\mathcal{A}}$ were to reject two distinct words in $\symDiffWords_r'$, then it would also reject a third word accepted by $\mathcal{A}_r$, resulting in a contradiction (\cref{lem:arDecompDifferentWords}).

More precisely, the idea behind the design of every $\mathcal{A}_r$ is that it performs $b$-parity checks on words of the form $u u_1 u_2$ with $u,u_1,u_2 \in \{a,b\}^r$.
Somewhat simplified, when reading such a word $u u_1 u_2$, the DFA $\mathcal{A}_r$ enters its accepting sink and therefore accepts if  $|u_1|_b \not\equiv_2 |u_2|_b$, and rejects otherwise.
Further, the words in $\symDiffWords_r'$ are exactly the words of the form $udc^\symCVar$ with $u \in \{a,b\}^r$ and $\symCVar$ linear in $r$, where $c$ and $d$ are dummy letters used to traverse the part of $\mathcal{A}_r$ responsible for the $b$-parity checks (\cref{def:arRelevantWords}).

We show that if a DFA $\mathcal{B} \in \opDecompSet{\mathcal{A}_r}$ rejects a word $w = udc^\symCVar$, then $\mathcal{B}$ revisits its initial state after reading $u$ (\cref{lem:arDecompStateRepetition}).
And further, we show that if $\mathcal{B}$ were to additionally reject a second word $w' = u'dc^\symCVar \in \symDiffWords_r'$, then the two initial runs of $\mathcal{B}$ on $w$ and $w'$ would have to be \symRunIdent{} (\cref{lem:arDecompDifferentRuns}).
This means in particular that $\mathcal{B}$ would revisit its initial state after reading $u = \sigma_1 \dots \sigma_r$, $u' = \sigma_1' \dots \sigma_r'$ and every $u'' = \sigma_1'' \dots \sigma_r''$ with $\sigma_i'' \in \{\sigma_i,\sigma_i'\}$.
Thus, by constructing such a word $u''$ with $|u|_b \not\equiv_2 |u''|_b$ (which is always easily possible), we could build a word $u u u'' w$ which $\mathcal{B}$ would reject: It would revisit the initial state three times when reading the prefix $u u u''$ before reading and rejecting $w$.
However, because $|u|_b \not\equiv_2 |u''|_b$ by construction, $\mathcal{A}_r$ would enter the accepting sink on $u u u''$ and therefore accept $u u u'' w$, leading to a contradiction.
Thus, no DFA $\mathcal{B} \in \opDecompSet{\mathcal{A}_r}$ can reject more than one word in $\symDiffWords_r'$ (\cref{lem:arDecompDifferentWords}).
Because, in every decomposition of $\mathcal{A}_r$, every word in $\symDiffWords_r'$ has to be rejected by some DFA in $\opDecompSet{\mathcal{A}_r}$, and because $|\symDiffWords_r'|$ is exponential, this immediately implies that the DFAs of the family $(\mathcal{A}_r)_{r \in \symNatNumGeq{1}}$  have exponential width (\cref{the:widthExponential}).

In \cref{subsec:mlsADFAp}, we present some results from \cite{spenner2026deciding} concerning minimal linear safety $\symADFAp$s and their compositionality.
Then in \cref{subsec:arConstruction}, we define the DFA family $(\mathcal{A}_r)_{r \in \symNatNumGeq{1}}$, and prove, in \cref{subsec:arCompositionality}, that every $\mathcal{A}_r$ of this family is a minimal linear safety $\symADFAp$ and is composite.
To conclude, we prove, in \cref{subsec:arWidthExponential}, that every $\mathcal{A}_r$ has exponential width, which completes the proof of \cref{the:widthExponential}.
The formal proofs of the results of \cref{sec:widthExponential} can be found in \cref{sec:widthExponentialProofs}.

\subsection{Compositionality of Minimal Linear Safety $\symADFAp$s}
\label{subsec:mlsADFAp}
As mentioned, the DFAs of the DFA family we use to prove \cref{the:widthExponential} belong to a specific class. Namely, they are minimal linear safety $\symADFAp$s.
The compositionality of the DFAs of this class was characterized in \cite{spenner2026deciding}, where this characterization was used in the \fontComplexityClass{NP}-hardness proof for \probPrimeDFA{}.
We use it to prove the exponential width.
Here, we restate the relevant results from \cite{spenner2026deciding} and give a short intuition for them.

As introduced in \cref{sec:preliminaries}, minimal linear safety $\symADFAp$s are essentially DFAs whose states are linearly ordered, whose only rejecting state is a rejecting sink, who possess an accepting sink, and whose only cycles are its sinks. The general form of minimal linear safety $\symADFAp$s is outlined in \cref{fig:pmADFAMinLinSafe}, to be found in \cref{subsec:mlsADFApProofs}, where its main attributes (linear, safety, "almost" acyclic) can be easily identified.

Note that a DFA $\mathcal{A}$ is composite if and only if, for every $w \notin \opLang{\mathcal{A}}$, there is a DFA $\mathcal{B} \in \opDecompSet{\mathcal{A}}$ with $w \notin \opLang{\mathcal{B}}$. Indeed, if this holds, then the collection of these DFAs represents a decomposition of $\mathcal{A}$. On the other hand, if no such $\mathcal{B} \in \opDecompSet{\mathcal{A}}$ exists for some $w \notin \opLang{\mathcal{A}}$, then this $w$ is a primality witness of $\mathcal{A}$. Thus, decomposing $\mathcal{A}$ can be viewed as trying to construct an appropriate $\mathcal{B} \in \opDecompSet{\mathcal{A}}$ for every $w \notin \opLang{\mathcal{A}}$.

When considering a minimal linear safety $\symADFAp$ $\mathcal{A}$, constructing such an appropriate DFA is relatively easy for all $w \notin \opLang{\mathcal{A}}$ on which $\mathcal{A}$ enters its rejecting sink (its only rejecting state) without first visiting every non-sink. For such a word $w \notin \opLang{\mathcal{A}}$ on which $\mathcal{A}$ does not visit a non-sink $q$, the appropriate DFA can essentially be constructed out of $\mathcal{A}$ by simply removing $q$ and using the accepting sink to accept all words on which $\mathcal{A}$ would have visited $q$ \cite[Definitions A.3, Lemma A.4, Definition A.6 and Lemmas A.7 and A.8]{spenner2026deciding}.
Thus, only the words on which $\mathcal{A}$ visits every non-sink before entering the rejecting sink are of real interest. Formally, we define:

\begin{restatable}[{\cite[Definition 3.6]{spenner2026deciding}}]{definitionRoman}{defdifficultWords}
	\label{def:difficultWords}\RestateRemark
	Consider a minimal linear safety $\symADFAp$ $\mathcal{A}$ over an alphabet $\Sigma$. Let $\symLinLenVar = \opLinLen{\mathcal{A}}$.
	Then we define the set $\opDiffWords{\mathcal{A}}$ of the \highlightDef{max-visiting words of} $\mathcal{A}$ as follows:
	\begin{align*}
		\opDiffWords{\mathcal{A}} = \{v \sigma \mid v \in \Sigma^\symLinLenVar \wedge \sigma \in \Sigma \wedge v \in \opLang{\mathcal{A}} \wedge v \sigma \notin \opLang{\mathcal{A}}\}. \tag*{\lipicsEnd}
	\end{align*}
\end{restatable}

We have to consider when it is possible to find, for every max-visiting word $w \in \opDiffWords{\mathcal{A}}$, a DFA $\mathcal{B} \in \opDecompSet{\mathcal{A}}$ with $w \notin \opLang{\mathcal{B}}$. Answering this delivers us the desired characterization of the compositionality of minimal linear safety $\symADFAp$s.

An important, if somewhat technical, insight is that only certain DFAs in $\opDecompSet{\mathcal{A}}$ are actually relevant \cite[Lemmas A.10 and A.11]{spenner2026deciding}. To fit our purposes in the coming sections, we rephrase the formalization of this insight compared to \cite{spenner2026deciding}. First, we define the subset $\opDecompSetSS{\mathcal{A}} \subseteq \opDecompSet{\mathcal{A}}$ of the actually relevant DFAs as:

\begin{restatable}{definitionRoman}{def:decompSetSS}
	\label{def:decompSetSS}\RestateRemark
	Consider a DFA $\mathcal{A}$. Then $\opDecompSetSS{\mathcal{A}}$ is the restriction of $\opDecompSet{\mathcal{A}}$ to safety DFAs possessing an accepting sink, that is:
	\begin{align*}
		\opDecompSetSS{\mathcal{A}} = \{\mathcal{B} \in \opDecompSet{\mathcal{A}} \mid \mathcal{B} \text{ is a safety DFA and possesses an accepting sink}\}. \tag*{\lipicsEnd}
	\end{align*}
\end{restatable}

Then we reformulate the result as:

\begin{restatable}[{\cite[Lemmas A.10 and A.11]{spenner2026deciding}}]{lemma}{lem:minSafeWithAccSinkDecompSet}
	\label{lem:minSafeWithAccSinkDecompSet}\RestateRemark
	Consider a minimal safety DFA $\mathcal{A}$ which possesses an accepting sink. Let $\mathcal{B} \in \opDecompSet{\mathcal{A}}$.
	Then there is a $\mathcal{B}' \in \opDecompSetSS{\mathcal{A}}$ with $\opSize{\mathcal{B}'} \leq \opSize{\mathcal{B}}$ so that $\opLang{\mathcal{B}'} \subseteq \opLang{\mathcal{B}}$ holds. \lipicsEnd
\end{restatable}

Thus, when we try to construct appropriate DFAs rejecting the max-visiting words of $\mathcal{A}$, we can restrict ourselves to the DFAs in $\opDecompSetSS{\mathcal{A}}$. Note that every DFA in $\opDecompSetSS{\mathcal{A}}$ possesses one accepting sink, one rejecting sink, and at most $\symLinLenVar$ accepting non-sinks, while the prefix $v$ of a max-visiting word $w = v \sigma \in \opDiffWords{\mathcal{A}}$ has length $\symLinLenVar$. Thus, if a $\mathcal{B} \in \opDecompSetSS{\mathcal{A}}$ with $v \sigma \notin \opLang{\mathcal{B}}$ exists, then the initial run of this $\mathcal{B}$ on $v$ has to visit some non-sink twice, that is, there are some $x,y,z$ with $w = xyz$ and $|y|,|z| > 0$ so that $\mathcal{B}$ reaches the same state after reading $x$, $xy$ and every further $xy^l$. This observation gives rise to the definition of the \symPPLong:

\begin{restatable}[{\cite[Definition 3.7]{spenner2026deciding}}]{definitionRoman}{defpP}
	\label{def:pP}\RestateRemark
	Consider a minimal linear safety $\symADFAp$ $\mathcal{A}$ over an alphabet $\Sigma$. We say that $\mathcal{A}$ has the \highlightDef{\symPPLong} (\highlightDef{\symPPShort}) if, for every max-visiting word $w \in \opDiffWords{\mathcal{A}}$, there are $x,y,z \in \Sigma^*$ with $w = xyz$ and $|y|,|z|>0$ so that $xy^lz \notin \opLang{\mathcal{A}}$ holds for every $l \in \symNatNum$. \lipicsEnd
\end{restatable}

With the \symPPShort{} defined, we can characterize the compositionality of minimal linear safety $\symADFAp$s as follows:

\begin{restatable}[{\cite[Theorem 3.9]{spenner2026deciding}}]{theorem}{thepmADFAMinLinSafeCompositionality}
	\label{the:pmADFAMinLinSafeCompositionality}\RestateRemark
	A minimal linear safety $\symADFAp$ is composite if and only if it has the \symPPShort. \lipicsEnd
\end{restatable}

\begin{proofsketch}
	Firstly, assume that $\mathcal{A}$ has the \symPPShort{} and consider some $w \in \opDiffWords{\mathcal{A}}$. Then there are fitting $x,y,z$ with $xy^lz \notin \opLang{\mathcal{A}}$ for every $l$. Exploiting this, we can construct a DFA $\mathcal{B} \in \opDecompSetSS{\mathcal{A}}$ with $w \notin \opLang{\mathcal{B}}$ essentially by merging the states that $\mathcal{A}$ reaches after reading $x$ and $xy$. In this way, we can construct an appropriate DFA for every max-visiting word, meaning that $\mathcal{A}$ is composite.
	
	Secondly, assume that $\mathcal{A}$ is composite and consider some $w = v \sigma \in \opDiffWords{\mathcal{A}}$. Because $\mathcal{A}$ is composite, there is a $\mathcal{B} \in \opDecompSetSS{\mathcal{A}}$ with $w \notin \opLang{\mathcal{B}}$. As argued above, this $\mathcal{B}$ visits some non-sink twice while reading $v$, which implies that there are some $x,y,z$ with $w = xyz$ and $|y|,|z| > 0$ so that $xy^lz \notin \opLang{\mathcal{B}}$ for all $l \in \symNatNum$. With $\opLang{\mathcal{A}} \subseteq \opLang{\mathcal{B}}$, we then also have $xy^lz \notin \opLang{\mathcal{A}}$ for all $l \in \symNatNum$, meaning that the \symPPShort-condition holds for the arbitrarily selected $w$. In total, the \symPPShort{}-condition holds for every $w \in \opDiffWords{\mathcal{A}}$. Thus, $\mathcal{A}$ has the \symPPShort.
\end{proofsketch}

We introduce, similarly to \cite{spenner2026deciding}, an alternative formulation of the \symPPShort, which uses the more handy $\opPump{w}{i,j;l}$-notation introduced in \cref{sec:preliminaries}:

\begin{restatable}[{\cite[Definition 3.8]{spenner2026deciding}}]{lemma}{lempP}
	\label{lem:pP}\RestateRemark
	Consider a minimal linear safety $\symADFAp$ $\mathcal{A}$. Let $\symLinLenVar = \opLinLen{\mathcal{A}}$. Then $\mathcal{A}$ has the \symPPShort{} if and only if, for every max-visiting word $w \in \opDiffWords{\mathcal{A}}$, there are $i,j \in \{1,\dots,\symLinLenVar+1\}$ with $i<j$ so that $\opPump{w}{i,j;l} \notin \opLang{\mathcal{A}}$ holds for every $l \in \symNatNum$. \lipicsEnd
\end{restatable}

We close this discussion by introducing one final bit of terminology.
For
a minimal linear safety $\symADFAp$ $\mathcal{A}$,
a max-visiting word $w \in \opDiffWords{\mathcal{A}}$
and indices $i,j$,
we say that the \highlightDef{\symPPShort-condition holds for $w,i,j$} if
$\opPump{w}{i,j;l} \notin \opLang{\mathcal{A}}$
holds for every $l \in \symNatNum$.
Note that $\opPump{w}{i,j;l} \notin \opLang{\mathcal{A}}$ implies $\opPump{w}{i,j;l}w' \notin \opLang{\mathcal{A}}$ for all words $w'$ because $\mathcal{A}$ is a safety DFA.

We have restated a number of results from \cite{spenner2026deciding} concerning minimal linear safety $\symADFAp$s and have given a short intuition for them. These results will be relevant in the following proof of \cref{the:widthExponential}, the existence of DFAs with exponential width.

\subsection{Construction of $\mathcal{A}_r$}
\label{subsec:arConstruction}
Towards the proof of \cref{the:widthExponential}, we define a family of DFAs $(\mathcal{A}_r)_{r \in \symNatNumGeq{1}}$ over an alphabet of size four.
We prove, for every $r \in \symNatNumGeq{1}$, that $\mathcal{A}_r$ is a composite DFA whose index is linear in~$r$ (namely, $\opInd{\mathcal{A}_r} = 5r+6$) and whose width is exponential in~$r$ (namely, $\opWidth{\mathcal{A}_r} \geq 2^r$).

Here in \cref{subsec:arConstruction}, we define the DFA family $(\mathcal{A}_r)_{r \in \symNatNumGeq{1}}$ and explain the main ideas behind it.
In \cref{subsec:arCompositionality}, we prove that every DFA of this family is composite, and in \cref{subsec:arWidthExponential}, we prove that the width of every DFA of this family is exponential in its index, thereby finalizing the proof of \cref{the:widthExponential}.

For the remainder of \cref{sec:widthExponential}, let $r \in \symNatNumGeq{1}$ and $\Sigma = \{a,b,c,d\}$.
Further, in the following, we are interested in the \highlightDef{$b$-parity} of strings $u \in \{a,b\}^r$, that is, in the value $|u|_b \pmod 2$. 
We call a string $u \in \{a,b\}^r$ a
\highlightDef{\symAbrStr}.
This name is motivated by the form of $\mathcal{A}_r$ (discussed below), whose first part allows "selecting" a string $u \in \{a,b\}^r$, with the subsequent parts performing $b$-parity checks.
Because we are only ever interested in the $b$-parity of
\symAbrStr{}s,
we usually omit the $b$ and talk about the \highlightDef{parity} of
\symAbrStr{}s.
Lastly, for $x,y \in \symNatNum$, we write $x \equiv_2 y$ if $x \equiv y \pmod 2$.

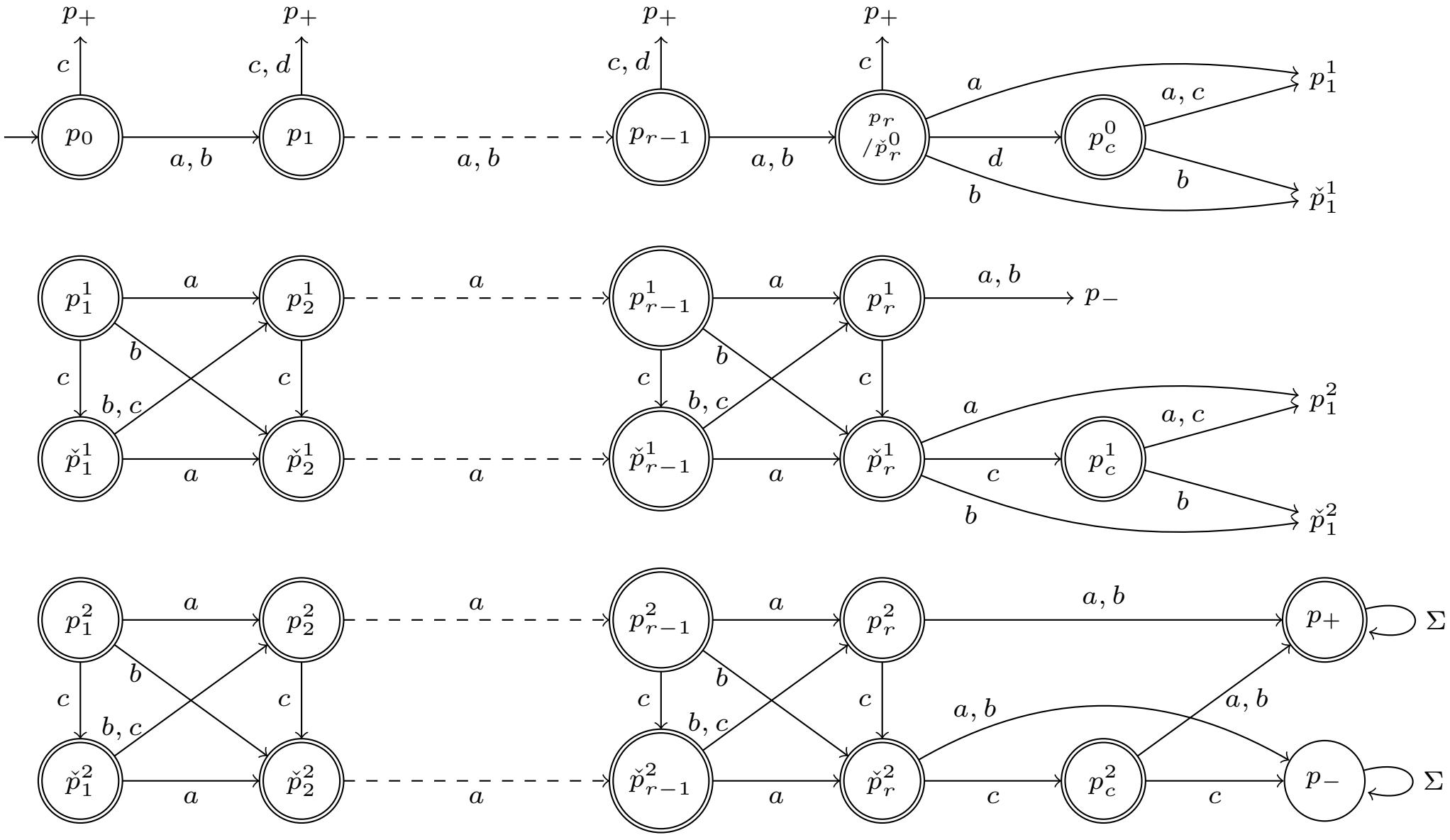
\begin{figure}[t] 
	\newcommand{\aS}{1.125} 
	\newcommand{\hS}{1.5} 
	\newcommand{\lHS}{1.5} 
	\newcommand{\vS}{2.0625} 
	\newcommand{\minSizeSS}{0.75cm}
	\centering
	\begin{tikzpicture}
		\scriptsize
		
		
		
		\node[state, minimum size=\minSizeSS, initial, accepting]	at (0 *	\vS, 0 * \hS + 0 * \aS + 0 * \lHS)	(p0)	{$p_0$};
		\node[state, minimum size=\minSizeSS, accepting]			at (1 *	\vS, 0 * \hS + 0 * \aS + 0 * \lHS)	(p1)	{$p_1$};
		
		\node[state, minimum size=\minSizeSS, accepting]			at (3 *	\vS - 0.375 * \vS, 0 * \hS + 0 * \aS + 0 * \lHS)	(pr-1)	{$p_{r-1}$};
		\node[state, minimum size=\minSizeSS, accepting, align=center]
		at (4 *	\vS - 0.375 * \vS, 0 * \hS + 0 * \aS + 0 * \lHS)	(pr)	{\tiny{$p_r$}\\\tiny{/$\check{p}_r^0$}};
		
		\node[state, minimum size=\minSizeSS, accepting]			at (5 *	\vS - 0.375 * \vS, 0 * \hS + 0 * \aS + 0 * \lHS)	(pc0)	{$p_c^0$};
		
		
		\node														at (0 *	\vS, 0 * \hS + 1 * \aS + 0 * \lHS)	(a01)	{$p_+$};
		\node														at (1 *	\vS, 0 * \hS + 1 * \aS + 0 * \lHS)	(a1)	{$p_+$};
		\node														at (3 *	\vS - 0.375 * \vS, 0 * \hS + 1 * \aS + 0 * \lHS)	(ar-1)	{$p_+$};
		\node														at (4 *	\vS - 0.375 * \vS, 0 * \hS + 1 * \aS + 0 * \lHS)	(ar)	{$p_+$};
		
		\node														at (6 * \vS - 0.375 * \vS, 0 * \hS + 0.5 * \aS + 0 * \lHS)	(ac0)	{$p_1^1$};
		\node														at (6 * \vS - 0.375 * \vS, 0 * \hS - 0.5 * \aS + 0 * \lHS)	(ac2)	{$\check{p}_1^1$};
		
		
		\draw	(p0)						edge[below]			node{$a,b$}		(p1);
		\draw	(p0)						edge[left]			node{$c$}		(a01);
		
		\draw	(p1)						edge[dashed,below]	node{$a,b$}		(pr-1);
		\draw	(p1)						edge[left]			node{$c,d$}		(a1);
		
		\draw	(pr-1)						edge[below]			node{$a,b$}		(pr);
		\draw	(pr-1)						edge[left]			node{$c,d$}		(ar-1);
		
		\draw	(pr)						edge[above,bend left=15]node[pos=0.125]{$a$}	(ac0);
		\draw	(pr)						edge[below,bend right=15]node[pos=0.125]{$b$}	(ac2);
		\draw	(pr)						edge[left]			node{$c$}		(ar);
		\draw	(pr)						edge[below]			node{$d$}		(pc0);
		
		\draw	(pc0)						edge[above]				node[pos=0.25]{$a,c$}(ac0);
		\draw	(pc0)						edge[below]				node[pos=0.25]{$b$}(ac2);

		
		
		\node[state, minimum size=\minSizeSS, accepting]			at (0 *	\vS, -0 * \hS + 0 * \aS - 1 * \lHS)	(p11)	{$p_1^1$};
		\node[state, minimum size=\minSizeSS, accepting]			at (0 *	\vS, -1 * \hS + 0 * \aS - 1 * \lHS)	(p11C)	{$\check{p}_1^1$};
		\node[state, minimum size=\minSizeSS, accepting]			at (1 *	\vS, -0 * \hS + 0 * \aS - 1 * \lHS)	(p21)	{$p_2^1$};
		\node[state, minimum size=\minSizeSS, accepting]			at (1 *	\vS, -1 * \hS + 0 * \aS - 1 * \lHS)	(p21C)	{$\check{p}_2^1$};
		
		\node[state, minimum size=\minSizeSS, accepting]			at (3 *	\vS - 0.375 * \vS, -0 * \hS + 0 * \aS - 1 * \lHS)	(pr-11)	{$p_{r-1}^1$};
		\node[state, minimum size=\minSizeSS, accepting]			at (3 *	\vS - 0.375 * \vS, -1 * \hS + 0 * \aS - 1 * \lHS)	(pr-11C)	{$\check{p}_{r-1}^1$};
		\node[state, minimum size=\minSizeSS, accepting]			at (4 *	\vS - 0.375 * \vS, -0 * \hS + 0 * \aS - 1 * \lHS)	(pr1)	{$p_r^1$};
		\node[state, minimum size=\minSizeSS, accepting]			at (4 *	\vS - 0.375 * \vS, -1 * \hS + 0 * \aS - 1 * \lHS)	(pr1C)	{$\check{p}_r^1$};
		
		\node[state, minimum size=\minSizeSS, accepting]			at (5 *	\vS - 0.375 * \vS, -1 * \hS + 0 * \aS - 1 * \lHS)	(pc1)	{$p_c^1$};
		
		
		\node														at (5 *	\vS - 0.375 * \vS, -0 * \hS + 0 * \aS - 1 * \lHS)	(br)	{$p_-$};
		
		
		\node														at (6 *	\vS - 0.375 * \vS, -1 * \hS + 0.5 * \aS - 1 * \lHS)	(bc0)	{$p_1^2$};
		\node														at (6 *	\vS - 0.375 * \vS, -1 * \hS - 0.5 * \aS - 1 * \lHS)	(bc2)	{$\check{p}_1^2$};
		
		
		\draw	(p11)						edge[above]			node{$a$}		(p21);
		\draw	(p11)						edge[left]			node[pos=0.25]{$b$}(p21C);
		\draw	(p11)						edge[left]			node{$c$}		(p11C);
		
		\draw	(p21)						edge[dashed,above]	node{$a$}		(pr-11);
		\draw	(p21)						edge[left]			node{$c$}		(p21C);
		
		\draw	(pr-11)						edge[above]			node{$a$}		(pr1);
		\draw	(pr-11)						edge[left]			node[pos=0.25]{$b$}(pr1C);
		\draw	(pr-11)						edge[left]			node{$c$}		(pr-11C);
		
		\draw	(pr1)						edge[left]			node{$c$}		(pr1C);
		\draw	(pr1)						edge[above]			node{$a,b$}	(br);
		
		\draw	(p11C)						edge[below]			node{$a$}		(p21C);
		\draw	(p11C)						edge[left]			node[pos=0.25]{$b,c$}(p21);
		
		\draw	(p21C)						edge[dashed,below]	node{$a$}		(pr-11C);
		
		\draw	(pr-11C)					edge[below]			node{$a$}		(pr1C);
		\draw	(pr-11C)					edge[left]			node[pos=0.25]{$b,c$}(pr1);
		
		\draw	(pr1C)						edge[above,bend left=15]node[pos=0.125]{$a$}	(bc0);
		\draw	(pr1C)						edge[below,bend right=15]node[pos=0.125]{$b$}	(bc2);
		\draw	(pr1C)						edge[below]			node{$c$}		(pc1);
		
		\draw	(pc1)						edge[above]				node[pos=0.25]{$a,c$}(bc0);
		\draw	(pc1)						edge[below]				node[pos=0.25]{$b$}(bc2);

		
		
		\node[state, minimum size=\minSizeSS, accepting]			at (0 *	\vS, -1 * \hS + 0 * \aS - 2 * \lHS)	(p12)	{$p_1^2$};
		\node[state, minimum size=\minSizeSS, accepting]			at (0 *	\vS, -2 * \hS + 0 * \aS - 2 * \lHS)	(p12C)	{$\check{p}_1^2$};
		\node[state, minimum size=\minSizeSS, accepting]			at (1 *	\vS, -1 * \hS + 0 * \aS - 2 * \lHS)	(p22)	{$p_2^2$};
		\node[state, minimum size=\minSizeSS, accepting]			at (1 *	\vS, -2 * \hS + 0 * \aS - 2 * \lHS)	(p22C)	{$\check{p}_2^2$};
		
		\node[state, minimum size=\minSizeSS, accepting]			at (3 *	\vS - 0.375 * \vS, -1 * \hS + 0 * \aS - 2 * \lHS)	(pr-12)	{$p_{r-1}^2$};
		\node[state, minimum size=\minSizeSS, accepting]			at (3 *	\vS - 0.375 * \vS, -2 * \hS + 0 * \aS - 2 * \lHS)	(pr-12C)	{$\check{p}_{r-1}^2$};
		\node[state, minimum size=\minSizeSS, accepting]			at (4 *	\vS - 0.375 * \vS, -1 * \hS + 0 * \aS - 2 * \lHS)	(pr2)	{$p_r^2$};
		\node[state, minimum size=\minSizeSS, accepting]			at (4 *	\vS - 0.375 * \vS, -2 * \hS + 0 * \aS - 2 * \lHS)	(pr2C)	{$\check{p}_r^2$};
		
		\node[state, minimum size=\minSizeSS, accepting]			at (5 *	\vS - 0.375 * \vS, -2 * \hS + 0 * \aS - 2 * \lHS)	(pc2)	{$p_c^2$};
		
		\node[state, minimum size=\minSizeSS, accepting]			at (6 *	\vS - 0.375 * \vS, -1 * \hS + 0 * \aS - 2 * \lHS)	(p+)	{$p_+$};
		\node[state, minimum size=\minSizeSS]						at (6 *	\vS - 0.375 * \vS, -2 * \hS + 0 * \aS - 2 * \lHS)	(p-)	{$p_-$};
		
		
		
		
		
		
		\draw	(p12)						edge[above]			node{$a$}		(p22);
		\draw	(p12)						edge[left]			node[pos=0.25]{$b$}(p22C);
		\draw	(p12)						edge[left]			node{$c$}		(p12C);
		
		\draw	(p22)						edge[dashed,above]	node{$a$}		(pr-12);
		\draw	(p22)						edge[left]			node{$c$}		(p22C);
		
		\draw	(pr-12)						edge[above]			node{$a$}		(pr2);
		\draw	(pr-12)						edge[left]			node[pos=0.25]{$b$}(pr2C);
		\draw	(pr-12)						edge[left]			node{$c$}		(pr-12C);
		
		\draw	(pr2)						edge[above]			node{$a,b$}		(p+);
		\draw	(pr2)						edge[left]			node{$c$}		(pr2C);
		
		\draw	(p12C)						edge[below]			node{$a$}		(p22C);
		\draw	(p12C)						edge[left]			node[pos=0.25]{$b,c$}(p22);
		
		\draw	(p22C)						edge[dashed,below]	node{$a$}		(pr-12C);
		
		\draw	(pr-12C)					edge[below]			node{$a$}		(pr2C);
		\draw	(pr-12C)					edge[left]			node[pos=0.25]{$b,c$}(pr2);
		
		\draw	(pr2C)						edge[above, bend left]node[pos=0.15]{$a,b$}(p-);
		\draw	(pr2C)						edge[below]			node{$c$}		(pc2);
		
		\draw	(pc2)						edge[right]			node{$a,b$}		(p+);
		\draw	(pc2)						edge[below]			node{$c$}		(p-);
		
		\draw	(p+)						edge[loop right]	node{$\Sigma$}	(p+);
		\draw	(p-)						edge[loop right]	node{$\Sigma$}	(p-);
	\end{tikzpicture}
	\caption{Minimal linear safety $\symADFAp$ $\mathcal{A}_r$ for an $r \in \symNatNumGeq{1}$. All $d$-transitions after $p_r$ as well as the one from $p_0$ lead to $p_-$ and are omitted.}
	\label{fig:ar}
\end{figure}

The DFA $\mathcal{A}_r = (Q_r,\Sigma,p_0,\delta_r,F_r)$ of the DFA family $(\mathcal{A}_r)_{r \in \symNatNumGeq{1}}$ is outlined in \cref{fig:ar}.
It is formally defined in \cref{def:ar}, to be found in \cref{subsec:arConstructionProofs}.

Conceptually, the DFA $\mathcal{A}_r$ consists of three parts, to which we refer as rows:
first the \highlightDef{selection row}, consisting of the states $p_0,\dots,p_r,p_c^0$, and then two \highlightDef{parity-check rows}, consisting of the states $p_1^1,\check{p}_1^1,\dots,p_r^1,\check{p}_r^1,p_c^1$ and $p_1^2,\check{p}_1^2,\dots,p_r^2,\check{p}_r^2,p_c^2$, respectively. Additionally, $\mathcal{A}_r$ has an accepting sink $p_+$ and a rejecting sink $p_-$.

The selection row simply ensures that every max-visiting word of $\mathcal{A}_r$ is prefixed by $ud$, where $u \in \{a,b\}^r$ is a \symAbrStr{} and $d$ is one of the two dummy letters (the other being $c$), which are necessary for technical reasons.
Thus, intuitively, when building a max-visiting word, the selection row enforces the selection of some \symAbrStr{} $u$ as a prefix (followed by a single $d$).
When proving the exponential width, we will consider a subset of the max-visiting words of $\mathcal{A}_r$ in which each \symAbrStr{} $u$ corresponds to exactly one max-visiting word, thus arriving at $2^r$ and thereby exponentially many words.

As their name suggests, the two parity-check rows
are designed to check the parity of a \symAbrStr, which is formalized as:

\begin{restatable}{lemma}{lemarParityRows}
	\label{lem:arParityRows}\RestateRemark
	Consider a \symAbrStr{} $u \in \{a,b\}^r$. Let $k \in \{1,2\}$. If $|u|_b \equiv_2 0$, then $\delta_r(\check{p}_r^{k-1},u) = p_r^k$ holds. Else, $\delta_r(\check{p}_r^{k-1},u) = \check{p}_r^k$ holds. \lipicsEnd
\end{restatable}

Note here that $p_r$ serves a double role in $\mathcal{A}_r$: It is part of the selection row, but it is also the designated entry state for the first parity-check row, functioning in this regard similar to $\check{p}_r^1$ with respect to the second parity-check row. Therefore, we denote $p_r$ also by $\check{p}_r^0$.

As \cref{lem:arParityRows} states, the two parity-check rows behave similarly on \symAbrStr{}s $u$, with the reached target state $p_r^k$ or $\check{p}_r^k$ indicating the parity of $u$.
However, the behavior of the target states $p_r^1,\check{p}_r^1$ of the first parity-check row and the target states $p_r^2,\check{p}_r^2$ of the second parity-check row on the letters $a,b$ is exactly reversed:
In the first parity-check row, $p_-$ is entered when reading $a,b$ in $p_r^1$, while one of the states $p_1^2,\check{p}_1^2$ and thereby the second parity-check row is entered when reading $a,b$ in $\check{p}_r^1$;
in the second parity-check row, $p_-$ is entered when reading $a,b$ in $\check{p}_r^2$, while $p_+$ is entered when reading $a,b$ in $p_r^2$.

Thus, when $\mathcal{A}_r$ reads a word $w = u u_1 u_2 u'$, where $u,u_1,u_2,u' \in \{a,b\}^r$ are \symAbrStr{}s, the two parity-check rows can be understood as filters:
The first parity-check row filters out $w$ (meaning $\mathcal{A}_r$ rejects $w$) if $|u_1|_b \equiv_2 0$;
the second parity-check row filters out $w$ if $|u_2|_b \equiv_2 1$.
Thus, such a word $w = u u_1 u_2 u'$ is accepted if and only if $|u_1|_b \equiv_2 1$ and $|u_2|_b \equiv_2 0$, and the best way to look at $\mathcal{A}_r$ is to understand it as a DFA testing this property for words of this form.

\subsection{Compositionality of $\mathcal{A}_r$}
\label{subsec:arCompositionality}
Our goal is to prove that $\mathcal{A}_r$ has exponential width.
We will do so in the subsequent \cref{subsec:arWidthExponential}.
A necessary condition for the exponential width of $\mathcal{A}_r$ is that $\mathcal{A}_r$ is composite.
This we will prove now.

We begin by making the following observation, which can be verified by inspecting \cref{def:ar,fig:ar}:

\begin{restatable}{lemma}{lemarIsMLSADFAp}
	\label{lem:arIsMLSADFAp}\RestateRemark
	The DFA $\mathcal{A}_r$ is a minimal linear safety $\symADFAp$. \lipicsEnd
\end{restatable}

Clearly, $\mathcal{A}_r$ is a safety DFA, with the rejecting sink $p_-$ being its only rejecting state.
Regarding $\mathcal{A}_r$ being a linear $\symADFAp$, note that each of the three rows of $\mathcal{A}_r$ can be fully traversed in exactly
one way.
Namely, the states of the selection row can be fully traversed in the order $p_0,\dots,p_r,p_c^0$ by reading a string $ud$, where $u \in \{a,b\}^r$ is a \symAbrStr.
Similarly, for $k \in \{1,2\}$ and starting in $p_c^{k-1}$, the states of the $k$-th selection row can be fully traversed in the order $p_1^k,\check{p}_1^k,\dots,p_r^k,\check{p}_r^k,p_c^k$ by reading a string in $\opLang{(a+c)c((b+c)c)^{r-1}c}$.
Intuitively, for each row, the respective order describes the "forward direction", while there are no "backward transitions", neither inside of the rows nor from a later row to an earlier one.
Because there are $a$- and $c$-transitions from $p_c^0$ to $p_1^1$ and from $p_c^1$ to $p_1^2$, the three linear orders over the states of the individual rows induce the linear order over all the non-sinks of $\mathcal{A}_r$.
Thus, $\mathcal{A}_r$ is acyclic (disregarding $p_+$) and its non-sinks are linearly ordered, meaning that $\mathcal{A}_r$ is a linear $\symADFAp$.
Lastly, the minimality of $\mathcal{A}_r$ holds because every two different non-sinks $p,p'$ of $\mathcal{A}_r$ occupy different positions in the linear order over the states, immediately implying that the lengths $l,l'$ of the words necessary to fully traverse the remainder of $\mathcal{A}_r$ and enter the rejecting sink differ for them. W.l.o.g.\ let $l > l'$, let $w$ be such a word of length $l$ for $p$, and let $v$ be the prefix of $w$ of length $l'$. Then $\delta_r(p,v)$ is a non-sink, while $\delta_r(p',v)$ is necessarily a sink. Thus, $v$ itself or, if $\delta_r(p',v) = p_+$, a suitable extension of $v$ differentiate $p$ and $p'$. Therefore, $\mathcal{A}_r$ is minimal.
In total, $\mathcal{A}_r$ is a minimal linear safety $\symADFAp$, meaning that \cref{lem:arIsMLSADFAp} holds.
This allows us to exploit in our proofs the results concerning minimal linear safety $\symADFAp$s from \cite{spenner2026deciding} which we restated in \cref{subsec:mlsADFAp}.

With \cref{the:pmADFAMinLinSafeCompositionality,lem:arIsMLSADFAp}, to prove the compositionality of $\mathcal{A}_r$, it is sufficient to prove that $\mathcal{A}_r$ has the \symPPShort. Working towards this, we first specify the set $\opDiffWords{\mathcal{A}_r}$ of the max-visiting words of $\mathcal{A}_r$. Following the above observations about the words on which the rows of $\mathcal{A}_r$ are fully traversed, it is easy to arrive at:

\begin{restatable}{lemma}{lemarMaxVisitingWords}
	\label{lem:arMaxVisitingWords}\RestateRemark
	The following holds:
	\begin{align*}
		\opDiffWords{\mathcal{A}_r} = \opLang{(a+b)^r d \cdot ((a+c)c ((b+c)c)^{r-1}c)^2 \cdot (c+d)}. \tag*{\lipicsEnd}
	\end{align*}
\end{restatable}

Knowing how the max-visiting words of $\mathcal{A}_r$ look like, we continue by stating:

\begin{restatable}{lemma}{lemarMaxVisitingWordsPumpings}
	\label{lem:arMaxVisitingWordsPumpings}\RestateRemark
	For every $w \in \opDiffWords{\mathcal{A}_r}$, the \symPPShort-condition holds for $w,i=1,j=r+1$. \lipicsEnd
\end{restatable}

With \cref{def:pP,lem:pP},
we can rephrase \cref{lem:arMaxVisitingWordsPumpings} as:
For every max-visiting word $w = udv \in \opDiffWords{\mathcal{A}_r}$, where $u \in \{a,b\}^r$ is a \symAbrStr{} and $v \in \opLang{((a+c)c ((b+c)c)^{r-1}c)^2 \cdot (c+d)}$,
we have $\opPump{w}{1,r+1;l} = u^l d v \notin \opLang{\mathcal{A}_r}$ for every $l \in \symNatNum$.

For $l < 4$, this is essentially guaranteed by the fact that we have $\delta_r(p,d) = p_-$ for every $p \in \{p_0, p_r^1, \check{p}_r^1, p_r^2, \check{p}_r^2\}$, which ensures that $p_-$ is entered if the letter $d$ is read "out of place".
For $l \geq 4$, the key is to recall the observation made at the end of \cref{subsec:arConstruction}: The two parity-check rows of $\mathcal{A}_r$ act as filters so that a word $u' u_1 u_2 u''$ with \symAbrStr{}s $u',u_1,u_2,u'' \in \{a,b\}^r$ is accepted if and only if $|u_1|_b \equiv_2 1$ and $|u_2|_b \equiv_2 0$. Because this never holds if $u_1 = u_2$, we get that $\mathcal{A}_r$ enters $p_-$ when reading $u^4$ and therefore rejects $\opPump{w}{1,r+1;l} = u^l d v$ for every $l \geq 4$.

The compositionality of $\mathcal{A}_r$ follows immediately from \cref{the:pmADFAMinLinSafeCompositionality}, \cref{lem:arIsMLSADFAp} and \cref{lem:arMaxVisitingWordsPumpings} and is formalized as:

\begin{restatable}{lemma}{lemarComposite}
	\label{lem:arComposite}\RestateRemark
	The minimal linear safety $\symADFAp$ $\mathcal{A}_r$ is composite. \lipicsEnd
\end{restatable}

With this result in hand, we can begin the actual proof of the exponential width of $\mathcal{A}_r$.

\subsection{Exponential Width of $\mathcal{A}_r$}
\label{subsec:arWidthExponential}
In the previous \cref{subsec:arCompositionality}, we have proven the compositionality of $\mathcal{A}_r$. To this end, we argued that, for every max-visiting word $w \in \opDiffWords{\mathcal{A}_r}$, the \symPPShort-condition holds for $w, i=1, j=r+1$. Now we want to prove that $\mathcal{A}_r$ has exponential width. As already mentioned, we do so by defining a subset $\symDiffWords_r' \subseteq \opDiffWords{\mathcal{A}_r}$ of exponentially many max-visiting words and then argue that, in every decomposition of $\mathcal{A}_r$, every word in $\symDiffWords_r'$ has to be rejected by a different DFA.
Crucial for this argumentation will be that the words in $\symDiffWords_r'$ adhere to a highly restricted form. This allows us to make very precise statements about the rejecting initial runs of DFAs in $\opDecompSetSS{\mathcal{A}_r}$ on the words in $\symDiffWords_r'$.

For the remainder of \cref{sec:widthExponential}, let $\symLinLenVar = \opLinLen{\mathcal{A}_r}$ and $\symCVar = (\symLinLenVar+1) - (r+1)$. With this, we define:

\begin{restatable}{definitionRoman}{defarRelevantWords}
	\label{def:arRelevantWords}\RestateRemark
	We define:
	\begin{align*}
		\symDiffWords_r' = \opLang{(a+b)^r d \cdot c^\symCVar}. \tag*{\lipicsEnd}
	\end{align*}
\end{restatable}

Clearly, we have $\symDiffWords_r' \subseteq \opDiffWords{\mathcal{A}_r}$ and $\opSize{\symDiffWords_r} = 2^{r}$.
Further, the mentioned highly restricted form of the words in $\symDiffWords_r'$ is apparent: Every word in $\symDiffWords_r'$ begins with a \symAbrStr{} $u \in \{a,b\}^r$, followed by a single $d$ and then $c^\symCVar$. The prefix $ud$ is used to fully traverse the selection row and is the part where the words in $\symDiffWords_r'$ differ. The suffix $c^\symCVar$ is used to fully traverse the two parity-check rows and is identical for every word in $\symDiffWords_r'$.

With \cref{lem:arMaxVisitingWordsPumpings} and $\symDiffWords_r' \subseteq \opDiffWords{\mathcal{A}_r}$, we have already established that, for every $w \in \symDiffWords_r'$, the \symPPShort-condition holds for $w, i=1, j=r+1$. A first important observation is that it holds only for $i=1, j=r+1$ (and no other values $i,j \in \{1,\dots,\symLinLenVar+1\}, i<j$), formalized as:

\begin{restatable}{lemma}{lemarRelevantWordsPumpings}
	\label{lem:arRelevantWordsPumpings}\RestateRemark
	For every $w \in \symDiffWords_r'$ and every $i,j \in \{1,\dots,\symLinLenVar+1\},i<j$ with $i \neq 1$ or $j \neq r+1$,
	it holds that $\delta_r(p_0,\opPump{w}{i,j;0}) \neq p_-$,
	meaning that the \symPPShort-condition does not hold for $w,i,j$. \lipicsEnd
\end{restatable}

\begin{proofsketch}
	For a word $w = udc^\symCVar \in \symDiffWords_r'$ with $u \in \{a,b\}^r$ and values $i,j \in \{1,\dots,\symLinLenVar+1\},i<j$, the pumping $\opPump{w}{i,j;0}$ simply removes a substring of $w$.
	For $i > r+1$, the removed substring consists only of $c$'s, so that $\opPump{w}{i,j;0} = udc^x$ for some $x < \symCVar$. Thus, the initial run of $\mathcal{A}_r$ on  $\opPump{w}{i,j;0} = udc^x$ is \symRunIdent{} to the one on $w = udc^\symCVar$ until it stops while traversing the parity-check rows and before entering $p_-$.
	For $1 < i \leq r+1$ as well as for $i = 1$ and $j \neq r+1$, the pumping $\opPump{w}{i,j;0}$ removes some part of the prefix $ud$ (and potentially also some part of the suffix $c^\symCVar$). The result is that when $\mathcal{A}_r$ reads $\opPump{w}{i,j;0}$, a $c$ or a $d$ is read "out of place": Either a $c$ is read in one of the states $p_0,\dots,p_r$, or a $d$ is read in one of the states $p_1,\dots,p_{r-1}$, both of which results in entering $p_+$.
	In total, we have  $\delta_r(p_0,\opPump{w}{i,j;0}) \neq p_-$ for every $i,j \in \{1,\dots,\symLinLenVar+1\},i<j$ with $i \neq 1$ or $j \neq r+1$, meaning that the pumping $\opPump{w}{i,j;0}$ witnesses that the \symPPShort-condition does not hold for $w,i,j$.
\end{proofsketch}

Now we use our insides regarding the words in $\symDiffWords_r'$ up to this point to make first statements about the rejecting initial runs of DFAs in $\opDecompSetSS{\mathcal{A}_r}$ on the words in $\symDiffWords_r'$.

With \cref{lem:arComposite}, we know that, for every $w = udc^\symCVar \in \symDiffWords_r'$, there is a $\mathcal{B} \in \opDecompSetSS{\mathcal{A}_r}$ with $w \notin \opLang{\mathcal{B}}$. Indeed, \cite[Definition A.6]{spenner2026deciding} tells us how such a $\mathcal{B}$ can look like: Essentially, we can start out with the DFA rejecting exactly the words in $\{wv \mid v \in \Sigma^*\}$ and then merge its initial state with the state reached after reading $u$. The resulting $\mathcal{B}$ rejects exactly the words in $\{u^l d c^\symCVar v \mid v \in \Sigma^*, l \in \symNatNum\}$.

This construction for $\mathcal{B}$ is only possible because, with  \cref{lem:arMaxVisitingWordsPumpings}, the \symPPShort-condition holds for $w,i=1,j=r+1$. Because $\opSize{\mathcal{B}} < \opSize{\mathcal{A}_r}$, the initial run of $\mathcal{B}$ on $w$ has to visit some state twice before entering the rejecting sink, and, with the \symPPShort-condition holding for $w,i=1,j=r+1$, this state can be the initial state, which is revisited after reading $u$.

Now \cref{lem:arRelevantWordsPumpings} tells us that the \symPPShort-condition does not hold for $w,i,j$ with $i \neq 1$ or $j \neq r+1$.
With this, for every $\mathcal{B} \in \opDecompSetSS{\mathcal{A}_r}$ with $w \notin \opLang{\mathcal{B}}$, exactly one state appears twice in the initial run $\symRun$ of $\mathcal{B}$ on $w$: the initial state, which is revisited after reading $u$.
Consequently, exactly $\symLinLenVar+1$ distinct states have to appear in $\symRun$: the initial state (visited twice), the rejecting sink (entered only on the last letter), and $\symLinLenVar-1$ further accepting non-sinks (each visited once).
Additionally, $\mathcal{B}$ possesses an accepting sink (naturally, not visited), meaning that $\opSize{\mathcal{B}} = \symLinLenVar + 2$, the maximum possible size.

We formalize these first statements about the rejecting initial runs of DFAs in $\opDecompSetSS{\mathcal{A}_r}$ on the words in $\symDiffWords_r'$ as:

\begin{restatable}{lemma}{lemarDecompStateRepetition}
	\label{lem:arDecompStateRepetition}\RestateRemark
	Let $w = \sigma_1 \dots \sigma_{\symLinLenVar+1} \in \symDiffWords_r'$ and let $\mathcal{B} = (S, \Sigma, s_I, \eta, G) \in \opDecompSetSS{\mathcal{A}_r}$ with $w \notin \opLang{\mathcal{B}}$.
	Let $\symRun = s_0, \sigma_1, s_1, \dots, \sigma_{\symLinLenVar+1}, s_{\symLinLenVar+1}$ be the initial run of $\mathcal{B}$ on $w$.
	Let $s_+$ be the accepting sink of $\mathcal{B}$.
	Then the following assertions hold:
	\begin{romanenumerate}
		\item $s_+$ does not appear in $\symRun$.
		\item $s_I$ appears exactly twice in $\symRun$, with $s_0 = s_I = s_r$.
		\item $|S| = \symLinLenVar + 2$, and every state in $S \setminus \{s_I,s_+\}$ appears exactly once in $\symRun$. \lipicsEnd
	\end{romanenumerate}
\end{restatable}

We use the insights stated in \cref{lem:arDecompStateRepetition} to make an even more precise statement regarding the rejecting initial runs of DFAs in $\opDecompSetSS{\mathcal{A}_r}$ on the words in $\symDiffWords_r'$:

\begin{restatable}{lemma}{lemarDecompDifferentRuns}
	\label{lem:arDecompDifferentRuns}\RestateRemark
	Let $w, w' \in \symDiffWords_r'$.
	Let $\mathcal{B} \in \opDecompSetSS{\mathcal{A}_r}$ with $w,w' \notin \opLang{\mathcal{B}}$.
	Let $\symRun$ be the initial run of $\mathcal{B}$ on $w$ and let $\symRun'$ be the initial run of $\mathcal{B}$ on $w'$. Then $\symRun$ and $\symRun'$ are \symRunIdent. \lipicsEnd
\end{restatable}

\begin{proofsketch}
	Let $\mathcal{B} = (S,\Sigma,s_I,\eta,G) \in \opDecompSetSS{\mathcal{A}_r}$ reject two different words $w = \sigma_1\dots\sigma_{\symLinLenVar+1}, w' = \sigma_1'\dots\sigma_{\symLinLenVar+1}' \in \symDiffWords_r'$, with initial runs $\symRun = s_0, \sigma_1, s_1, \dots, \sigma_{\symLinLenVar+1}, s_{\symLinLenVar+1}$ and $\symRun' = s_0', \sigma_1', s_1', \dots, \sigma_{\symLinLenVar+1}', s_{\symLinLenVar+1}'$.
	Towards a contradiction, assume that $\symRun$ and $\symRun'$ are not \symRunIdent.
	
	Let $x$ be the minimum value in $\{0,\dots,\symLinLenVar+1\}$ with $s_x \neq s_x'$. 
	With \cref{lem:arRelevantWordsPumpings} Assertion (ii), we have $s_0 = s_I = s_0'$ and $s_r = s_I = s_r'$. 
	Further, we clearly also have $s_{\symLinLenVar+1} = s_{\symLinLenVar+1}'$, with both being the rejecting sink (the only rejecting state). Thus, we have $x \in \{0,\dots,\symLinLenVar+1\} \setminus \{0,r,\symLinLenVar+1\}$.
	And lastly, with \cref{lem:arRelevantWordsPumpings} Assertion (iii), $s_x$ also appears in $\symRun'$, meaning that there is a $y \in \{0,\dots,\symLinLenVar+1\} \setminus \{0,r,\symLinLenVar+1\}, x<y$ with $s_x = s_y'$.
	
	We can now define $w'' = \sigma_1 \dots \sigma_x \sigma_{x+1}' \dots \sigma_{\symLinLenVar+1}'$. With $w, w' \in \symDiffWords_r'$, we clearly also have $w'' \in \symDiffWords_r'$. But using $s_x = s_y'$, we can prove $\eta(s_I, \opPump{w''}{x+1,y+1;0}) = \eta(s_I, w') \notin G$.
	For this, note that $\opPump{w''}{x+1,y+1;0} = \sigma_1 \dots \sigma_x \sigma_{y+1}' \dots \sigma_{\symLinLenVar+1}'$.
	
	Thus, $\mathcal{B}$ rejects the pumping $\opPump{w''}{x+1,y+1;0}$. However, together, $x,y \in \{0,\dots,\symLinLenVar+1\} \setminus \{0,r,\symLinLenVar+1\}$ and \cref{lem:arRelevantWordsPumpings} imply that $\opPump{w''}{x+1,y+1;0}$ is accepted by $\mathcal{A}_r$, yielding a contradiction: $\opPump{w''}{x+1,y+1;0}$ witnesses $\opLang{\mathcal{A}_r} \not\subseteq \opLang{\mathcal{B}}$.
\end{proofsketch}

We have everything to take the final step towards proving the exponential width of $\mathcal{A}_r$.

\begin{restatable}{lemma}{lemarDecompDifferentWords}
	\label{lem:arDecompDifferentWords}\RestateRemark
	Let $\mathcal{B} \in \opDecompSetSS{\mathcal{A}_r}$.
	Then there is at most one $w \in \symDiffWords_r'$ with $w \notin \opLang{\mathcal{B}}$. \lipicsEnd
\end{restatable}

\begin{proofsketch}
	Let $\mathcal{B} = (S,\Sigma,s_I,\eta,G) \in \opDecompSetSS{\mathcal{A}_r}$ and let $w = udc^\symCVar = \sigma_1\dots\sigma_{\symLinLenVar+1}, w' = u'dc^\symCVar = \sigma_1'\dots\sigma_{\symLinLenVar+1}' \in \symDiffWords_r'$ with $w \neq w'$, where $u, u' \in \{a,b\}^r$. Let $\symRun = s_0, \sigma_1, s_1, \dots, \sigma_{\symLinLenVar+1}, s_{\symLinLenVar+1}$ and $\symRun' = s_0', \sigma_1', s_1', \dots, \sigma_{\symLinLenVar+1}', s_{\symLinLenVar+1}'$ be the initial runs of $\mathcal{B}$ on $w$ and $w'$. Towards a contradiction, assume that $w, w' \notin \opLang{\mathcal{B}}$.
	
	With $udc^\symCVar = w \neq w' = u'dc^\symCVar$, there is an $x \in \{1,\dots,r\}$ with $\sigma_x \neq \sigma_x'$. We define $u'' = \sigma_1 \dots \sigma_{x-1} \sigma_x' \sigma_{x+1} \dots \sigma_r$. Clearly, we have $|u|_b \not\equiv_2 |u''|_b$.
	
	Let $s_0'',\dots,s_r''$ be the states of the initial run of $\mathcal{B}$ on $u''$.
	With \cref{lem:arDecompDifferentRuns}, the initial runs $\symRun$ and $\symRun'$ are \symRunIdent. In particular, $s_0,\dots,s_r = s_0',\dots,s_r'$ holds. Using this, it is possible to prove that $s_0,\dots,s_r = s_0'',\dots,s_r''$ holds as well.
	
	With this result in hand, we now construct a word $\hat{w} \notin \opLang{\mathcal{A}_r} \setminus \opLang{\mathcal{B}}$, thereby arriving at a contradiction.
	We assume $|u|_b \equiv_2 1$, which implies $|u''|_b \equiv_2 0$, and define $\hat{w} = uuu''udc^\symCVar$.
	(The case $|u|_b \equiv_2 0$, implying $|u''|_b \equiv_2 1$, is virtually identical. There, we define $\hat{w} = uu''uudc^\symCVar$.)
	
	As outlined at the end of \cref{subsec:arConstruction}, the idea behind the design of $\mathcal{A}_r$ is to check, for concatenations $\acute{u} u_1 u_2 \grave{u}$ of \symAbrStr{}s $\acute{u},u_1,u_2,\grave{u} \in \{a,b\}^r$, whether $|u_1|_b \equiv_2 1$ and $|u_2|_b \equiv_2 0$ holds: If this holds, $\mathcal{A}_r$ enters $p_+$ and accepts; else, it enters $p_-$ and rejects.
	Here, we have defined $\hat{w}$ so that it is prefixed by such a concatenation $uuu''u$. And because $|u|_b \equiv_2 1$ and $|u''|_b \equiv_2 0$ holds by assumption, $\mathcal{A}_r$ enters $p_+$ when reading $uuu''u$. Thus, $\hat{w} \in \opLang{\mathcal{A}_r}$ holds.
	
	To argue that $\hat{w} \notin \opLang{\mathcal{B}}$ holds, we use that we have $s_0 = s_I = s_r$ with \cref{lem:arDecompStateRepetition} Assertion (ii). With $s_0,\dots,s_r = s_0'',\dots,s_r''$, we then also have $s_0'' = s_I = s_r''$. Therefore, when reading $\hat{w}$, the DFA $\mathcal{B}$ revisits $s_I$ after reading the prefixes $u$, $uu$ and $uuu''$ of $\hat{w}$. Thus, we have $\eta(s_I,\hat{w}) = \eta(s_I,uuu''udc^\symCVar) = \eta(s_I,udc^\symCVar) = \eta(s_I,w) \notin G$, meaning $\hat{w} \notin \opLang{\mathcal{B}}$.
	
	Thus, we have arrived at a contradiction: $\hat{w}$ witnesses $\opLang{\mathcal{A}_r} \not\subseteq \opLang{\mathcal{B}}$.
\end{proofsketch}

Now we have everything we need to prove \cref{the:widthExponential}.

\begin{proof}[Proof of \cref{the:widthExponential}]
	We prove the properties outlined in \cref{the:widthExponential} for $\mathcal{A}_r$, thereby proving that the family $(\mathcal{A}_r)_{r \in \symNatNumGeq{1}}$ witnesses \cref{the:widthExponential}.
	
	First, $\mathcal{A}_r$ is defined over the alphabet $\Sigma = \{a,b,c,d\}$, that is, over an alphabet of size four.
	Second, with \cref{lem:arComposite}, the DFA $\mathcal{A}_r$ is composite.
	And third, we clearly have $\opSize{\mathcal{A}_r} = 5r+6$.
	
	Further, fourth, every word in $\symDiffWords_r'$ is rejected by $\mathcal{A}_r$. And with \cref{lem:arDecompDifferentWords}, in every decomposition of $\mathcal{A}_r$, every word in $\symDiffWords_r'$ has to be rejected by a different DFA. Thus, we have $\opWidth{\mathcal{A}_r} \geq \opSize{\symDiffWords_r'} = 2^r$.
	
	And lastly, fifth, with \cref{lem:arDecompStateRepetition} Assertion (iii), every DFA $\mathcal{B} \in \opDecompSetSS{\mathcal{A}_r}$ rejecting a word in $\symDiffWords_r'$ has to have exactly size $\symLinLenVar+2 = \opSize{\mathcal{A}_r}-1$, which is the maximum possible size for a DFA in a decomposition of $\mathcal{A}_r$.
	
	We have proven all the properties outlined in \cref{the:widthExponential} for $\mathcal{A}_r$, thereby proving that the family $(\mathcal{A}_r)_{r \in \symNatNumGeq{1}}$ witnesses \cref{the:widthExponential}. The proof is complete.
\end{proof}

\section{The Width of Finite Languages}
\label{sec:widthFiniteLanguages}
\cref{sec:widthExponential} showed the existence of DFAs with exponential width.
In light of this, it is natural to ask which DFA classes have (at most) polynomial width.
This is known to be the case for
unary DFAs (tight sublogarithmic upper bound for the width) \cite[Thereoms 11 and 12]{jecker2020unary},
commutative permutation DFAs (linear upper and sublinear lower bound) \cite[Theorem 10]{jecker2021decomposing},
and DFAs recognizing ideals (upper bound linear in the alphabet size, apparently no lower bound) \cite[Theorem 15]{berry2026decomposition}.
Here, we prove a polynomial upper bound for the width of \symADFA{}s, and additionally provide a linear lower bound.

The compositionality of \symADFA{}s, and thereby of finite languages, was characterized in \cite{spenner2023decomposing}. However, \cite{spenner2023decomposing} did not consider the width of finite languages. Indeed, all three decompositions offered in the proofs of \cite[Claim 3.2 (a), (c), and (d)]{spenner2023decomposing} use exponentially many DFAs, meaning that \cite{spenner2023decomposing} implicitly establishes only an exponential upper bound for the width of finite languages.
Further, \cite{spenner2023decomposing} does not provide a lower bound.

We prove a polynomial upper bound for the width of finite languages, which in particular depends only on the index of the finite language and not on the alphabet size:

\begin{restatable}{theorem}{thewidthFiniteLanguagesUpper}
	\label{the:widthFiniteLanguagesUpper}\RestateRemark
	There is a constant $c$ such that
	$\opWidth{L} \leq c \cdot \opInd{L}^2 \log(\opInd{L})$
	holds for every composite finite language $L$ over alphabet $\Sigma$. \lipicsEnd
\end{restatable}

Additionally, we prove the existence of finite languages with linear width:

\begin{restatable}{theorem}{thewidthFiniteLanguagesLower}
	\label{the:widthFiniteLanguagesLower}\RestateRemark
	There is a family of composite finite languages
	$(\opBreveInd{L}{m})_{m \in \symNatNum}$
	over an alphabet of size two such that
	$\opInd{\opBreveInd{L}{m}} = 4m+7$
	and
	$\opWidth{\opBreveInd{L}{m}} \geq m+1$
	hold for every $m \in \symNatNum$. \lipicsEnd
\end{restatable}

\subsection{A Polynomial Upper Bound for the Width of Finite Languages}
\label{subsec:widthFiniteLanguagesUpper}
As mentioned, the compositionality of \symADFA{}s and thereby of finite languages was characterized in \cite{spenner2023decomposing}.
In particular, Claim 3.2 in \cite{spenner2023decomposing} establishes five categories of \symADFA{}s, so that every \symADFA{} falls into one of these categories, and proves primality for two and compositionality for the remaining three of them.
To prove compositionality, Appendix A in \cite{spenner2023decomposing} outlines, for each of the three categories, a decomposition of the \symADFA{}s of the respective category. However, for each category, the outlined decomposition uses exponentially many DFAs.
We prove \cref{the:widthFiniteLanguagesUpper} by improving the decomposition for each of the three categories.
Our goal is a polynomial upper bound, independent of the alphabet size, with small exponents. We achieve the independence of the alphabet size and reach a linear upper bound for two categories, with the upper bound stated in \cref{the:widthFiniteLanguagesUpper} remaining only for the third.
A detailed discussion with proofs for every category is given in \cref{sec:widthFiniteLanguagesUpperProofs}. Here, due to space restriction, we only give a brief overview.

Broadly speaking, we make two kinds of improvements.
Firstly, we completely replace some DFA constructions used in \cite{spenner2023decomposing}, in particular the ones contributing exponentially many DFAs.
As an example for a complete replacement, in the proof of \cite[Claim 3.2 (a)]{spenner2023decomposing}, the decomposition deals with an exponentially large set of words $w$ it has to reject
by using for each a separate DFA $\mathcal{A}_w$ for the required rejection.
The improved decomposition uses only one DFA per state of the given \symADFA{} to reject these words, thus only linearly many.

And secondly, we retain but modify the four most complicated DFA constructions, used in the proof of \cite[Claim 3.2 (c)]{spenner2023decomposing}, to make the number of DFAs they contribute independent of the alphabet size.

\subsection{Finite Languages with Linear Width}
\label{subsec:widthFiniteLanguagesLower}
Our approach for the proof of \cref{the:widthFiniteLanguagesLower} is similar to the one for \cref{the:widthExponential}:
We define a family of composite minimal \symADFA{}s and thereby of composite finite languages; we specify, for each \symADFA{} of the family, a set of rejected words; we prove statements about the initial runs on them; and lastly we prove that, in every decomposition, each of these words has to be rejected by a different DFA.

\begin{figure}[t] 
	\centering
	\begin{tikzpicture}[
		node distance = 0.325cm and 1cm,
		every state/.style={minimum size=0.825cm}
	]
		\scriptsize
		\node[state, initial, accepting] 					(q0) 			{$q_0$};
		\node[state, right=of q0, accepting]				(q1)			{$q_1$};
		\node[state, right=of q1, accepting]				(q2)			{$q_{0,0}$};
		\node[state, right=of q2, accepting]				(q3)			{$q_{0,1}$};
		\node[state, right=of q3, accepting]				(q4)			{$q_{0,2}$};
		\node[state, right=of q4, accepting]				(q5)			{$q_{0,3}$};
		\node[state, right=of q5, accepting]				(q6)			{$q_{1,0}$};
		
		\node[below=of q2, draw=none]						(emptyNode0)	{};
		\node[below=of q3]									(dotsNode00)	{\dots};
		\node[below=of q4]									(dotsNode01)	{\dots};
		\node[below=of q5]									(dotsNode02)	{\dots};
		
		\node[state, below=of emptyNode0, accepting]		(q4i+2)		{$q_{i,0}$};
		\node[state, right=of q4i+2, accepting]				(q4i+3)		{$q_{i,1}$};
		\node[state, right=of q4i+3, accepting]				(q4i+4)		{$q_{i,2}$};
		\node[state, right=of q4i+4, accepting]				(q4i+5)		{$q_{i,3}$};
		\node[state, right=of q4i+5, accepting]				(q4ip1+2)	{$q_{i+1,0}$};
		
		\node[below=of q4i+2, draw=none]					(emptyNode1)	{};
		\node[below=of q4i+3]								(dotsNode10)	{\dots};
		\node[below=of q4i+4]								(dotsNode11)	{\dots};
		\node[below=of q4i+5]								(dotsNode12)	{\dots};
		
		\node[state, below=of emptyNode1, accepting]		(q4m+2)		{$q_{m,0}$};
		\node[state, right=of q4m+2, accepting]				(q4m+3)		{$q_{m,1}$};
		\node[state, right=of q4m+3, accepting]				(q4m+4)		{$q_{m,2}$};
		\node[state, right=of q4m+4, accepting]				(q4m+5)		{$q_{m,3}$};
		\node[state, right=of q4m+5]						(q4mp1+2)	{$q_{m+1,0}$};
		
		\draw	(q0)	edge[bend right, below]				node[pos=0.375]{$a$}	(q2);
		\draw	(q0)	edge[above]							node{$b$}				(q1);
		
		\draw	(q1)	edge[above]							node{$a$}				(q2);
		\draw	(q1)	edge[bend right, below]				node[pos=0.375]{$b$}	(q3);
		
		\draw	(q2)	edge[above]							node{$a$}				(q3);		
		\draw	(q2)	edge[looseness=0.20, out=45, in=135, above]node[pos=0.1]{$b$}(q6);
		
		\draw	(q3)	edge[above]							node{$a,b$}				(q4);
		
		\draw	(q4)	edge[above]							node{$a,b$}				(q5);
		
		\draw	(q5)	edge[above]							node{$a,b$}				(q6);
		
		\draw	(q4i+2)	edge[above]							node{$a$}				(q4i+3);		
		\draw	(q4i+2)	edge[looseness=0.20, out=45, in=135, above]node[pos=0.1]{$b$}(q4ip1+2);
		
		\draw	(q4i+3)	edge[above]							node{$a,b$}				(q4i+4);
		
		\draw	(q4i+4)	edge[above]							node{$a,b$}				(q4i+5);
		
		\draw	(q4i+5)	edge[above]							node{$a,b$}				(q4ip1+2);
		
		\draw	(q4m+2)	edge[above]							node{$a$}				(q4m+3);		
		\draw	(q4m+2)	edge[looseness=0.20, out=45, in=135, above]node[pos=0.1]{$b$}(q4mp1+2);
		
		\draw	(q4m+3)	edge[above]							node{$a,b$}				(q4m+4);
		
		\draw	(q4m+4)	edge[above]							node{$a,b$}				(q4m+5);
		
		\draw	(q4m+5)	edge[above]							node{$a,b$}				(q4mp1+2);
		
		\draw	(q4mp1+2)	edge[loop right]				node{$a,b$}				(q4mp1+2);
	\end{tikzpicture}
	\caption{
		Non-trivial minimal linear \symADFA{} $\opBreveInd{\mathcal{A}}{m}$ for $m \in \symNatNum$.
		The right-most state in a row is identical to the left-most state in the next row.
	}
	\label{fig:breveAm}
\end{figure}
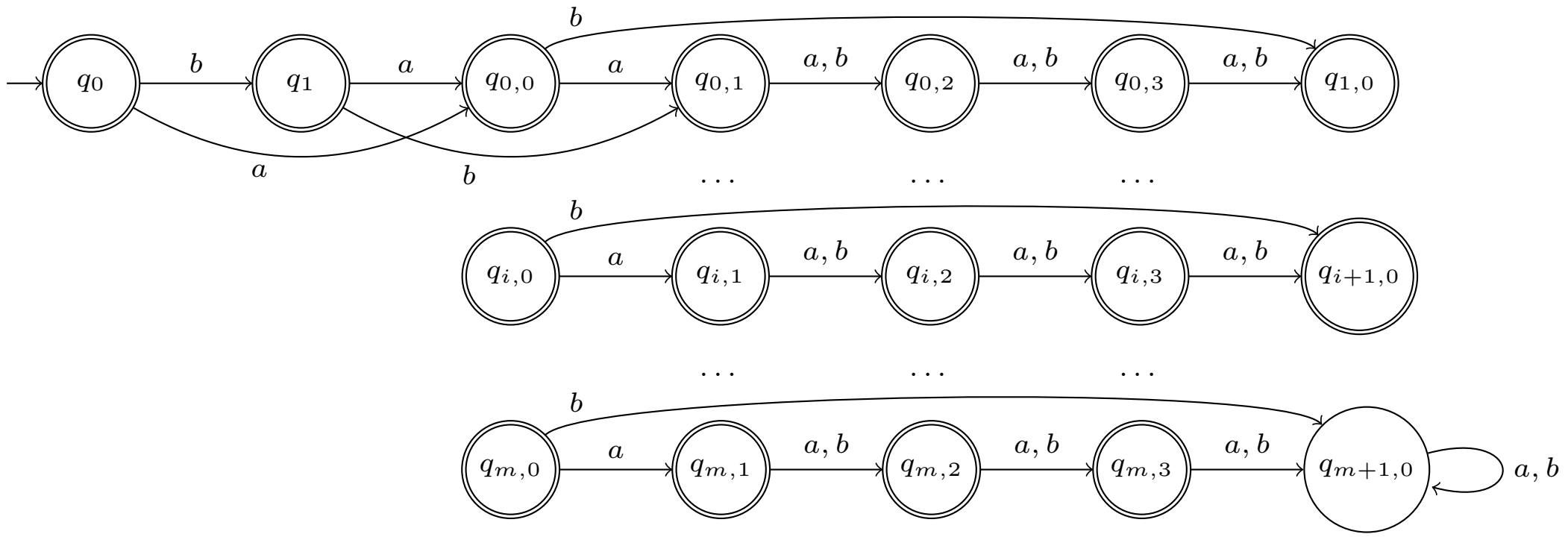

For the remainder of \cref{subsec:widthFiniteLanguagesLower}, let $m \in \symNatNum$ and $\Sigma = \{a,b\}$.
The DFA $\opBreveInd{\mathcal{A}}{m} = (\breve{Q}_m, \Sigma,q_0, \breve{\delta}_m, \breve{F}_m)$ is outlined in \cref{fig:breveAm}. It is formally defined in \cref{def:breveAm}, to be found in \cref{sec:widthFiniteLanguagesLowerProofs}. We define $\opBreveInd{L}{m} = \opLang{\opBreveInd{\mathcal{A}}{m}}$.

It is easy to verify that $\opBreveInd{\mathcal{A}}{m}$ is a non-trivial minimal \symADFA{} with $\opSize{\opBreveInd{\mathcal{A}}{m}} = 4m+7$.
And with the characterization of the compositionality of \symADFA{}s in \cite[Theorem 3.1 and Claim 3.2]{spenner2023decomposing}, it is also possible to verify that $\opBreveInd{\mathcal{A}}{m}$ is composite
(see \cref{lem:breveAm_compositionality}).
What remains to be done is to prove the linear width of $\opBreveInd{\mathcal{A}}{m}$.
Towards this, we define $m+1$ words as follows:

\begin{restatable}{definitionRoman}{defbrevewmi}
	\label{def:brevewmi}\RestateRemark
	For every $i \in \{0,\dots,m\}$, we define:
	\begin{align*}
		\opBreveInd{w}{m,i} = baa^{4i}ba^{4(m-i)}. \tag*{\lipicsEnd}
	\end{align*}
\end{restatable}

Let $i \in \{0,\dots,m\}$. We begin by making two easily verifiable but important observations regarding $\opBreveInd{w}{m,i}$.
Firstly, as desired, we have $\opBreveInd{w}{m,i} \notin \opBreveInd{L}{m}$.
This means that, in every decomposition of $\opBreveInd{\mathcal{A}}{m}$, there has to be some DFA rejecting $\opBreveInd{w}{m,i}$.
And secondly, for every $r,s \in \{1,\dots,4m+4\}, r < s$, there is an $l \in \symNatNum$ so that the pumping $\opPump{\opBreveInd{w}{m,i}}{r,s;l}$ is accepted by $\opBreveInd{\mathcal{A}}{m}$.
For $r=1, s=2$, this is witnessed by $l=2$, and for every other $r,s$, this is witnessed by $l=0$.
This second observation implies:

\begin{restatable}{lemma}{lembrevewmiobsRun}
	\label{lem:brevewmi_obsRun}\RestateRemark
	Let $i \in \{0,\dots,m\}$. Let $\mathcal{B} = (S,\Sigma,s_I,\eta,G) \in \opDecompSet{\opBreveInd{\mathcal{A}}{m}}$. If $\opBreveInd{w}{m,i} \notin \opLang{\mathcal{B}}$, then no state appears more than once in the initial run of $\mathcal{B}$ on $\opBreveInd{w}{m,i}$.
	\lipicsEnd
\end{restatable}

\begin{proofsketch}
	Let $i \in \{0,\dots,m\}$ and $\mathcal{B} = (S,\Sigma,s_I,\eta,G) \in \opDecompSet{\opBreveInd{\mathcal{A}}{m}}$. Towards a proof by contraposition, assume that some state appears at least twice in the initial run of $\mathcal{B}$ on $\opBreveInd{w}{m,i}$. Clearly, then there are $r,s \in \{1,\dots,4m+4\}, r < s$ with $\eta(s_I,\opBreveInd{w}{m,i}) = \eta(s_I,\opPump{\opBreveInd{w}{m,i}}{r,s;l})$ for all $l \in \symNatNum$. However, the observation from above implies $\opPump{\opBreveInd{w}{m,i}}{r,s;l} \in \opBreveInd{L}{m} \subseteq \opLang{\mathcal{B}}$ for some $l$, which then also means $\opBreveInd{w}{m,i} \in \opLang{\mathcal{B}}$.
\end{proofsketch}

\cref{lem:brevewmi_obsRun} leads us to the central lemma towards \cref{the:widthFiniteLanguagesLower}:

\begin{restatable}{lemma}{lembrevewmiBrevewmj}
	\label{lem:brevewmiBrevewmj}\RestateRemark
	Let $\mathcal{B} \in \alpha(\opBreveInd{\mathcal{A}}{m})$.
	Then there is at most one $i \in \{0,\dots,m\}$ with $\opBreveInd{w}{m,i} \notin \opLang{\mathcal{B}}$. \lipicsEnd
\end{restatable}

\begin{proofsketch}
	Let $\mathcal{B} = (S,\Sigma,s_I,\eta,G) \in \alpha(\opBreveInd{\mathcal{A}}{m})$.
	Towards a contradiction, assume that there are $i,j \in \{0,\dots,m\}, i < j$ with $\opBreveInd{w}{m,i},\opBreveInd{w}{m,j} \notin \opLang{\mathcal{B}}$.
	Note that $i<j$ means that $\opBreveInd{w}{m,i}, \opBreveInd{w}{m,j}$ share the prefix $baa^{4i}$, then diverge with $baa^{4i}b$ for $\opBreveInd{w}{m,i}$ and $baa^{4i}a$ for $\opBreveInd{w}{m,j}$.
	
	Let $Q_i$ be the set of states appearing in the initial run of $\mathcal{B}$ on $\opBreveInd{w}{m,i}$.
	With $\opSize{\mathcal{B}} <  \opSize{\opBreveInd{\mathcal{A}}{m}} = 4m+7$, $|\opBreveInd{w}{m,i}| = 4m+3$ and \cref{lem:brevewmi_obsRun}, we have $|S \setminus Q_i| \leq 2$.
	
	Note that, with \cref{lem:brevewmi_obsRun} and $|S \setminus Q_i| \leq 2$, there are at most two prefixes $v$ of $\opBreveInd{w}{m,j}$ with $\eta(s_I,v) \notin Q_i$, implying $\eta(s_I,baa^{4i}a^{x}) \in Q_i$ for some $x \in \{1,2,3\}$.
	
	And note further that, again with \cref{lem:brevewmi_obsRun}, this state $\eta(s_I,baa^{4i}a^{x})$ can appear in the initial run of $\mathcal{B}$ on $\opBreveInd{w}{m,i}$ only after the shared prefix $baa^{4i}$ is read, as otherwise the state $\eta(s_I,baa^{4i}a^{x})$ would appear twice in the initial run of $\mathcal{B}$ on $\opBreveInd{w}{m,j}$: a first time in the run up to the shared prefix $baa^{4i}$, a second time for $baa^{4i}a^{x}$. Thus, we have $\eta(s_I,baa^{4i}a^{x}) = \eta(s_I,baa^{4i}ba^{y})$ for some $y \in \{0,\dots,4(m-i)\}$.
	
	With $\eta(s_I,baa^{4i}a^{x}) = \eta(s_I,baa^{4i}ba^{y})$,
	we get
	$
			\eta(s_I,\opBreveInd{w}{m,i})
	=		\eta(
				\eta(s_I,baa^{4i}ba^{y}), a^{4(m-i) - y}
			)
	=		\eta(
				\eta(s_I,baa^{4i}a^{x}), a^{4(m-i) - y}
			)
	=		\eta(s_I,baa^{4m + x - y})
	$,
	which means $baa^{4m + x - y} \notin \opLang{\mathcal{B}}$.
	But with $4m+x-y \leq 4m+3$, we have $baa^{4m + x - y} \in \opBreveInd{L}{m}$.
	We have arrived at a contradiction.
\end{proofsketch}

To summarize, $\opBreveInd{\mathcal{A}}{m}$ is a composite minimal \symADFA{} with $\opSize{\opBreveInd{\mathcal{A}}{m}} = 4m+7$ rejecting the $m+1$ words $\opBreveInd{w}{m,0},\dots,\opBreveInd{w}{m,m}$. And with \cref{lem:brevewmiBrevewmj}, in every decomposition of $\opBreveInd{\mathcal{A}}{m}$, each of these words has to be rejected by a different DFA in $\alpha(\opBreveInd{\mathcal{A}}{m})$, which implies $\opWidth{\opBreveInd{\mathcal{A}}{m}} \geq m+1$. Thus, the language family $(\opBreveInd{L}{m})_{m \in \symNatNum}$ induced by the \symADFA{}s $\opBreveInd{\mathcal{A}}{m}$ witnesses \cref{the:widthFiniteLanguagesLower}.

\section{Discussion}
\label{sec:discussion}
It is known that \probPrimeDFA{} is \fontComplexityClass{NP}-hard \cite[Theorem 3.1]{spenner2026deciding} and in \fontComplexityClass{ExpSpace} \cite[Theorem 2.4]{kupferman2015prime}, the latter being the upper bound derived from the number of DFAs at all usable in the decomposition of a given DFA. Established over 10 years ago, an improvement of this upper bound still proves elusive.
A longstanding conjecture was that the width of DFAs could be bounded polynomially, which would have delivered a simple \fontComplexityClass{PSpace}-algorithm \cite[Section 4]{kupferman2015prime}.
This paper refuted this conjecture by proving the existence of a family of composite DFAs with exponential width, thereby showing that such an algorithm is not feasible.

However, this result does not rule out the possibility of improving the upper bound for \probPrimeDFA{}.
Indeed, it is known that \probPrimeDFA{} restricted to the class of DFAs used to prove the exponential width (namely, minimal linear safety $\symADFAp$s) is \fontComplexityClass{NP}-complete \cite[Theorem 3.13]{spenner2026deciding}.
Thus, it is possible to detect the compositionality of a DFA with exponential width in nondeterministic polytime.
This resembles the following prior result: It is possible to detect the primality of a DFA whose shortest primality witness has exponential length in logspace \cite[Theorems 13 and 15]{jecker2020unary}.
These results give hope that the upper bound can be improved despite the complex behavior arising in decompositions.

Regarding practical applications, one lesson of this paper is that the standard notion of DFA compositionality can be impractical in the worst possible sense, as we have in fact proven the existence of a family of composite DFAs whose decompositions require exponentially many DFAs of the maximum possible size (that is, only one state smaller than the respective underlying DFA).
This opens up questions as:
For which DFA classes can the width be bounded polynomially?
And which DFA classes can be decomposed into DFAs under practically more relevant notions of compositionality?

Regarding the first question, a polynomial bound for the width has been known for unary DFAs, commutative permutation DFAs, and DFAs recognizing ideals \cite{jecker2020unary,jecker2021decomposing,berry2026decomposition}.
Here, we proved it for \symADFA{}s and thereby for finite languages,
showing, somewhat surprisingly, that small alterations like the addition of an accepting sink can increase the width from polynomial (\symADFA{}s) to exponential ($\symADFAp$s).
We also proved a linear lower bound for the width of \symADFA{}s, leaving open the question whether the upper bound can be improved to linearity.

Regarding the second question, the research of practically more relevant notions is wide open. Indeed, such notions have yet to be circumscribed and investigated.



\bibliography{spennerExponentialWidth}

\newpage 
\appendix
\section{Overview over the Appendix}
\label{sec:overviewOverProofs}
In the following appendix, we present the full arguments with complete formal proofs for the results presented in the body of the paper. As mentioned in \cref{sec:introduction}, some of the technical constructions are quite complicated and lengthy, resulting in a fairly extensive appendix. Additionally, for the sake of readability, we decided to keep the appendix largely self-contained, at times repeating results from other works, thereby further adding to its length. Every such instance is accompanied by a clear reference, and if the result is modified, this is also pointed out and the modification is discussed.

Here in \cref{sec:overviewOverProofs}, we give an overview over the appendix. In particular, we discuss what are new contributions, what significant modifications to earlier results, and what only minor modifications or restatements.
This is mainly important for \cref{sec:widthFiniteLanguagesUpperProofs}, which discusses the upper bound for the width of finite languages: As mentioned in \cref{sec:introduction,subsec:widthFiniteLanguagesUpper}, this upper bound is shown by improving the decompositions from \cite{spenner2023decomposing}, and while we make a number of new contributions, similarities still remain. 

The structure of the appendix mirrors that of the body of the paper. In \cref{sec:preliminariesProofs} (corresponding to \cref{sec:preliminaries}), we discuss a technical preliminary result, in \cref{sec:widthExponentialProofs} (corresponding to \cref{sec:widthExponential}), we discuss the exponential width, and in \cref{sec:widthFiniteLanguagesProofs} (corresponding to \cref{sec:widthFiniteLanguages}), we discuss the width of finite languages, with \cref{sec:widthFiniteLanguagesUpperProofs} (corresponding to \cref{subsec:widthFiniteLanguagesUpper}) covering the upper and \cref{sec:widthFiniteLanguagesLowerProofs} (corresponding to \cref{subsec:widthFiniteLanguagesLower}) the lower bound.

\paragraph*{About \cref{sec:preliminariesProofs} (Proofs for \cref{sec:preliminaries})}
In \cref{sec:preliminariesProofs}, we discuss only \cref{lem:aDFASizeAndLinearity}, which establishes a connection between the linearity of \symADFA{}s and $\symADFAp$s and their size. This result is a simple generalization of \cite[Lemma 3.4]{spenner2026deciding}, which only considered $\symADFAp$s. Only very few changes to the original proof were necessary to arrive at the generalization.

\paragraph*{About \cref{sec:widthExponentialProofs} (Proofs for \cref{sec:widthExponential})}
In \cref{sec:widthExponentialProofs}, we give a detailed discussion of the result concerning DFAs with exponential width (\cref{the:widthExponential}).
We build upon the characterization of the compositionality of $\symADFAp$s from \cite{spenner2026deciding}, but the DFAs $\mathcal{A}_r$ (\cref{def:ar,fig:ar}), which form the basis of our proofs, as well as the central \cref{lem:arDecompStateRepetition,lem:arDecompDifferentRuns,lem:arDecompDifferentWords}, are new.

Given that both this paper and \cite{spenner2026deciding} use minimal linear safety $\symADFAp$s to prove results connected to compositionality and primality, some resemblances between the works arise naturally. In particular, the proofs of \cref{lem:arIsMLSADFAp,lem:arMaxVisitingWords,lem:arMaxVisitingWordsPumpings}, in \cref{subsec:arCompositionalityProofs}, as well as the proof of \cref{lem:arRelevantWordsPumpings} in \cref{subsec:arWidthExponentialProofs}, resemble to varying degrees the proofs of \cite[Lemmas 3.5, 3.11, and 3.12]{spenner2026deciding}. This is pointed out again ahead of the respective lemmas.
These lemmas can be understood as preliminary statements about the $\mathcal{A}_r$'s, stating that the $\mathcal{A}_r$'s are indeed minimal linear safety $\symADFAp$s, and how they behave on their respective max-visiting words. Similar preliminary statements were given in \cite{spenner2026deciding}, albeit for entirely different $\symADFAp$s.
After \cref{lem:arRelevantWordsPumpings}, the similarities to \cite{spenner2026deciding} vanish because the subsequent statements are more closely tailored to the desired main result concerning the exponential width.

\paragraph*{About \cref{sec:widthFiniteLanguagesUpperProofs} (Proofs for \cref{subsec:widthFiniteLanguagesUpper})}
In \cref{sec:widthFiniteLanguagesUpperProofs}, we present in detail the result concerning the upper bound for the width of finite languages (\cref{the:widthFiniteLanguagesUpper}).
As is discussed at the beginning of \cref{sec:widthFiniteLanguagesUpperProofs}, to establish the upper bound, we consider three categories of composite \symADFA{}s, outlining for each a decomposition respecting the upper bound (\cref{cla:widthFiniteLanguagesUpper}). The three categories were originally established in \cite[Claim 3.2]{spenner2023decomposing}, but the decompositions presented in \cite[Appendix A]{spenner2023decomposing} used exponentially many DFAs.
We improve the decompositions from \cite{spenner2023decomposing} by replacing some DFA constructions with new ones, while retaining but refining others.
Our goal is a polynomial upper bound, independent of the alphabet size, with small exponents.
Here, we list our contributions. More details can be found in \cref{sec:widthFiniteLanguagesUpperProofs}.
\begin{itemize}
	\item To prove \cref{cla:widthFiniteLanguagesUpper} (\ref{claAss:widthFiniteLanguagesUpperNonlinear}) in \cref{subsec:widthFiniteLanguagesUpperNonlinearProofs}, we introduce the DFA construction $\mathcal{A}_{q,q'}$ (\cref{def:Aqq,lem:Aqq}).
	It replaces the DFA construction $\mathcal{A}_w$ from the proof of \cite[Claim 3.2 (a)]{spenner2023decomposing}, which contributes exponentially many DFAs to the decomposition.
	\item To prove \cref{cla:widthFiniteLanguagesUpper} (\ref{claAss:widthFiniteLanguagesUpperNonSigmaNNonsafety}) and (\ref{claAss:widthFiniteLanguagesUpperNonSigmaNCEP}) in \cref{subsec:widthFiniteLanguagesUpperNonSigmaNNonsafetyProofs,subsec:widthFiniteLanguagesUpperNonSigmaNCEPProofs}, we introduce the DFA construction $\dot{\mathcal{A}}_i$ (\cref{def:dotAi}, \cref{subfig:fl_dotAi}, and \cref{lem:dotAi}).
	It replaces a number of DFA constructions, in particular $\mathcal{A}_{\underline{i}}$ and $\mathcal{A}_w^!$ from the proofs of \cite[Claim 3.2 (c) and (d)]{spenner2023decomposing} which contribute exponentially many DFAs to the decomposition.
	\item To prove \cref{cla:widthFiniteLanguagesUpper} (\ref{claAss:widthFiniteLanguagesUpperNonSigmaNNonsafety}) in \cref{subsec:widthFiniteLanguagesUpperNonSigmaNNonsafetyProofs}, we modify the four DFA constructions $\mathcal{A}_w',\mathcal{A}_w'',\mathcal{A}_w''',\mathcal{A}_w''''$ from the proof of \cite[Claim 3.2 (c)]{spenner2023decomposing} (Definitions \ref{def:Aw'}, \ref{def:Aw''}, \ref{def:Aw'''}, and \ref{def:Aw''''}, \cref{lem:Aw',lem:Aw'',lem:Aw''',lem:Aw''''}).
	In \cite{spenner2023decomposing}, these four DFA constructions contribute about $\opSize{\mathcal{A}}^2|\Sigma|$ DFAs to the decomposition, meaning that their contribution is only polynomial but depends on the alphabet size. With our modifications, these four DFA constructions contribute about $\opSize{\mathcal{A}}^2 \log(\min\{\opSize{\mathcal{A}},|\Sigma|\})$ DFAs to the decomposition. Thus, we remove the dependency on the alphabet size and replace a linear factor with a $\log$-factor.
	Central for these modifications is a new partitioning of the alphabet (Definitions \ref{def:setSigmai} and \ref{def:setSigmaC}, \cref{lem:setSigmai}).
	\item To prove \cref{cla:widthFiniteLanguagesUpper} (\ref{claAss:widthFiniteLanguagesUpperNonSigmaNCEP}) in \cref{subsec:widthFiniteLanguagesUpperNonSigmaNCEPProofs}, we give a new characterization of the \symCEPShort{} (\cref{lem:CEP}). Based on this, we introduce the DFA construction $\ddot{\mathcal{A}}_\sigma$ (\cref{def:Asigma}, \cref{fig:fl_Asigma}, and \cref{lem:Asigma}). It replaces the DFA construction $\mathcal{A}_{i,l}$ from the proof of \cite[Claim 3.2 (d)]{spenner2023decomposing}. Thereby, we replace a quadratic factor with a linear factor.
	\item In \cref{subsec:widthFiniteLanguagesUpperNonSigmaNCEPProofs}, we additionally discuss the connection between the \symCEPShort{} for \symADFA{}s and the \symPPShort{} for $\symADFAp$s. Indeed, we prove that the \symCEPShort{} is essentially equivalent to the \symPPShort{} (\cref{lem:comparisonCEPAndPP}).
\end{itemize}

\paragraph*{About \cref{sec:widthFiniteLanguagesLowerProofs} (Proofs for \cref{subsec:widthFiniteLanguagesLower})}
In \cref{sec:widthFiniteLanguagesLowerProofs}, we give a detailed discussion of the result concerning the lower bound for the width of finite languages (\cref{the:widthFiniteLanguagesLower}). We build upon the characterization of the compositionality of finite languages in \cite{spenner2023decomposing}, but the DFAs $\opBreveInd{\mathcal{A}}{m}$ (\cref{def:breveAm,fig:breveAm}) and all the lemmas concerning them are new.
\section{Proofs for Section \ref{sec:preliminaries}}
\label{sec:preliminariesProofs}
In \cref{sec:preliminaries}, we introduced \symADFA{}s, $\symADFAp$s and linear DFAs.
In \cref{sec:widthExponential,sec:widthExponentialProofs}, we are concerned with minimal $\symADFAp$s,
and in \cref{sec:widthFiniteLanguages,sec:widthFiniteLanguagesUpperProofs,sec:widthFiniteLanguagesLowerProofs}, we are concerned with non-trivial minimal \symADFA{}s.
With \cref{lem:aDFASizeAndLinearity}, we now introduce a result that establishes,
for these two types of DFAs,
a connection between the number of their states and their linearity.

\cref{lem:aDFASizeAndLinearity} is used in the proof of \cref{lem:arIsMLSADFAp} to prove that the analyzed minimal $\symADFAp$ $\mathcal{A}_r$ is linear. Further, it is used in the proofs of the improvement of the upper bound for the width of finite languages in \cref{sec:widthFiniteLanguagesUpperProofs}.

\cref{lem:aDFASizeAndLinearity} is a simple generalization of \cite[Lemma 3.4]{spenner2026deciding}, which only considers minimal $\symADFAp$s (but not non-trivial minimal \symADFA{}s).
Only very few changes to the proof of \cite[Lemma 3.4]{spenner2026deciding} are necessary to prove \cref{lem:aDFASizeAndLinearity}.
Nevertheless, for the sake of readability, we provide a full proof of \cref{lem:aDFASizeAndLinearity}.

\begin{restatable}[Generalization of {\cite[Lemma 3.4]{spenner2026deciding}}]{lemma}{lemaDFASizeAndLinearity}
	\label{lem:aDFASizeAndLinearity}\RestateRemark
	Let $\mathcal{A} = (Q, \Sigma, q_I, \delta, F)$ be a non-trivial minimal \symADFA{} or a minimal $\symADFAp$. Let $l \in \{1,2\}$ be the number of sinks of $\mathcal{A}$. Then the following assertions holds:
	\begin{romanenumerate}
		\item $\opSize{\mathcal{A}} \geq \opLinLen{\mathcal{A}} + l + 1$.
		\item $\mathcal{A}$ is linear if and only if $\opSize{\mathcal{A}} = \opLinLen{\mathcal{A}} + l + 1$. \lipicsEnd
	\end{romanenumerate}
\end{restatable}

\begin{proof}[Proof of \cref{lem:aDFASizeAndLinearity}]
	Let $\mathcal{A} = (Q, \Sigma, q_I, \delta, F)$ be a non-trivial minimal \symADFA{} or a minimal $\symADFAp$.
	Note that this implies that $q_I$ is a non-sink and that $\opLinLen{\mathcal{A}}$ is defined.
	Let $l \in \{1,2\}$ be the number of sinks of $\mathcal{A}$.
	
	Let $U \subset Q$ be the set of non-sinks of $\mathcal{A}$. As just mentioned, we have $q_I \in U$. Let $\symLinLenVar = \opLinLen{\mathcal{A}}$.
	
	We consider Assertion (i). We argue that $\opSize{\mathcal{A}} \geq \symLinLenVar + l + 1$ holds. Note that this is equivalent to $\symLinLenVar \leq \opSize{\mathcal{A}} - l - 1$.
	
	Towards a proof by contraposition, let $w \in \Sigma^*$ with $w > \opSize{\mathcal{A}} - l - 1$. We argue that $\delta(q_I, w) \notin U$, meaning that $\delta(q_I, w)$ is a sink.
	
	Consider the initial run of $\mathcal{A}$ on $w$. Because $\mathcal{A}$ is acyclic (disregarding a potential accepting sink), every non-sink can appear at most once in this run. With $|U| = \opSize{\mathcal{A}} - l$ and $w > \opSize{\mathcal{A}} - l - 1$, this immediately implies that a sink has to appear in this run. Thus, this run ends in a sink, meaning $\delta(q_I, w) \notin U$.
	
	We have argued that $\delta(q_I, w) \notin U$ for every $w \in \Sigma^*$ with $w > \opSize{\mathcal{A}} - l - 1$.
	The proof by contraposition of Assertion (i) is complete.
	
	Next, we consider Assertion (ii). We prove the two directions of the equivalence separately.
	
	We start by assuming that $\opSize{\mathcal{A}} = \symLinLenVar + l + 1$ holds. We prove that $\mathcal{A}$ is linear.
	
	We begin by introducing the following claim:
	
	\begin{claimWithinProof}
		\label{claWP:qqP}
		Let $q, q' \in U, q \neq q'$. Then either $q'$ is reachable from $q$, or $q$ is reachable from $q'$, but not both.
	\end{claimWithinProof}
	\begin{claimproof}
		Let $w \in \Sigma^\symLinLenVar$ be a word on which $\mathcal{A}$ does not enter a sink. By assumption, we have $|w| = \symLinLenVar = \opSize{\mathcal{A}} - l - 1$. Additionally, because $\mathcal{A}$ is acyclic (disregarding a potential accepting sink), no state appears more than once in the initial run of $\mathcal{A}$ on $w$. Thus, the initial run of $\mathcal{A}$ on $w$ contains $|w| + 1 = \symLinLenVar + 1 = \opSize{\mathcal{A}} - l$ distinct states, no sinks, and no state appears more than once. Clearly, this means that the initial run of $\mathcal{A}$ on $w$ contains exactly the $\opSize{\mathcal{A}} - l$ non-sinks of $\mathcal{A}$. In particular, this implies that, for every two non-sinks $q, q' \in U, q \neq q'$, we have that $q'$ is reachable from $q$ or that $q$ is reachable from $q'$. Because $\mathcal{A}$ is acyclic (disregarding a potential accepting sink), it can not be that $q'$ is reachable from $q$ and that $q$ is reachable from $q'$. Therefore, we have that, for every two non-sinks $q, q' \in U, q \neq q'$, either $q'$ is reachable from $q$, or $q$ is reachable from $q'$, but not both. The proof of \cref{claWP:qqP} is complete.
	\end{claimproof}
	
	With \cref{claWP:qqP} in hand, we come to the actual proof of the linearity of $\mathcal{A}$. Let $q, q' \in Q, q \neq q'$. We prove that exactly one of the three linearity conditions holds. We make a case distinction. Case 1 is very simple. Case 2 is made simple by \cref{claWP:qqP}.
	\begin{description}
		\item[Case 1: \normalfont{At least one of the states $q, q'$ is a sink.}] W.l.o.g.\ let $q$ be a sink. This clearly implies that $q'$ is unreachable from $q$, meaning that the first linearity condition does not hold.
		
		If $q$ is reachable from $q'$, then the second linearity condition holds and the third linearity condition does not hold. Thus, exactly one of the three linearity conditions holds, namely, the second one.
		
		If $q$ is not reachable from $q'$, then the second linearity condition does not hold and the third linearity condition holds. Thus, exactly one of the three linearity conditions holds, namely, the third one.
		
		We are done with Case 1.
		
		\item[Case 2: \normalfont{Both $q, q'$ are non-sinks.}] With \cref{claWP:qqP}, we have that either $q'$ is reachable from $q$, or $q$ is reachable from $q'$, but not both. This immediately implies that exactly one of the three linearity conditions holds, either the first or the second one. We are done with Case 2.
	\end{description}
	With Cases 1 and 2, exactly one of the three linearity conditions holds. Thus, $\mathcal{A}$ is linear. We have proven the first direction of the equivalence.
	
	Next, we assume that $\mathcal{A}$ is linear. We prove that $\opSize{\mathcal{A}} = \symLinLenVar + l + 1$ holds. Note that $\opSize{\mathcal{A}} \geq \symLinLenVar + l + 1$ holds with Assertion (i). Therefore, we only have to prove $\opSize{\mathcal{A}} \leq \symLinLenVar + l + 1$. Note that this is equivalent to $\symLinLenVar \geq \opSize{\mathcal{A}} - l - 1$. To prove $\symLinLenVar \geq \opSize{\mathcal{A}} - l - 1$, we construct a word of length at least $\opSize{\mathcal{A}} - l - 1$ on which $\mathcal{A}$ does not enter a sink.
	
	To start, we introduce a further claim:
	\begin{claimWithinProof}
		\label{claWP:u}
		Let $U' \subseteq U$. Then there is a state $q \in U'$ so that every state in $U'$ is reachable from $q$.
	\end{claimWithinProof}
	\begin{claimproof}
		\cref{claWP:u} holds trivially for $|U| = 1$. Thus, we assume $|U| > 1$.
		
		We employ a prove by induction over the size of the subsets. \cref{claWP:u} holds trivially for all subsets $U' \subseteq U$ with $\opSize{U'} \leq 1$. Now let
		$i \in \{1, \dots, |U|-1\}$
		arbitrary but fixed. We assume that \cref{claWP:u} holds for all subsets $U' \subseteq U$ with $\opSize{U'} = i$. We prove that \cref{claWP:u} then holds for all subsets  $U' \subseteq U$ with $\opSize{U'} = i+1$.
		
		Let $U' \subseteq U$ with $|U'| = i+1$. Consider some $U'' \subset U'$ with $|U''| = i$. By assumption, there is a $q \in U''$ so that every state in $U''$ is reachable from $q$. Let $\hat{q} \in U' \setminus U''$. Thus, state $\hat{q}$ is the sole state in $U'$ that is not in $U''$. Because $\mathcal{A}$ is linear and $q,\hat{q} \in U$, either $q$ is reachable from $\hat{q}$, or $\hat{q}$ is reachable from $q$.
		\begin{description}
			\item[Case 1: \normalfont{$q$ is reachable from $\hat{q}$.}]
			By selection of $q$, every state in $U''$ is reachable from $q$. And by assumption, this state $q$ is reachable from $\hat{q}$, which is the sole state in $U' \setminus U''$. Thus, every state in $U'$ is reachable from $\hat{q}$. We are done with Case 1.
			\item[Case 2: \normalfont{$\hat{q}$ is reachable from $q$.}]
			By selection of $q$, every state in $U''$ is reachable from $q$. And by assumption, state $\hat{q}$, which is the sole state in $U' \setminus U''$, is reachable from $q$. Thus, every state in $U'$ is reachable from $q$. We are done with Case 2.
		\end{description}
		With Cases 1 and 2, \cref{claWP:u} holds for $U'$.
		
		We have proven that \cref{claWP:u} holds for all subsets $U' \subseteq U$ with $\opSize{U'} = i+1$ under the assumption that it holds for all subsets $U' \subseteq U$ with $\opSize{U'} = i$. By induction, \cref{claWP:u} holds for all subsets. The proof of \cref{claWP:u} is complete.
	\end{claimproof}
	
	With \cref{claWP:u} in hand, we construct a word of length at least $\opSize{\mathcal{A}} - l - 1$ on which $\mathcal{A}$ does not enter a sink.
	We do so by using a simple procedure which exploits \cref{claWP:u} to iteratively construct a word $w$ on which $\mathcal{A}$ visits every of its non-sinks.
	Intuitively, throughout the procedure, the set $X$ contains all non-sinks not visited by $\mathcal{A}$ on $w$ as well as the state $x = \delta(q_I,w)$ currently reached by $\mathcal{A}$ on $w$.
	Further, it holds throughout the procedure that every state in $X$ is reachable from $x$. That there is a state in $X$ from which every state in $X$ is reachable is guaranteed by \cref{claWP:u}.
	The procedure is as follows:
	\begin{enumerate}
		\item Initialize $X = U$. As argued above, we have $q_I \in U$. Note that every state in $U$ is reachable from $q_I$ because $\mathcal{A}$ is minimal. Initialize $x = q_I$. Initialize $w = \varepsilon$.
		\item While $\opSize{X} > 1$, consider $X' = X \setminus \{x\}$. With \cref{claWP:u}, there is a state $x' \in X'$ so that every state in $X'$ is reachable from $x'$. Because $x'$ is reachable from $x$, there is a word $v \in \Sigma^+$ with $\delta(x,v) = x'$. Make the following updates: $X \leftarrow X', x \leftarrow x', w \leftarrow w v$.
		\item Return $w$.
	\end{enumerate}
	
	Clearly, the procedure constructs a word $w$ with $|w| \geq \opSize{U} - 1 = \opSize{\mathcal{A}} - l - 1$ on which $\mathcal{A}$ does not enter a sink. Indeed, the initial run of $\mathcal{A}$ on $w$ ends in the sole state that is not removed from $X$ during the procedure. Thus, $w$ witnesses $\symLinLenVar \geq \opSize{\mathcal{A}} - l - 1$.
	
	We have just proven that $\symLinLenVar \geq \opSize{\mathcal{A}} - l - 1$ holds. We mentioned above that $\symLinLenVar \leq \opSize{\mathcal{A}} - l - 1$ holds with Assertion (i). In total, we have that $\symLinLenVar = \opSize{\mathcal{A}} - l - 1$ holds. We have proven the second direction of the equivalence.
	
	In total, we have proven both directions of the equivalence. The proof of Assertion (ii) is complete.
	
	We have proven Assertions (i) and (ii). The proof is complete.
\end{proof}
\section{Proofs for Section \ref{sec:widthExponential}}
\label{sec:widthExponentialProofs}
In \cref{sec:widthExponential}, we outlined the main ideas behind the proof of the existence of a family of composite DFAs with exponential width. Here, we present the full argument with complete formal proofs.

As in \cref{sec:widthExponential}, the goal is to prove:

\thewidthExponential*

The structure of \cref{sec:widthExponentialProofs} mirrors that of \cref{sec:widthExponential}.
In \cref{subsec:mlsADFApProofs} (corresponding to \cref{subsec:mlsADFAp}), we simply point to \cite{spenner2026deciding} since the results presented in \cref{subsec:mlsADFAp} are taken directly from \cite{spenner2026deciding}.
In \cref{subsec:arConstructionProofs} (correspondng to \cref{subsec:arConstruction}), we introduce the DFA family for whose DFAs we will prove the exponential width. We give a formal definition of the DFAs of the family and prove a relevant property.
Then in \cref{subsec:arCompositionalityProofs} (corresponding to \cref{subsec:arCompositionality}), we prove that the DFAs of the introduced family are composite, which is a necessary condition for them having exponential width.
Lastly, in \cref{subsec:arWidthExponentialProofs} (corresponding to \cref{subsec:arWidthExponential}), we give the actual proof that the DFAs of the family have exponential width, thereby proving \cref{the:widthExponential}.

\subsection{Proofs for Section \ref{subsec:mlsADFAp}}
\label{subsec:mlsADFApProofs}
With the exceptions of \cref{def:decompSetSS,lem:minSafeWithAccSinkDecompSet}, the definitions, lemmas and theorems of \cref{subsec:mlsADFAp} are taken directly from \cite{spenner2026deciding}, and all relevant proofs for them can be found there. Together, \cref{def:decompSetSS,lem:minSafeWithAccSinkDecompSet} are a rephrasing of \cite[Lemmas A.10 and A.11]{spenner2026deciding} that better fits our purposes. As a consequence, \cref{lem:minSafeWithAccSinkDecompSet} follows immediately from \cite[Lemmas A.10 and A.11]{spenner2026deciding}, which are proven in \cite{spenner2026deciding}.

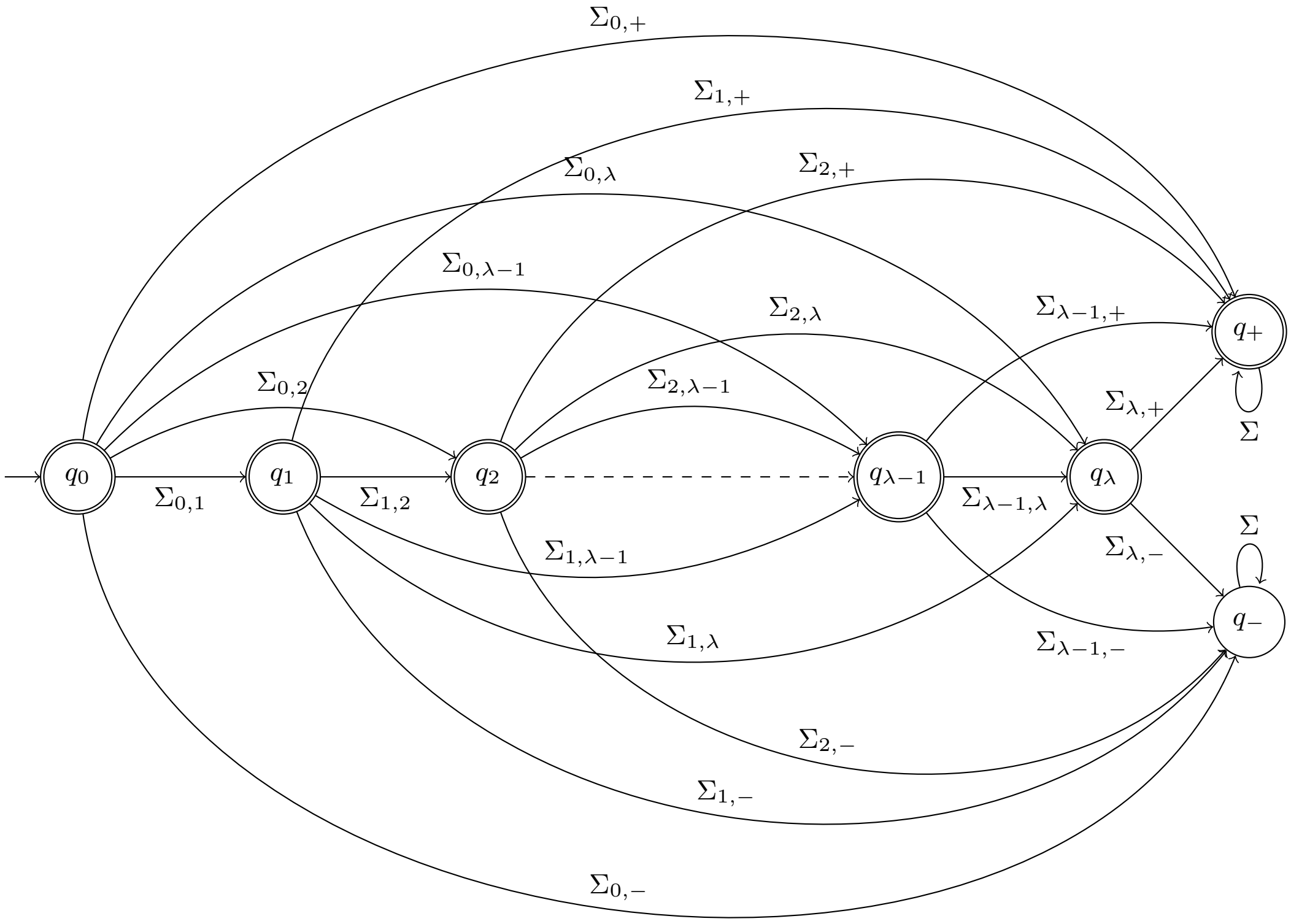
\begin{figure}[t] 
	\centering
	\begin{tikzpicture}[node distance=2.2125cm]
		\footnotesize
		\node[state, initial, accepting] 					(q0) 	{$q_0$};
		\node[state, right of=q0, accepting] 				(q1) 	{$q_1$};
		\node[state, right of=q1, accepting] 				(q2) 	{$q_2$};
		\node[state, right of=q2, draw=none]				(emptyNode) 	{};
		\node[state, right of=emptyNode, accepting] 		(qn-1) 	{$q_{\symLinLenVar-1}$};
		\node[state, right of=qn-1, accepting] 				(qn) 	{$q_\symLinLenVar$};
		\node[state, above right of=qn, accepting] 			(q+) 	{$q_+$};
		\node[state, below right of=qn] 					(q-) 	{$q_-$};
		
		\draw	(q0)	edge[below]							node{$\Sigma_{0,1}$}	(q1);
		\draw	(q0)	edge[above, bend left=30]			node{$\Sigma_{0,2}$}	(q2);
		\draw	(q0)	edge[above, bend left=45]			node{$\Sigma_{0,\symLinLenVar-1}$}	(qn-1);
		\draw	(q0)	edge[above, bend left=60]			node{$\Sigma_{0,\symLinLenVar}$}	(qn);
		\draw	(q0)	edge[above, bend left=75]			node{$\Sigma_{0,+}$}	(q+);
		\draw	(q0)	edge[above, bend right=75]			node{$\Sigma_{0,-}$}	(q-);
		
		\draw	(q1)	edge[below]							node{$\Sigma_{1,2}$}	(q2);
		\draw	(q1)	edge[above, bend right=30]			node{$\Sigma_{1,\symLinLenVar-1}$}	(qn-1);
		\draw	(q1)	edge[above, bend right=45]			node{$\Sigma_{1,\symLinLenVar}$}	(qn);
		\draw	(q1)	edge[above, bend left=67.5]			node{$\Sigma_{1,+}$}	(q+);
		\draw	(q1)	edge[above, bend right=60]			node{$\Sigma_{1,-}$}	(q-);
		
		\draw	(q2)	edge[dashed]						node{}	(qn-1);
		\draw	(q2)	edge[above, bend left=30]			node{$\Sigma_{2,\symLinLenVar-1}$}	(qn-1);
		\draw	(q2)	edge[above, bend left=45]			node{$\Sigma_{2,\symLinLenVar}$}	(qn);
		\draw	(q2)	edge[above, bend left=60]			node{$\Sigma_{2,+}$}	(q+);
		\draw	(q2)	edge[above, bend right=60]			node{$\Sigma_{2,-}$}	(q-);
		
		\draw	(qn-1)	edge[below]							node{$\Sigma_{\symLinLenVar-1,\symLinLenVar}$}	(qn);
		\draw	(qn-1)	edge[above, bend left=30]			node[pos=0.6]{$\Sigma_{\symLinLenVar-1,+}$}(q+);
		\draw	(qn-1)	edge[below, bend right=30]			node[pos=0.6]{$\Sigma_{\symLinLenVar-1,-}$}(q-);
		
		\draw	(qn)	edge[left]							node{$\Sigma_{\symLinLenVar,+}$}	(q+);
		\draw	(qn)	edge[left]							node{$\Sigma_{\symLinLenVar,-}$}	(q-);
		
		\draw	(q+)	edge[loop below]					node{$\Sigma$}			(q+);
		
		\draw	(q-)	edge[loop above]					node{$\Sigma$}			(q-);
	\end{tikzpicture}
	\caption{
		Minimal linear safety $\symADFAp$ $\mathcal{A}$ with $\symLinLenVar = \opLinLen{\mathcal{A}}$. We have $\Sigma_{i-1, i} \neq \emptyset$ for all $i \in \{1, \dots, \symLinLenVar\}$ and $\Sigma_{\symLinLenVar,-} \neq \emptyset$.
		Reproduced from \cite[Figure 3]{spenner2026deciding} with permission.}
	\label{fig:pmADFAMinLinSafe}
\end{figure}

Also taken directly from \cite{spenner2026deciding} is \cref{fig:pmADFAMinLinSafe}, which outlines the general form of minimal linear safety $\symADFAp$s.

\subsection{Proofs for Section \ref{subsec:arConstruction}}
\label{subsec:arConstructionProofs}
We use the same terminology and the same assumptions as in \cref{sec:widthExponential}. For the sake of readability, we restate them here.

For the remainder of \cref{sec:widthExponentialProofs}, let $r \in \symNatNumGeq{1}$ and $\Sigma = \{a,b,c,d\}$.
Further, in the following, we are interested in the \highlightDef{$b$-parity} of strings $u \in \{a,b\}^r$, that is, in the value $|u|_b \pmod 2$. 
We call a string $u \in \{a,b\}^r$ a
\highlightDef{\symAbrStr}.
Because we are only ever interested in the $b$-parity of
\symAbrStr{}s,
we usually omit the $b$ and talk about the \highlightDef{parity} of
\symAbrStr{}s.
Lastly, for $x,y \in \symNatNum$, we write $x \equiv_2 y$ if $x \equiv y \pmod 2$.

We consider the DFA $\mathcal{A}_r$ of the DFA family $(\mathcal{A}_r)_{r \in \symNatNumGeq{1}}$. As outlined above, we formally define $\mathcal{A}_r$ here in \cref{subsec:arConstructionProofs}. Additionally, we prove a relevant property. Subsequently, we prove the compositionality of $\mathcal{A}_r$ in \cref{subsec:arCompositionalityProofs} and its exponential width in \cref{subsec:arWidthExponentialProofs}, thereby showing that the DFA family $(\mathcal{A}_r)_{r \in \symNatNumGeq{1}}$ witnesses \cref{the:widthExponential}.

The DFA $\mathcal{A}_r = (Q_r,\Sigma,p_0,\delta_r,F_r)$ is outlined in \cref{fig:ar} and formally defined as follows:

\begin{restatable}{definitionRoman}{defar}
	\label{def:ar}\RestateRemark
	We define the DFA $\mathcal{A}_r = (Q_r,\Sigma,p_0,\delta_r,F_r)$ as:
	\begin{align*}
		Q_r 	& = \{p_0, \dots, p_r\} \cup \{p_c^0\} \cup \{p_i^k, \check{p}_i^k, p_c^k \mid k \in \{1, 2\} \wedge i \in \{1, \dots, r\}\} \cup \{p_+, p_-\}, \\
		F_r	& = Q \setminus \{p_-\}, \\
		\delta_r(p_i, \sigma) & =
		\begin{cases}
			p_{i+1}			& \text{ if $i < r$ and $\sigma \in \{a,b\}$} \\
			p_1^1			& \text{ if $i = r$ and $\sigma = a$} \\
			\check{p}_1^1	& \text{ if $i = r$ and $\sigma = b$} \\
			p_+				& \text{ if $\sigma = c$} \\
			p_-				& \text{ if $i = 0$ and $\sigma = d$} \\
			p_+				& \text{ if $0< i < r$ and $\sigma = d$} \\
			p_c^0			& \text{ else, thus if $i = r$ and $\sigma = d$}
		\end{cases} \\
		& \text{for all } i \in \{0, \dots, r\}, \\
		\delta_r(p_i^k, \sigma) & =
		\begin{cases}
			p_{i+1}^k			& \text{ if $i < r$ and $\sigma = a$} \\
			\check{p}_{i+1}^k	& \text{ if $i < r$ and $\sigma = b$} \\
			p_-					& \text{ if $i = r$ and $k = 1$ and $\sigma \in \{a,b\}$} \\
			p_+					& \text{ if $i = r$ and $k = 2$ and $\sigma \in \{a,b\}$} \\
			\check{p}_i^k		& \text{ if $\sigma = c$} \\
			p_-					& \text{ else, thus if $\sigma = d$}
		\end{cases} \\
		& \text{for all } k \in \{1, 2\}, i \in \{1, \dots, r\}, \\
		\delta_r(\check{p}_i^k, \sigma) & =
		\begin{cases}
			\check{p}_{i+1}^k	& \text{ if $i < r$ and $\sigma = a$} \\
			p_{i+1}^k			& \text{ if $i < r$ and $\sigma = b$} \\
			p_1^2				& \text{ if $i = r$ and $k = 1$ and $\sigma = a$} \\
			\check{p}_1^2		& \text{ if $i = r$ and $k = 1$ and $\sigma = b$} \\
			p_-					& \text{ if $i = r$ and $k = 2$ and $\sigma \in \{a,b\}$} \\
			p_{i+1}^k			& \text{ if $i < r$ and $\sigma = c$} \\
			p_c^k				& \text{ if $i = r$ and $\sigma = c$} \\
			p_-					& \text{ else, thus if $\sigma = d$}
		\end{cases} \\
		& \text{for all } k \in \{1, 2\}, i \in \{1, \dots, r\}, \\
		\delta_r(p_c^k, \sigma) & =
		\begin{cases}
			p_1^{k+1}			& \text{ if $k < 2$ and $\sigma \in \{a,c\}$} \\
			\check{p}_1^{k+1}	& \text{ if $k < 2$ and $\sigma = b$} \\
			p_+					& \text{ if $k = 2$ and $\sigma \in \{a,b\}$} \\
			p_-					& \text{ if $k = 2$ and $\sigma = c$} \\
			p_-					& \text{ else, thus if $\sigma = d$}
		\end{cases} \\
		& \text{for all } k \in \{0, 1, 2\}, \\
		\delta_r(p, \sigma) & = p \\
		& \text{for all } p \in \{p_+,p_-\}. \tag*{\lipicsEnd}
	\end{align*}
\end{restatable}

We begin working towards \cref{the:widthExponential} by proving that the behavior of the parity-check rows on \symAbrStr{}s is as intended. Namely, when starting in a state $\check{p}_r^{k-1}$, where $k \in \{1,2\}$, and reading a \symAbrStr{} $u \in \{a,b\}^r$, which of the two states $p_r^k,\check{p}_r^k$ is reached depends on the parity of $|u|_b$: We have $\delta_r(\check{p}_r^{k-1},u) = p_r^k$ if $|u|_b \equiv_2 0$, and $\delta_r(\check{p}_r^{k-1},u) = \check{p}_r^k$ if $|u|_b \equiv_2 1$. This is formalized as:

\lemarParityRows*

\begin{proof}[Proof of \cref{lem:arParityRows}]
	Let $k \in \{1,2\}$.
	
	The key observation is:
	\begin{itemize}
		\item We have $\delta_r(\check{p}_r^{k-1},a) = p_1^k$ and $\delta_r(\check{p}_r^{k-1},b) = \check{p}_1^k$;
		\item and for $i \in \{1,\dots,r-1\}$, we have $\delta_r(p_i^k,a) = p_{i+1}^k$ and $\delta_r(p_i^k,b) = \check{p}_{i+1}^k$;
		\item and also for $i \in \{1,\dots,r-1\}$, we have $\delta_r(\check{p}_i^k,a) = \check{p}_{i+1}^k$ and $\delta_r(\check{p}_i^k,b) = p_{i+1}^k$.
	\end{itemize}
	In other words, when reading a letter $a,b$ in one of the states $\check{p}_r^{k-1}$ or $p_1^k,\check{p}_1^k,\dots,p_r^k,\check{p}_r^k$, the DFA $\mathcal{A}_r$ advances "one index" (from $\check{p}_r^{k-1}$ to $p_1^k,\check{p}_1^k$; from $p_i^k,\check{p}_i^k$ to $p_{i+1}^k,\check{p}_{i+1}^k$), while switching between the $p$- and $\check{p}$-states for $b$ and staying in the $p$- or $\check{p}$-states for $a$. 
	
	With this observation, it is straightforward to proof via induction: For every $\sigma_1 \dots \sigma_r \in \{a,b\}^r$ and every $i \in \{1,\dots,r\}$, we have
	$\delta_r(\check{p}_r^{k-1}, \sigma_1\dots\sigma_i) = p_i^k$ if $|\sigma_1\dots\sigma_i|_b \equiv_2 0$,
	and
	$\delta_r(\check{p}_r^{k-1}, \sigma_1\dots\sigma_i) = \check{p}_i^k$ if $|\sigma_1\dots\sigma_i|_b \equiv_2 1$.
	
	And for $i = r$, this immediately gives us the lemma. The proof is complete.
\end{proof}

We have formally defined the DFA $\mathcal{A}_r$ and proven a relevant property. Working towards \cref{the:widthExponential}, we next prove the compositionality of $\mathcal{A}_r$. After that, we prove the exponential width of $\mathcal{A}_r$.

\subsection{Proofs for Section \ref{subsec:arCompositionality}}
\label{subsec:arCompositionalityProofs}
We have introduced the DFA $\mathcal{A}_r$. Now we prove that $\mathcal{A}_r$ is composite, which is a necessary condition for it having exponential width.

We begin by making the following crucial observation:

\lemarIsMLSADFAp*

The proof of \cref{lem:arIsMLSADFAp} is built on observations about the structure of $\mathcal{A}_r$. The same observations are relevant for the proof of the following \cref{lem:arMaxVisitingWords}. Therefore, we proof both lemmas together after stating \cref{lem:arMaxVisitingWords}.

\cref{lem:arIsMLSADFAp} is important because it allows us to use the results presented in \cref{subsec:mlsADFAp} to prove the compositionality of $\mathcal{A}_r$. In particular, with Definitions \ref{def:difficultWords} and \ref{def:pP} and \cref{the:pmADFAMinLinSafeCompositionality}, we now know that the compositionality of $\mathcal{A}_r$ depends only on its max-visiting words: If, for every max-visiting word $w \in \opDiffWords{\mathcal{A}_r}$, there are fitting values $i,j$ so that the \symPPShort-condition holds for $w,i,j$, then $\mathcal{A}_r$ is composite; else, it is prime. Thus, to prove the compositionality of $\mathcal{A}_r$, it is sufficient to prove, for every max-visiting word $w \in \opDiffWords{\mathcal{A}_r}$, the existence of such values $i,j$.

To prove this, we first have to state how the max-visiting words of $\mathcal{A}_r$ look like. We do so in the following lemma:

\lemarMaxVisitingWords*

We mentioned that the proofs of \cref{lem:arIsMLSADFAp,lem:arMaxVisitingWords} are built on the same observations about the structure of $\mathcal{A}_r$, and that we therefore prove these two lemmas together. Thus, the following proof covers both lemmas.

The following proof very closely resembles the proof of \cite[Lemmas 3.5 and 3.11 Assertion (i)]{spenner2026deciding}, in which similar properties are shown for a different DFA.
Differences between the proofs arise because the underlying DFAs, and therefore their max-visiting words and the initial runs they induce, differ. But the argumentative structure is virtually identical.

\begin{proof}[Proof of \cref{lem:arIsMLSADFAp,lem:arMaxVisitingWords}]
	We begin by repeating some observations made in \cref{subsec:arConstruction,subsec:arCompositionality}
	
	As outlined in \cref{subsec:arConstruction}, the DFA $\mathcal{A}_r$ consists of three rows: first the selection row, consisting of the states $p_0,\dots,p_r,p_c^0$, and then two parity-check rows, consisting of the states $p_1^1,\check{p}_1^1,\dots,p_r^1,\check{p}_r^1,p_c^1$ and $p_1^2,\check{p}_1^2,\dots,p_r^2,\check{p}_r^2,p_c^2$, respectively. Additionally, $\mathcal{A}_r$ has an accepting sink $p_+$ and a rejecting sink $p_-$.
	
	And as observed in \cref{subsec:arCompositionality}, the following observations can be verified by inspecting \cref{def:ar,fig:ar}:
	\begin{itemize}
		\item Each of the three rows of $\mathcal{A}_r$ can be fully traversed in exactly one way, with the initial state $p_0$ being the entry state for the selection row, and $p_c^{k-1}$ being the entry state for the $k$-th selection row, where $k \in \{1,2\}$.
		\item The states of the selection row can be fully traversed in the order $p_0,\dots,p_r,p_c^0$ by reading a string $ud$, where $u \in \{a,b\}^r$ is a \symAbrStr.
		\item For $k \in \{1,2\}$ and starting in $p_c^{k-1}$, the states of the $k$-th selection row can be fully traversed in the order $p_1^k,\check{p}_1^k,\dots,p_r^k,\check{p}_r^k,p_c^k$ by reading a string in $\opLang{(a+c)c((b+c)c)^{r-1}c}$.
	\end{itemize}

	Next, we define the set $J$ of words on which the three rows of $\mathcal{A}_r$, and thereby all non-sinks of $\mathcal{A}_r$, can be fully traversed. We do this by concatenating the sets of words, given above, on which the three individual rows are fully traversed. We get:
	\begin{align*}
		J 	&= \opLang{(a+b)^rd} \cdot \opLang{(a+c)c((b+c)c)^{r-1}c} \cdot \opLang{(a+c)c((b+c)c)^{r-1}c} \\
			&= \opLang{(a+b)^rd \cdot (a+c)c((b+c)c)^{r-1}c \cdot (a+c)c((b+c)c)^{r-1}c} \\
			&= \opLang{(a+b)^rd \cdot ((a+c)c((b+c)c)^{r-1}c)^2}.
	\end{align*}

	In the following, we write $q \preceq q'$ for $q,q' \in Q_r$ if $q'$ is reachable from $q$. Additionally, let $U = Q_r \setminus \{p_+,p_-\}$ be the set of non-sinks of $\mathcal{A}_r$.

	Now we make four further observations about $\mathcal{A}_r$. They build on the observations from above, and they too can be verified by inspecting \cref{def:ar,fig:ar}.

	\begin{enumerate}[(1)]
		\item As outlined above, the set $J$ contains exactly the words on which the initial run of $\mathcal{A}_r$ contains exactly the non-sinks of $\mathcal{A}_r$, with each non-sink appearing exactly once. For each word $w \in J$, the non-sinks appear in the initial run of $\mathcal{A}_r$ on $w$ in the following order, which we will denote by $\symRun_J$:
		\begin{align*}
			& p_0,\dots,p_r,p_c^0, \\
			& p_1^1,\check{p}_1^1,\dots,p_r^1,\check{p}_r^1,p_c^1, \\
			& p_1^2,\check{p}_1^2,\dots,p_r^2,\check{p}_r^2,p_c^2.
		\end{align*}
		The order $\symRun_J$ is simply a concatenation of the rows of $\mathcal{A}_r$ as they were presented above.
		Note that, for $q,q' \in U, q \neq q'$, we have $q \preceq q'$ if $q$ appears prior to $q'$ in $\symRun_J$.
		\item As already observed in \cref{subsec:arCompositionality}, the order $\symRun_J$ describes the "forward direction" in $\mathcal{A}_r$, and there are no "backward transitions" in $\mathcal{A}_r$.
		More formally, this means that, for $q,q' \in U$ where $q$ appears prior to $q'$ in $\symRun_J$, there is no transition from $q'$ to $q$. Clearly, this implies $q' \not\preceq q$ for all $q,q' \in U, q \neq q'$ where $q$ appears prior to $q'$ in $\symRun_J$.
		Together with Observation (1), this implies, for all $q,q' \in U, q \neq q'$, that $q \preceq q'$ if and only if $q$ appears prior to $q'$ in $\symRun_J$.
		\item The DFA $\mathcal{A}_r$ has two sinks, namely, the accepting sink $p_+$ and the rejecting sink $p_-$. These two sinks are the only two states of $\mathcal{A}_r$ which have self-loops.
		\item Both sinks $p_+, p_-$ of $\mathcal{A}_r$ are reachable from $p_c^2$, which is the last state in $\symRun_J$. This immediately implies $q \preceq p_+$ and $q \preceq p_-$ for every $q \in U$.
	\end{enumerate}

	We have introduced some notation and four observations. With this done, we can move on to the proofs of the two lemmas.
	
	We begin with \cref{lem:arIsMLSADFAp}.
	
	We start by arguing that $\mathcal{A}_r$ is an $\symADFAp$, meaning that $\mathcal{A}_r$ is "almost" an \symADFA{} but additionally has an accepting sink. This follows immediately from Observations (1)--(3). The non-sinks of $\mathcal{A}_r$ can be traversed only in one "direction", which is specified by $\symRun_J$. There are no "backward transitions", meaning that, as stated in Observation (2), the order in $\symRun_J$ corresponds to the reachability relation $\preceq$ over the non-sinks of $\mathcal{A}_r$.
	
	More formally, let $q,q' \in U, q \neq q'$. With Observations (1) and (2), we have $q \preceq q'$ if and only if $q$ appears prior to $q'$ in $\symRun_J$. Thus, we have either $q \preceq q'$ or $q' \preceq q$ but not both. This immediately implies that $\mathcal{A}_r$ is acyclic (disregarding $p_+$).
	Additionally, $\mathcal{A}_r$ has both accepting and rejecting sinks. Therefore, in total, $\mathcal{A}_r$ is an $\symADFAp$.
	
	Next, we argue that $\mathcal{A}_r$ is minimal. With Observations (1) and (4), every state in $\mathcal{A}_r$ is reachable. Let $q, q' \in Q_r, q \neq q'$. We argue that there is a word $w \in \Sigma^*$ with $\delta_r(q, w) \in F_r$ if and only if $\delta_r(q', w) \notin F_r$. Together with the reachability of every state, this implies minimality. We make a case distinction, specifying an appropriate $w$ for each case.
	\begin{description}
		\item[Case 1: \normalfont{Both states $q, q'$ are sinks.}] Then one of the states is the accepting sink and the other the rejecting sink. Thus, we have $q \in F_r$ if and only if $q' \notin F_r$. We can select $w = \varepsilon$. We are done with Case 1.
		\item[Case 2: \normalfont{Exactly one of the states $q, q'$ is a sink.}] W.l.o.g.\ let $q'$ be the sink.
		\begin{description}
			\item[Case 2.1: \normalfont{$q' = p_-$.}] Then we have $q \in F_r$ and $q' \notin F_r$. We can select $w = \varepsilon$. We are done with Case 2.1.
			
			\item[Case 2.2: \normalfont{$q' = p_+$.}] Then, with Observation (4), there is a word $w' \in \Sigma^+$ with $\delta_r(q, w') = p_- \notin F_r$ and $\delta_r(q', w') = p_+ \in F_r$. We can select $w = w'$. We are done with Case 2.2.
		\end{description}
		With Cases 2.1 and 2.2, we are done with Case 2.
		\item[Case 3: \normalfont{Both states $q, q'$ are non-sinks.}] As remarked above, with Observations (1) and (2), we then have either $q \preceq q'$ or $q' \preceq q$ but not both. W.l.o.g.\ let $q \preceq q'$. 
		
		Note that the states reachable from $q$ are the two sinks and the states that appear after $q$ in $\symRun_J$.
		Similarly, the states reachable from $q'$ are the two sinks and the states that appear after $q'$ in $\symRun_J$.
		Thus, with $q \preceq q'$, there are strictly more states, and in particular strictly more non-sinks, reachable from $q$ than from $q'$.
		
		Let $w' = a^r d c^{4r+2}$. Note that $w' \in J$, with $a^r d \in \opLang{(a+b)^rd}$ and $c^{4r+2} \in \opLang{((a+c)c((b+c)c)^{r-1}c)^2}$.
		Let $u',v' \in \Sigma^*$ with $w' = u' v'$ and $\delta_r(p_0, u') = q$. Then we have $\delta_r(q, v') = p_c^2$. Note that the run of $\mathcal{A}_r$ on $v'$ starting in $q$ contains exactly the non-sinks reachable from $q$.
		Now consider the run of $\mathcal{A}_r$ on $v'$ starting in $q'$. Because strictly more non-sinks are reachable from $q$ than from $q'$, because the run of $\mathcal{A}_r$ on $v'$ starting in $q$ contains all non-sinks reachable from $q$, and because $\mathcal{A}_r$ is acyclic, we necessarily have $\delta_r(q', v') \in \{p_+, p_-\}$.
		\begin{description}
			\item[Case 3.1: \normalfont{$\delta_r(q', v') = p_-$.}] Then we have $\delta_r(q, v') \in F_r$ and $\delta_r(q', v') \notin F_r$. We can select $w = v'$. We are done with Case 3.1.
			
			\item[Case 3.2: \normalfont{$\delta_r(q', v') = p_+$.}] Then we have $\delta_r(q, v'c) \notin F_r$ and $\delta_r(q', v'c) \in F_r$. We can select $w = v' c$. We are done with Case 3.2.
		\end{description}
		With Cases 3.1 and 3.2, we are done with Case 3.
	\end{description}
	With Cases 1–3, we have argued that there is a word $w \in \Sigma^*$ so that $\delta_r(q, w) \in F_r$ if and only if $\delta_r(q', w) \notin F_r$. This implies the minimality of $\mathcal{A}_r$.
	
	So far, we have argued that $\mathcal{A}_r$ is a minimal $\symADFAp$.
	Next, we use \cref{lem:aDFASizeAndLinearity} to argue for the linearity of $\mathcal{A}_r$.
	It is easy to verify that $\opSize{\mathcal{A}_r} = 5r+6$ and that, for every $w \in J$, we have $|w| = r + 1 + 2 \cdot (2 + 2(r-1) + 1) = r + 1 + 2 \cdot (2r+1) = r + 1 + 4r + 2 = 5r + 3$.
	Thus, every word in $J$ witnesses $\opLinLen{\mathcal{A}_r} \geq 5r + 3 = (5r + 6) - 2 - 1 = \opSize{\mathcal{A}_r} - 2 - 1$.
	And, with \cref{lem:aDFASizeAndLinearity} Assertion (i), we have $\opLinLen{\mathcal{A}_r} \leq \opSize{\mathcal{A}_r} - 2 - 1$.
	In total, we therefore have $\opLinLen{\mathcal{A}_r} = \opSize{\mathcal{A}_r} - 2 - 1$.
	With \cref{lem:aDFASizeAndLinearity} Assertion (ii), this implies that $\mathcal{A}_r$ is linear.
	
	Lastly, $\mathcal{A}_r$ is minimal and has exactly one rejecting state, which is a rejecting sink. Thus, $\mathcal{A}_r$ is a safety DFA.
	
	In total, we have argued that $\mathcal{A}_r$ is an $\symADFAp$, is minimal, is linear and is a safety DFA. In other words, we have argued that $\mathcal{A}_r$ is a minimal linear safety $\symADFAp$. The proof of \cref{lem:arIsMLSADFAp} is complete.
	
	Next, we consider \cref{lem:arMaxVisitingWords}. But this follows immediately from Observation (1). The set $J$ contains exactly the words on which the initial run of $\mathcal{A}_r$ contains exactly the non-sinks of $\mathcal{A}_r$. The state $p_c^2$, which is the last state in $\symRun_J$, is the last state of any such run. With $\delta_r(p_c^2, \sigma) = p_+$ for $\sigma \in \{a,b\}$ and $\delta_r(p_c^2, \sigma) = p_-$ for $\sigma \in \{c,d\}$, we get:
	\begin{align*}
		\opDiffWords{\mathcal{A}_r}	&= J \cdot \{c,d\} \\
									&= \opLang{(a+b)^rd \cdot ((a+c)c((b+c)c)^{r-1}c)^2} \cdot \{c,d\} \\
									&= \opLang{(a+b)^rd \cdot ((a+c)c((b+c)c)^{r-1}c)^2 \cdot (c+d)}.
	\end{align*}
	The proof of \cref{lem:arMaxVisitingWords} is complete.
\end{proof}

Having outlined the form of the max-visiting words with \cref{lem:arMaxVisitingWords}, we can now consider, for every max-visiting word $w \in \opDiffWords{\mathcal{A}_r}$, for which values fitting values $i,j$ the \symPPShort-condition holds for $w,i,j$. As the following lemma states, the same values, namely, $i=1$ and $j=r+1$, are suitable for every max-visiting word.

\lemarMaxVisitingWordsPumpings*

The proof of \cref{lem:arMaxVisitingWordsPumpings} relies on two ideas behind the design of $\mathcal{A}_r$:
Firstly, that the rejecting sink is entered whenever a $d$ is read "out of place", meaning in any other state than $p_-$;
and secondly, that, when reading a concatenation $u u_1 u_2 u'$ of \symAbrStr{}s $u,u_1,u_2,u' \in \{a,b\}^r$, the DFA $\mathcal{A}_r$ enters either $p_+$ or $p_-$, depending on whether $|u_1|_b \equiv_2 1$ and $|u_1|_b \equiv_2 0$ holds or not.

The following proof has some parallels to the proof of \cite[Lemmas 3.12]{spenner2026deciding}, in which a somewhat similar statement is shown for a different minimal linear safety $\symADFAp$.
However, the key insight becoming apparent in this proof, that, for every $w \in \opDiffWords{\mathcal{A}_r}$, the \symPPShort-condition holds for $w,i=1,j=r+1$ because of the way the two parity-check rows interact, is unique to this proof. Indeed, this is one of the main ideas behind the design of $\mathcal{A}_r$. 

\begin{proof}[Proof of \cref{lem:arMaxVisitingWordsPumpings}]
	Let $w \in \opDiffWords{\mathcal{A}_r}$. With \cref{lem:arMaxVisitingWords}, we have $w = udv$ with $u \in \{a,b\}^r$ and $v \in \opLang{((a+c)c ((b+c)c)^{r-1}c)^2 \cdot (c+d)}$. Let $l \in \symNatNum$. We prove $\delta_r(p_0,\opPump{w}{1,r+1;l}) = \delta_r(p_0,u^ldv) = p_-$ by employing a case distinction over $l$, thereby proving that the \symPPShort-condition holds for $w,i=1,j=r+1$.
	\begin{description}
		\item[Case 1: \normalfont{$l = 0$.}] Then we have $\opPump{w}{1,r+1;l} = d v$. With $\delta_r(p_0, d) = p_-$, we have $\delta_r(p_0, \opPump{w}{1,r+1;l}) = p_-$. We are done with Case 1.
		
		\item[Case 2: \normalfont{$l = 1$.}] Then we have $\opPump{w}{1,r+1;l} = w$ and therefore trivially $\delta_r(p_0, \opPump{w}{1,r+1;l}) = p_-$. We are done with Case 2.
		
		\item[Case 3: \normalfont{$l = 2$.}] Then we have $\opPump{w}{1,r+1;l} = u^2 d v$. 
		
		With \cref{lem:arParityRows}, we have $\delta_r(p_0,u^2) \in \{p_r^1,\check{p}_r^1\}$, depending on the parity of $|u|_b$. After the first reading of $u$, the $\symADFAp$ $\mathcal{A}_r$ is in $p_r$. Then $\mathcal{A}_r$ reads $u$ a second time, traverses the first parity-check row, and ends in $p_r^1$ if $|u|_b \equiv_2 0$ and $\check{p}_r^1$ if $|u|_b \equiv_2 1$.
		
		Then, with $\delta_r(p, d) = p_-$ for $p \in \{p_r^1,\check{p}_r^1\}$, we have $\delta_r(p_0, \opPump{w}{1,r+1;l}) = p_-$. We are done with Case 3.
		
		\item[Case 4: \normalfont{$l \geq 3$.}] Then we have $\opPump{w}{1,r+1;l} = u^l d v$ for $l \geq 3$. For Case 4, we employ a further case distinction which considers the parity of $|u|_b$.
		\begin{description}
			\item[Case 4.1: \normalfont{$|u|_b \equiv_2 0$.}] With \cref{lem:arParityRows}, we have $\delta_r(p_0,u^2) = p_r^1$. After the first reading of $u$, the $\symADFAp$ $\mathcal{A}_r$ is in $p_r$. Then $\mathcal{A}_r$ reads $u$ a second time, traverses the first parity-check row, and, because $|u|_b \equiv_2 0$, ends in $p_r^1$ (instead of $\check{p}_r^1$).
			
			Then, with $\delta_r(p_r^1,\sigma) = p_-$ for $\sigma \in \{a,b\}$, we have $\delta_r(p_0, \opPump{w}{1,r+1;l}) = p_-$. We are done with Case 4.1.
			
			\item[Case 4.2: \normalfont{$|u|_b \equiv_2 1$.}] With \cref{lem:arParityRows}, we have $\delta_r(p_0,u^3) = \check{p}_r^2$. After the first reading of $u$, the $\symADFAp$ $\mathcal{A}_r$ is in $p_r$. Then $\mathcal{A}_r$ reads $u$ a second time, traverses the first parity-check row, and, because $|u|_b \equiv_2 1$, ends in $\check{p}_r^1$ (instead of $p_r^1$). Next, it reads $u$ a third time, traverses the second parity-check row, and, again because $|u|_b \equiv_2 1$, ends in $\check{p}_r^2$ (instead of $p_r^2$).
			
			Now note that $\delta_r(\check{p}_r^2,\sigma) = p_-$ for $\sigma \in \{a,b,d\}$. So both for $l = 3$ (where the next letter is $d$) and $l > 3$ (where the next letter is $a$ or $b$), the $\symADFAp$ $\mathcal{A}_r$ enters $p_-$ for the first letter after $u^3$. Formally, this means that, with $\delta_r(p_0,u^3) = \check{p}_r^2$ and $\delta_r(\check{p}_r^2,\sigma) = p_-$ for $\sigma \in \{a,b,d\}$, we have $\delta_r(p_0, \opPump{w}{1,r+1;l}) = p_-$. We are done with Case 4.2
		\end{description}
		With Cases 4.1 and 4.2, we are done with Case 4.
	\end{description}
	With Cases 1--4, we have $\delta_r(p_0,\opPump{w}{1,r+1;l}) = \delta_r(p_0,u^ldv) = p_-$. Thus, the \symPPShort-condition holds for $w,i=1,j=r+1$. The proof is complete.
\end{proof}

The compositionality of $\mathcal{A}_r$ follows immediately from \cref{the:pmADFAMinLinSafeCompositionality}, \cref{lem:arIsMLSADFAp}, and \cref{lem:arMaxVisitingWordsPumpings} and is formalized as:

\lemarComposite*

We have proven the compositionality of $\mathcal{A}_r$ and can move on to prove its exponential width.

\subsection{Proofs for Section \ref{subsec:arWidthExponential}}
\label{subsec:arWidthExponentialProofs}
With \cref{lem:arComposite}, we have established the compositionality of $\mathcal{A}_r$. To arrive at \cref{the:widthExponential}, we still have to prove its exponential width. For the sake of readability, we introduce a new lemma that states exactly which properties of $\mathcal{A}_r$ we still have to prove:

\begin{restatable}{lemma}{lemarWidthExponential}
	\label{lem:arWidthExponential}\RestateRemark
	It holds that $\opWidth{\mathcal{A}_r} \geq |\symDiffWords_r'| = 2^r$ and that every decomposition of $\mathcal{A}_r$ has to use at least $2^r$ DFAs of size $\opSize{\mathcal{A}_r}-1$. \lipicsEnd
\end{restatable}

In the following, we work towards the proof of \cref{lem:arWidthExponential}, which then immediately gives us the desired \cref{the:widthExponential}.

For the remainder of \cref{sec:widthExponentialProofs}, let $\symLinLenVar = \opLinLen{\mathcal{A}_r}$ and $\symCVar = (\symLinLenVar+1) - (r+1)$. With this, we define:

\defarRelevantWords*

Clearly, we have $\symDiffWords_r' \subseteq \opDiffWords{\mathcal{A}_r}$ and $\opSize{\symDiffWords_r} = 2^{r}$. To prove \cref{lem:arWidthExponential}, we show that, in every decomposition of $\mathcal{A}_r$, every word in $\symDiffWords_r'$ has to be rejected by a different DFA of size $\opSize{\mathcal{A}_r}-1$. Crucial for this will be the simple structure of the words in $\symDiffWords_r'$.

Firstly, the simple structure of the words in $\symDiffWords_r'$ allows us to greatly restrict, for every $w \in \symDiffWords_r'$, for which values $i,j$ the \symPPShort-condition holds for $w,i,j$. Indeed, with \cref{lem:arMaxVisitingWordsPumpings}, we already know that it holds for $i=1,j=r+1$; with \cref{lem:arRelevantWordsPumpings}, we show that it only holds for $i=1,j=r+1$.

Secondly, the simple structure of the words in $\symDiffWords_r'$, together with \cref{lem:arRelevantWordsPumpings}, allows us to make very precise statements about the rejecting initial runs of DFAs in $\opDecompSetSS{\mathcal{A}_r}$ on the words in $\symDiffWords_r'$. These statements are formalized in \cref{lem:arDecompStateRepetition,lem:arDecompDifferentRuns}, which then allow us to prove \cref{lem:arDecompDifferentWords} and thereafter \cref{lem:arWidthExponential}.

We begin by proving \cref{lem:arRelevantWordsPumpings}:

\lemarRelevantWordsPumpings*

The following proof is almost identical to the proof of \cite[Lemma 3.11 Assertion (ii)]{spenner2026deciding}, in which a similar statement is shown for a different minimal linear safety $\symADFAp$.

\begin{proof}[Proof of \cref{lem:arRelevantWordsPumpings}]
	Let $w \in \symDiffWords_r'$. Note that, with \cref{def:arRelevantWords}, we have $w = u d c^\symCVar$ with $u \in \{a,b\}^r$. Let $i,j \in \{1,\dots,\symLinLenVar+1\},i<j$ with $i \neq 1$ or $j \neq r+1$. We prove that $\delta_r(p_0,\opPump{w}{i,j;0}) \neq p_-$ by employing nested case distinctions over $i$ and $j$.
	\begin{description}
		\item[Case 1: \normalfont{$i > 1$.}]$ $
		\begin{description}
			\item[Case 1.1: \normalfont{$i > r+1$.}] Then we remove only $c$'s, meaning that $\opPump{w}{i,j;0}= u d c^x$ with $x \in \symNatNumGeq{1}, x < \symCVar$. Thus, the situation is equivalent to removing a suffix of $w$. Clearly, this means that the initial run of $\mathcal{A}_r$ on $\opPump{w}{i,j;0}$ does not reach $p_-$ but ends in one of the non-sinks. Thus, we have $\delta_r(p_0, \opPump{w}{i,j;0}) \neq p_-$. We are done with Case 1.1.
			
			\item[Case 1.2: \normalfont{$i = r + 1$.}] Then we definitely remove the $d$ and potentially also $c$'s, meaning that $\opPump{w}{i,j;0}= u c^x$ with $x \in \symNatNumGeq{1}, x \leq \symCVar$. With $\delta_r(p_0, u) = p_r$ and $\delta_r(p_r, c) = p_+$, we have $\delta_r(p_0, \opPump{w}{i,j;0}) = p_+ \neq p_-$. We are done with Case 1.2.
			
			\item[Case 1.3: \normalfont{$1 < i < r + 1$.}] Then we remove some but not all $a$'s and $b$'s and potentially also the $d$ and $c$'s, meaning that $\opPump{w}{i,j;0}= v e c^x$ with $v \in \opLang{(a+b)^{r'}}, r' \in \symNatNumGeq{1}, r' < r$ and $e \in \{d, \varepsilon\}$ and $x \in \symNatNumGeq{1}, x \leq \symCVar$. With $\delta_r(p_0, v) = p_{r'}$ and
			$\delta_r(p_{r'}, \sigma) = p_+$ for $\sigma \in \{c,d\}$,
			we have $\delta_r(p_0, \opPump{w}{i,j;0}) = p_+ \neq p_-$. We are done with Case 1.3.
		\end{description}
		With Cases 1.1--1.3, we have $\delta_r(p_0, \opPump{w}{i,j;0}) \neq p_-$. We are done with Case 1.
		
		\item[Case 2: \normalfont{$i = 1$.}] This implies $j \neq r+1$.
		\begin{description}
			\item[Case 2.1: \normalfont{$j > r + 1$.}] Then we remove all $a$'s and $b$'s as well as the $d$ and potentially also $c$'s, meaning that $w = c^x$ with $x \in \symNatNumGeq{1}, x \leq \symCVar$. With $\delta_r(p_0, c) = p_+ \neq p_-$, we have $\delta_r(p_0, \opPump{w}{i,j;0}) = p_+ \neq p_-$. We are done with Case 2.1.
			
			\item[Case 2.2: \normalfont{$j < r + 1$.}] Then we remove some but not all $a$'s and $b$'s, meaning that $w = v d c^\symCVar$ with $v \in \opLang{(a+b)^{r'}}, r' \in \symNatNumGeq{1}, r' < r$. With $\delta_r(p_0, v) = p_{r'}$ and $\delta_r(p_{r'}, d) = p_+$, we have $\delta_r(p_0, \opPump{w}{i,j;0}) = p_+ \neq p_-$. We are done with Case 2.2.
		\end{description}
		With Cases 2.1 and 2.2, we have $\delta_r(p_0, \opPump{w}{i,j;0}) \neq p_-$. We are done with Case 2.
	\end{description}
	With Cases 1 and 2, we have $\delta_r(p_0, \opPump{w}{i,j;0}) \neq p_-$.
	
	With $\delta_r(p_0, \opPump{w}{i,j;0}) \neq p_-$ and \cref{lem:pP}, we immediately get that the \symPPShort-condition does not hold for $w,i,j$.
	
	We have proven that, for every $w \in \symDiffWords_r'$ and every $i,j \in \{1,\dots,\symLinLenVar+1\},i<j$ with $i \neq 1$ or $j \neq r+1$, we have $\delta_r(p_0, \opPump{w}{i,j;0}) \neq p_-$, and that therefore the \symPPShort-condition does not hold for $w,i,j$. The proof is complete.
\end{proof}

Next, we start making the statements about the rejecting initial runs of DFAs in $\opDecompSetSS{\mathcal{A}_r}$ on the words in $\symDiffWords_r'$. The first statement concerns the appearances of states in such runs.

\lemarDecompStateRepetition*

\begin{proof}[Proof of \cref{lem:arDecompStateRepetition}]
	Let $w = \sigma_1 \dots \sigma_{\symLinLenVar+1} \in \symDiffWords_r'$ and let $\mathcal{B} = (S, \Sigma, s_I, \eta, G) \in \opDecompSetSS{\mathcal{A}_r}$ with $w \notin \opLang{\mathcal{B}}$.
	Let $\symRun = s_0, \sigma_1, s_1, \dots, \sigma_{\symLinLenVar+1}, s_{\symLinLenVar+1}$ be the initial run of $\mathcal{B}$ on $w$.
	Let $s_+$ be the accepting sink of $\mathcal{B}$.
	
	The proof of Assertion (i) is trivial. We have $s_{\symLinLenVar+1} \notin G$ because $w \notin \opLang{\mathcal{B}}$. Therefore, $\mathcal{B}$ cannot enter the accepting sink in its initial run on $w$, meaning that $s_+$ cannot appear in $\symRun$. The proof of Assertion (i) is complete.
	
	Towards the prove of Assertions (ii) and (iii), we introduce the following claim:
	
	\begin{claimWithinProof}
		\label{claWP:arDecompStateRepetition}
		Let $x,y \in \{0, \dots, \symLinLenVar+1\}, x<y$. Then $s_x = s_y$ holds if and only if $x=0$ and $y=r$.
	\end{claimWithinProof}	
	
	\begin{claimproof}
		To prove the claim, we begin by observing that at least one state appears more than once in $\symRun$, and then prove that this can only be the case for the states $s_0,s_r$. This immediately implies the claim.
		
		With Assertion (i), the accepting sink $s_+$ does not appear in $\symRun$.
		Thus, with $\opSize{S \setminus \{s_+\}} = \opSize{\mathcal{B}}-1 < \opSize{\mathcal{A}_r}-1 = (\symLinLenVar+3)-1 = \symLinLenVar+2$, there are at most $\symLinLenVar+1$ distinct states that can appear in $\symRun$.
		And because $|w| = \symLinLenVar + 1$, this means that at least one state appears more than once in $\symRun$.
		
		Now let $x,y \in \{0, \dots, \symLinLenVar+1\}, x<y$ with $s_x = s_y$, meaning that $x,y$ are such that the state $s_x = s_y$ appears twice in $\symRun$. As just argued, such values $x,y$ exist. We prove that $x=0$ and $y=r$ holds.

		Firstly, note that $s_x = s_y$ implies $\eta(s_I, w) = \eta(s_I, \opPump{w}{x+1,y+1;0})$.
		And because $w \notin \opLang{\mathcal{B}}$ holds by assumption, we thus have, with $\eta(s_I, \opPump{w}{x+1,y+1;0}) = \eta(s_I, w) \notin G$, also $\opPump{w}{x+1,y+1;0} \notin \opLang{\mathcal{B}}$. Further, with $\opLang{\mathcal{A}_r} \subseteq \opLang{\mathcal{B}}$, this implies $\opPump{w}{x+1,y+1;0} \notin \opLang{\mathcal{A}_r}$.
		 
		Secondly, note that, in the initial run of $\mathcal{A}_r$ on $w$, the rejecting sink, which is the only rejecting state of $\mathcal{A}_r$, is only entered on the last letter. Thus, every prefix $u$ of $w$ with $|u| < |w|$ is accepted by $\mathcal{A}_r$ and, with $\opLang{\mathcal{A}_r} \subseteq \opLang{\mathcal{B}}$, therefore also by $\mathcal{B}$. This implies that the last state $s_{\symLinLenVar+1}$ is the only rejecting state in $\symRun$. In particular, this means that $s_{\symLinLenVar+1}$ cannot appear more than once in $\symRun$, meaning $y < \symLinLenVar+1$.
		
		To summarize these two points, we have $\opPump{w}{x+1,y+1;0} \notin \opLang{\mathcal{A}_r}$ where $x,y \in \{0, \dots, \symLinLenVar+1\}, x<y$, and we have $y < \symLinLenVar+1$.
		Put more simply, we have $\opPump{w}{x+1,y+1;0} \notin \opLang{\mathcal{A}_r}$, where $x,y \in \{0, \dots, \symLinLenVar\}, x<y$.
		
		Now note that, with $w \in \symDiffWords_r'$ and \cref{lem:arRelevantWordsPumpings}, we have $\delta_r(p_0,\opPump{w}{i,j;0}) \neq p_-$ and therefore $\opPump{w}{i,j;0} \in \opLang{\mathcal{A}_r}$ for all $i,j \in \{1,\dots,\symLinLenVar+1\},i<j$ with $i \neq 1$ or $j \neq r+1$. Because we have $\opPump{w}{x+1,y+1;0} \notin \opLang{\mathcal{A}_r}$ and $x+1,y+1 \in \{1,\dots,\symLinLenVar+1\},x+1<y+1$, we immediately get $x+1=1$ and $y+1=r+1$ and therefore $x=0$ and $y=r$.
		
		In total, we have argued that there have to exist $x,y \in \{0, \dots, \symLinLenVar+1\}, x<y$ with $s_x = s_y$, and that only $x=0$ and $y=r$ are suitable candidates. The proof of the claim is complete.
	\end{claimproof}
	
	From \cref{claWP:arDecompStateRepetition} follows immediately that $s_I$ appears twice in $\symRun$, with $s_0 = s_I = s_r$, but not a third time. In other words, $s_I$ appears exactly twice in $\symRun$, with $s_0 = s_I = s_r$.
	The proof of Assertion (ii) is complete.
	
	Further, from \cref{claWP:arDecompStateRepetition} follows immediately that every other state in $S$ appears at most once in $\symRun$. Together with Assertions (i) and (ii), this means that the $\symLinLenVar$ remaining states $s_1,\dots,s_{r-1},s_{r+1},\dots,s_{\symLinLenVar+1}$ of $\symRun$ have to be covered by distinct states from $S \setminus \{s_I,s_+\}$, implying $|S \setminus \{s_I,s_+\}| \geq \symLinLenVar$.
	With $\opSize{S \setminus \{s_I,s_+\}} = \opSize{\mathcal{B}}-2 < \opSize{\mathcal{A}_r}-2 = (\symLinLenVar+3)-2 = \symLinLenVar+1$, this means $\symLinLenVar \leq |S \setminus \{s_I,s_+\}| < \symLinLenVar+1$ and therefore $|S| = \symLinLenVar+2$, and that every state in $S \setminus \{s_I,s_+\}$ appears exactly once in $\symRun$.
	The proof of Assertion (iii) complete.
	
	We have proven Assertions (i)--(iii). The proof is complete.
\end{proof}

Note that \cref{lem:arDecompStateRepetition} Assertion (iii) already gives us that a DFA $\mathcal{B} \in \opDecompSetSS{\mathcal{A}_r}$ rejecting a word $w \in \symDiffWords_r'$ has to have size $\symLinLenVar+2 = \opSize{\mathcal{A}_r}-1$, that is, the maximum possible size. Thus, to prove \cref{lem:arWidthExponential}, the thing left to prove is that such a DFA $\mathcal{B} \in \opDecompSetSS{\mathcal{A}_r}$ cannot reject two different words $w,w' \in \symDiffWords_r'$. Towards this, we prove that if such a DFA were to reject two such  words, then the two rejecting initial runs would be \symRunIdent.

\lemarDecompDifferentRuns*

\begin{proof}[Proof of \cref{lem:arDecompDifferentRuns}]
	Let $w = \sigma_1 \dots \sigma_{\symLinLenVar+1}, w' = \sigma_1' \dots \sigma_{\symLinLenVar+1}' \in \symDiffWords_r'$.
	Let $\mathcal{B} = (S, \Sigma, s_I, \eta, G)$ be a DFA.
	Let $\symRun = s_0, \sigma_1, s_1, \dots, \sigma_{\symLinLenVar+1}, s_{\symLinLenVar+1}$ be the initial run of $\mathcal{B}$ on $w$ and let $\symRun' = s_0', \sigma_1, s_1', \dots, \sigma_{\symLinLenVar+1}, s_{\symLinLenVar+1}'$ be the initial run of $\mathcal{B}$ on $w'$.
	
	We want to prove that if $\mathcal{B} \in \opDecompSetSS{\mathcal{A}_r}$ holds, then $\symRun$ and $\symRun'$ are \symRunIdent.
	Towards a proof by contraposition, we assume $s_0,\dots,s_{\symLinLenVar+1} \neq s_0',\dots,s_{\symLinLenVar+1}'$. We prove $\mathcal{B} \notin \opDecompSetSS{\mathcal{A}_r}$.
	
	First, assume that $\opSize{\mathcal{B}} \geq \opSize{\mathcal{A}_r}$ or that $\mathcal{B}$ is not a minimal safety DFA which possesses an accepting sink.
	Then, with \cref{def:decompSetSS}, we immediately get $\mathcal{B} \notin \opDecompSetSS{\mathcal{A}_r}$.
	Therefore, for the remainder of the proof, we can assume that $\opSize{\mathcal{B}} < \opSize{\mathcal{A}_r}$ and that $\mathcal{B}$ is a minimal safety DFA which possesses an accepting sink. Let $s_+$ denote this accepting sink of $\mathcal{B}$.
	
	And second, assume that
	at least one of \cref{lem:arDecompStateRepetition} Assertions (i)--(iii)
	does not hold for $\mathcal{B}$ and $w$
	or for $\mathcal{B}$ and $w'$.
	Then, with the contraposition of \cref{lem:arDecompStateRepetition}, we immediately get $\mathcal{B} \notin \opDecompSetSS{\mathcal{A}_r}$.
	Therefore, for the remainder of the proof, we can assume that
	\cref{lem:arDecompStateRepetition} Assertions (i)--(iii) hold
	for $\mathcal{B}$ and $w$
	and for $\mathcal{B}$ and $w'$.
	
	To summarize, we consider two words $w,w' \in \symDiffWords_r', w \neq w'$, a DFA $\mathcal{B}$, the initial run $\symRun = s_0, \sigma_1, s_1, \dots, \sigma_{\symLinLenVar+1}, s_{\symLinLenVar+1}$ of $\mathcal{B}$ on $w$, and the initial run $\symRun' = s_0', \sigma_1, s_1', \dots, \sigma_{\symLinLenVar+1}, s_{\symLinLenVar+1}'$ of $\mathcal{B}$ on $w'$.
	We assume $s_0,\dots,s_{\symLinLenVar+1} \neq s_0',\dots,s_{\symLinLenVar+1}'$.
	With the first point made above, we additionally assume $\opSize{\mathcal{B}} < \opSize{\mathcal{A}_r}$ and that $\mathcal{B}$ is a minimal safety DFA which possesses an accepting sink.
	And with the second point made above, we further assume that \cref{lem:arDecompStateRepetition} Assertions (i)--(iii) hold for $\mathcal{B}$ and $w$ and for $\mathcal{B}$ and $w'$.
	Under these assumptions, we want to prove $\opLang{\mathcal{A}_r} \not\subseteq \opLang{\mathcal{B}}$, which immediately implies $\mathcal{B} \notin \opDecompSetSS{\mathcal{A}_r}$.
	
	Clearly, we have $s_0 = s_0'$ and $s_{\symLinLenVar+1} = s_{\symLinLenVar+1}'$, where $s_0 = s_0'$ is equal to the initial state $s_I$ and $s_{\symLinLenVar+1} = s_{\symLinLenVar+1}'$ is equal to the rejecting sink, which is the only rejecting state of $\mathcal{B}$. Additionally, \cref{lem:arDecompStateRepetition} Assertion (ii) guarantees $s_0 = s_r$ and $s_0' = s_r'$, so that we further have $s_r = s_0 = s_0' = s_r'$.
	
	Together with $s_0,\dots,s_{\symLinLenVar+1} \neq s_0',\dots,s_{\symLinLenVar+1}'$, the equalities $s_0 = s_0', s_r = s_r', s_{\symLinLenVar+1} = s_{\symLinLenVar+1}'$ imply that there is an $x \in \{0,\dots,\symLinLenVar+1\} \setminus \{0,r,\symLinLenVar+1\}$ with $s_x \neq s_x'$. Let $x$ be the minimum value in $\{0,\dots,\symLinLenVar+1\} \setminus \{0,r,\symLinLenVar+1\}$ for which $s_x \neq s_x'$ holds.
	
	Now we argue that $s_x$ appears exactly once in $\symRun$ as well as in $\symRun'$.
	Firstly, with \cref{lem:arDecompStateRepetition} Assertion (i), we have $s_x \neq s_+$ because $s_+$ does not appear in $\symRun$ at all.
	Secondly, with \cref{lem:arDecompStateRepetition} Assertion (ii) and $x \in \{0,\dots,\symLinLenVar+1\} \setminus \{0,r,\symLinLenVar+1\}$ , we have $s_x \neq s_I$ because $s_I$ appears exactly twice in $\symRun$, with $s_0 \neq s_x$ and $s_r \neq s_x$ being the only occurrences of $s_I$ in $\symRun$.
	Thus, with these two observations, we have $s_x \in S \setminus \{s_I,s_+\}$.
	And this, together with \cref{lem:arDecompStateRepetition} Assertion (iii), immediately implies that $s_x$ appears exactly once in $\symRun$ as well as in $\symRun'$ because all states in $S \setminus \{s_I,s_+\}$ appear exactly once in $\symRun$ as well as in $\symRun'$.
	
	We have argued that $s_x$ appears exactly once in $\symRun$ as well as in $\symRun'$.
	And, by selection, $s_x$ is the first state in which $\symRun$ and $\symRun'$ differ.
	This then immediately implies that there is a $y \in \{0,\dots,\symLinLenVar+1\} \setminus \{0,r,\symLinLenVar+1\}, x<y$ with $s_x = s_y'$.
	
	Now consider the word $w'' = \sigma_1 \dots \sigma_x \sigma_{x+1}' \dots \sigma_{\symLinLenVar}'$. With $w,w' \in \symDiffWords_r'$, we clearly also have $w'' \in \symDiffWords_r'$. Additionally, we have:
	\begin{align*}
		& \eta(s_I, \opPump{w''}{x+1,y+1;0}) \\
		=	& \eta(s_I, \sigma_1 \dots \sigma_x \sigma_{y+1}' \dots \sigma_{\symLinLenVar+1}') \\
		=	& \eta(\eta(s_I, \sigma_1 \dots \sigma_x), \sigma_{y+1}' \dots \sigma_{\symLinLenVar+1}') \\
		=	& \eta(s_x,\sigma_{y+1}' \dots \sigma_{\symLinLenVar+1}') \\
		=	& \eta(s_y',\sigma_{y+1}' \dots \sigma_{\symLinLenVar+1}') \\
		=	& \eta(\eta(s_I,\sigma_1' \dots \sigma_y'),\sigma_{y+1}' \dots \sigma_{\symLinLenVar+1}') \\
		=	& \eta(s_I, \sigma_1' \dots \sigma_y' \sigma_{y+1}' \dots \sigma_{\symLinLenVar+1}') \\
		=	& \eta(s_I, w') \notin G.
	\end{align*}
	Thus, we have $\opPump{w''}{x+1,y+1;0} \notin \opLang{\mathcal{B}}$.
	
	However, with $w'' \in \symDiffWords_r'$ and $x,y \in \{0,\dots,\symLinLenVar+1\} \setminus \{0,r,\symLinLenVar+1\}, x<y$, which in particular implies $x+1,y+1 \in \{1,\dots,\symLinLenVar+1\}, x+1<y+1$ with $x+1 \neq 1$ or $y+1 \neq r+1$, we have $\opPump{w''}{x+1,y+1;0} \in \opLang{\mathcal{A}_r}$ with \cref{lem:arRelevantWordsPumpings}.
	
	We have argued that $\opPump{w''}{x+1,y+1;0} \in \opLang{\mathcal{A}_r} \setminus \opLang{\mathcal{B}}$ holds. Thus, $\opPump{w''}{x+1,y+1;0}$ witnesses $\opLang{\mathcal{A}_r} \not\subseteq \opLang{\mathcal{B}}$, which immediately implies $\mathcal{B} \notin \opDecompSetSS{\mathcal{A}_r}$.
	The proof by contraposition is complete.
\end{proof}

With \cref{lem:arDecompStateRepetition,lem:arDecompDifferentWords}, we have established the two precise statements about the rejecting initial runs of DFAs in $\opDecompSetSS{\mathcal{A}_r}$ on the words in $\symDiffWords_r'$. Combining these with the main ideas behind the design of $\mathcal{A}_r$ yields:

\lemarDecompDifferentWords*

\begin{proof}[Proof of \cref{lem:arDecompDifferentWords}]
	Let $\mathcal{B} = (S, \Sigma, s_I, \eta, G)$ be a DFA.
	Let $w = \sigma_1 \dots \sigma_{\symLinLenVar+1}, w' = \sigma_1' \dots \sigma_{\symLinLenVar+1}' \in \symDiffWords_r'$ with $w \neq w'$.
	Towards a proof by contraposition, assume that $w \notin \opLang{\mathcal{B}}$ and $w' \notin \opLang{\mathcal{B}}$.
	We prove $\mathcal{B} \notin \opDecompSetSS{\mathcal{A}_r}$.
	
	From here on, let $\symRun = s_0, \sigma_1, s_1, \dots, \sigma_{\symLinLenVar+1}, s_{\symLinLenVar+1}$ be the initial run of $\mathcal{B}$ on $w$ and let $\symRun' = s_0', \sigma_1', s_1', \dots, \sigma_{\symLinLenVar+1}', s_{\symLinLenVar+1}'$ be the initial run of $\mathcal{B}$ on $w'$.
	
	First, for the remainder of the proof, we can assume that $\opSize{\mathcal{B}} < \opSize{\mathcal{A}_r}$ and that $\mathcal{B}$ is a minimal safety DFA which possesses an accepting sink. Let $s_+$ denote the accepting sink of $\mathcal{B}$.
	The argument here is identical to the one we made in the proof of \cref{lem:arDecompDifferentRuns}.
	
	Second, for the remainder of the proof, we can assume that \cref{lem:arDecompStateRepetition} Assertion (ii) holds for $\mathcal{B}$ and $w$.
	The argument here is virtually identical to the one we made in the proof of \cref{lem:arDecompDifferentRuns}.
	
	And third, assume that $\symRun$ and $\symRun'$ are not \symRunIdent.
	Then, with the contraposition of \cref{lem:arDecompDifferentRuns}, we immediately get $\mathcal{B} \notin \opDecompSetSS{\mathcal{A}_r}$.
	Therefore, for the remainder of the proof, we can assume that $\symRun$ and $\symRun'$ are \symRunIdent.
	
	To summarize, we consider a DFA $\mathcal{B}$, two words $w,w' \in \symDiffWords_r', w \neq w'$, the initial run $\symRun = s_0, \sigma_1, s_1, \dots, \sigma_{\symLinLenVar+1}, s_{\symLinLenVar+1}$ of $\mathcal{B}$ on $w$, and the initial run $\symRun' = s_0', \sigma_1', s_1', \dots, \sigma_{\symLinLenVar+1}', s_{\symLinLenVar+1}'$ of $\mathcal{B}$ on $w'$.
	We assume $w \notin \opLang{\mathcal{B}}$ and $w' \notin \opLang{\mathcal{B}}$.
	With the first point made above, we additionally assume $\opSize{\mathcal{B}} < \opSize{\mathcal{A}_r}$ and that $\mathcal{B}$ is a minimal safety DFA which possesses an accepting sink.
	With the second point made above, we further assume that \cref{lem:arDecompStateRepetition} Assertion (ii) holds for $\mathcal{B}$ and $w$.
	And with the third point made above, we assume that $\symRun$ and $\symRun'$ are \symRunIdent.
	Under these assumptions, we want to prove $\opLang{\mathcal{A}_r} \not\subseteq \opLang{\mathcal{B}}$, which immediately implies $\mathcal{B} \notin \opDecompSetSS{\mathcal{A}_r}$.
	
	Let $u = \sigma_1 \dots \sigma_r, u' = \sigma_1' \dots \sigma_r'$. Note that, with \cref{def:arRelevantWords}, we have $u,u' \in \{a,b\}^r$ and $w = u d c^\symCVar, w' = u' d c^\symCVar$. With $w \neq w'$, there is an $x \in \{1,\dots,r\}$ with $\sigma_x \neq \sigma_x'$, meaning that one of these two letters is an $a$, the other a $b$. We define $u'' = \sigma_1 \dots \sigma_{x-1} \sigma_x' \sigma_{x+1} \dots \sigma_r$.
	Clearly, we have $|u|_b \not\equiv_2 |u''|_b$.
	Let $s_0'',\dots,s_r''$ be the states of the initial run of $\mathcal{B}$ on $u''$.
	
	Going forward, we want to use $u$ and $u''$ to define a word $\hat{w}$ with $\hat{w} \in \opLang{\mathcal{A}_r} \setminus \opLang{\mathcal{B}}$. To do so, we first prove $s_0,\dots,s_r = s_0'',\dots,s_r''$.
	
	Recall that $\symRun$ and $\symRun'$ are \symRunIdent, meaning $s_0,\dots,s_{\symLinLenVar+1} = s_0',\dots,s_{\symLinLenVar+1}'$.
	In particular, we have $s_0,\dots,s_r = s_0',\dots,s_r'$.
	
	Because $u = \sigma_1 \dots \sigma_r$ and $u'' = \sigma_1 \dots \sigma_{x-1} \sigma_x' \sigma_{x+1} \dots \sigma_r$ differ only in the letter at the $x$-th position, we clearly have $s_i = s_i''$ for all $i \in \{1,\dots,x-1\}$.
	For the critical letter $\sigma_x'$, we then have $s_x'' = \delta_r(s_{x-1}'',\sigma_x') = \delta_r(s_{x-1}, \sigma_x') = \delta_r(s_{x-1}', \sigma_x') = s_x' = s_x$, where we exploit $s_{x-1}'' = s_{x-1} = s_{x-1}'$ and $s_x' = s_x$.
	With $s_x = s_x''$, we then obviously have $s_i = s_i''$ for all $i \in \{x+1,\dots,r\}$.
	Thus, in total, we have $s_0,\dots,s_r = s_0'',\dots,s_r''$.
	
	With this result in hand, we will now use $u$ and $u''$ to define a word $\hat{w}$ with $\hat{w} \in \opLang{\mathcal{A}_r} \setminus \opLang{\mathcal{B}}$. To be precise, we make a case distinction over the parity of $|u|_b$, with $\hat{w}$ differing slightly for the two cases. However, the argument is virtually identical in the two cases.
	\begin{description}
		\item[Case 1: \normalfont{$|u|_b \equiv_2 1$.}] Note that this implies $|u''|_b \equiv_2 0$.
		
		We define $\hat{w} = u u u'' u d c^\symCVar$.
		
		We start by arguing that $\hat{w} \in \opLang{\mathcal{A}_r}$ holds.
		Clearly, we have $\delta_r(p_0,u) = \check{p}_r^0$.
		With \cref{lem:arParityRows} and $|u|_b \equiv_2 1$, we then have $\delta_r(p_0,u u) = \delta_r(\check{p}_r^0,u) = \check{p}_r^1$.
		And with \cref{lem:arParityRows} and $|u''|_b \equiv_2 0$, we then have $\delta_r(p_0,u u u'') = \delta_r(\check{p}_r^1,u'') = p_r^2$.
		With $\delta_r(p_r^2,\sigma) = p_+$ for all $\sigma \in \{a,b\}$, we then have $\delta_r(p_0,u u u'' u) = \delta_r(p_r^2,u) = p_+$.
		This directly implies $\delta_r(p_0,\hat{w}) = p_+$, meaning $\hat{w} \in \opLang{\mathcal{A}_r}$ holds.
		
		Next, we argue that $\hat{w} \notin \opLang{B}$ holds.
		Recall that \cref{lem:arDecompStateRepetition} Assertion (ii) holds for $\mathcal{B}$ and $w$, meaning in particular $s_0 = s_I = s_r$. Since we just argued that $s_0,\dots,s_r = s_0'',\dots,s_r''$, we also have $s_0'' = s_I = s_r''$.
		Because we have $s_0 = s_I = s_r$ and $s_0'' = s_I = s_r''$, the DFA $\mathcal{B}$ ends up in the initial state $s_I$ every time it finishes reading one of the substrings $u$ and $u''$. Thus, we have $\eta(s_I,\hat{w}) = \eta(s_I, u u u'' u d c^\symCVar ) = \eta(s_I, u u'' u d c^\symCVar ) = \eta(s_I, u'' u d c^\symCVar ) = \eta(s_I, u d c^\symCVar ) = \eta(s_I, w)$.
		And with $w \notin \opLang{\mathcal{B}}$, we then have $\eta(s_I,\hat{w}) = \eta(s_I, w) \notin G$ and therefore $\hat{w} \notin \opLang{\mathcal{B}}$.
		
		In total, we have $\hat{w} \in \opLang{\mathcal{A}_r} \setminus \opLang{\mathcal{B}}$. We are done with Case 1.
		\item[Case 2: \normalfont{$|u|_b \equiv_2 0$.}] Note that this implies $|u''|_b \equiv_2 1$.
		
		We define $\hat{w} = u u'' u u d c^\symCVar$. 
		
		Note that the only difference to Case 1 is that the substrings $u$ and $u''$ at the second and third positions in $\hat{w}$ are switched. This switch is necessary to achieve $\hat{w} \in \opLang{\mathcal{A}_r}$: After reaching $\check{p}_r^0$ on reading $u$, the substring with the odd number of $b$'s has to be read next to reach $\check{p}_r^1$, and then the substring with the even number of $b$'s has to be read to reach $p_r^2$. Other than that, the proof for $\hat{w} \in \opLang{\mathcal{A}_r}$ is analogous to Case 1.
		
		Similarly, the proof for $\hat{w} \notin \opLang{\mathcal{B}}$ is analogous to Case 1 as well: Because we have $s_0 = s_I = s_r$ and $s_0'' = s_I = s_r''$, the order in which the substrings $u$ and $u''$ are read is irrelevant.
		
		Thus, we have $\hat{w} \in \opLang{\mathcal{A}_r} \setminus \opLang{\mathcal{B}}$. We are done with Case 2.
	\end{description}
	With Cases 1 and 2, we have proven that there is a word $\hat{w}$ with $\hat{w} \in \opLang{\mathcal{A}_r} \setminus \opLang{\mathcal{B}}$.
	Thus, $\hat{w}$ witnesses $\opLang{\mathcal{A}_r} \not\subseteq \opLang{\mathcal{B}}$, which immediately implies $\mathcal{B} \notin \opDecompSetSS{\mathcal{A}_r}$.
	The proof by contraposition is complete.
\end{proof}

\cref{lem:arDecompStateRepetition} Assertion (iii) and \cref{lem:arDecompDifferentWords} immediately imply \cref{lem:arWidthExponential}. For the sake of completeness, we offer a formal proof.

\begin{proof}[Proof of \cref{lem:arWidthExponential}]
	With \cref{lem:arComposite}, $\mathcal{A}_r$ is composite.
	And with
	\cref{lem:arIsMLSADFAp,lem:minSafeWithAccSinkDecompSet},
	if $\mathcal{A}$ is $t$-factors composite for some $t \in \symNatNumGeq{1}$, then it is $t$-factors composite using only DFAs in $\opDecompSetSS{\mathcal{A}_r}$.
	
	We prove that every collection of DFAs in $\opDecompSetSS{\mathcal{A}_r}$ that does not contain at least $2^r$ DFAs of size $\opSize{\mathcal{A}_r}-1 = \symLinLenVar+2$ is not a decomposition of $\mathcal{A}_r$.
	
	Let $t \in \symNatNumGeq{1}$. Let $\mathcal{B}_1,\dots,\mathcal{B}_t \in \opDecompSetSS{\mathcal{A}_r}$. Let $s \leq t$ be the number of DFAs of size $\symLinLenVar+2$ among $\mathcal{B}_1,\dots,\mathcal{B}_t$. W.l.o.g.\ we assume that $\mathcal{B}_1,\dots,\mathcal{B}_s$ are the DFAs of size $\symLinLenVar+2$ among $\mathcal{B}_1,\dots,\mathcal{B}_t$.
	
	We assume $s < 2^r$ and prove that there is a word $w \in \symDiffWords_r'$ for which $w \in \bigcap_{i=1}^t \opLang{\mathcal{B}_i}$ holds, implying that $\mathcal{B}_1,\dots,\mathcal{B}_t$ is not a decomposition of $\mathcal{A}_r$.
	
	With \cref{lem:arDecompStateRepetition} Assertion (iii), every DFA in $\opDecompSetSS{\mathcal{A}_r}$ which rejects a word in $\symDiffWords_r'$ has to be of size $\symLinLenVar+2$. Thus, for every word $w \in \symDiffWords_r'$, we have that $w \in \bigcap_{i=1}^s \opLang{\mathcal{B}_i}$ implies $w \in \bigcap_{i=1}^t \opLang{\mathcal{B}_i}$. Therefore, it is sufficient to show that there is a word $w \in \symDiffWords_r'$ with $w \in \bigcap_{i=1}^s \opLang{\mathcal{B}_i}$.
	
	With \cref{lem:arDecompDifferentWords}, every $\mathcal{B}_i$ with $i \leq s$ rejects at most one of the words in $\symDiffWords_r'$. Thus, taken together, the DFAs $\mathcal{B}_1,\dots,\mathcal{B}_s$ reject at most $s$ of the words in $\symDiffWords_r'$. Because $s < 2^r = |\symDiffWords_r'|$, there is at least one word $w \in \symDiffWords_r'$ for which $w \in \bigcap_{i=1}^s \opLang{\mathcal{B}_i}$ holds. 
	As just argued, for this word, we also have $w \in \bigcap_{i=1}^t \opLang{\mathcal{B}_i}$, meaning that $\mathcal{B}_1,\dots,\mathcal{B}_t$ is not a decomposition of $\mathcal{A}_r$.
	
	We have proven that every collection of DFAs in $\opDecompSetSS{\mathcal{A}_r}$ that does not contain at least $2^r$ DFAs of size $\symLinLenVar+2 = \opSize{\mathcal{A}_r}-1$ is not a decomposition of $\mathcal{A}_r$.
	Taking the contraposition, every collection of DFAs in $\opDecompSetSS{\mathcal{A}_r}$ that is a decomposition of $\mathcal{A}_r$ has to contain at least $2^r$ DFAs of size $\opSize{\mathcal{A}_r}-1$.
	As argued,
	with \cref{lem:arIsMLSADFAp,lem:minSafeWithAccSinkDecompSet},
	this implies $\opWidth{\mathcal{A}_r} \geq |\symDiffWords_r'| = 2^r$ and that every decomposition of $\mathcal{A}_r$ has to use at least $2^r$ DFAs of size $\opSize{\mathcal{A}_r}-1$. The proof is complete.
\end{proof}

Together with the simple observation that $\opSize{\mathcal{A}_r} = 5r+6$ holds, \cref{lem:arWidthExponential} immediately implies \cref{the:widthExponential}, with the DFA family $(\mathcal{A}_r)_{r \in \symNatNumGeq{1}}$ witnessing the theorem.

A proof of \cref{the:widthExponential}, which is essentially just a summary of the argumentative structure of \cref{sec:widthExponential} (and thereby also of \cref{sec:widthExponentialProofs}), is offered at the end of \cref{sec:widthExponential}.
Note that this proof does not use \cref{lem:arWidthExponential}, which was newly introduced in \cref{sec:widthExponentialProofs} for the sake of readability, and therefore omits the (rather simple) argument just presented in the proof of \cref{lem:arWidthExponential}.
Thus, \cref{lem:arWidthExponential} adds a small detail to the proof of \cref{the:widthExponential} presented at the end of \cref{sec:widthExponential}.

With \cref{the:widthExponential}, we have proven the existence of a family of composite DFAs, defined over an alphabet of size four, whose width is exponential in their index, and whose decompositions require exponentially many DFAs of the maximum possible size.

\section{Proofs for Section \ref{sec:widthFiniteLanguages}}
\label{sec:widthFiniteLanguagesProofs}
In \cref{sec:widthFiniteLanguages}, we discussed the width of \symADFA{}s and thereby of finite languages. We presented two main results: A polynomial upper bound, independent of the alphabet size, and a linear lower bound (\cref{the:widthFiniteLanguagesUpper,the:widthFiniteLanguagesLower}). Due to space restrictions, the upper bound was only briefly discussed in \cref{subsec:widthFiniteLanguagesUpper}, while more details were given for the lower bound in \cref{subsec:widthFiniteLanguagesLower}.
Here, we present the full arguments with complete formal proofs for both results.

The structure of \cref{sec:widthFiniteLanguagesProofs} mirrors that of \cref{sec:widthFiniteLanguages}, with \cref{sec:widthFiniteLanguagesUpperProofs} (corresponding to \cref{subsec:widthFiniteLanguagesUpper}) giving details on the upper bound and \cref{sec:widthFiniteLanguagesLowerProofs} (corresponding to \cref{subsec:widthFiniteLanguagesLower}) on the lower bound.

\subsection{Proofs for Section \ref{subsec:widthFiniteLanguagesUpper}}
\label{sec:widthFiniteLanguagesUpperProofs}
Our goal here in \cref{sec:widthFiniteLanguagesUpperProofs} is to prove \cref{the:widthFiniteLanguagesUpper}, which reads:

\thewidthFiniteLanguagesUpper*

The compositionality of \symADFA{}s and thereby of finite languages was characterized in \cite[Theorem 3.1 and Claim 3.2]{spenner2023decomposing}.
That is, these results describe which finite languages are composite and which are prime.
In particular, \cite[Claim 3.2]{spenner2023decomposing} establishes five categories of \symADFA{}s, so that every \symADFA{} falls into one of these categories, and proves primality for two and compositionality for the remaining three of them.
To prove compositionality, \cite[Appendix A]{spenner2023decomposing} outlines, for each of the three categories, a decomposition of the \symADFA{}s of the respective category. However, for each category, the outlined decomposition uses exponentially many DFAs.

By proving \cref{the:widthFiniteLanguagesUpper}, we improve upon the results from \cite{spenner2023decomposing} by showing that every composite \symADFA{} and thereby every composite finite language has polynomial width.

To prove \cref{the:widthFiniteLanguagesUpper}, we revisit the three categories of composite \symADFA{}s established in \cite[Claim 3.2]{spenner2023decomposing}. For each category, we improve the decomposition to achieve the polynomial upper bound.
To do so, we replace some DFA constructions used in \cite{spenner2023decomposing} with new ones, and we also refine some of the ones used in \cite{spenner2023decomposing}.
The following claim summarizes the results of these improvements:

\begin{restatable}{claim}{clawidthFiniteLanguagesUpper}
	\label{cla:widthFiniteLanguagesUpper}\RestateRemark
	Consider a non-trivial minimal \symADFA{} $\mathcal{A} = (Q,\Sigma,q_I,\delta,F)$. Let $\symLinLenVar = \opLinLen{\mathcal{A}}$. Then the following assertions hold:
	\begin{alphaenumerate}
		\item
		$\mathcal{A}$ is composite with
		$\opWidth{\mathcal{A}} \leq 2 \opSize{\mathcal{A}} + 2$
		if $\mathcal{A}$ is not linear.
		\label{claAss:widthFiniteLanguagesUpperNonlinear}
		\item
		$\mathcal{A}$ is composite with
		$\opWidth{\mathcal{A}} \leq
		2 \opSize{\mathcal{A}}^2 \log(\min\{\opSize{\mathcal{A}},|\Sigma|\}) +
		2 \opSize{\mathcal{A}} \min\{\opSize{\mathcal{A}},|\Sigma|\} +
		2 \opSize{\mathcal{A}} \log(\min\{\opSize{\mathcal{A}},|\Sigma|\}) +
		\opSize{\mathcal{A}} +
		1$
		if there is no $\sigma \in \Sigma$ with $\sigma^\symLinLenVar \in \opLang{\mathcal{A}}$ and $\mathcal{A}$ is not a safety DFA.
		\label{claAss:widthFiniteLanguagesUpperNonSigmaNNonsafety}
		\item
		$\mathcal{A}$ is composite with
		$\opWidth{\mathcal{A}} \leq \opSize{\mathcal{A}} + \min\{\opSize{\mathcal{A}},|\Sigma|\} + 1$
		if there is no $\sigma \in \Sigma$ with $\sigma^\symLinLenVar \in \opLang{\mathcal{A}}$ and $\mathcal{A}$ has the \symCEPShort.
		\label{claAss:widthFiniteLanguagesUpperNonSigmaNCEP}
		\lipicsEnd
	\end{alphaenumerate}
\end{restatable}

We briefly note that the \symCEPLong{} (\symCEPShort) is a property for \symADFA{}s similar to the \symPPShort{} for $\symADFAp$s. Further details are given in \cref{subsec:widthFiniteLanguagesUpperNonSigmaNCEPProofs}.

To prove \cref{the:widthFiniteLanguagesUpper}, it suffices to prove \cref{cla:widthFiniteLanguagesUpper}.
In
\cref{subsec:widthFiniteLanguagesUpperNonlinearProofs,subsec:widthFiniteLanguagesUpperNonSigmaNNonsafetyProofs,subsec:widthFiniteLanguagesUpperNonSigmaNCEPProofs},
we prove
\cref{cla:widthFiniteLanguagesUpper} (\ref{claAss:widthFiniteLanguagesUpperNonlinear})--(\ref{claAss:widthFiniteLanguagesUpperNonSigmaNCEP})
one after another.

\cref{subsec:widthFiniteLanguagesUpperNonlinearProofs,subsec:widthFiniteLanguagesUpperNonSigmaNNonsafetyProofs,subsec:widthFiniteLanguagesUpperNonSigmaNCEPProofs} all begin with a short introduction in which we briefly present the respective relevant result from \cite{spenner2023decomposing} and describe our contributions. (See \cref{sec:overviewOverProofs} for a list of our contributions.)
After the introduction follows the proof of the respective upper bound.
For the sake of readability, in addition to presenting our contributions, we repeat results from \cite{spenner2023decomposing}, so that each of \cref{subsec:widthFiniteLanguagesUpperNonlinearProofs,subsec:widthFiniteLanguagesUpperNonSigmaNNonsafetyProofs,subsec:widthFiniteLanguagesUpperNonSigmaNCEPProofs} is a complete proof of the respective upper bound.
As a consequence, \cref{subsec:widthFiniteLanguagesUpperNonlinearProofs,subsec:widthFiniteLanguagesUpperNonSigmaNNonsafetyProofs,subsec:widthFiniteLanguagesUpperNonSigmaNCEPProofs} are quite lengthy but, we hope, for the most part self-contained.

For the remainder of \cref{sec:widthFiniteLanguagesUpperProofs}, let $\mathcal{A} = (Q,\Sigma,q_I,\delta,F)$ be a non-trivial minimal \symADFA{} deciding a language $L$.
Let $\symLinLenVar = \opLinLen{\mathcal{A}}$.
Together, the non-triviality and the minimality of $\mathcal{A}$ imply $\opLang{\mathcal{A}} \neq \emptyset$. 
We denote the rejecting sink of $\mathcal{A}$ by $q_{\symLinLenVar+1}$.
Because $\mathcal{A}$ is minimal, we have $\delta(q_I,w) = \delta(q_I,w') \in F$ for all
$w,w' \in \Sigma^\symLinLenVar$ with $\delta(q_I,w) \neq q_{\symLinLenVar+1}$ and $\delta(q_I,w') \neq q_{\symLinLenVar+1}$.
We denote this state by $q_\symLinLenVar$, so $q_\symLinLenVar = \delta(q_I,w)$ for all
$w \in \Sigma^\symLinLenVar$ with $\delta(q_I,w) \neq q_{\symLinLenVar+1}$.
Note that $q_\symLinLenVar$ is accepting and that $\delta(q_\symLinLenVar,\sigma) = q_{\symLinLenVar+1}$ for all $\sigma \in \Sigma$.

We introduce some additional notation for the remainder of \cref{sec:widthFiniteLanguagesUpperProofs}. Often, we consider DFAs with numbered states where each state carries its respective number as an index. That is, we consider DFAs with states $q_0,\dots,q_m$ for some $m \in \symNatNum$. In these instances, we write $\opIndex{q_i}=i$. So we use $\opIndex{q_i}$ to signify the index $i$ of $q_i$.

\subsubsection{Towards Claim \ref{cla:widthFiniteLanguagesUpper} (\ref{claAss:widthFiniteLanguagesUpperNonlinear}) -- Non-Linear \symADFA{}s}
\label{subsec:widthFiniteLanguagesUpperNonlinearProofs}
We begin by proving \cref{cla:widthFiniteLanguagesUpper} (\ref{claAss:widthFiniteLanguagesUpperNonlinear}).
That is, we prove that, if the non-trivial minimal \symADFA{} $\mathcal{A}$ is non-linear, then $\mathcal{A}$ is composite with $\opWidth{\mathcal{A}} \leq 2 \opSize{\mathcal{A}} + 2$.
To do so, we assume throughout \cref{subsec:widthFiniteLanguagesUpperNonlinearProofs} that the non-trivial minimal \symADFA{} $\mathcal{A}$ is non-linear. Recall that, with \cref{lem:aDFASizeAndLinearity}, this implies $\opSize{\mathcal{A}} > \symLinLenVar + 2$.

\paragraph*{Introduction}
The compositionality of non-trivial minimal non-linear \symADFA{}s was proven in \cite[Claim 3.2 (a)]{spenner2023decomposing}. The decomposition used in the proof of \cite[Claim 3.2 (a)]{spenner2023decomposing} employs the following idea: Use one DFA to reject all words $w$ with $|w| > \symLinLenVar$; and, for every $w$ with $|w| \leq \symLinLenVar$ rejected by the given \symADFA, use one DFA that rejects exactly $w$. Because these DFAs taken together reject every word rejected by the given \symADFA{} (and because they are sufficiently small), they form a decomposition of the given \symADFA. However, because one DFA is used for every word $w$ with $|w| \leq \symLinLenVar$ rejected by the given \symADFA, this decomposition can necessitate exponentially many DFAs.

With \cref{lem:fl_characterization_non-linear}, we provide a decomposition of $\mathcal{A}$ into linearly many sufficiently small DFAs. This proves \cref{cla:widthFiniteLanguagesUpper} (\ref{claAss:widthFiniteLanguagesUpperNonlinear}).
Working towards this decomposition, we outline three DFA constructions in Definitions \ref{def:hatA}, \ref{def:Aleqn}, and \ref{def:Aqq}, and state their relevant properties in \cref{lem:hatA,lem:Aleqn,lem:Aqq}.

The basic idea of the decomposition is similar to the proof of \cite[Claim 3.2 (a)]{spenner2023decomposing}.
With $\opSize{\mathcal{A}} > \symLinLenVar + 2$, we essentially have a surplus of states when considering a non-linear \symADFA. This surplus allows us to construct one DFA rejecting overlong words and a number of further DFAs taking care of the remaining shorter words left to reject.
Thus, like the proof of \cite[Claim 3.2 (a)]{spenner2023decomposing}, we use the DFA $\mathcal{A}_{\leq \symLinLenVar}$ (\cref{def:Aleqn,lem:Aleqn}) to reject words $w$ with $|w| > \symLinLenVar$.
But we then further show that the remaining words can be rejected using only linearly many DFAs.
To do so, we introduce the DFA $\hat{\mathcal{A}}$ (\cref{def:hatA,lem:hatA}) and, crucially, the DFA construction $\mathcal{A}_{q,q'}$ (\cref{def:Aqq,lem:Aqq}).

To summarize, our main contribution here in \cref{subsec:widthFiniteLanguagesUpperNonlinearProofs} is the introduction of the DFA construction $\mathcal{A}_{q,q'}$, with which we improve the number of DFAs necessary from exponential to linear.

\paragraph*{DFAs $\hat{\mathcal{A}}$, $\mathcal{A}_{\leq \symLinLenVar}$, DFA Construction $\mathcal{A}_{q,q'}$}
First, we outline the DFA $\hat{\mathcal{A}}$.
We reuse this DFA below in
\cref{subsec:widthFiniteLanguagesUpperNonSigmaNNonsafetyProofs,subsec:widthFiniteLanguagesUpperNonSigmaNCEPProofs}
in the proofs towards
\cref{cla:widthFiniteLanguagesUpper} (\ref{claAss:widthFiniteLanguagesUpperNonSigmaNNonsafety}) and (\ref{claAss:widthFiniteLanguagesUpperNonSigmaNCEP}).

The DFA $\hat{\mathcal{A}}$ is similar to the DFA construction $\hat{\mathcal{A}}_d$ from \cite[Lemma 3.3]{spenner2023decomposing}. However, given that there are slight differences in the definitions and given that the properties of $\hat{\mathcal{A}}_d$ are stated in \cite[Lemma 3.3]{spenner2023decomposing} only in combination with further DFA constructions, we provide a formal definition and a proof for its relevant properties.

\begin{definitionRoman}[Based on DFA construction $\hat{\mathcal{A}}_d$ from {\cite[Lemma 3.3]{spenner2023decomposing}}] 
	\label{def:hatA}
	We define DFA $\hat{\mathcal{A}} = (\hat{Q},\Sigma,q_I,\hat{\delta},\hat{F})$ where:
	\begin{align*}
		\hat{Q}				&= Q \setminus \{q_{\symLinLenVar+1}\}, \\
		\hat{F}				&= F, \\
		\hat{\delta}(q,\sigma)&=
		\begin{cases}
			q_I					&\text{ if $\delta(q,\sigma) = q_{\symLinLenVar+1}$} \\
			\delta(q,\sigma) 	&\text{ else, thus if $\delta(q,\sigma) \neq q_{\symLinLenVar+1}$}
		\end{cases}.
	\end{align*}
	\lipicsEnd
\end{definitionRoman}

The DFA $\hat{\mathcal{A}}$ is constructed out of $\mathcal{A}$ by removing $q_{\symLinLenVar+1}$ and redirecting all in-$q_{\symLinLenVar+1}$-transitions into $q_I$. The set of accepting states remains unchanged. Note that the choice of $q_I$ is arbitrary. Every other state in $Q \setminus \{q_{\symLinLenVar+1}\}$ would have been suitable. The DFA $\hat{\mathcal{A}}$ is used to reject all words $w \notin L$ on which the initial run of $\mathcal{A}$ does not end in $q_{\symLinLenVar+1}$. \cref{lem:hatA} states the relevant properties of $\hat{\mathcal{A}}$.

\begin{lemma}[Based on DFA construction $\hat{\mathcal{A}}_d$ from {\cite[Lemma 3.3]{spenner2023decomposing}}] 
	\label{lem:hatA}
	The following assertions hold:
	\begin{romanenumerate}
		\item $\hat{\mathcal{A}} \in \opDecompSet{\mathcal{A}}$.
		\item Let $w \notin L$ with $\delta(q_I,w) \neq q_{\symLinLenVar+1}$. Then $w \notin \opLang{\hat{\mathcal{A}}}$ holds. \lipicsEnd
	\end{romanenumerate}
\end{lemma}

\begin{proof}[Proof of \cref{lem:hatA}]
	The key observation is that $\hat{\mathcal{A}}$ replicates every initial run of $\mathcal{A}$ that does not end in the rejecting sink. 
	More formally, we have $\hat{\delta}(q_I,w) = \delta(q_I, w)$ for all $w \in \Sigma^*$ with $\delta(q_I, w) \neq q_{\symLinLenVar+1}$. This follows immediately from the definition of $\hat{\mathcal{A}}$. With this observation, it is easy to prove Assertions (i) and (ii).
	
	We consider Assertion (i). We have $\opSize{\hat{\mathcal{A}}} = \opSize{\mathcal{A}} - 1 < \opSize{\mathcal{A}}$. Thus, $\hat{\mathcal{A}}$ is sufficiently small. To prove $L \subseteq \opLang{\hat{\mathcal{A}}}$, let $w \in L$. Then we have $\delta(q_I, w) \neq q_{\symLinLenVar+1}$. With the above observation, this implies $\hat{\delta}(q_I,w) = \delta(q_I, w)$ and therefore $w \in \opLang{\hat{\mathcal{A}}}$. Thus, we have $L \subseteq \opLang{\hat{\mathcal{A}}}$. With $\opSize{\hat{\mathcal{A}}} < \opSize{\mathcal{A}}$ and $L \subseteq \opLang{\hat{\mathcal{A}}}$, we have $\hat{\mathcal{A}} \in \opDecompSet{\mathcal{A}}$. The proof of Assertion (i) is complete.
	
	Next, we consider Assertion (ii). Let $w \notin L$ with $\delta(q_I,w) \neq q_{\symLinLenVar+1}$. With the above observation, this implies $\hat{\delta}(q_I,w) = \delta(q_I, w)$ and therefore $w \notin \opLang{\hat{\mathcal{A}}}$. The proof of Assertion (ii) is complete.
	
	We have proven Assertions (i) and (ii). The proof is complete.
\end{proof}

Next, we introduce the DFA $\mathcal{A}_{\leq \symLinLenVar}$. As mentioned, this DFA is already used in the proof of \cite[Claim 3.2 (a)]{spenner2023decomposing}.

\begin{definitionRoman}[{Proof of \cite[Claim 3.2 (a)]{spenner2023decomposing}}] 
	\label{def:Aleqn}
	We define $\mathcal{A}_{\leq \symLinLenVar} = (Q_{\leq \symLinLenVar},\Sigma,q_0,\delta_{\leq \symLinLenVar},F_{\leq \symLinLenVar})$ where:
	\begin{align*}
		Q_{\leq \symLinLenVar}				&= \{q_0,\dots,q_{\symLinLenVar+1}\}, \\
		F_{\leq \symLinLenVar}				&= Q_{\leq \symLinLenVar} \setminus \{q_{\symLinLenVar+1}\}, \\
		\delta_{\leq \symLinLenVar}(q_i,\sigma) &=
		\begin{cases}
			q_{i+1}				&\text{ if $i<\symLinLenVar+1$} \\
			q_{\symLinLenVar+1}				&\text{ else, thus if $i=\symLinLenVar+1$}
		\end{cases}.
	\end{align*}
	\lipicsEnd
\end{definitionRoman}

Clearly, $\mathcal{A}_{\leq \symLinLenVar}$ is the minimal DFA deciding $\Sigma^{\leq \symLinLenVar}$. Thus, \cref{lem:Aleqn}, which states the relevant properties of $\mathcal{A}_{\leq \symLinLenVar}$, holds trivially.

\begin{lemma}[{Proof of \cite[Claim 3.2 (a)]{spenner2023decomposing}}] 
	\label{lem:Aleqn}
	The following assertions hold:
	\begin{romanenumerate}
		\item $\mathcal{A}_{\leq \symLinLenVar} \in \opDecompSet{\mathcal{A}}$.
		\item $\opLang{\mathcal{A}_{\leq \symLinLenVar}} = \Sigma^{\leq \symLinLenVar}$. \lipicsEnd
	\end{romanenumerate}
\end{lemma}

We now come to our main contribution regarding the decomposition of non-trivial minimal non-linear \symADFA{}s, the DFA construction $\mathcal{A}_{q,q'}$.
This DFA construction does not appear in \cite{spenner2023decomposing}. It is newly introduced here to prove the linear width of non-trivial minimal non-linear \symADFA{}s.

\begin{definitionRoman} 
	\label{def:Aqq}
	Let $q,q' \in Q \setminus \{q_I,q_{\symLinLenVar+1}\}$. We define $A_{q,q'} = (Q_{q,q'},\Sigma,q_I,\delta_{q,q'},F_{q,q'})$ where:
	\begin{align*}
		Q_{q,q'}				&= (Q \setminus \{q,q'\}) \cup \{q_+\}, \\
		F_{q,q'}				&= (F \setminus \{q,q'\}) \cup \{q_+\}, \\
		\delta_{q,q'}(p,\sigma)	&=
		\begin{cases}
			\delta(p,\sigma)	&\text{ if $p \in Q$ and $\delta(p,\sigma) \in Q_{q,q'}$} \\
			q_+					&\text{ else, thus if $p = q_+$ or $\delta(p,\sigma) \in \{q,q'\}$}
		\end{cases}.
	\end{align*}
	Here, state $q_+$ is a newly introduced state, meaning $q_+ \notin Q$. \lipicsEnd
\end{definitionRoman}

For $q,q' \in Q \setminus \{q_I,q_{\symLinLenVar+1}\}$, the DFA $\mathcal{A}_{q,q'}$ is constructed out of $\mathcal{A}$ by removing $q$ and $q'$, adding an accepting sink $q_+$, and redirecting all in-$q$-transitions and all in-$q'$-transitions into $q_+$.
For $q \neq q'$, the DFA $\mathcal{A}_{q,q'}$ is used to reject all words $w \notin L$ with $\delta(q_I,w)=q_{\symLinLenVar+1}$ on which the initial run of $\mathcal{A}$ contains neither $q$ nor $q'$. \cref{lem:Aqq} states the relevant properties of $\mathcal{A}_{q,q'}$.

\begin{lemma} 
	\label{lem:Aqq}
	The following assertions hold:
	\begin{romanenumerate}
		\item $\mathcal{A}_{q,q'} \in \opDecompSet{\mathcal{A}}$ for all $q,q' \in Q \setminus \{q_I,q_{\symLinLenVar+1}\}, q \neq q'$.
		\item Let $q,q' \in Q \setminus \{q_I,q_{\symLinLenVar+1}\}, q \neq q'$. Let $w \notin L$ so that the initial run of $\mathcal{A}$ on $w$ contains neither $q$ nor $q'$. Then $w \notin \opLang{\mathcal{A}_{q,q'}}$ holds. \lipicsEnd
	\end{romanenumerate}
\end{lemma}

\begin{proof}[Proof of \cref{lem:Aqq}]
	Let $q,q' \in Q \setminus \{q_I,q_{\symLinLenVar+1}\}, q \neq q'$. We prove Assertions (i) and (ii) for $\mathcal{A}_{q,q'}$.
	
	The proof is similar to the proof of \cref{lem:hatA}.
	The key observation is that $\mathcal{A}_{q,q'}$ replicates every initial run of $\mathcal{A}$ which contains neither $q$ nor $q'$, whereas every run of $\mathcal{A}$ which contains $q$ or $q'$ corresponds to an accepting run of $\mathcal{A}_{q,q'}$. More formally, consider $w \in \Sigma^*$. If the initial run of $\mathcal{A}$ on $w$ contains neither $q$ nor $q'$, we have $\delta_{q,q'}(q_I,w) = \delta(q_I,w)$. Else, we have $\delta_{q,q'}(q_I,w) = q_+$. This follows immediately from the definition of $\mathcal{A}_{q,q'}$. With this observation, it is easy to prove Assertions (i) and (ii).
	
	We consider Assertion (i). We have $\opSize{\mathcal{A}_{q,q'}} = \opSize{\mathcal{A}} - 1 < \opSize{\mathcal{A}}$. Thus, $\mathcal{A}_{q,q'}$ is sufficiently small. To prove $L \subseteq \opLang{\mathcal{A}_{q,q'}}$, let $w \in L$. If the initial run of $\mathcal{A}$ on $w$ contains neither $q$ nor $q'$, we have $\delta_{q,q'}(q_I,w) = \delta(q_I,w)$ and therefore $w \in \opLang{\mathcal{A}_{q,q'}}$ with the above observation. Else, we have $\delta_{q,q'}(q_I,w) = q_+$ and therefore $w \in \opLang{\mathcal{A}_{q,q'}}$ with the above observation. Thus, we have $L \subseteq \opLang{\mathcal{A}_{q,q'}}$. With $\opSize{\mathcal{A}_{q,q'}} < \opSize{\mathcal{A}}$ and $L \subseteq \opLang{\mathcal{A}_{q,q'}}$, we have $\mathcal{A}_{q,q'} \in \opDecompSet{\mathcal{A}}$. The proof of Assertion (i) is complete.
	
	Next, we consider Assertion (ii). Let $w \notin L$ so that the initial run of $\mathcal{A}$ on $w$ contains neither $q$ nor $q'$. With the above observation, this implies $\delta_{q,q'}(q_I,w) = \delta(q_I,w)$ and therefore $w \notin \opLang{\mathcal{A}_{q,q'}}$. The proof of Assertion (ii) is complete.
	
	We have proven Assertions (i) and (ii). The proof is complete.
\end{proof}

\paragraph*{Conclusion}
With the DFAs from Definitions \ref{def:hatA} and \ref{def:Aleqn} and the DFA construction from \cref{def:Aqq} in hand, we can now give an efficient decomposition of $\mathcal{A}$.

\begin{lemma} 
	\label{lem:fl_characterization_non-linear}
	Let $\dot{q},\ddot{q} \in Q$ so that $\dot{q}$ is not reachable from $\ddot{q}$ and $\ddot{q}$ is not reachable from $\dot{q}$. Let $X = \{(q,q') \in \{\dot{q},\ddot{q}\} \times (Q \setminus \{q_I,q_{\symLinLenVar+1}\}) \mid q \neq q'\}$. Then the following holds:
	\begin{align*}
		L = \opLang{\hat{\mathcal{A}}} \cap \opLang{\mathcal{A}_{\leq \symLinLenVar}} \cap \bigcap_{(q,q') \in X} \opLang{\mathcal{A}_{q,q'}}.
	\end{align*}
	Thus, $\mathcal{A}$ is composite. \lipicsEnd
\end{lemma}

\begin{proof}[Proof of \cref{lem:fl_characterization_non-linear}]
	Let $\dot{q},\ddot{q}, X$ be as required. Note that, because $\mathcal{A}$ is not linear, at least two states unreachable from each other exist and can be selected. We denote the language created by the intersections on the right hand side by $L_\cap$. With \cref{lem:hatA,lem:Aleqn,lem:Aqq}, all DFAs used to create $L_\cap$ are in $\opDecompSet{\mathcal{A}}$. Therefore, they are sufficiently small and $L \subseteq L_\cap$ holds. We only have to prove $L_\cap \subseteq L$.
	
	To prove $L_\cap \subseteq L$, let $w \notin L$. We show $w \notin L_\cap$. If $w \notin \opLang{\hat{\mathcal{A}}} \cap \opLang{\mathcal{A}_{\leq \symLinLenVar}}$, this holds trivially. Therefore, we assume $w \in \opLang{\hat{\mathcal{A}}} \cap \opLang{\mathcal{A}_{\leq \symLinLenVar}}$. Using \cref{lem:hatA,lem:Aleqn}, we can make two observations about $w$ under this assumption: With $w \in \opLang{\mathcal{A}_{\leq \symLinLenVar}}$, we have $|w| \leq \symLinLenVar$; and with $w \in \opLang{\hat{\mathcal{A}}}$, we have $\delta(q_I,w) = q_{\symLinLenVar+1}$.
	
	Let $Q_w$ be the set of states contained in the initial run of $\mathcal{A}$ on $w$. With $|w| \leq \symLinLenVar$, we have $|Q_w| \leq \symLinLenVar+1$. Clearly, we have $q_I \in Q_w$. Additionally, we just observed that $q_{\symLinLenVar+1} \in Q_w$. Thus, from the at least $\symLinLenVar+1$ states in $Q \setminus \{q_I,q_{\symLinLenVar+1}\}$, at most $\symLinLenVar-1$ are contained in $Q_w$. Further, because $\dot{q}$ and $\ddot{q}$ are unreachable from each other, we have $\dot{q} \notin Q_w$ or $\ddot{q} \notin Q_w$ or both. Then we can select $(q,q') \in X$ with $q,q' \notin Q_w$. With \cref{lem:Aqq}, this implies $w \notin \opLang{\mathcal{A}_{q,q'}}$. Thus, we have $w \notin L_\cap$ and therefore $L_\cap \subseteq L$.
	
	We have proven $L_\cap \subseteq L$. We already argued that $L \subseteq L_\cap$ holds. Therefore, we have $L = L_\cap$. Additionally, we argued that the DFAs used to create $L_\cap$ are sufficiently small. Thus, we have proven the compositionality of $\mathcal{A}$. The proof is complete.
\end{proof}

\cref{lem:fl_characterization_non-linear} implies \cref{cla:widthFiniteLanguagesUpper} (\ref{claAss:widthFiniteLanguagesUpperNonlinear}).

\begin{proof}[Proof of \cref{cla:widthFiniteLanguagesUpper} (\ref{claAss:widthFiniteLanguagesUpperNonlinear})]
	\cref{lem:fl_characterization_non-linear} specifies a decomposition of the non-trivial minimal non-linear \symADFA{} $\mathcal{A}$. The decomposition uses (slightly fewer than) $2 \opSize{\mathcal{A}}$ DFAs based on the DFA construction $\mathcal{A}_{q,q'}$. Additionally, it only uses the DFAs $\hat{\mathcal{A}}$ and $\mathcal{A}_{\leq \symLinLenVar}$.
	
	In total, $\mathcal{A}$ is composite with $\opWidth{\mathcal{A}} \leq 2 \opSize{\mathcal{A}} + 2$.
	
	This proves that the upper bound, stated in
	\cref{cla:widthFiniteLanguagesUpper} (\ref{claAss:widthFiniteLanguagesUpperNonlinear}),
	for the width of
	non-trivial minimal non-linear \symADFA{}s,
	holds.
\end{proof}

\begin{figure}[t] 
	\centering
	\begin{tikzpicture}[node distance=2.25cm]
		\footnotesize
		\node[state, initial, dash dot] 					(q0) 	{$q_0$};
		\node[state, right of=q0, dash dot] 				(q1) 	{$q_1$};
		\node[state, right of=q1, dash dot] 				(q2) 	{$q_2$};
		\node[state, right of=q2, draw=none]				(empty-node) 	{};
		\node[state, right of=empty-node, dash dot] 		(qn-1) 	{$q_{\symLinLenVar-1}$};
		\node[state, right of=qn-1, accepting] 				(qn) 	{$q_\symLinLenVar$};
		\node[state, right of=qn] 							(qn+1) 	{$q_{\symLinLenVar+1}$};
		
		\draw	(q0)	edge[below]							node{$\Sigma_{0,1}$}	(q1);
		\draw	(q0)	edge[above, bend left=30]			node{$\Sigma_{0,2}$}	(q2);
		\draw	(q0)	edge[above, bend left=45]			node{$\Sigma_{0,\symLinLenVar-1}$}	(qn-1);
		\draw	(q0)	edge[above, bend left=60]			node{$\Sigma_{0,\symLinLenVar}$}	(qn);
		\draw	(q0)	edge[above, bend left=75]			node{$\Sigma_{0,\symLinLenVar+1}$}	(qn+1);
		
		\draw	(q1)	edge[below]							node{$\Sigma_{1,2}$}	(q2);
		\draw	(q1)	edge[above, bend right=30]			node{$\Sigma_{1,\symLinLenVar-1}$}	(qn-1);
		\draw	(q1)	edge[above, bend right=45]			node{$\Sigma_{1,\symLinLenVar}$}	(qn);
		\draw	(q1)	edge[above, bend right=60]			node{$\Sigma_{1,\symLinLenVar+1}$}	(qn+1);
		
		\draw	(q2)	edge[dashed]						node{}	(qn-1);
		\draw	(q2)	edge[above, bend left=30]			node{$\Sigma_{2,\symLinLenVar-1}$}	(qn-1);
		\draw	(q2)	edge[above, bend left=45]			node{$\Sigma_{2,\symLinLenVar}$}	(qn);
		\draw	(q2)	edge[above, bend left=60]			node{$\Sigma_{2,\symLinLenVar+1}$}	(qn+1);
		
		\draw	(qn-1)	edge[below]							node{$\Sigma_{\symLinLenVar-1,\symLinLenVar}$}	(qn);
		\draw	(qn-1)	edge[above, bend right=50]			node{$\Sigma_{\symLinLenVar-1,\symLinLenVar+1}$}(qn+1);
		
		\draw	(qn)	edge[below]							node{$\Sigma_{\symLinLenVar,\symLinLenVar+1}$}	(qn+1);
		
		\draw	(qn+1)	edge[loop below]					node{$\Sigma$}			(qn+1);
	\end{tikzpicture}
	\caption{Non-trivial minimal linear \symADFA{} $\mathcal{A}$ deciding a non-empty language, with $\symLinLenVar = \opLinLen{\mathcal{A}}$. We have $\Sigma_{\symLinLenVar,\symLinLenVar+1} = \Sigma$. If $\sigma^\symLinLenVar \notin \opLang{\mathcal{A}}$ for every $\sigma \in \Sigma$, then we have $\symLinLenVar>1$ and, for every $\sigma \in \Sigma$, there exists an $i \in \{1,\dots,\symLinLenVar\}$ with $\sigma \notin \Sigma_{i-1,i}$.}
	\label{fig:fl_minLinDFA}
\end{figure}
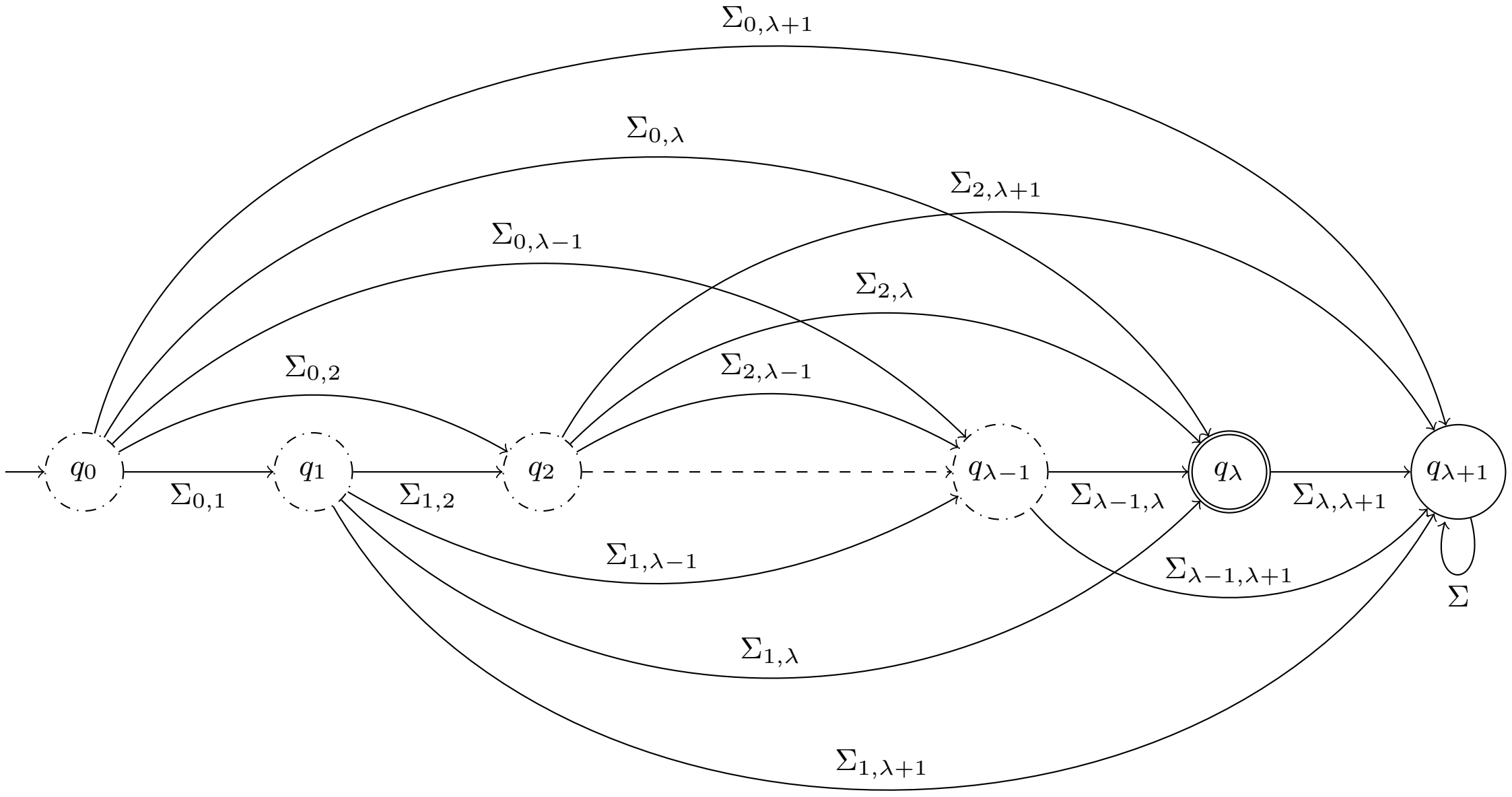

Here in \cref{subsec:widthFiniteLanguagesUpperNonlinearProofs}, we have proven that non-trivial minimal non-linear \symADFA{}s can be decomposed into linearly many DFAs.
For the remainder of \cref{sec:widthFiniteLanguagesUpperProofs}, we assume that the non-trivial minimal \symADFA{} $\mathcal{A}$ is linear with $\sigma^\symLinLenVar \notin L$ for all $\sigma \in \Sigma$.
Recall that, with \cref{lem:aDFASizeAndLinearity}, the linearity of $\mathcal{A}$ implies $\opSize{\mathcal{A}} = \symLinLenVar+2$.
Further, note that $\sigma^\symLinLenVar \notin L$ for all $\sigma \in \Sigma$ implies $\symLinLenVar > 1$.
W.l.o.g.\ we assume $Q = \{q_0,\dots,q_{\symLinLenVar+1}\}$ with $q_j$ being reachable from $q_i$ for all $i,j \in \{0,\dots,\symLinLenVar+1\},i<j$. This implies $q_I = q_0$ and that $q_{\symLinLenVar+1}$ continues to denote the rejecting sink. We define $\Sigma_{i,j} = \{\sigma \in \Sigma \mid \delta(q_i,\sigma) = q_j\}$. Note that, because $\sigma^\symLinLenVar \notin L$ for all $\sigma \in \Sigma$, there exists, for every $\sigma \in \Sigma$, an $i \in \{1,\dots,\symLinLenVar\}$ with $\sigma \notin \Sigma_{i-1,i}$. Note further that $q_\symLinLenVar \in F$ and that $\Sigma_{\symLinLenVar,\symLinLenVar+1} = \Sigma$. The form of $\mathcal{A}$ is outlined in \Cref{fig:fl_minLinDFA}.

\subsubsection{Towards Claim \ref{cla:widthFiniteLanguagesUpper} (\ref{claAss:widthFiniteLanguagesUpperNonSigmaNNonsafety}) -- Linear Non-Safety \symADFA{}s}
\label{subsec:widthFiniteLanguagesUpperNonSigmaNNonsafetyProofs}
Now we prove \cref{cla:widthFiniteLanguagesUpper} (\ref{claAss:widthFiniteLanguagesUpperNonSigmaNNonsafety}).
That is, we prove that, if the non-trivial minimal \symADFA{} $\mathcal{A}$ accepts no word $\sigma^\symLinLenVar$ and is not a safety DFA, then $\mathcal{A}$ is composite with
$\opWidth{\mathcal{A}} \leq
2 \opSize{\mathcal{A}}^2 \log(\min\{\opSize{\mathcal{A}},|\Sigma|\}) +
2 \opSize{\mathcal{A}} \min\{\opSize{\mathcal{A}},|\Sigma|\} +
2 \opSize{\mathcal{A}} \log(\min\{\opSize{\mathcal{A}},|\Sigma|\}) +
\opSize{\mathcal{A}} +
1$.

\paragraph*{Introduction}
The compositionality of non-trivial minimal non-safety \symADFA{}s rejecting all words $\sigma^\symLinLenVar$ was proven in \cite[Claim 3.2 (c)]{spenner2023decomposing}.
However, the proof of \cite[Claim 3.2 (c)]{spenner2023decomposing} employs nine different DFA constructions.
Two of these DFA constructions, $\mathcal{A}_{\underline{i}}$ and $\mathcal{A}_w^!$, contribute exponentially many DFAs to the decomposition.
Additionally, the number of DFAs contributed by the DFA constructions $\mathcal{A}_w',\mathcal{A}_w'',\mathcal{A}_w''',\mathcal{A}_w''''$ is polynomial but depends both on the size of the given \symADFA{} and on the size of its alphabet.

Thus, the decomposition in the proof of \cite[Claim 3.2 (c)]{spenner2023decomposing} uses a large number of DFA constructions, has exponential width, and even the polynomial factors of the width depend on the alphabet size.
Here, we simplify the decomposition and achieve polynomial width depending only on the automaton size and thus independent of the alphabet size.
We offer two main contributions.

\begin{figure}[t!] 
	\begin{subfigure}{.75\textwidth}
		\centering
		\begin{tikzpicture}[node distance=2.5cm]
			\footnotesize
			\node[state, initial, dash dot] 					(q0) 	{$q_0$};
			\node[state, right of=q0, dash dot]					(q1) 	{$q_1$};
			\node[state, right of=q1, draw=none]				(emptyNode0) 	{};
			\node[state, right of=emptyNode0, draw=none]		(emptyNode1) 	{};
			\node[state, right of=emptyNode1, dash dot]			(qn-1) 	{$q_{\symLinLenVar-1}$};
			\node[state, right of=qn-1, accepting] 				(qn) 	{$q_\symLinLenVar$};
			
			\draw	(q0)	edge[above]							node{$\Sigma_{0,1}$}				(q1);
			\draw	(q0)	edge[bend left=52.5, above]			node{$\Sigma_{0,{\symLinLenVar-1}}$}			(qn-1);
			\draw	(q0)	edge[bend left=60, above]			node{$\Sigma_{0,{\symLinLenVar}}$}				(qn);
			\draw	(q0)	edge[loop below]					node{$\Sigma_{0,\symLinLenVar+1}$}				(q0);
			
			\draw	(q1)	edge[dashed]						node{}								(qn-1);
			\draw	(q1)	edge[bend left=30, above]			node{$\Sigma_{1,\symLinLenVar-1}$}				(qn-1);
			\draw	(q1)	edge[bend left=52.5, above]			node{$\Sigma_{1,\symLinLenVar}$}				(qn);
			\draw	(q1)	edge[bend left=37.5, above]			node{$\Sigma_{1,\symLinLenVar+1}$}				(q0);
			
			\draw	(qn-1)	edge[above]							node{$\Sigma_{\symLinLenVar-1,\symLinLenVar}$}				(qn);
			\draw	(qn-1)	edge[bend left=45, above]			node{$\Sigma_{\symLinLenVar-1,\symLinLenVar+1}$}			(q0);
			
			\draw	(qn)	edge[bend left=52.5, above]			node{$\Sigma_{\symLinLenVar,\symLinLenVar+1}$}				(q0);
		\end{tikzpicture}
		\caption{$\hat{\mathcal{A}}$.}
		\label{subfig:fl_hatA}
	\end{subfigure}\hfill
	\begin{subfigure}{.75\textwidth}
		\centering
		\begin{tikzpicture}[node distance=2.075cm]
			\footnotesize
			\node[state, initial, accepting] 					(q0) 	{$q_0$};
			\node[state, right of=q0, draw=none]				(emptyNode0) 	{};
			\node[state, right of=emptyNode0, accepting]		(qi-1) 	{$q_{i-1}$};
			\node[state, right of=qi-1, accepting]				(qi+1) 	{$q_{i+1}$};
			\node[state, right of=qi+1, draw=none]				(emptyNode1) 	{};
			\node[state, right of=emptyNode1, accepting]		(qn) 	{$q_\symLinLenVar$};
			\node[state, right of=qn]							(qn+1) 	{$q_{\symLinLenVar+1}$};
			
			\draw	(q0)	edge[dashed]						node{}								(qi-1);
			\draw	(q0)	edge[bend left=15, above]			node{$\Sigma_{0,{i-1}},\Sigma_{0,i}$}(qi-1);
			\draw	(q0)	edge[bend left=45, above]			node{$\Sigma_{0,{i+1}}$}			(qi+1);
			\draw	(q0)	edge[bend left=52.5, below]			node{$\Sigma_{0,{\symLinLenVar}}$}				(qn);
			\draw	(q0)	edge[bend left=60, below]			node{$\Sigma_{0,{\symLinLenVar+1}}$}			(qn+1);
			
			\draw	(qi-1)	edge[loop below]					node{$\Sigma_{i-1,i}$}				(qi-1);
			\draw	(qi-1)	edge[above]							node{$\opComplement{\Sigma_{i-1,i}}$}(qi+1);
			
			\draw	(qi+1)	edge[dashed, above]					node{$\Sigma$}						(qn);
			
			\draw	(qn)	edge[above]							node{$\Sigma$}						(qn+1);
			\draw	(qn+1)	edge[loop below]					node{$\Sigma$}						(qn+1);
		\end{tikzpicture}
		\caption{$\dot{\mathcal{A}}_i$.}
		\label{subfig:fl_dotAi}
	\end{subfigure}
	\caption{DFA $\hat{\mathcal{A}}$. DFA $\dot{\mathcal{A}}_i$ for $i \in \{1,\dots,\symLinLenVar\}$.}
\label{fig:fl_hatA_dotAi}
\end{figure}
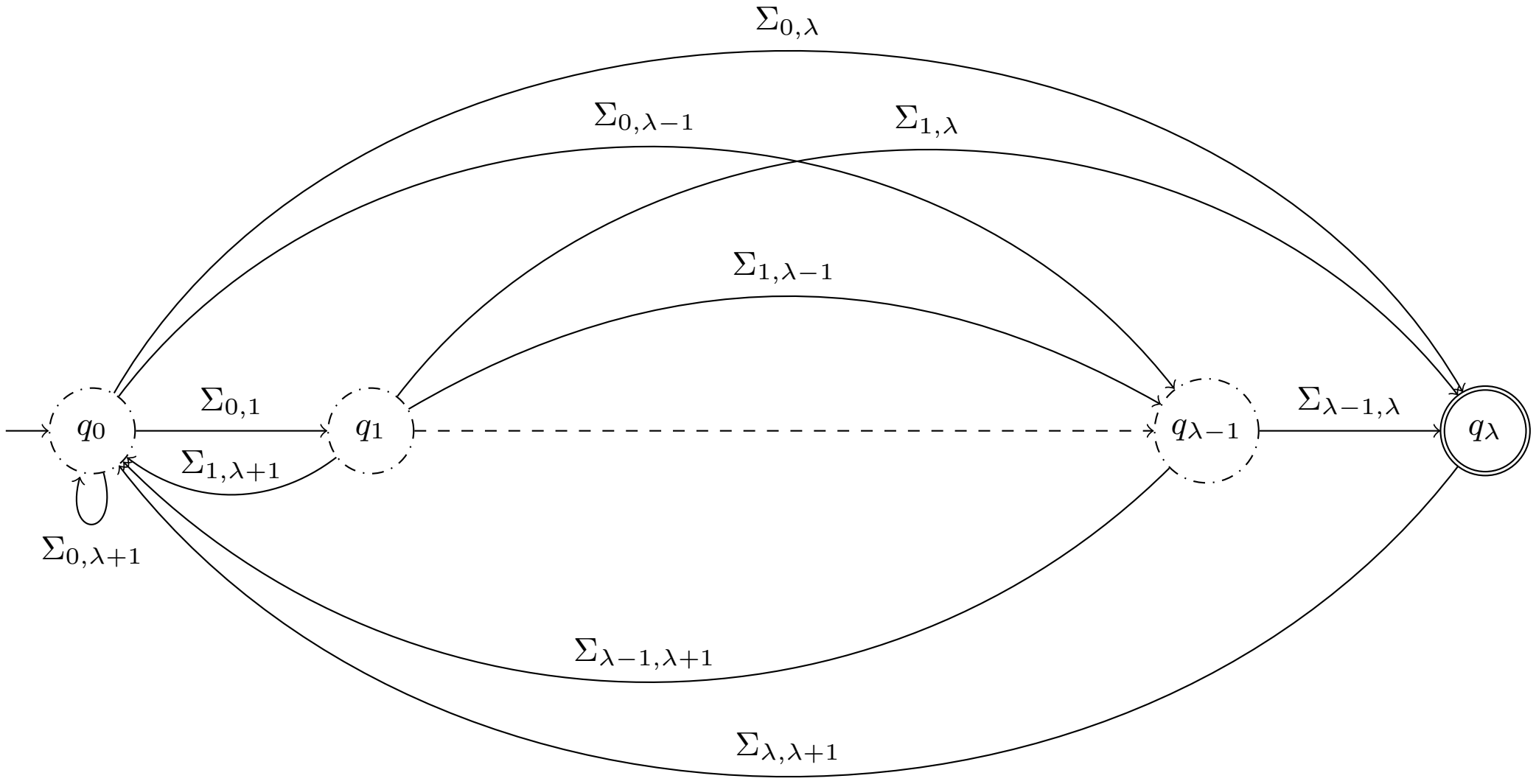
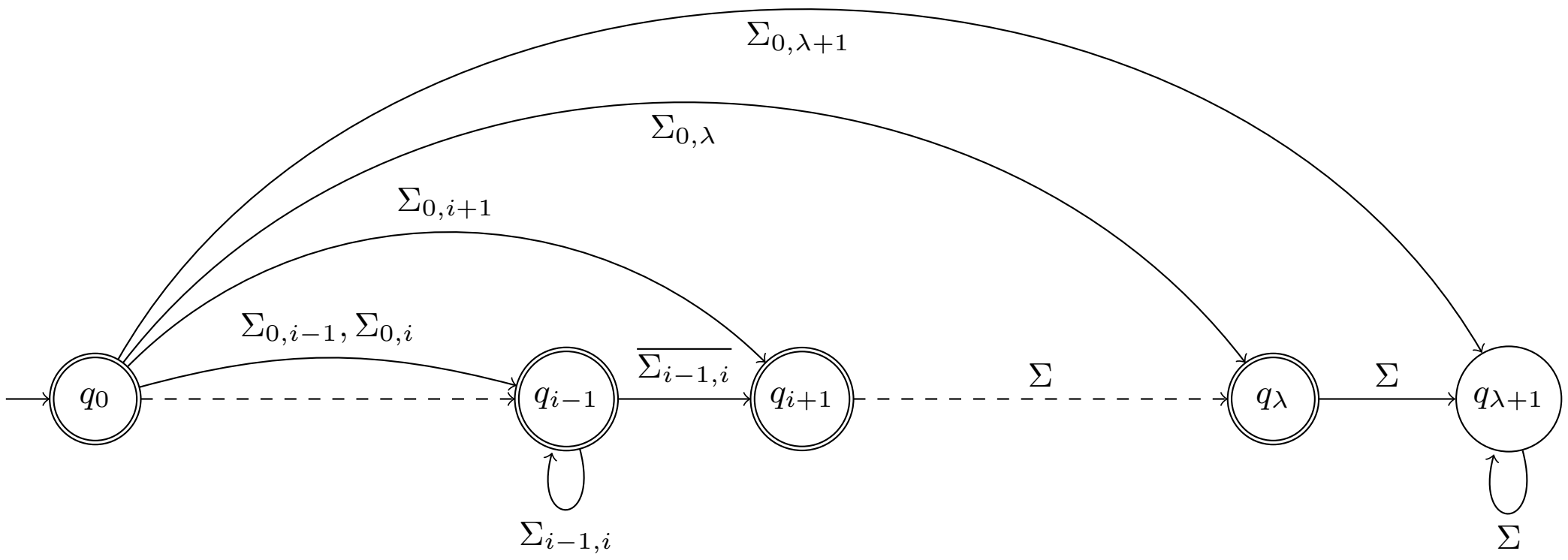

Firstly, we introduce the DFA construction $\dot{\mathcal{A}}_i$ (\cref{def:dotAi}, \cref{subfig:fl_dotAi}, and \cref{lem:dotAi}). We use $\dot{\mathcal{A}}_i$ together with the already introduced DFA $\hat{\mathcal{A}}$ to replace five more complicated DFA constructions used in the proof of \cite[Claim 3.2 (c)]{spenner2023decomposing}, thereby simplifying the decomposition. And in particular, we replace the DFA constructions causing the exponential width of the decomposition, thereby achieving polynomial width.

Secondly, we modify the DFA constructions $\mathcal{A}_w',\mathcal{A}_w'',\mathcal{A}_w''',\mathcal{A}_w''''$ to achieve polynomial width independent of the alphabet size (Definitions \ref{def:Aw'}, \ref{def:Aw''}, \ref{def:Aw'''}, and \ref{def:Aw''''}, \cref{lem:Aw',lem:Aw'',lem:Aw''',lem:Aw''''}).
Central for these modifications is a new partitioning of the alphabet (Definitions \ref{def:setSigmai} and \ref{def:setSigmaC}, \cref{lem:setSigmai}).

The proof of \cref{cla:widthFiniteLanguagesUpper} (\ref{claAss:widthFiniteLanguagesUpperNonSigmaNNonsafety}) consists of two proof steps. In the first proof step, we use the DFA $\hat{\mathcal{A}}$ and the DFA construction $\dot{\mathcal{A}}_i$ to eliminate all $w \notin L$ which do not conform to a very specific structure. Essentially, after the first proof step, we are left with words $w \notin L$ with $\symLinLenVar < |w| \leq \symLinLenVar+(\symLinLenVar-2)$ for which every subsequence (not just every subword) of length $\symLinLenVar$ is in $L$. In the second proof step, we outline the four DFA constructions $\mathcal{A}_w',\mathcal{A}_w'',\mathcal{A}_w''',\mathcal{A}_w''''$ dealing with these words. Together, the DFA and the five DFA constructions can be used to decompose $\mathcal{A}$.

\paragraph*{First Proof Step: DFA $\hat{\mathcal{A}}$, DFA Construction $\dot{\mathcal{A}}_i$}
We begin with the first proof step. The two main elements of this step are outlined in \cref{fig:fl_hatA_dotAi}. The first is the DFA $\hat{\mathcal{A}}$ from \cref{def:hatA}. As in \cref{subsec:widthFiniteLanguagesUpperNonlinearProofs}, we use $\hat{\mathcal{A}}$ to reject all words $w \notin L$ on which the initial run of $\mathcal{A}$ does not end in $q_{\symLinLenVar+1}$. The second is the newly introduced DFA construction $\dot{\mathcal{A}}_i$.

As mentioned at the end of \cref{subsec:widthFiniteLanguagesUpperNonlinearProofs}, we assume that the non-trivial minimal \symADFA{} $\mathcal{A}$ is linear with $\sigma^\symLinLenVar \notin L$ for all $\sigma \in \Sigma$. This implies $\opSize{\mathcal{A}} = \symLinLenVar + 2$ and $\symLinLenVar > 1$.

For the first proof step, we do not assume that $\mathcal{A}$ is a non-safety DFA. In particular, the DFA construction $\dot{\mathcal{A}}_i$ is independent of this assumption. We introduce this assumption further below for the second proof step.

We introduce the DFA construction $\dot{\mathcal{A}}_i$. We reuse this DFA construction below in \cref{subsec:widthFiniteLanguagesUpperNonSigmaNCEPProofs} in the proofs towards \cref{cla:widthFiniteLanguagesUpper} (\ref{claAss:widthFiniteLanguagesUpperNonSigmaNCEP}).

\begin{definitionRoman} 
	\label{def:dotAi}
	Let $i \in \{1,\dots,\symLinLenVar\}$. We define $\dot{\mathcal{A}}_i = (\dot{Q}_i,\Sigma,q_0,\dot{\delta}_i,\dot{F}_i)$ where:
	\begin{align*}
		\dot{Q}_i				&= Q \setminus \{q_i\}, \\
		\dot{F}_i				&= \dot{Q}_i \setminus \{q_{\symLinLenVar+1}\}, \\
		\dot{\delta}_i(q_j,\sigma)&=
		\begin{cases}
			\delta(q_j,\sigma)	&\text{ if $j<i-1$ and $\delta(q_j,\sigma) \neq q_i$}\\
			q_{i-1}				&\text{ if $j<i-1$ and $\delta(q_j,\sigma) = q_i$}\\
			q_{i-1}				&\text{ if $j=i-1$ and $\sigma \in \Sigma_{i-1,i}$}\\
			q_{i+1}				&\text{ if $j=i-1$ and $\sigma \notin \Sigma_{i-1,i}$}\\
			q_{j+1}				&\text{ if $i+1 \leq j<\symLinLenVar+1$}\\
			q_{n+1}				&\text{ else, thus if $j=\symLinLenVar+1$}
		\end{cases}.
	\end{align*}
	\lipicsEnd
\end{definitionRoman}

For every $i \in \{1,\dots,\symLinLenVar\}$, the DFA $\dot{\mathcal{A}}_i$ is constructed out of $\mathcal{A}$ by removing state $q_i$, redirecting all in-$q_i$-transitions into $q_{i-1}$, and making all states except the sink $q_{\symLinLenVar+1}$ accepting. States $q_0,\dots,q_{i-2}$ simulate the behavior of $\mathcal{A}$. For states $q_{i+1},\dots,q_\symLinLenVar$, the DFA $\dot{\mathcal{A}}_i$ advances exactly one state for each letter.
Broadly speaking, the use of $\dot{\mathcal{A}}_i$ is to reject words $w \notin L$ on which the initial run of $\mathcal{A}$ does not contain $q_i$. From this idea, a number of interesting properties follow. All relevant properties of $\dot{\mathcal{A}}_i$ are stated in \cref{lem:dotAi}.

\begin{lemma} 
	\label{lem:dotAi}
	The following assertions hold:
	\begin{romanenumerate}
		\item $\dot{\mathcal{A}}_i \in \opDecompSet{\mathcal{A}}$ for all $i \in \{1,\dots,\symLinLenVar\}$.
		\item Let $w \notin L$ so that $w$ contains a subsequence $u$ with $|u|=\symLinLenVar,u \notin L$. Then $w \notin \bigcap_{i=1}^\symLinLenVar \opLang{\dot{\mathcal{A}}_i}$ holds.
		\item Let $w \notin L$ with $\delta(q_0,w) = q_{\symLinLenVar+1}$ so that $w$ is not an extension of a word $u$ with $|u|=\symLinLenVar, u \in L$. Then $w \notin \bigcap_{i=1}^\symLinLenVar \opLang{\dot{\mathcal{A}}_i}$ holds.
		\item Let $\sigma \in \Sigma$. Let $i \in \{1,\dots,\symLinLenVar\}$ with $\sigma \notin \Sigma_{i-1,i}$. Let $w = \sigma_1\dots\sigma_m \in \Sigma^m$ so that $\sigma_j=\sigma$ for a $j \in \{i,\dots,m\}$ with $m-j \geq \symLinLenVar-i$. Then $w \notin \opLang{\dot{\mathcal{A}}_i}$ holds.
		\item Let $w \in \Sigma^{>\symLinLenVar+(\symLinLenVar-2)}$. Then $w \notin \bigcap_{i=1}^\symLinLenVar \opLang{\dot{\mathcal{A}}_i}$ holds. \lipicsEnd 
	\end{romanenumerate}
\end{lemma}

\begin{proof}[Proof of \cref{lem:dotAi}]
	We begin with Assertion (i). Let $i \in \{1,\dots,\symLinLenVar\}$. We argue for the auxiliary observation that we have $\opIndex{\dot{\delta}_i(q_0,w)} \leq \opIndex{\delta(q_0,w)}$ for all $w \in \Sigma^*$. Because $q_{\symLinLenVar+1}$ is the only rejecting state of $\dot{\mathcal{A}}_i$, this implies that $\dot{\mathcal{A}}_i$ only rejects words on which $\mathcal{A}$ reaches the rejecting sink. Thus, we have $L \subseteq \opLang{\dot{\mathcal{A}}_i}$.
	
	Let $w = \sigma_1\dots\sigma_m \in \Sigma^m$. Clearly, we have $\opIndex{\dot{\delta}_i(q_0,\sigma_1\dots\sigma_j)} = \opIndex{\delta(q_0,\sigma_1\dots\sigma_j)}$ for all $j \in \{0, \dots, m\}$ with $\opIndex{\delta(q_0,\sigma_1\dots\sigma_j)} < i$. Thus, if $\opIndex{\delta(q_0,\sigma_1\dots\sigma_j)} < i$ holds for all $j \in \{0,\dots,m\}$, we are already done. Else, let $l \in \{1,\dots,m\}$ be the unique value with $\opIndex{\delta(q_0,\sigma_1\dots\sigma_{l-1})} < i$ and $\opIndex{\delta(q_0,\sigma_1\dots\sigma_l)} \geq i$.
	
	Because we have $\opIndex{\dot{\delta}_i(q_0,\sigma_1\dots\sigma_{l-1})} = \opIndex{\delta(q_0,\sigma_1\dots\sigma_{l-1})}$ by selection of $l$, we have:
	\begin{align*}
		\opIndex{\dot{\delta}_i(q_0,\sigma_1\dots\sigma_l)} = \begin{cases}
			i-1											&\text{ if $\opIndex{\delta(q_0,\sigma_1\dots\sigma_{l-1})} < i-1$}\\
			&\text{ and $\opIndex{\delta(q_0,\sigma_1\dots\sigma_l)} = i$}\\
			\opIndex{\delta(q_0,\sigma_1\dots\sigma_l)} &\text{ if $\opIndex{\delta(q_0,\sigma_1\dots\sigma_{l-1})} < i-1$}\\
			&\text{ and $\opIndex{\delta(q_0,\sigma_1\dots\sigma_l)} > i$}\\
			i-1											&\text{ if $\opIndex{\delta(q_0,\sigma_1\dots\sigma_{l-1})} = i-1$}\\
			&\text{ and $\opIndex{\delta(q_0,\sigma_1\dots\sigma_l)} = i$}\\
			i+1											&\text{ else, thus}\\
			&\text{ if $\opIndex{\delta(q_0,\sigma_1\dots\sigma_{l-1})} = i-1$}\\
			&\text{ and $\opIndex{\delta(q_0,\sigma_1\dots\sigma_l)} > i$}
		\end{cases}.
	\end{align*}
	Thus, we have $i - 1 \leq \opIndex{\dot{\delta}_i(q_0,\sigma_1\dots\sigma_l)} \leq \opIndex{\delta(q_0,\sigma_1\dots\sigma_l)}$. And in particular, we have $\opIndex{\dot{\delta}_i(q_0,\sigma_1\dots\sigma_l)} < \opIndex{\delta(q_0,\sigma_1\dots\sigma_l)}$ if $\opIndex{\dot{\delta}_i(q_0,\sigma_1\dots\sigma_l)} = i - 1$.
	
	Now note that if $\opIndex{\dot{\delta}_i(q_0,\sigma_1\dots\sigma_l)} > i - 1$, then $\opIndex{\dot{\delta}_i(q_0,\sigma_1\dots\sigma_l)} \leq \opIndex{\delta(q_0,\sigma_1\dots\sigma_l)}$, and, for each remaining letter of $w$, the DFA $\dot{\mathcal{A}}_i$ advances at most one state, whereas $\mathcal{A}$ advances at least one state. Therefore, the weak inequality continues to hold, meaning $\opIndex{\dot{\delta}_i(q_0,\sigma_1\dots\sigma_j)} \leq \opIndex{\delta(q_0,\sigma_1\dots\sigma_j)}$ for all $j \in \{l+1,\dots,m\}$.
	
	Else, so if $\opIndex{\dot{\delta}_i(q_0,\sigma_1\dots\sigma_l)} = i - 1$, then $\opIndex{\dot{\delta}_i(q_0,\sigma_1\dots\sigma_l)} < \opIndex{\delta(q_0,\sigma_1\dots\sigma_l)}$, and, for each remaining letter of $w$, the DFA $\dot{\mathcal{A}}_i$ advances once at most two states (from $q_{i-1}$ to $q_{i+1}$) and at most one state otherwise, whereas $\mathcal{A}$ advances always at least one state. Therefore, the strict inequality can at most be turned into a weak inequality, meaning $\opIndex{\dot{\delta}_i(q_0,\sigma_1\dots\sigma_j)} \leq \opIndex{\delta(q_0,\sigma_1\dots\sigma_j)}$ for all $j \in \{l+1,\dots,m\}$.
	
	In total, we thus have $\opIndex{\dot{\delta}_i(q_0,\sigma_1\dots\sigma_j)} \leq \opIndex{\delta(q_0,\sigma_1\dots\sigma_j)}$ for all $j \in \{0,\dots,m\}$. Our auxiliary observation is valid.
	
	As argued, our auxiliary observation implies $L \subseteq \opLang{\dot{\mathcal{A}}_i}$. Additionally, we have $\opSize{\dot{\mathcal{A}}_i} = \opSize{\mathcal{A}}-1 < \opSize{\mathcal{A}}$. Thus, we have $\dot{\mathcal{A}}_i \in \opDecompSet{\mathcal{A}}$. The proof of Assertion (i) is complete.
	
	Next, we consider Assertion (ii). To do so, we consider a word $w = \sigma_1\dots\sigma_m \notin L$ which contains a subsequence $u$ with $|u|=\symLinLenVar,u \notin L$. We argue that $w \notin \bigcap_{i=1}^\symLinLenVar \opLang{\dot{\mathcal{A}}_i}$.
	
	Consider the initial run of $\mathcal{A}$ on $u$. With $|u|=\symLinLenVar$ and $u \notin L$, this run has to end in $q_{\symLinLenVar+1}$. Thus, there is at least one state in $Q\setminus\{q_0,q_{\symLinLenVar+1}\}$ that is not contained in this run. Let $i$ be the minimum value in $\{1,\dots,\symLinLenVar\}$ so that $q_i$ is not contained in the initial run of $\mathcal{A}$ on $u$. We argue that $w \notin \opLang{\dot{\mathcal{A}}_i}$.
	
	Let $j_1,\dots,j_\symLinLenVar \in \{1,\dots,m\}$ with $1 \leq j_1 < \dots < j_\symLinLenVar \leq m$ and $\sigma_{j_1}\dots\sigma_{j_\symLinLenVar} = u$. Note that we have $\opIndex{\delta(q_0,\sigma_{j_1}\dots\sigma_{j_{i-1}})} = i-1$ and $\opIndex{\delta(q_0,\sigma_{j_1}\dots\sigma_{j_i})} \geq i+1$. This implies $\opIndex{\dot{\delta}_i(q_0,\sigma_{j_1}\dots\sigma_{j_{i-1}})} = i-1$ and $\opIndex{\dot{\delta}_i(q_0,\sigma_{j_1}\dots\sigma_{j_i})} = i+1$. Clearly, we then have $\opIndex{\dot{\delta}_i(q_0,\sigma_1\dots\sigma_{j_{i-1}}\dots\sigma_{j_i-1})} \geq i-1$ and $\opIndex{\dot{\delta}_i(q_0,\sigma_1\dots\sigma_{j_i})} \geq i+1$. Because $|\sigma_{j_i+1}\dots\sigma_m| \geq |\sigma_{j_{i+1}}\dots\sigma_{j_\symLinLenVar}| = \symLinLenVar-i$ and because $\dot{\mathcal{A}}_i$ advances from $q_{i+1}$ onward one state for each letter, we have $\dot{\delta}_i(q_0,w) = q_{\symLinLenVar+1}$ and thus $w \notin \opLang{\dot{\mathcal{A}}_i}$.
	
	We have argued that $w \notin \opLang{\dot{\mathcal{A}}_i}$ where $i$ is the minimum value in $\{1,\dots,\symLinLenVar\}$ so that $q_i$ is not contained in the initial run of $\mathcal{A}$ on $u$. Thus, we have $w \notin \bigcap_{i=1}^\symLinLenVar \opLang{\dot{\mathcal{A}}_i}$. The proof of Assertion (ii) is complete.
	
	Now we consider Assertion (iii). Let $w \notin L$ with $\delta(q_0,w) = q_{\symLinLenVar+1}$ so that $w$ is not an extension of a word $u$ with $|u|=\symLinLenVar, u \in L$. Then there is at least one state in $\{q_1,\dots,q_\symLinLenVar\}$ which is not contained in the initial run of $\mathcal{A}$ on $w$. Let $i$ be the maximum value in $\{1,\dots,\symLinLenVar\}$ so that $q_i$ is not contained in the initial run of $\mathcal{A}$ on $w$. We argue that $w \notin \opLang{\dot{\mathcal{A}}_i}$.
	
	By selection of $w$, there are $u \in \Sigma^*,\sigma \in \Sigma,v \in \Sigma^{> \symLinLenVar-(i+1)}$ so that $w=u \sigma v$ and $\opIndex{\delta(q_0,u)}<i, \opIndex{\delta(q_0,u\sigma)}=i+1$. Clearly, we have $\opIndex{\dot{\delta}_i(q_0,u\sigma)}=i+1$. With $|v| > \symLinLenVar-(i+1)$, we then have $\opIndex{\dot{\delta}_i(q_0,u\sigma v)}=\symLinLenVar+1$. Thus, we have $w \notin \opLang{\dot{\mathcal{A}}_i}$, implying $w \notin \bigcap_{i=1}^\symLinLenVar \opLang{\dot{\mathcal{A}}_i}$. The proof of Assertion (iii) is complete.
	
	Next, we consider Assertion (iv). Let $\sigma \in \Sigma$. Let $i \in \{1,\dots,\symLinLenVar\}$ with $\sigma \notin \Sigma_{i-1,i}$. Note that such an $i$ exists because, by assumption, $\sigma^\symLinLenVar \notin L$ holds for all $\sigma \in \Sigma$. Let $w = \sigma_1\dots\sigma_m \in \Sigma^m$ so that $\sigma_j=\sigma$ for a $j \in \{i,\dots,m\}$ with $m-j \geq \symLinLenVar-i$. We argue that $w \notin \opLang{\dot{\mathcal{A}}_i}$ holds.
	
	Because $\dot{\mathcal{A}}_i$ advances at least one state for each letter until it reaches $q_{i-1}$ and because $j-1 \geq i-1$, we have $\opIndex{\dot{\delta}_i(q_0,\sigma_1\dots\sigma_{j-1})} \geq i-1$. And because $\sigma \notin \Sigma_{i-1,i}$ by selection, we then have $\opIndex{\dot{\delta}_i(q_0,\sigma_1\dots\sigma_j)} \geq i+1$. From here on, $\dot{\mathcal{A}}_i$ advances one state for each letter and enters the rejecting sink after at most $(\symLinLenVar+1)-(i+1) = \symLinLenVar-i$ more letters. Because there are $|\sigma_{j+1}\dots\sigma_m| = m-j \geq \symLinLenVar-i$ letters left, we have $w \notin \opLang{\dot{\mathcal{A}}_i}$. The proof of Assertion (iv) is complete.
	
	Lastly, we consider Assertion (v), which follows from Assertion (iv). Let $w = \sigma_1\dots\sigma_m \in \Sigma^{>\symLinLenVar+(n-2)}$. Let $i \in \{1,\dots,\symLinLenVar\}$ with $\sigma_\symLinLenVar \notin \Sigma_{i-1,i}$. Again, note that such an $i$ exists because, by assumption, $\sigma^\symLinLenVar \notin L$ holds for all $\sigma \in \Sigma$. In the terminology of Assertion (iv), we have $m > \symLinLenVar+(\symLinLenVar-2), j=\symLinLenVar, i \geq 1$. Thus, we have $m-j = m-\symLinLenVar \geq (\symLinLenVar+(\symLinLenVar-2)+1)-\symLinLenVar = \symLinLenVar-1 \geq \symLinLenVar-i$. With Assertion (iv), we then have $w \notin \opLang{\dot{\mathcal{A}}_i}$ and therefore $w \notin \bigcap_{i=1}^\symLinLenVar \opLang{\dot{\mathcal{A}}_i}$. The proof of Assertion (v) is complete.
	
	We have proven Assertions (i)–(v). The proof is complete.
\end{proof}

This already concludes the first proof step.
The DFA $\hat{\mathcal{A}}$ and the DFA construction $\dot{\mathcal{A}}_i$ are all we need to limit the word structure in preparation for the second proof step. The relevant properties of $\hat{\mathcal{A}}$ and $\dot{\mathcal{A}}_i$ are summarized in \cref{lem:hatA,lem:dotAi}. Here, we give a brief and informal overview.

Consider a word $w \notin L$.
If $\delta(q_0,w) \neq q_{\symLinLenVar+1}$, we have $w \notin \opLang{\hat{\mathcal{A}}}$.
If $\delta(q_0,w) = q_{\symLinLenVar+1}$ and $w$ is not an extension of a word $u$ with $|u|=\symLinLenVar,u \in L$, we have $w \notin \bigcap_{i=1}^\symLinLenVar \opLang{\dot{\mathcal{A}}_i}$.
And lastly, if $|w| > \symLinLenVar+(\symLinLenVar-2)$ or if $w$ contains a subsequence $u$ with $|u|=\symLinLenVar, u \notin L$, we also have $w \notin \bigcap_{i=1}^\symLinLenVar \opLang{\dot{\mathcal{A}}_i}$.

Therefore, the DFA constructions of the second proof step only have to consider words $w \notin L$ with $n < |w| \leq \symLinLenVar+(\symLinLenVar-2)$ in which every subsequence of length $\symLinLenVar$ is in $L$.

\paragraph*{Second Proof Step: Preparations}
We now come to the second proof step. As mentioned above, now we introduce the assumption that $\mathcal{A}$ is not a safety DFA. To be precise, for the remainder of \cref{subsec:widthFiniteLanguagesUpperNonSigmaNNonsafetyProofs}, we assume that $\mathcal{A}$ is not a safety DFA. Let $d \in \{0, \dots, \symLinLenVar-1\}$ with $q_d \notin F$. In total, we then have that $\mathcal{A}$ is a non-trivial minimal linear non-safety \symADFA{} with $\sigma^\symLinLenVar \notin L$ for all $\sigma \in \Sigma$ and $q_d \notin F$.

The idea of the second proof step is to construct,
for every word $w \notin L$ with $n < |w| \leq \symLinLenVar+(\symLinLenVar-2)$ in which every subsequence of length $\symLinLenVar$ is in $L$,
a specific DFA $\tilde{\mathcal{A}}_w \in \opDecompSet{\mathcal{A}}$ with $w \notin \opLang{\tilde{\mathcal{A}}_w}$. As mentioned above, we actually use four different DFA constructions to accomplish this. But they share a number of similarities, which we informally discuss now.
All four constructions remove the rejecting sink from $\mathcal{A}$ and utilize $q_d$ as the only rejecting state. Thus, we have $\tilde{\mathcal{A}}_w = (\tilde{Q}_w,\Sigma,q_0,\tilde{\delta}_w,\tilde{F}_w)$ with $\tilde{Q} = \{q_0,\dots,q_\symLinLenVar\}$, $\tilde{F}_w = \tilde{Q}_w \setminus \{q_d\}$ and $\tilde{\delta}_w(q_0,w) = q_d$.
Further, all four constructions assure, for all $v \in \Sigma^*$, that $\tilde{\delta}_w(q_0,v) = q_d$ holds only if $\delta(q_0,v) \in \{q_d,q_{\symLinLenVar+1}\}$.
In order to utilize $q_d$ in this manner, $\tilde{\mathcal{A}}_w$ simulates the behavior of $\mathcal{A}$ for states $q_0,\dots,q_{d-1}$. 
The task is to select the transitions of states $q_{d},\dots,q_\symLinLenVar$. And this is where the four constructions actually differ.

The four DFA constructions $\mathcal{A}_w', \mathcal{A}_w'', \mathcal{A}_w''', \mathcal{A}_w''''$ broadly follow \cite[Lemmas A.2–A.5]{spenner2023decomposing}.
However, the original DFA constructions contribute about $\opSize{\mathcal{A}}^2|\Sigma|$ DFAs to the upper bound for the width of finite languages, meaning in particular that the upper bound depends on the alphabet size.
Here, we modify the four DFA constructions to replace the factor $|\Sigma|$ with the factor $\log(\min\{\opSize{\mathcal{A}},|\Sigma|\})$, thus obtaining the upper bound $\opBigO{\opSize{\mathcal{A}}^2\log(\min\{\opSize{\mathcal{A}},|\Sigma|\})}$. In particular, this upper bound is independent of the alphabet size.

We start by introducing the technique used to get from $|\Sigma|$ to $\min\{\opSize{\mathcal{A}},|\Sigma|\}$. Afterwards, we introduce a further idea to get to $\log(\min\{\opSize{\mathcal{A}},|\Sigma|\})$.

We introduce the technique used to get from $|\Sigma|$ to $\min\{\opSize{\mathcal{A}},|\Sigma|\}$.
In the original constructions, the letters of $\Sigma$ are used individually, which results in $\opSize{\mathcal{A}}^2$ DFAs for every letter in $\Sigma$.
The key idea, formalized in \cref{def:setSigmai,lem:setSigmai}, to achieve the factor $\min\{\opSize{\mathcal{A}},|\Sigma|\}$ and thereby independence of $|\Sigma|$, is to identify letters which are equivalent with respect to the four DFA constructions and to group them together. In this way, it suffices to have $\opSize{\mathcal{A}}^2$ DFAs for every group of equivalent letters. Because the number of such groups can be bounded by $\min\{\opSize{\mathcal{A}},|\Sigma|\}$, we get the desired improvement.

We begin by formally introducing the groups $\Sigma_1,\dots,\Sigma_{\symLinLenVar-1}$ of letters equivalent with respect to the four DFA constructions.

\begin{definitionRoman} 
	\label{def:setSigmai}
	Let $\tau \in \{1,\dots,\symLinLenVar-1\}$. Then we define:
	\begin{align*}
		\Sigma_\tau = (\bigcap_{i=\tau+1}^\symLinLenVar \Sigma_{i-1,i}) \setminus \Sigma_{\tau-1,\tau}. \tag*{\lipicsEnd}
	\end{align*}
\end{definitionRoman}

Thus, for every $\tau \in \{1,\dots,\symLinLenVar-1\}$, the set $\Sigma_\tau$ contains exactly the letters in $\Sigma$ which are not in $\Sigma_{\tau-1,\tau}$ but are in $\Sigma_{\tau,\tau+1},\dots,\Sigma_{\symLinLenVar-1,\symLinLenVar}$. The following lemma states a number of important properties of the sets $\Sigma_\tau$.

\begin{lemma} 
	\label{lem:setSigmai}
	The following assertions hold:
	\begin{romanenumerate}
		\item The sets $\Sigma_1,\dots,\Sigma_{\symLinLenVar-1}$ are a partition of the set $\Sigma_{\symLinLenVar-1,\symLinLenVar}$.
	\end{romanenumerate}
	Let $m \in \symNatNum, m \geq \symLinLenVar$. Let $w = \sigma_1 \dots \sigma_m \in \Sigma^m$ such that every subsequence of $w$ of length $\symLinLenVar$ is in $L$.
	\begin{romanenumerate}
		\setcounter{enumi}{1}
		\item Let $i \in \{\symLinLenVar,\dots,m\}$. Then $\sigma_i \in \Sigma_\tau$ holds for exactly one $\tau \in \{1,\dots,\symLinLenVar-1\}$.
		\item Let $l \in \{1,\dots,\symLinLenVar\}, \tau \in \{1,\dots,\symLinLenVar-1\}$ so that $|\sigma_{\symLinLenVar-l+1}\dots\sigma_m|_{\Sigma_\tau} \geq l$. Then $\tau \leq \symLinLenVar - l$ holds.
		\item $|w|_{\Sigma_\tau} \leq \symLinLenVar-1$ holds for every $\tau \in \{1,\dots,\symLinLenVar-1\}$. \lipicsEnd
	\end{romanenumerate}
\end{lemma}

\begin{proof}[Proof of \ref{lem:setSigmai}]
	We begin with Assertion (i). We prove that the sets $\Sigma_1,\dots,\Sigma_{\symLinLenVar-1}$ are a partition of the set $\Sigma_{\symLinLenVar-1,\symLinLenVar}$. That is, we prove that $\bigcup_{\tau=1}^{\symLinLenVar-1} \Sigma_\tau = \Sigma_{\symLinLenVar-1,\symLinLenVar}$ and that $\Sigma_1,\dots,\Sigma_{\symLinLenVar-1}$ are pairwise disjunct.
	
	Firstly, for every $\tau \in \{1,\dots,\symLinLenVar-1\}$, we obviously have $\Sigma_\tau = (\bigcap_{i=\tau+1}^\symLinLenVar \Sigma_{i-1,i}) \setminus \Sigma_{\tau-1,\tau} \subseteq \Sigma_{\symLinLenVar-1,\symLinLenVar}$. Thus, we have $\bigcup_{\tau=1}^{\symLinLenVar-1} \Sigma_\tau \subseteq \Sigma_{\symLinLenVar-1,\symLinLenVar}$.
	
	Secondly, let $\sigma \in \Sigma_{\symLinLenVar-1,\symLinLenVar}$. Because $\sigma^\symLinLenVar \notin L$, there clearly is a $\tau \in \{1,\dots,\symLinLenVar-1\}$ with $\sigma \notin \Sigma_{\tau-1,\tau}$. Let $\tau$ be the maximum value in $\{1,\dots,\symLinLenVar-1\}$ with $\sigma \notin \Sigma_{\tau-1,\tau}$. Then we have $\sigma \notin \Sigma_{\tau-1,\tau}$ and $\sigma \in \Sigma_{i-1,i}$ for every $i \in \{\tau+1,\dots,\symLinLenVar\}$. Thus, we have $\sigma \in \Sigma_\tau$. We have proven that, for every $\sigma \in \Sigma_{\symLinLenVar-1,\symLinLenVar}$, we have $\sigma \in \Sigma_\tau$ for some $\tau \in \{1,\dots,\symLinLenVar-1\}$. Therefore, we have $\Sigma_{\symLinLenVar-1,\symLinLenVar} \subseteq \bigcup_{\tau=1}^{\symLinLenVar-1} \Sigma_\tau$.
	
	And thirdly, let $\tau_1,\tau_2 \in \{1,\dots,\symLinLenVar-1\}, \tau_1 \neq \tau_2$. Let $\sigma \in \Sigma_{\tau_1}$. We prove $\sigma \notin \Sigma_{\tau_2}$. We employ a case distinction over $\tau_1,\tau_2$.
	\begin{description}
		\item[Case 1: \normalfont{$\tau_1 < \tau_2$.}] With $\tau_1 < \tau_2$, we have that $\sigma \in \Sigma_{\tau_1}$ implies $\sigma \in \Sigma_{\tau_2-1,\tau_2}$. And this implies $\sigma \notin \Sigma_{\tau_2}$.
		\item[Case 1: \normalfont{$\tau_1 > \tau_2$.}] We have that $\sigma \in \Sigma_{\tau_1}$ implies $\sigma \notin \Sigma_{\tau_1-1,\tau_1}$. With $\tau_1 > \tau_2$, this implies $\sigma \notin \Sigma_{\tau_2}$.
	\end{description}
	We have proven that, for every $\tau_1,\tau_2 \in \{1,\dots,\symLinLenVar-1\}, \tau_1 \neq \tau_2$, we have that $\sigma \in \Sigma_{\tau_1}$ implies $\sigma \notin \Sigma_{\tau_2}$. Therefore, we have that $\Sigma_1,\dots,\Sigma_{\symLinLenVar-1}$ are pairwise disjunct.
	
	Together, the three points just made imply that the sets $\Sigma_1,\dots,\Sigma_{\symLinLenVar-1}$ are a partition of the set $\Sigma_{\symLinLenVar-1,\symLinLenVar}$. The proof of Assertion (i) is complete.
	
	For the remainder of the proof, let  $m \in \symNatNum, m \geq \symLinLenVar$, and let $w = \sigma_1 \dots \sigma_m \in \Sigma^m$ such that every subsequence of $w$ of length $\symLinLenVar$ is in $L$.
	
	We consider Assertion (ii). Let $i \in \{\symLinLenVar,\dots,m\}$. We prove that $\sigma_i \in \Sigma_\tau$ holds for exactly one $\tau \in \{1,\dots,\symLinLenVar-1\}$.
	
	Because, by assumption, every subsequence of $w$ of length $\symLinLenVar$ is in $L$, we have $\sigma_1\dots\sigma_{\symLinLenVar-1}\sigma_i \in L$. Clearly, this implies $\sigma_i \in \Sigma_{\symLinLenVar-1,\symLinLenVar}$. And because, with Assertion (i), the sets $\Sigma_1,\dots,\Sigma_{\symLinLenVar-1}$ are a partition of the set $\Sigma_{\symLinLenVar-1,\symLinLenVar}$, this then implies that $\sigma_i \in \Sigma_\tau$ holds for exactly one $\tau \in \{1,\dots,\symLinLenVar-1\}$. The proof of Assertion (ii) is complete.
	
	Next, we consider Assertion (iii). Let $l \in \{1,\dots,\symLinLenVar\}, \tau \in \{1,\dots,\symLinLenVar-1\}$ so that $|\sigma_{\symLinLenVar-l+1}\dots\sigma_m|_{\Sigma_\tau} \geq l$. We prove that $\tau \leq \symLinLenVar - l$ holds.
	
	To start, note that $|\sigma_{\symLinLenVar-l+1}\dots\sigma_m|_{\Sigma_\tau} \geq l$ implies that there are $\sigma_{\symLinLenVar-l+1}',\dots,\sigma_\symLinLenVar' \in \Sigma_\tau$ so that $\sigma_1\dots\sigma_{\symLinLenVar-l}\sigma_{\symLinLenVar-l+1}'\dots\sigma_\symLinLenVar'$ is a subsequence of $w$ of length $\symLinLenVar$.
	Because, by assumption, every subsequence of $w$ of length $\symLinLenVar$ is in $L$, this implies $\sigma_1\dots\sigma_{\symLinLenVar-l}\sigma_{\symLinLenVar-l+1}'\dots\sigma_\symLinLenVar' \in L$. And clearly, this implies $\sigma_i' \in \Sigma_{i-1,i}$ for every $i \in \{\symLinLenVar-l+1,\symLinLenVar\}$.
	
	Now note that, by definition of $\Sigma_\tau$, we have $\Sigma_\tau \cap \Sigma_{\tau-1,\tau} = \emptyset$. As just argued, for every $i \in \{\symLinLenVar-l+1,\dots,\symLinLenVar\}$, we have $\sigma_i' \in \Sigma_\tau$ and $\sigma_i' \in \Sigma_{i-1,i}$, implying $\Sigma_\tau \cap \Sigma_{i-1,i} \neq \emptyset$ and therefore $\tau \neq i$. Thus, we have $\tau \notin \{\symLinLenVar-l+1,\dots,\symLinLenVar\}$ and therefore $\tau \leq \symLinLenVar-l$.
	
	We have proven that, for every $l \in \{1,\dots,\symLinLenVar\}, \tau \in \{1,\dots,\symLinLenVar-1\}$ with $|\sigma_{\symLinLenVar-l+1}\dots\sigma_m|_{\Sigma_\tau} \geq l$, we have $\tau \leq \symLinLenVar - l$. The proof of Assertion (iii) is complete.
	
	To conclude, we consider Assertion (iv). We prove that $|\sigma_1 \dots \sigma_m|_{\Sigma_\tau} \leq \symLinLenVar-1$ holds for every $\tau \in \{1,\dots,\symLinLenVar-1\}$.
	
	Assertion (iv) follows immediately from Assertion (iii). Let $\tau \in \{1,\dots,\symLinLenVar-1\}$. For $l = \symLinLenVar$, we then have $\tau > 0 = \symLinLenVar - \symLinLenVar = \symLinLenVar - l$. Together with Assertion (iii), this implies $|\sigma_1 \dots \sigma_m|_{\Sigma_\tau} < l = \symLinLenVar$, that is, $|\sigma_1 \dots \sigma_m|_{\Sigma_\tau} \leq \symLinLenVar-1$. 
	
	We have proven that $|\sigma_1 \dots \sigma_m|_{\Sigma_\tau} \leq \symLinLenVar-1$ holds for every $\tau \in \{1,\dots,\symLinLenVar-1\}$. The proof of Assertion (iv) is complete.
	
	We have proven Assertions (i)--(iv). The proof is complete.
\end{proof}

Note that, with \cref{lem:setSigmai} Assertion (i), at most $\min\{\opSize{\mathcal{A}},|\Sigma|\}$ of the sets $\Sigma_1,\dots,\Sigma_{\symLinLenVar-1}$ are non-empty. Because only non-empty sets are relevant for the DFA constructions, this yields the factor $\min\{\opSize{\mathcal{A}},|\Sigma|\}$ in the improved upper bound.

The sets $\Sigma_\tau$ are the key to get from factor $|\Sigma|$ to $\min\{\opSize{\mathcal{A}},|\Sigma|\}$ in the upper bound.
Now we introduce a further idea to improve this factor to $\log(\min\{\opSize{\mathcal{A}},|\Sigma|\})$.

The crucial observation is that two of the four DFA constructions $\mathcal{A}_w', \mathcal{A}_w'', \mathcal{A}_w''', \mathcal{A}_w''''$, namely, $\mathcal{A}_w''$ and $\mathcal{A}_w''''$, have to "separate" pairs of non-empty sets $\Sigma_\tau, \Sigma_{\tau'}$ with $\tau \neq \tau'$.
Here, separating means finding a set that is a superset of $\Sigma_\tau$ and disjoint from $\Sigma_{\tau'}$.
Doing this naively results in a factor of $\min\{\opSize{\mathcal{A}},|\Sigma|\}$ for the upper bound:
To separate $\Sigma_\tau$ from every other $\Sigma_{\tau'}$, we can simply select the set $\Sigma_\tau$ itself, as this set is trivially a superset of $\Sigma_\tau$ and disjoint from every other $\Sigma_{\tau'}$.
However, we improve the factor for the upper bound for the width from $\min\{\opSize{\mathcal{A}},|\Sigma|\}$ to $\log(\min\{\opSize{\mathcal{A}},|\Sigma|\})$ by defining about $\log(\min\{\opSize{\mathcal{A}},|\Sigma|\})$ sets that separate the pairs of sets $\Sigma_\tau, \Sigma_{\tau'}$ in this manner.

For the remainder of \cref{subsec:widthFiniteLanguagesUpperNonSigmaNNonsafetyProofs}, let $\symBinRepLen = \lceil \log ( |\{\tau \in \{1,\dots,\symLinLenVar-1 \} \mid \Sigma_\tau \neq \emptyset\}| ) \rceil$ be the logarithm of the number of the non-empty sets $\Sigma_\tau$, rounded up to the next integer.
Clearly, it is possible to assign, to every $\tau \in \{1,\dots,\symLinLenVar-1 \}$ with $\Sigma_\tau \neq \emptyset$, a unique binary code
$\symBinRepLet_1^\tau \dots \symBinRepLet_\symBinRepLen^\tau \in \{0,1\}^{\symBinRepLen}$
of length $\symBinRepLen$.
Here, unique means $\symBinRepLet_1^\tau \dots \symBinRepLet_\symBinRepLen^\tau \neq \symBinRepLet_1^{\tau'} \dots \symBinRepLet_\symBinRepLen^{\tau'}$ for every $\tau,\tau' \in \{1,\dots,\symLinLenVar-1 \}, \tau \neq \tau'$ with $\Sigma_\tau,\Sigma_{\tau'} \neq \emptyset$.
For the remainder of \cref{subsec:widthFiniteLanguagesUpperNonSigmaNNonsafetyProofs}, for every $\tau \in \{1,\dots,\symLinLenVar-1 \}$ with $\Sigma_\tau \neq \emptyset$, let $\symBinRepLet_1^\tau \dots \symBinRepLet_\symBinRepLen^\tau \in \{0,1\}^{\symBinRepLen}$ be such a unique binary code. 

We use these binary codes to define $\opBigO{\log(\min\{\opSize{\mathcal{A}},|\Sigma|\})}$ sets in the following way:

\begin{definitionRoman} 
	\label{def:setSigmaC}
	Let $\gamma \in \{1,\dots,\symBinRepLen\}$ and $\symBinRepLet \in \{0,1\}$. Then we define:
	\begin{align*}
		\Sigma_{\symBinRepLet_\gamma=\symBinRepLet} = \bigcup_{\tau \in \{1,\dots,\symLinLenVar-1\}, \Sigma_\tau \neq \emptyset, \symBinRepLet_\gamma^\tau=\symBinRepLet} \Sigma_\tau. \tag*{\lipicsEnd}
	\end{align*}
\end{definitionRoman}

In other words, $\Sigma_{\symBinRepLet_\gamma=\symBinRepLet}$ is the union of all non-empty sets $\Sigma_\tau$ whose binary codes have the value $\symBinRepLet$ at the $\gamma$-th position. Thus, for every $\gamma \in \{1,\dots,\symBinRepLen\}$, the two sets $\Sigma_{\symBinRepLet_\gamma=0},\Sigma_{\symBinRepLet_\gamma=1}$ are a partition of $\Sigma_{\symLinLenVar-1,\symLinLenVar}$.

In particular, these sets $\Sigma_{\symBinRepLet_\gamma=\symBinRepLet}$ allow us to separate pairs of non-empty sets $\Sigma_\tau, \Sigma_{\tau'}$ with $\tau \neq \tau'$ in the following way:
Let $\tau,\tau' \in \{1,\dots,\symLinLenVar-1 \}, \tau \neq \tau'$ with $\Sigma_\tau,\Sigma_{\tau'} \neq \emptyset$ and let $\gamma \in \{1,\dots,\theta\}$ with $\symBinRepLet_\gamma^\tau \neq \symBinRepLet_\gamma^{\tau'}$; then we have $\Sigma_\tau \subseteq \Sigma_{\symBinRepLet_\gamma = \symBinRepLet_\gamma^\tau}$ and $\Sigma_{\tau'} \cap \Sigma_{\symBinRepLet_\gamma = \symBinRepLet_\gamma^\tau} = \emptyset$, and symmetrically $\Sigma_\tau' \subseteq \Sigma_{\symBinRepLet_\gamma = \symBinRepLet_\gamma^{\tau'}}$ and $\Sigma_\tau \cap \Sigma_{\symBinRepLet_\gamma = \symBinRepLet_\gamma^{\tau'}} = \emptyset$.
Thus, the $\opBigO{\log(\min\{\opSize{\mathcal{A}},|\Sigma|\})}$ sets $\Sigma_{\symBinRepLet_\gamma=\symBinRepLet}$ can be used to separate
all pairs of non-empty sets $\Sigma_\tau, \Sigma_{\tau'}$,
meaning that this implementation of the separation contributes a factor $\opBigO{\log(\min\{\opSize{\mathcal{A}},|\Sigma|\})}$ to the upper bound.

\paragraph*{Second Proof Step: DFA Constructions $\mathcal{A}_w', \mathcal{A}_w'', \mathcal{A}_w''', \mathcal{A}_w''''$}
We define the four DFA constructions $\mathcal{A}_w', \mathcal{A}_w'', \mathcal{A}_w''', \mathcal{A}_w''''$ in Definitions \ref{def:Aw'}, \ref{def:Aw''}, \ref{def:Aw'''}, and \ref{def:Aw''''} and state their relevant properties in \cref{lem:Aw',lem:Aw'',lem:Aw''',lem:Aw''''}.

All four DFA constructions are based on words $w = \sigma_1\dots\sigma_m \notin L$ with $w \in \opLang{\hat{\mathcal{A}}} \cap \bigcap_{i=1}^\symLinLenVar \opLang{\dot{\mathcal{A}}_i}$.
As outlined above, with \cref{lem:hatA,lem:dotAi}, this implies $\symLinLenVar < m \leq \symLinLenVar+(\symLinLenVar-2)$ and that every subsequence of $w$ of length $\symLinLenVar$ is in $L$.
Further, with \cref{lem:setSigmai} Assertion (ii), this then implies, for every $i \in \{\symLinLenVar,\dots,m\}$, that $\sigma_i \in \Sigma_\tau$ holds for exactly one $\tau \in \{1,\dots,\symLinLenVar-1\}$.
These observations are used for all four DFA constructions.
Additionally, to prove the relevant properties regarding the two more complicated DFA constructions $\mathcal{A}_w''', \mathcal{A}_w''''$, we exploit the properties of the sets $\Sigma_1,\dots,\Sigma_{\symLinLenVar}$ which are formalized in \cref{lem:setSigmai} Assertions (iii) and (iv).

We begin with the DFA construction $\mathcal{A}_w'$, which is relatively simple. Here, we consider words with $|\sigma_{d+1}\dots\sigma_{m}|_{\Sigma_\tau} \leq \symLinLenVar-d$, where $\tau \in \{1,\dots,\symLinLenVar-1\}$ with $\sigma_m \in \Sigma_\tau$. With this, $\mathcal{A}_w'$ can simply advance for every occurrence a letter in $\Sigma_\tau$ and a certain number of letters not in $\Sigma_\tau$ to move from $q_d$ to $q_\symLinLenVar$. For the last occurrence of a letter in $\Sigma_\tau$, which is also the last letter of the given word, $\mathcal{A}_w'$ can move from $q_\symLinLenVar$ to $q_d$, rejecting the word. We formalize this idea in \cref{def:Aw'} and \cref{lem:Aw'}.

\cref{def:Aw'} and \cref{lem:Aw'} are modifications of \cite[Lemma A.2]{spenner2023decomposing}. The changes concern the use of the set $\Sigma_\tau$ instead of the individual letter $\sigma_m$.

\begin{definitionRoman}{\cite[Modification of Lemma A.2]{spenner2023decomposing}} 
	\label{def:Aw'}
	Let $w = \sigma_1\dots\sigma_m \notin L$ such that the following conditions hold:
	\begin{alphaenumerate}
		\item $w \in \opLang{\hat{\mathcal{A}}} \cap \bigcap_{i=1}^\symLinLenVar \opLang{\dot{\mathcal{A}}_i}$. In particular, note that this implies $\symLinLenVar < m \leq \symLinLenVar+(\symLinLenVar-2)$ and that every subsequence of $w$ of length $\symLinLenVar$ is in $L$.
		This then implies that $\sigma_m \in \Sigma_\tau$ holds for exactly one $\tau \in \{1,\dots,\symLinLenVar-1\}$.
	\end{alphaenumerate}
	Let $\tau \in \{1,\dots,\symLinLenVar-1\}$ be the unique value with $\sigma_m \in \Sigma_\tau$.
	\begin{alphaenumerate}
		\setcounter{enumi}{1}
		\item $|\sigma_{d+1}\dots\sigma_{m}|_{\Sigma_\tau} \leq \symLinLenVar-d$.
	\end{alphaenumerate}

	Let $k$ be the minimum value in $\{d+2,\dots,\symLinLenVar+1\}$ so that $|\sigma_k \dots \sigma_{m-1}|_{\Sigma_\tau} = \symLinLenVar-k+1$. 
	Note that $\symLinLenVar-(d+2)+1 = \symLinLenVar-d-1 \geq |\sigma_{d+1}\dots\sigma_{m-1}|_{\Sigma_\tau} \geq |\sigma_{d+2}\dots\sigma_{m-1}|_{\Sigma_\tau}$ 
	and $\symLinLenVar-(\symLinLenVar+1)+1 = 0 \leq |\sigma_{\symLinLenVar+1}\dots\sigma_{m-1}|_{\Sigma_\tau}$.
	Because $\symLinLenVar-k+1$ decreases by one for every increase of $k$ by one,
	and because $|\sigma_k \dots \sigma_{m-1}|_{\Sigma_\tau}$ decreases by one or remains unchanged for every increase of $k$ by one,
	there is a $k \in \{d+2,\dots,\symLinLenVar+1\}$ so that $|\sigma_k \dots \sigma_{m-1}|_{\Sigma_\tau} = \symLinLenVar-k+1$.
	
	We define $\mathcal{A}_w' = (Q_w',\Sigma,q_0,\delta_w',F_w')$ where:
	\begin{align*}
		Q_w' &= \{q_0,\dots,q_\symLinLenVar\}, \\
		F_w' &= Q_w' \setminus \{q_d\}, \\
		\delta_w'(q_j,\sigma) &= \begin{cases}
			\delta(q_j,\sigma) 	&\text{ if $j < d$ and $\delta(q_j,\sigma) \neq q_{\symLinLenVar+1}$} \\
			q_j					&\text{ if $j < d$ and $\delta(q_j,\sigma) = q_{\symLinLenVar+1}$} \\ 
			&\text{ (arbitrary definition possible)} \\
			q_{d+1}				&\text{ if $j=d$} \\
			q_{j+1}				&\text{ if $d < j < k-1$} \\
			q_j					&\text{ if $k-1 \leq j < n$ and $\sigma \in \Sigma_\tau$} \\
			q_d					&\text{ if $j=\symLinLenVar$ and $\sigma \in \Sigma_\tau$} \\
			q_j					&\text{ else, thus if $k-1 \leq j$ and $\sigma \notin \Sigma_\tau$}
		\end{cases}.
	\end{align*}
	\lipicsEnd
\end{definitionRoman}

\begin{lemma}{\cite[Modification of Lemma A.2]{spenner2023decomposing}} 
	\label{lem:Aw'}
	Let $m,w$ be such that the conditions from \cref{def:Aw'} hold. Then the following assertions hold:
	\begin{romanenumerate}
		\item $\mathcal{A}_w' \in \opDecompSet{\mathcal{A}}$.
		\item $w \notin \opLang{\mathcal{A}_w'}$.
	\end{romanenumerate}
	
	Making Assertion (ii) more specific,
	for $w = \sigma_1 \dots \sigma_m$ and $i \in \{1,\dots,\symLinLenVar-1\}$ with $\sigma_m \in \Sigma_\tau$,
	the following holds:
	\begin{align*}
		\delta_w'(q_0,\sigma_1 \dots \sigma_d) &= q_d \\
		\delta_w'(q_0,\sigma_1 \dots \sigma_{d+1}) &= q_{d+1} \\
		\delta_w'(q_0,\sigma_1 \dots \sigma_{k-1}) &= q_{k-1} \\
		\delta_w'(q_0,\sigma_1 \dots \sigma_{r}) &= q_{s} \text{ for each $r \in \{k,\dots,m-1\}$, with $s=k-1+|\sigma_k\dots\sigma_r|_{\Sigma_\tau}$} \\
		\delta_w'(q_0,\sigma_1 \dots \sigma_m) &= q_d. \tag*{\lipicsEnd}
	\end{align*}
\end{lemma}

The subsequent proof is almost identical to the proof of \cite[Lemma A.2]{spenner2023decomposing}, with only slight changes made to incorporate the use of the set $\Sigma_\tau$.

\begin{proof}[Proof of \cref{lem:Aw'}]
	Let $m,w$ be as required. Let $\tau,k$ be as defined in \cref{def:Aw'}.
	
	We begin with Assertion (i).
	We have $\opSize{\mathcal{A}_w'} = \opSize{\mathcal{A}}-1 < \opSize{\mathcal{A}}$. Thus, $\mathcal{A}_w'$ is sufficiently small.
	To prove $L \subseteq \opLang{\mathcal{A}_w'}$, let $w' \notin \opLang{\mathcal{A}_w'}$.
	Since $q_d$ is the only rejecting state of $\mathcal{A}_w'$, we have $\delta_w'(q_0,w') = q_d$. Note that $\mathcal{A}_w'$ simulates the behavior of $\mathcal{A}$ for states $q_0,\dots,q_{d-1}$, advances at most one state at a time for states $q_{d+1},\dots,q_{\symLinLenVar-1}$, and moves from $q_d$ to $q_{d+1}$ for every letter.
	This implies that either $\delta(q_0,w') = q_d$ or $\delta(q_0,w') = q_{\symLinLenVar+1}$ holds. Therefore, we have $w' \notin L$ and thus $L \subseteq \opLang{\mathcal{A}_w'}$. 
	With $\opSize{\mathcal{A}_w'} < \opSize{\mathcal{A}}$ and $L \subseteq \opLang{\mathcal{A}_w'}$, we have $\mathcal{A}_w' \in \alpha(\mathcal{A})$. The proof of Assertion (i) is complete.
	
	We turn to Assertion (ii). We argue that $w \notin \opLang{\mathcal{A}_w'}$.
	Because every subsequence of $w$ of length $\symLinLenVar$ is in $L$, we have $\sigma_1\dots\sigma_\symLinLenVar \in L$.
	Additionally, $q_d$ is left for $q_{d+1}$ for every letter.
	Thus, we have $\delta_w'(q_0,\sigma_1\dots\sigma_{d}) = q_d$ and $\delta_w'(q_0,\sigma_1\dots\sigma_{d+1}) = q_{d+1}$.
	Further, because $\mathcal{A}_w'$ advances exactly one state for every letter for states $q_{d+1},\dots,q_{k-2}$, we have $\delta_w'(q_0,\sigma_1\dots\sigma_{k-1}) = q_{k-1}$.
	For states $q_{k-1},\dots,q_{\symLinLenVar-1}$, the DFA $\mathcal{A}_w'$ advances exactly one state for every letter in $\Sigma_\tau$ and stays put for every other letter. Therefore, we have $\delta_w'(q_0,\sigma_1 \dots \sigma_{r}) = q_{s}$ for each $r \in \{k,\dots,m-1\}$ where $s=k-1+|\sigma_k\dots\sigma_r|_{\Sigma_\tau}$. In particular, note that $\delta_w'(q_0,\sigma_1 \dots \sigma_{m-1}) = q_\symLinLenVar$ because we have $|\sigma_k \dots \sigma_{m-1}|_{\Sigma_\tau} = \symLinLenVar-k+1$ by selection of $k$.
	Because $q_\symLinLenVar$ is left for $q_d$ for the letter $\sigma_m \in \Sigma_\tau$, we have $\delta_w'(q_0,\sigma_1 \dots \sigma_m) = q_d$. 
	
	We have argued that $\delta_w'(q_0,w) = q_d$ and therefore $w \notin \opLang{\mathcal{A}_w'}$. We have used that $\mathcal{A}_w'$ simulates the behavior of $\mathcal{A}$ for states $q_0,\dots,q_{d-1}$ and then advances in such a way that there is just one letter in $\Sigma_\tau$ left to read once state $q_\symLinLenVar$ is reached, namely, the last letter $\sigma_m$ of $w$. On reading this last letter, the rejecting state $q_d$ is reached. The proof of Assertion (ii) is complete.
	
	We have proven Assertions (i) and (ii). The proof is complete.
\end{proof}

Next, we consider words with $|\sigma_{d+1}\dots\sigma_{m}|_{\Sigma_\tau} > \symLinLenVar-d$ and $\sigma_{\symLinLenVar+1} \notin \Sigma_\tau$, where $\tau \in \{1,\dots,\symLinLenVar-1\}$ with $\sigma_m \in \Sigma_\tau$. We outline the DFA construction $\mathcal{A}_w''$. This construction is also fairly simple. Because $|\sigma_{d+1}\dots\sigma_{m}|_{\Sigma_\tau} > \symLinLenVar-d$, the idea of advancing for each occurrence of a letter in $\Sigma_\tau$, which we used for $\mathcal{A}_w'$, is not applicable. But with $\sigma_{\symLinLenVar+1} \notin \Sigma_\tau$, the DFA $\mathcal{A}_w''$ can simply simulate the behavior of $\mathcal{A}$ for states $q_{d},\dots,q_{\symLinLenVar-1}$, thus reaching state $q_\symLinLenVar$ after reading $\sigma_1\dots\sigma_\symLinLenVar$. Then, $\mathcal{A}_w''$ can circle back to an appropriate state so that $q_\symLinLenVar$ is reached a second time after reading $\sigma_1\dots\sigma_{m-1}$. Because $\sigma_{\symLinLenVar+1} \notin \Sigma_\tau$, it can then move from $q_\symLinLenVar$ to $q_d$. We formalize this in \cref{def:Aw''} and \cref{lem:Aw''}.

\cref{def:Aw''} and \cref{lem:Aw''} are modifications of \cite[Lemma A.3]{spenner2023decomposing}. The changes concern the use of the sets $\Sigma_\tau$ and $\Sigma_{\symBinRepLet_\gamma = \symBinRepLet_\gamma^\tau}$ instead of the individual letters $\sigma_{n+1},\sigma_m$.

\begin{definitionRoman}[{\cite[Modification of Lemma A.3]{spenner2023decomposing}}] 
	\label{def:Aw''}
	Let $w = \sigma_1\dots\sigma_m \notin L$ such that the following conditions hold:
	\begin{alphaenumerate}
		\item $w \in \opLang{\hat{\mathcal{A}}} \cap \bigcap_{i=1}^\symLinLenVar \opLang{\dot{\mathcal{A}}_i}$. In particular, note that this implies $\symLinLenVar < m \leq \symLinLenVar+(\symLinLenVar-2)$ and that every subsequence of $w$ of length $\symLinLenVar$ is in $L$.
		This then implies that $\sigma_m \in \Sigma_\tau$ holds for exactly one $\tau \in \{1,\dots,\symLinLenVar-1\}$.
	\end{alphaenumerate}
	Let $\tau \in \{1,\dots,\symLinLenVar-1\}$ be the unique value with $\sigma_m \in \Sigma_\tau$.
	\begin{alphaenumerate}
		\setcounter{enumi}{1}
		\item $|\sigma_{d+1}\dots\sigma_{m}|_{\Sigma_\tau} > \symLinLenVar-d$.
		\item $\sigma_{\symLinLenVar+1} \notin \Sigma_\tau$. Note that this implies $m \geq \symLinLenVar+2$. Thus, we have $\symLinLenVar+2 \leq m \leq \symLinLenVar+(\symLinLenVar-2)$. This further implies $\symLinLenVar \geq 4$.
	\end{alphaenumerate}

	Because every subsequence of $w$ of length $\symLinLenVar$ is in $L$, we have $\sigma_{\symLinLenVar+1} \in \Sigma_{\symLinLenVar-1,\symLinLenVar}$. This implies that $\sigma_{\symLinLenVar+1} \in \Sigma_{\tau'}$ holds for exactly one $\tau' \in \{1,\dots,\symLinLenVar-1\}$. 
	Let $\tau' \in \{1,\dots,\symLinLenVar-1\}$ be the unique value with $\sigma_{\symLinLenVar+1} \in \Sigma_{\tau'}$. With $\sigma_{\symLinLenVar+1} \notin \Sigma_\tau$, we have $\tau' \neq \tau$. Let $\gamma$ be the minimum value in $\{1,\dots,\symBinRepLen\}$ with $\symBinRepLet_\gamma^\tau \neq \symBinRepLet_\gamma^{\tau'}$. Note that this implies $\sigma_{\symLinLenVar+1} \notin \Sigma_{\symBinRepLet_\gamma = \symBinRepLet_\gamma^\tau}$ and $\sigma_m \in \Sigma_{\symBinRepLet_\gamma = \symBinRepLet_\gamma^\tau}$.
	
	We define $\mathcal{A}_w'' = (Q_w'',\Sigma,q_0,\delta_w'',F_w'')$ where:
	\begin{align*}
		Q_w'' &= \{q_0,\dots,q_\symLinLenVar\}, \\
		F_w'' &= Q_w'' \setminus \{q_d\}, \\
		\delta_w''(q_i,\sigma) &= \begin{cases}
			\delta(q_i,\sigma) 		&\text{ if $i < \symLinLenVar$ and $\delta(q_i,\sigma) \neq q_{\symLinLenVar+1}$} \\
			q_i						&\text{ if $i < \symLinLenVar$ and $\delta(q_i,\sigma) = q_{\symLinLenVar+1}$} \\
			&\text{ (arbitrary definition possible)} \\
			q_{\symLinLenVar-[(m-1)-(\symLinLenVar+2)+1]}	&\text{ if $i = \symLinLenVar$ and $\sigma \notin \Sigma_{\symBinRepLet_\gamma = \symBinRepLet_\gamma^\tau}$} \\
			q_d						&\text{ else, thus if $i = \symLinLenVar$ and $\sigma \in \Sigma_{\symBinRepLet_\gamma = \symBinRepLet_\gamma^\tau}$}
		\end{cases}.
	\end{align*}
	\lipicsEnd
\end{definitionRoman}

\begin{lemma}[{\cite[Modification of Lemma A.3]{spenner2023decomposing}}] 
	\label{lem:Aw''}
	Let $m,w$ be such that the conditions from \cref{def:Aw''} hold. Then the following assertions hold:
	\begin{romanenumerate}
		\item $\mathcal{A}_w'' \in \opDecompSet{\mathcal{A}}$.
		\item $w \notin \opLang{\mathcal{A}_w''}$.
	\end{romanenumerate}
	
	Making Assertion (ii) more specific, the following holds:
	\begin{align*}
		\delta_w''(q_0,\sigma_1 \dots \sigma_\symLinLenVar) &= q_\symLinLenVar \\
		\delta_w''(q_0,\sigma_1 \dots \sigma_{\symLinLenVar+1}) &= q_{\symLinLenVar-[(m-1)-(\symLinLenVar+2)+1]}\\
		\delta_w''(q_0,\sigma_1 \dots \sigma_{m'}) &= q_{\symLinLenVar-[(m-1)-(\symLinLenVar+2)+1] + (m'-(\symLinLenVar+1))} \text{ for each $m' \in \{\symLinLenVar+2,\dots,m-1\}$} \\
		\delta_w''(q_0,\sigma_1 \dots \sigma_m) &= q_d. \tag*{\lipicsEnd}
	\end{align*}
\end{lemma}

The subsequent proof is almost identical to the proof of \cite[Lemma A.3]{spenner2023decomposing}, with only slight changes made to incorporate the use of the set $\Sigma_{\symBinRepLet_\gamma = \symBinRepLet_\gamma^\tau}$.

\begin{proof}[Proof of \cref{lem:Aw''}]
	Let $m,w$ be as required. Let $\tau,\gamma$ be as defined in \cref{def:Aw'''}.
	
	We begin by showing that $\mathcal{A}_w''$ is well-defined. That is, we show that $\symLinLenVar-[(m-1)-(\symLinLenVar+2)+1] \in \{0,\dots,\symLinLenVar\}$. Note that $\symLinLenVar-[(m-1)-(\symLinLenVar+2)+1] = 2\symLinLenVar+2-m$. Because $\symLinLenVar+2 \leq m \leq \symLinLenVar+(\symLinLenVar-2)$, we have $\symLinLenVar-[(m-1)-(\symLinLenVar+2)+1] = 2\symLinLenVar+2-m \geq 2\symLinLenVar+2-(\symLinLenVar+(\symLinLenVar-2)) = 4$ and $\symLinLenVar-[(m-1)-(\symLinLenVar+2)+1] = 2\symLinLenVar+2-m \leq 2\symLinLenVar+2-(\symLinLenVar+2) = \symLinLenVar$. Thus, we have $4 \leq \symLinLenVar-[(m-1)-(\symLinLenVar+2)+1] \leq \symLinLenVar$. As remarked in \cref{def:Aw''}, we have $\symLinLenVar \geq 4$. Thus, $\mathcal{A}_w''$ is well-defined.
	
	Next, we turn to Assertion (i). The argumentation here is similar to the proof of \cref{lem:Aw'}. We have $\opSize{\mathcal{A}_w''} = \opSize{\mathcal{A}} - 1 < \opSize{\mathcal{A}}$. Thus, $\mathcal{A}_w''$ is sufficiently small. And for every $w' \in \Sigma^*$, we have $\delta_w''(q_0,w') = q_d$ only if $\delta(q_0,w')=q_d$ or $\delta(q_0,w')=q_{\symLinLenVar+1}$. This implies $L \subseteq \opLang{\mathcal{A}_w''}$. Thus, we have $\mathcal{A}_w'' \in \alpha(\mathcal{A})$. The proof of Assertion (i) is complete.
	
	To conclude, we consider Assertion (ii). We argue that $w \notin \opLang{\mathcal{A}_w''}$.
	The key observation is that, because every subsequence of $w$ of length $\symLinLenVar$ is in $L$, the subsequence $\sigma_1\dots\sigma_\symLinLenVar$ and the subsequence $\sigma_1\dots\sigma_{\symLinLenVar-[(m-1)-(\symLinLenVar+2)+1]}\sigma_{\symLinLenVar+2}\dots\sigma_{m-1}$ are both in $L$.
	Firstly, this implies $\delta_w''(q_0,\sigma_1\dots\sigma_\symLinLenVar) = q_\symLinLenVar$, and then $\delta_w''(q_0,\sigma_1\dots\sigma_{\symLinLenVar+1}) = q_{\symLinLenVar-[(m-1)-(\symLinLenVar+2)+1]}$ with $\sigma_{\symLinLenVar+1} \notin \Sigma_{\symBinRepLet_\gamma = \symBinRepLet_\gamma^\tau}$.
	And secondly, this implies $\delta_w''(q_{\symLinLenVar-[(m-1)-(\symLinLenVar+2)+1]},\sigma_{\symLinLenVar+2}\dots\sigma_{m-1}) = q_\symLinLenVar$, and then $\delta_w''(q_0,w) = q_d$ with $\sigma_m \in \Sigma_{\symBinRepLet_\gamma = \symBinRepLet_\gamma^\tau}$.
	
	We have argued that $\delta_w''(q_0,w) = q_d$ and therefore $w \notin \opLang{\mathcal{A}_w''}$.
	To summarize the approach, we use that every subsequence of $w$ of length $\symLinLenVar$ is in $L$. Together with $\sigma_{\symLinLenVar+1}\notin\Sigma_{\symBinRepLet_\gamma = \symBinRepLet_\gamma^\tau}$ and $\sigma_m \in \Sigma_{\symBinRepLet_\gamma = \symBinRepLet_\gamma^\tau}$, this allows $\mathcal{A}_w''$ to simulate the behavior of $\mathcal{A}$ for states $q_0,\dots,q_{\symLinLenVar-1}$ and to circle back to an appropriate state every time $q_\symLinLenVar$ is reached.
	The proof of Assertion (ii) is complete.
	
	We have proven Assertions (i) and (ii). The proof is complete.
\end{proof}

For the final two DFA constructions, we consider words with $|\sigma_{d+1}\dots\sigma_{m}|_{\Sigma_\tau} > \symLinLenVar-d$ and $\sigma_{\symLinLenVar+1} \in \Sigma_\tau$, where $\tau \in \{1,\dots,\symLinLenVar-1\}$ with $\sigma_m \in \Sigma_\tau$. Here, the two ideas used for $\mathcal{A}_w'$ and $\mathcal{A}_w''$ are not directly applicable. Consequently, the DFA constructions are more complex. We make a further case distinction depending on the number of occurrences of letters in $\Sigma_\tau$ before the occurrence of the last letter not in $\Sigma_\tau$. If the number of such occurrences is sufficiently small, we can adapt the idea of advancing only for occurrences of letters in $\Sigma_\tau$. Else, we can adapt the idea of simulating the behavior of $\mathcal{A}$ for states $q_{d},\dots,q_{\symLinLenVar-1}$ and circling back twice. We formalize the first case in \cref{def:Aw'''} and \cref{lem:Aw'''} and the second case in \cref{def:Aw''''} and \cref{lem:Aw''''}.

\cref{def:Aw'''} and \cref{lem:Aw'''} are modifications of \cite[Lemma A.4]{spenner2023decomposing}. The changes concern the use of the set $\Sigma_\tau$ instead of the individual letter $\sigma_m$.

\begin{definitionRoman}[{\cite[Modification of Lemma A.4]{spenner2023decomposing}}] 
	\label{def:Aw'''}
	Let $w = \sigma_1\dots\sigma_m \notin L$ such that the following conditions hold:
	\begin{alphaenumerate}
		\item $w \in \opLang{\hat{\mathcal{A}}} \cap \bigcap_{i=1}^\symLinLenVar \opLang{\dot{\mathcal{A}}_i}$. In particular, note that this implies $\symLinLenVar < m \leq \symLinLenVar+(\symLinLenVar-2)$ and that every subsequence of $w$ of length $\symLinLenVar$ is in $L$.
		This then implies that $\sigma_m \in \Sigma_\tau$ holds for exactly one $\tau \in \{1,\dots,\symLinLenVar-1\}$.
	\end{alphaenumerate}
	Let $\tau \in \{1,\dots,\symLinLenVar-1\}$ be the unique value with $\sigma_m \in \Sigma_\tau$.
	\begin{alphaenumerate}
		\setcounter{enumi}{1}
		\item $|\sigma_{d+1}\dots\sigma_{m}|_{\Sigma_\tau} > \symLinLenVar-d$.
		\item $\sigma_{\symLinLenVar+1} \in \Sigma_\tau$.
		\item Let $v \in \Sigma_\tau^+$ and $u \in \Sigma^*$ with $u \neq u' \sigma$ for every $u' \in \Sigma^*, \sigma \in \Sigma_\tau$ such that $w = \sigma_1\dots\sigma_d u v$. Let $x = |v|$. Let $b \in \{0,1\}$ with $b = 1$ if $\sigma_{d+1} \notin \Sigma_\tau$ and $b = 0$ otherwise. Then $|u|_{\Sigma_\tau} = |\sigma_{d+1}\dots\sigma_{m-x}|_{\Sigma_\tau} < \symLinLenVar-d-b$ holds.
	\end{alphaenumerate}

	Let $l = |\sigma_{d+1}\dots\sigma_m|_{\Sigma_\tau}$.
	
	We define $\mathcal{A}_w''' = (Q_w''',\Sigma,q_0,\delta_w''',F_w''')$ where:
	\begin{align*}
		Q_w''' &= \{q_0,\dots,q_\symLinLenVar\}, \\
		F_w''' &= Q_w''' \setminus \{q_d\}, \\
		\delta_w'''(q_i,\sigma) &= \begin{cases}
			\delta(q_i,\sigma)	&\text{ if $i < d$ and $\delta(q_i,\sigma) \neq q_{\symLinLenVar+1}$} \\
			q_i					&\text{ if $i < d$ and $\delta(q_i,\sigma) = q_{\symLinLenVar+1}$} \\ 
			&\text{ (arbitrary definition possible)} \\
			q_{d+1}				&\text{ if $i = d$} \\
			q_{i+1}				&\text{ if $d < i < \symLinLenVar$ and $\sigma \in \Sigma_\tau$} \\
			q_i					&\text{ if $d < i < \symLinLenVar$ and $\sigma \notin \Sigma_\tau$} \\
			q_{d-[x-(\symLinLenVar-(d+b+(l-x))+1)]} &\text{ if $i = \symLinLenVar$ and $\sigma \in \Sigma_\tau$} \\
			q_\symLinLenVar		&\text{ else, thus if $i = \symLinLenVar$ and $\sigma \notin \Sigma_\tau$}
		\end{cases}.
	\end{align*}
	\lipicsEnd
\end{definitionRoman}

\begin{lemma}[{\cite[Modification of Lemma A.4]{spenner2023decomposing}}] 
	\label{lem:Aw'''}
	Let $m,w$ be such that the conditions from \cref{def:Aw'''} hold. Then the following assertions hold:
	\begin{romanenumerate}
		\item $\mathcal{A}_w''' \in \opDecompSet{\mathcal{A}}$.
		\item $w \notin \opLang{\mathcal{A}_w'''}$.
	\end{romanenumerate}
	
	Making Assertion (ii) more specific, the following holds:
	\begin{align*}
		\delta_w'''(q_0,\sigma_1 \dots \sigma_d) &= q_d \\
		\delta_w'''(q_0,\sigma_1 \dots \sigma_{d+1}) &= q_{d+1} \\
		\delta_w'''(q_0,\sigma_1 \dots \sigma_{m-x}) &= q_{d+b+(l-x)} \\
		\delta_w'''(q_0,\sigma_1 \dots \sigma_{m'}) &= q_{d+b+(l-x) + (m'-(m-x))} \\
		&\text{\hspace{-20mm} for each} \\
		&\text{\hspace{-20mm} $m' \in \{(m-x)+1, \dots, m - [x-(\symLinLenVar-(d+b+(l-x)))]\}$} \\
		\delta_w'''(q_0,\sigma_1 \dots \sigma_{m - [x-(\symLinLenVar-(d+b+(l-x))+1)]}) &= q_{d-[x-(\symLinLenVar-(d+b+(l-x))+1)]} \\
		\delta_w'''(q_0,\sigma_1 \dots \sigma_m) &= q_d. \tag*{\lipicsEnd}
		%
	\end{align*}
\end{lemma}

The subsequent proof follows the proof of \cite[Lemma A.4]{spenner2023decomposing}, but its later parts rely on insights connected with the set $\Sigma_\tau$ and therefore differ from the earlier proof.

\begin{proof}[Proof of \cref{lem:Aw'''}]
	Let $m,w$ be as required. Let $\tau,u,v,x,b,l$ be as defined in \cref{def:Aw'''}.
	
	Again, we begin by showing that $\mathcal{A}_w'''$ is well-defined. That is, we show that $d-[x-(\symLinLenVar-(d+b+(l-x))+1)] \in \{0,\dots,\symLinLenVar\}$. Note that $d-[x-(\symLinLenVar-(d+b+(l-x))+1)] = \symLinLenVar-l-b+1$.
	
	On the one hand, because every subsequence of $w$ of length $\symLinLenVar$ is in $L$, we have $|w|_{\Sigma_\tau} \leq \symLinLenVar-1$ with \cref{lem:setSigmai} Assertion (iv). This implies $l \leq \symLinLenVar-1$. We further have $b \leq 1$. Therefore, we have $d-[x-(\symLinLenVar-(d+b+(l-x))+1)] = \symLinLenVar-l-b+1 \geq \symLinLenVar-(\symLinLenVar-1)-(1)+1 = 1$.
	On the other hand, we have $l > \symLinLenVar-d$ and $b \geq 0$. Therefore, we have $d-[x-(\symLinLenVar-(d+b+(l-x))+1)] = \symLinLenVar-l-b+1 \leq \symLinLenVar-(\symLinLenVar-d+1)-(0)+1 = d < \symLinLenVar$.
	Taken together, we have $1 \leq d-[x-(\symLinLenVar-(d+b+(l-x))+1)] \leq d < \symLinLenVar$.
	
	Further, note that $\symLinLenVar < \symLinLenVar+(\symLinLenVar-2)$ holds by definition, which implies $2 < \symLinLenVar$.
	And note that, as just argued, we have $\symLinLenVar-d < l \leq \symLinLenVar-1$.
	This implies $\symLinLenVar-1 > \symLinLenVar-d$ and thus $d > 1$.
	
	Thus, we have $1 \leq d-[x-(\symLinLenVar-(d+b+(l-x))+1)] \leq d < \symLinLenVar$ and $1 < d$. The DFA $\mathcal{A}_w'''$ is well-defined.
	
	Next, we turn to Assertion (i).
	Again, we refer to the proof of \cref{lem:Aw'}.
	We have $\opSize{\mathcal{A}_w'''} = \opSize{\mathcal{A}}-1 < \opSize{\mathcal{A}}$. Thus, $\mathcal{A}_w'''$ is sufficiently small.
	And for every $w' \in \Sigma^*$, we have $\delta_w'''(q_0,w') = q_d$ only if $\delta(q_0,w')=q_d$ or $\delta(q_0,w')=q_{\symLinLenVar+1}$. This implies $L \subseteq \opLang{\mathcal{A}_w'''}$.
	Thus, we have $\mathcal{A}_w''' \in \alpha(\mathcal{A})$.
	The proof of Assertion (i) is complete.
	
	To conclude, we consider Assertion (ii).
	We argue that $w \notin \opLang{\mathcal{A}_w'''}$.
	Again, we exploit that every subsequence of $w$ of length $\symLinLenVar$ is in $L$.
	
	Clearly, we have $\delta_w'''(q_0,\sigma_1\dots\sigma_d) = q_d$ and $\delta_w'''(q_0,\sigma_1\dots\sigma_{d+1}) = q_{d+1}$.
	Note that the first occurrence of a letter in $\Sigma_\tau$ in the subword $\sigma_{d+1}\dots\sigma_m$ is read in $q_{d+b}$.
	Note further that, with $l > \symLinLenVar-d$, there are enough occurrences of letters in $\Sigma_\tau$ in the subword $\sigma_{d+1}\dots\sigma_m$ to reach $q_\symLinLenVar$ and afterwards $q_{d-[x-(\symLinLenVar-(d+b+(l-x))+1)]}$.
	Also, we have $l-x = |u|_{\Sigma_\tau} < \symLinLenVar-d-b$ by definition. Therefore, we have $d+b+(l-x) < \symLinLenVar$.
	This implies that $q_\symLinLenVar$ is reached only after $u$ is read completely.
	To be precise, we have $\delta_w'''(q_0,\sigma_1\dots\sigma_du) = q_{d+b+(l-x)}$ with $d+b+(l-x) < \symLinLenVar$.
	After this, there are $|v|_{\Sigma_\tau} = x$ many letters in $\Sigma_\tau$ left to be read. On these, starting from state $q_{d+b+(l-x)}$, the states $q_\symLinLenVar$, then $q_{d-[x-(\symLinLenVar-(d+b+(l-x))+1)]}$, and then $q_d$ have to be reached.
	
	From state $q_{d+b+(l-x)}$, the state $q_\symLinLenVar$ is reached after additionally reading
	$\symLinLenVar-(d+b+(l-x))$ many letters in $\Sigma_\tau$.
	Note here that $x > \symLinLenVar-(d+b+(l-x))$ follows from $l > \symLinLenVar - d$, which holds by definition.
	Note further that $v \in \Sigma_\tau^x$ also holds by definition.
	Let $v = v_1 \sigma v_2$ with $v_1,v_2 \in \Sigma_\tau^*, \sigma \in \Sigma_\tau, |v_1| = \symLinLenVar-(d+b+(l-x)), |v_2| = x - (\symLinLenVar-(d+b+(l-x))+1)$.
	Then we have
	$\delta_w'''(q_0,\sigma_1\dots\sigma_du v_1) = q_\symLinLenVar$ and
	$\delta_w'''(q_0,\sigma_1\dots\sigma_du v_1 \sigma) = q_{d-[x-(\symLinLenVar-(d+b+(l-x))+1)]}$.
	After this, only the suffix $v_2$, consisting of $x - (\symLinLenVar-(d+b+(l-x))+1)$ letters in $\Sigma_\tau$, remains, while the DFA $\mathcal{A}_w'''$ is in state $q_{d-[x-(\symLinLenVar-(d+b+(l-x))+1)]}$.
	
	All we have to show now is that $\delta_w'''(q_{d-[x-(\symLinLenVar-(d+b+(l-x))+1)]},v_2) = q_d$ holds. 
	With $v_2 \in \Sigma_\tau^*,|v_2| = x - (\symLinLenVar-(d+b+(l-x))+1)$, it is sufficient to prove:
	$\forall i \in \{d-[x-(\symLinLenVar-(d+b+(l-x))+1)]+1,\dots,d\}.\Sigma_\tau \subseteq \Sigma_{i-1,i}$.
	And for this, it is sufficient to prove:
	$\tau < d-[x-(\symLinLenVar-(d+b+(l-x))+1)]+1$.	
	
	Note that, by assumption, we have $|\sigma_{d+1}\dots\sigma_m|_{\Sigma_\tau} = l > \symLinLenVar-d$.
	And, as already remarked above, with \cref{lem:setSigmai} Assertion (iv), we have $l \leq \symLinLenVar-1$, meaning in particular $l \in \{1,\dots,\symLinLenVar\}$.
	Thus, we have $|\sigma_{\symLinLenVar-l+1}\dots\sigma_m|_{\Sigma_\tau} \geq |\sigma_{d+1}\dots\sigma_m|_{\Sigma_\tau} = l$ and $l \in \{1,\dots,\symLinLenVar\}$. With \cref{lem:setSigmai} Assertion (iii), this implies $\tau \leq \symLinLenVar - l$. Therefore, it is sufficient to prove: $\symLinLenVar - l + 1 \leq d-[x-(\symLinLenVar-(d+b+(l-x))+1)]+1$.
	
	And for this, simply note that $b \leq 1$ implies $d-[x-(\symLinLenVar-(d+b+(l-x))+1)]+1 = \symLinLenVar-l-b+1+1 \geq \symLinLenVar-l+1$.
	
	We have proven
	$\tau < d-[x-(\symLinLenVar-(d+b+(l-x))+1)]+1$.
	As argued above, this implies $\delta_w'''(q_{d-[x-(\symLinLenVar-(d+b+(l-x))+1)]},v_2) = q_d$.
	In total, we then have $\delta_w'''(q_0,w) = q_d$.
	
	We have argued that $\delta_w'''(q_0,w) = q_d$ and therefore $w \notin \opLang{\mathcal{A}_w'''}$. To summarize the approach, $\mathcal{A}_w'''$ uses states $q_d,\dots,q_\symLinLenVar$ to read so many letters in $\Sigma_\tau$ that only a suffix consisting of letters in $\Sigma_\tau$ is left once state $q_\symLinLenVar$ is reached. The DFA $\mathcal{A}_w'''$ can then circle back to an appropriate state. Here, we again rely on the fact that every subsequence of $w$ of length $\symLinLenVar$ is in $L$, so that, after circling back, the DFA advances exactly one state for every occurrence a letter in $\Sigma_\tau$. The proof of Assertion (ii) is complete.
	
	We have proven Assertion (i) and (ii). The proof is complete.
\end{proof}

\cref{def:Aw''''} and \cref{lem:Aw''''} are modifications of \cite[Lemma A.5]{spenner2023decomposing}. The changes concern the use of the sets $\Sigma_\tau$ and $\Sigma_{\symBinRepLet_\gamma = \symBinRepLet_\gamma^\tau}$ instead of the individual letters $\sigma_{m-x},\sigma_m$.

\begin{definitionRoman}[{\cite[Modification of Lemma A.5]{spenner2023decomposing}}] 
	\label{def:Aw''''}
	Let $w = \sigma_1\dots\sigma_m \notin L$ such that the following conditions hold:
	\begin{alphaenumerate}
		\item $w \in \opLang{\hat{\mathcal{A}}} \cap \bigcap_{i=1}^\symLinLenVar \opLang{\dot{\mathcal{A}}_i}$. In particular, note that this implies $\symLinLenVar < m \leq \symLinLenVar+(\symLinLenVar-2)$ and that every subsequence of $w$ of length $\symLinLenVar$ is in $L$.
		This then implies that $\sigma_m \in \Sigma_\tau$ holds for exactly one $\tau \in \{1,\dots,\symLinLenVar-1\}$.
	\end{alphaenumerate}
	Let $\tau \in \{1,\dots,\symLinLenVar-1\}$ be the unique value with $\sigma_m \in \Sigma_\tau$.
	\begin{alphaenumerate}
		\setcounter{enumi}{1}
		\item $|\sigma_{d+1}\dots\sigma_{m}|_{\Sigma_\tau} > \symLinLenVar-d$.
		\item $\sigma_{\symLinLenVar+1} \in \Sigma_\tau$.
		\item Let $v \in \Sigma_\tau^+$ and $u \in \Sigma^*$ with $u \neq u' \sigma$ for every $u' \in \Sigma^*, \sigma \in \Sigma_\tau$ such that $w = \sigma_1\dots\sigma_d u v$. Let $x = |v|$. Let $b \in \{0,1\}$ with $b = 1$ if $\sigma_{d+1} \notin \Sigma_\tau$ and $b = 0$ otherwise. Then $|u|_{\Sigma_\tau} = |\sigma_{d+1}\dots\sigma_{m-x}|_{\Sigma_\tau} \geq \symLinLenVar-d-b$ holds.
	\end{alphaenumerate}

	As is shown in the proof of \cref{lem:Aw''''}, $|u|_{\Sigma_\tau} \geq \symLinLenVar-d-b$ implies $m-x \geq \symLinLenVar+2$.
	And because every subsequence of $w$ of length $\symLinLenVar$ is in $L$, we then have $\sigma_{m-x} \in \Sigma_{\symLinLenVar-1,\symLinLenVar}$. This implies that $\sigma_{m-x} \in \Sigma_{\tau'}$ holds for exactly one $\tau' \in \{1,\dots,\symLinLenVar-1\}$. 
	Let $\tau' \in \{1,\dots,\symLinLenVar-1\}$ be the unique value with $\sigma_{m-x} \in \Sigma_{\tau'}$. With $\sigma_{m-x} \notin \Sigma_\tau$, we have $\tau' \neq \tau$. Let $\gamma$ be the minimum value in $\{1,\dots,\symBinRepLen\}$ with $\symBinRepLet_\gamma^\tau \neq \symBinRepLet_\gamma^{\tau'}$. Note that this implies $\sigma_{\symLinLenVar+1} \in \Sigma_{\symBinRepLet_\gamma = \symBinRepLet_\gamma^\tau}$ and $\sigma_{m-x} \notin \Sigma_{\symBinRepLet_\gamma = \symBinRepLet_\gamma^\tau}$.
	
	We define $\mathcal{A}_w'''' = (Q_w'''',\Sigma,q_0,\delta_w'''',F_w'''')$ where:
	\begin{align*}
		Q_w'''' &= \{q_0,\dots,q_\symLinLenVar\}, \\
		F_w'''' &= Q_w'''' \setminus \{q_d\}, \\
		\delta_w''''(q_i,\sigma) &= \begin{cases}
			\delta(q_i,\sigma) 			&\text{ if $i < \symLinLenVar$ and $\delta(q_i,\sigma) \neq q_{\symLinLenVar+1}$} \\
			q_i							&\text{ if $i < \symLinLenVar$ and $\delta(q_i,\sigma) = q_{\symLinLenVar+1}$} \\
			&\text{ (arbitrary definition possible)} \\
			q_{\symLinLenVar-[(m-x-1) - (\symLinLenVar+2) + 1]}	&\text{ if $i = \symLinLenVar$ and $\sigma \in \Sigma_{\symBinRepLet_\gamma = \symBinRepLet_\gamma^\tau}$} \\
			q_{d-x}						&\text{ else, thus if $i = \symLinLenVar$ and $\sigma \notin \Sigma_{\symBinRepLet_\gamma = \symBinRepLet_\gamma^\tau}$}
		\end{cases}.
	\end{align*}
	\lipicsEnd
\end{definitionRoman}

\begin{lemma}[{\cite[Modification of Lemma A.5]{spenner2023decomposing}}] 
	\label{lem:Aw''''}
	Let $m,w$ be such that the conditions from \cref{def:Aw''''} hold. Then the following assertions hold:
	\begin{romanenumerate}
		\item $\mathcal{A}_w'''' \in \opDecompSet{\mathcal{A}}$.
		\item $w \notin \opLang{\mathcal{A}_w''''}$.
	\end{romanenumerate}
	
	Making Assertion (ii) more specific, the following holds:
	\begin{align*}
		\delta_w''''(q_0,\sigma_1 \dots \sigma_\symLinLenVar) 		&= q_\symLinLenVar \\
		\delta_w''''(q_0,\sigma_1 \dots \sigma_{\symLinLenVar+1}) 	&= q_{\symLinLenVar-[(m-x-1) - (\symLinLenVar+2) + 1]} \\
		\delta_w''''(q_0,\sigma_1 \dots \sigma_{m'}) 	&= q_{\symLinLenVar-[(m-x-1) - (\symLinLenVar+2) + 1] + (m'-(\symLinLenVar+1))} \\ 
		&\text{\hspace{10mm} for each $m' \in \{\symLinLenVar+2,\dots,m-x-1\}$} \\
		\delta_w''''(q_0,\sigma_1 \dots \sigma_{m-x}) 	&= q_{d-x} \\
		\delta_w''''(q_0,\sigma_1 \dots \sigma_m) 		&= q_d. \tag*{\lipicsEnd}
	\end{align*}
\end{lemma}

The subsequent proof follows the proof of \cite[Lemma A.5]{spenner2023decomposing}, but its later parts rely on insights connected with the set $\Sigma_\tau$ and therefore differ from the earlier proof.

\begin{proof}[Proof of \cref{lem:Aw''''}]
	Let $m,w$ be as required. Let $\tau,x,u,b,\gamma$ be as defined in \cref{def:Aw''''}. Let $l = |\sigma_{d+1}\dots\sigma_m|_{\sigma_m}$.
	
	Again, we begin by showing that $\mathcal{A}_w''''$ is well-defined. That is, we show that $m-x \in \{\symLinLenVar+2,\dots,m\}$ and that $\symLinLenVar-[(m-x-1) - (\symLinLenVar+2) + 1],d-x \in \{0,\dots,\symLinLenVar\}$.
	
	We start by showing that $m-x \in \{\symLinLenVar+2,\dots,m\}$.
	
	Note that, with $w = \sigma_1\dots\sigma_duv,u \in \Sigma^*, v \in \Sigma_\tau^+$, we have $1 \leq x \leq m-d$, which implies $d \leq m-x \leq m-1$.
	To show $m-x \in \{\symLinLenVar+2,\dots,m\}$, we first proof $m-x > d$. Towards a contradiction, assume $m-x = d$.
	
	Then we have $u = \varepsilon$ and therefore $w = \sigma_1\dots\sigma_d v$. This implies $\sigma_{d+1} \in \Sigma_\tau$, meaning $b = 0$. And this then implies $|u|_{\Sigma_\tau} = 0 < 1 = \symLinLenVar-(\symLinLenVar-1) \leq \symLinLenVar-d = \symLinLenVar-d-b$. But $|u|_{\Sigma_\tau} < \symLinLenVar-d-b$ is a contradiction to the condition $|u|_{\Sigma_\tau} \geq \symLinLenVar-d-b$.
	
	Thus, we have shown that $m-x > d$ holds.
	
	Next, we prove $m-x \geq \symLinLenVar+2$. Towards a contradiction, assume $m-x < \symLinLenVar+2$.
	
	Then we have $d < m-x < \symLinLenVar+2$. Since $\sigma_{\symLinLenVar+1} \in \Sigma_\tau$ and $\sigma_{m-x} \notin \Sigma_\tau$ by definition, we have $m-x \neq \symLinLenVar+1$ and therefore $d < m-x < \symLinLenVar+1$. This implies:
	\begin{align*}
		|u|_{\Sigma_\tau}	&= |\sigma_{d+1}\dots\sigma_{m-x}|_{\Sigma_\tau} \\
		&= (1-b) + |\sigma_{d+2}\dots\sigma_{m-x}|_{\Sigma_\tau}\\
		&= (1-b) + |\sigma_{d+2}\dots\sigma_{m-x-1}|_{\Sigma_\tau}\\
		&\leq (1-b) + |\sigma_{d+2}\dots\sigma_{m-x-1}|\\
		&= (1-b) + (m-x-1) - (d+2) + 1\\
		&= (m-x)-b-d-1\\
		&< (m-x)-b-d\\
		&\leq \symLinLenVar-b-d.
	\end{align*}
	Again, $|u|_{\Sigma_\tau} < \symLinLenVar-d-b$ is a contradiction to the condition $|u|_{\Sigma_\tau} \geq \symLinLenVar-d-b$.
	
	Thus, we have shown $m-x \geq \symLinLenVar+2$.
	In total, we have $m-x \in \{\symLinLenVar+2,\dots,m\}$. Thus, we were able to select the value $\gamma$ as done in \cref{def:Aw''''}.
	
	We continue by showing $\symLinLenVar-[(m-x-1) - (\symLinLenVar+2) + 1] \in \{0,\dots,\symLinLenVar\}$. Here, we use $m-x \geq \symLinLenVar+2$, which we have just proven.
	
	With $m-x \geq \symLinLenVar+2$, we have $\symLinLenVar-[(m-x-1) - (\symLinLenVar+2) + 1] = 2\symLinLenVar+2-(m-x) \leq 2\symLinLenVar+2-(\symLinLenVar+2) = \symLinLenVar$. Additionally, since $m \leq \symLinLenVar+(\symLinLenVar-2)$, we have $\symLinLenVar-[(m-x-1) - (\symLinLenVar+2) + 1] = 2\symLinLenVar+2-(m-x) \geq 2\symLinLenVar+2-(\symLinLenVar+(\symLinLenVar-2))+x = x+4$. Taken together, we have $x+4 \leq \symLinLenVar-[(m-x-1) - (\symLinLenVar+2) + 1] \leq \symLinLenVar$.
	
	Note that we have $m-x \geq \symLinLenVar+2$ and $m \leq \symLinLenVar+(\symLinLenVar-2)$. This implies $\symLinLenVar+2+x \leq \symLinLenVar+(\symLinLenVar-2)$ and therefore $x+4 \leq \symLinLenVar$. We have proven $\symLinLenVar-[(m-x-1) - (\symLinLenVar+2) + 1] \in \{0,\dots,\symLinLenVar\}$.
	
	Next, we proof $d-x \in \{0,\dots,\symLinLenVar\}$.
	Note that $l = |\sigma_{d+1}\dots\sigma_m|_{\Sigma_\tau} = |uv|_{\Sigma_\tau} = |u|_{\Sigma_\tau}+|v|_{\Sigma_\tau} = |u|_{\Sigma_\tau}+x$ and therefore $x = l - |u|_{\Sigma_\tau}$.
	Further, as in the proof of \cref{lem:Aw'''}, because every subsequence of $w$ of length $\symLinLenVar$ is in $L$, we have $|w|_{\Sigma_\tau} \leq \symLinLenVar-1$ with \cref{lem:setSigmai} Assertion (iv), which then implies $l \leq \symLinLenVar-1$.
	Lastly, $|u|_{\Sigma_\tau} \geq \symLinLenVar-d-b$ holds by requirement. Taken together, we have:
	\begin{align*}
		x 	&= l - |u|_{\Sigma_\tau}\\
		&\leq  (\symLinLenVar-1) - (\symLinLenVar-d-b)\\
		&= d+b-1\\
		&\leq d+1-1\\
		&= d. 
	\end{align*}
	This implies $d-x \geq d-d = 0$.
	Further, because $d \leq \symLinLenVar-1$ and $x \geq 1$, we have $d-x \leq (\symLinLenVar-1)-1 = \symLinLenVar-2$.
	Taken together, we have $0 \leq d-x \leq \symLinLenVar-2$. Again, note that $\symLinLenVar < m \leq \symLinLenVar+(\symLinLenVar-2)$ implies $2 < \symLinLenVar$. We have proven $d-x \in \{0,\dots,\symLinLenVar\}$.
	
	In total,
	with $m-x \in \{\symLinLenVar+2,\dots,m\}$
	and $\symLinLenVar-[(m-x-1) - (\symLinLenVar+2) + 1],d-x \in \{0,\dots,\symLinLenVar\}$, the DFA $\mathcal{A}_w''''$ is well-defined.
	
	Next, we turn to Assertion (i).
	Yet again, we refer to the proof of \cref{lem:Aw'}.
	We have $\opSize{\mathcal{A}_w''''} = \opSize{\mathcal{A}}-1 < \opSize{\mathcal{A}}$. Thus, $\mathcal{A}_w''''$ is sufficiently small.
	And for every $w' \in \Sigma^*$, we have $\delta_w''''(q_0,w') = q_d$ only if $\delta(q_0,w')=q_d$ or $\delta(q_0,w')=q_{\symLinLenVar+1}$. This implies $L \subseteq \opLang{\mathcal{A}_w''''}$.
	Therefore, we have $\mathcal{A}_w'''' \in \alpha(\mathcal{A})$.
	The proof of Assertion (i) is complete.
	
	To conclude, we consider Assertion (ii). We argue that $w \notin \opLang{\mathcal{A}_w''''}$. As before, we exploit that every subsequence of $w$ of length $\symLinLenVar$ is in $L$.
	
	It is again obvious that we have $\delta_w''''(q_0,\sigma_1\dots\sigma_\symLinLenVar) = q_\symLinLenVar$, and then $\delta_w''''(q_0,\sigma_1\dots\sigma_{\symLinLenVar+1}) = q_{\symLinLenVar-[(m-x-1) - (\symLinLenVar+2) + 1]}$ with $\sigma_{\symLinLenVar+1} \in \Sigma_{\symBinRepLet_\gamma = \symBinRepLet_\gamma^\tau}$.
	
	Now note that $\psi = \sigma_1\dots\sigma_{\symLinLenVar-[(m-x-1) - (\symLinLenVar+2) + 1]}\sigma_{\symLinLenVar+2}\dots\sigma_{m-x-1}$ is a subsequence of $w$ with $|\psi| = \symLinLenVar$. This implies $\psi \in L$ and thus $\delta_w''''(q_{\symLinLenVar-[(m-x-1) - (\symLinLenVar+2) + 1]},\sigma_{\symLinLenVar+2}\dots\sigma_{m-x-1}) = q_\symLinLenVar$. Therefore, we have $\delta_w''''(q_0,\sigma_1\dots\sigma_{m-x-1}) = q_\symLinLenVar$, and then $\delta_w''''(q_0,\sigma_1\dots\sigma_du) = \delta_w''''(q_0,\sigma_1\dots\sigma_{m-x}) = q_{d-x}$ with $\sigma_{m-x} \notin \Sigma_{\symBinRepLet_\gamma = \symBinRepLet_\gamma^\tau}$.
	
	After reading $\sigma_1\dots\sigma_{m-x} = \sigma_1\dots\sigma_du$, only the suffix $v$ is left to be read. We have to show that $\delta_w''''(q_{d-x},v) = q_d$ holds. Note that $v \in \Sigma_\tau^x$.
	Therefore, it is sufficient to prove:
	$\forall i \in \{d-x+1,\dots,d\}.\Sigma_\tau \subseteq \Sigma_{i-1,i}$.
	And for this, it is sufficient to prove:
	$\tau < d-x+1$.
	
	As in the proof of \cref{lem:Aw'''}, we exploit that we have $|\sigma_{\symLinLenVar-l+1}\dots\sigma_m|_{\Sigma_\tau} \geq |\sigma_{d+1}\dots\sigma_m|_{\Sigma_\tau} = l$ and $l \in \{1,\dots,\symLinLenVar\}$. With \cref{lem:setSigmai} Assertion (iii), this implies $\tau \leq \symLinLenVar - l$, meaning $\tau-1 < \symLinLenVar-l$.
	
	Next, we use $\tau-1 < \symLinLenVar-l$ to arrive at $\tau < d-x+1$.
	To do so, we exploit \cref{lem:dotAi} Assertion (iv) and $w \in \opLang{\dot{\mathcal{A}}_\tau}$.
	
	Let $t$ be the minimum value in $\{d+1,\dots,m\}$ with $\sigma_t \in \Sigma_\tau$.
	Note that $\sigma_t \in \Sigma_\tau$ implies $\sigma_t \notin \Sigma_{\tau-1,\tau}$.
	Also note that $l > \symLinLenVar-d$ and $\symLinLenVar-l > \tau-1$ imply $d > \symLinLenVar-l > \tau-1$, meaning in particular $t \geq d+1 > \tau$.
	
	With $w \in \opLang{\dot{\mathcal{A}}_\tau}$ and \cref{lem:dotAi} Assertion (iv), we then have $m-t < \symLinLenVar-\tau$, meaning in particular $|\sigma_t\dots\sigma_m| = m-t+1 \leq \symLinLenVar-\tau$.
	This implies:
	\begin{align*}
		l	&= |\sigma_{d+1}\dots\sigma_m|_{\Sigma_\tau}\\
		&= |\sigma_{t}\dots\sigma_m|_{\Sigma_\tau}\\
		&= |\sigma_{t}\dots\sigma_{m-x-1}\sigma_{m-x}\sigma_{m-x+1}\dots\sigma_m|_{\Sigma_\tau}\\
		&= |\sigma_{t}\dots\sigma_{m-x-1}\sigma_{m-x+1}\dots\sigma_m|_{\Sigma_\tau}\\
		&\leq |\sigma_{t}\dots\sigma_{m-x-1}\sigma_{m-x+1}\dots\sigma_m|\\
		&= |\sigma_t \dots \sigma_m|-1\\
		&\leq (\symLinLenVar-\tau)-1.
	\end{align*}
	With $x = l - |u|_{\Sigma_\tau}$ and $l \leq \symLinLenVar-\tau-1$ and $|u|_{\Sigma_\tau} \geq \symLinLenVar-d-b$, we get:
	\begin{align*}
		x	&= l - |u|_{\Sigma_\tau}\\
		&\leq (\symLinLenVar-\tau-1) - (\symLinLenVar-d-b)\\
		&= d+b-\tau-1\\
		&\leq d+1-\tau-1\\
		&= d-\tau.
	\end{align*}
	Thus, we have $1 \leq x \leq d-\tau$. Note that, with $\tau-1 < \symLinLenVar-l < d$, we have $\tau \leq d-1$ and therefore indeed $1 \leq d-\tau$.
	
	In conclusion, we have $x \leq d-\tau$ and therefore $\tau \leq d-x < d-x+1$. As argued above, this implies $\delta_w''''(q_{d-x},v) = q_d$. In total, we then have $\delta_w''''(q_0,w) = q_d$. 
	
	We have argued that $\delta_w''''(q_0,w) = q_d$ and therefore $w \notin \opLang{\mathcal{A}_w''''}$.
	To summarize the approach, $\mathcal{A}_w''''$ simulates the behavior of $\mathcal{A}$ for states $q_0,\dots,q_{\symLinLenVar-1}$ and circles back to appropriate states, similar to $\mathcal{A}_w''$.
	However, because $\sigma_{\symLinLenVar+1} \in \Sigma_\tau$, the construction is more complicated, and we need to argue more carefully why $\mathcal{A}_w''''$ indeed advances one state for each letter during its entire run on $w$.
	The proof of Assertion (ii) is complete.
	
	We have proven Assertions (i) and (ii). The proof is complete.
\end{proof}

\paragraph*{Conclusion}
With the simpler DFA constructions $\mathcal{A}_w'$ and $\mathcal{A}_w''$ and the more complicated DFA constructions $\mathcal{A}_w'''$ and $\mathcal{A}_w''''$, we have the four DFA constructions of the second proof step. Note that every $w \notin L$ with $w \in \opLang{\hat{\mathcal{A}}} \cap \bigcap_{i=1}^\symLinLenVar \opLang{\dot{\mathcal{A}}_i}$ meets the conditions of one of the four DFA constructions, which are outlined in Definitions \ref{def:Aw'}, \ref{def:Aw''}, \ref{def:Aw'''}, and \ref{def:Aw''''}. Thus, such a word $w$ is rejected by a DFA that follows one of the four constructions. This is already the idea we use to prove the compositionality of $\mathcal{A}$, formalized in the following lemma:

\begin{lemma} 
	\label{lem:fl_characterization_non-sigmaN+non-safety}
	Consider Definitions \ref{def:Aw'}, \ref{def:Aw''}, \ref{def:Aw'''}, and \ref{def:Aw''''}. Let $X',X'',X''',X''''$ be the sets of words for which the conditions of the respective definition hold. Then the following holds:
	\begin{align*}
		L 	&= \opLang{\hat{\mathcal{A}}} \cap \bigcap_{i=1}^\symLinLenVar \opLang{\dot{\mathcal{A}}_i} \\
			&\cap \bigcap_{w \in X'} \opLang{\mathcal{A}_w'} \cap \bigcap_{w \in X''} \opLang{\mathcal{A}_w''} \cap \bigcap_{w \in X'''} \opLang{\mathcal{A}_w'''} \cap \bigcap_{w \in X'''''} \opLang{\mathcal{A}_w''''}.
	\end{align*}
	Thus, $\mathcal{A}$ is composite. \lipicsEnd
\end{lemma}

\begin{proof}[Proof of \cref{lem:fl_characterization_non-sigmaN+non-safety}]
	Let $X',X'',X''',X''''$ be as required. We denote the language created by the intersections on the right hand side by $L_\cap$. With \cref{lem:hatA,lem:dotAi,lem:Aw',lem:Aw'',lem:Aw''',lem:Aw''''}, all DFAs used to create $L_\cap$ are in $\opDecompSet{\mathcal{A}}$. Therefore, they are sufficiently small and $L \subseteq L_\cap$ holds. We only have to prove $L_\cap \subseteq L$.
	
	To prove $L_\cap \subseteq L$, let $w \notin L$. We show $w \notin L_\cap$. If $w \notin \opLang{\hat{\mathcal{A}}} \cap \bigcap_{i=1}^\symLinLenVar \opLang{\dot{\mathcal{A}}_i}$, this holds trivially. Therefore, we assume $w \in \opLang{\hat{\mathcal{A}}} \cap \bigcap_{i=1}^\symLinLenVar \opLang{\dot{\mathcal{A}}_i}$. Then we clearly have $w \in X' \cup X'' \cup X''' \cup X''''$. With \cref{lem:Aw',lem:Aw'',lem:Aw''',lem:Aw''''}, this implies $w \notin \bigcap_{w \in X'} \opLang{\mathcal{A}_w'} \cap \bigcap_{w \in X''} \opLang{\mathcal{A}_w''} \cap \bigcap_{w \in X'''} \opLang{\mathcal{A}_w'''} \cap \bigcap_{w \in X'''''} \opLang{\mathcal{A}_w''''}$ and therefore $w \notin L_\cap$. Thus, we have $L_\cap \subseteq L$.
	
	We have proven $L_\cap \subseteq L$. We already argued that $L \subseteq L_\cap$ holds. Additionally, we argued that the DFAs used to create $L_\cap$ are sufficiently small. Thus, we have proven the compositionality of $\mathcal{A}$. The proof is complete.
\end{proof}

Together, \cref{lem:fl_characterization_non-sigmaN+non-safety} and a closer inspection of Definitions \ref{def:Aw'}, \ref{def:Aw''}, \ref{def:Aw'''}, and \ref{def:Aw''''} imply \cref{cla:widthFiniteLanguagesUpper} (\ref{claAss:widthFiniteLanguagesUpperNonSigmaNNonsafety}).

\begin{proof}[Proof of \cref{cla:widthFiniteLanguagesUpper} (\ref{claAss:widthFiniteLanguagesUpperNonSigmaNNonsafety})]
	\cref{lem:fl_characterization_non-sigmaN+non-safety} specifies a decomposition of the non-trivial minimal linear non-safety \symADFA{} $\mathcal{A}$ for which $\sigma^\symLinLenVar \notin L$ holds for all $\sigma \in \Sigma$. The decomposition uses DFA constructions $\mathcal{A}_w',\mathcal{A}_w'',\mathcal{A}_w''',\mathcal{A}_w''''$. These DFA constructions are based on words $w \in \Sigma^*$ with $\symLinLenVar < |w| \leq \symLinLenVar+(\symLinLenVar-2)$. Therefore, the width of this decomposition appears to be exponential.
	
	However, an inspection of the DFA constructions $\mathcal{A}_w',\mathcal{A}_w'',\mathcal{A}_w''',\mathcal{A}_w''''$, which are provided in Definitions \ref{def:Aw'}, \ref{def:Aw''}, \ref{def:Aw'''}, and \ref{def:Aw''''}, reveals that there are only polynomially many different DFAs based on these DFA constructions. The definitions of these DFA constructions over words are only made to facilitate the proofs. 
	
	To be more precise, we can observe the following:
	\begin{itemize}
		\item There are at most
		$\opSize{\mathcal{A}} \min\{\opSize{\mathcal{A}},|\Sigma|\}$
		different DFAs based on the DFA construction
		$\mathcal{A}_w'$:
		The DFAs based on this construction only differ in the value
		$k \in \{d+1,\dots,\symLinLenVar+1\}$,
		and the value
		$\tau \in \{1,\dots,\symLinLenVar-1\}$ with $\Sigma_\tau \neq \emptyset$.
		\item There are at most
		$2 \opSize{\mathcal{A}} \log(\min\{\opSize{\mathcal{A}},|\Sigma|\})$
		different DFAs based on the DFA construction
		$\mathcal{A}_w''$:
		The DFAs based on this construction only differ in the value
		$\symLinLenVar-[(m-1)-(\symLinLenVar+2)+1] \in \{0,\dots,\symLinLenVar\}$,
		and the value
		$\gamma \in \{1,\dots,\symBinRepLen\}$,
		and the value
		$\symBinRepLet_\gamma^\tau \in \{0,1\}$.
		\item There are at most
		$\opSize{\mathcal{A}} \min\{\opSize{\mathcal{A}},|\Sigma|\}$
		different DFAs based on the DFA construction
		$\mathcal{A}_w'''$:
		The DFAs based on this construction only differ in the value
		$d-[x-(\symLinLenVar-(d+b+(l-x))+1)] \in \{0,\dots,\symLinLenVar\}$,
		and the value
		$\tau \in \{1,\dots,\symLinLenVar-1\}$ with $\Sigma_\tau \neq \emptyset$.
		\item There are at most
		$2 \opSize{\mathcal{A}}^2 \log(\min\{\opSize{\mathcal{A}},|\Sigma|\})$
		different DFAs based on the DFA construction
		$\mathcal{A}_w''''$:
		The DFAs based on this construction only differ in the value
		$\symLinLenVar-[(m-x-1) - (\symLinLenVar+2) + 1] \in \{0,\dots,\symLinLenVar\}$,
		and the value
		$d-x \in \{0,\dots,\symLinLenVar\}$,
		and the value
		$\gamma \in \{1,\dots,\symBinRepLen\}$,
		and the value
		$\symBinRepLet_\gamma^\tau \in \{0,1\}$.
	\end{itemize}

	In addition to the DFA constructions $\mathcal{A}_w',\mathcal{A}_w'',\mathcal{A}_w''',\mathcal{A}_w''''$, only the DFA construction $\dot{\mathcal{A}}_i$, based on which there are at most $\opSize{\mathcal{A}}$ different DFAs, and the DFA $\hat{\mathcal{A}}$ are used in the decomposition provided in \cref{lem:fl_characterization_non-sigmaN+non-safety}.
	
	In total, $\mathcal{A}$ is composite with
	$\opWidth{\mathcal{A}} \leq
	2 \opSize{\mathcal{A}}^2 \log(\min\{\opSize{\mathcal{A}},|\Sigma|\}) +
	2 \opSize{\mathcal{A}} \min\{\opSize{\mathcal{A}},|\Sigma|\} +
	2 \opSize{\mathcal{A}} \log(\min\{\opSize{\mathcal{A}},|\Sigma|\}) +
	\opSize{\mathcal{A}} +
	1$.
	
	This proves that the upper bound, stated in
	\cref{cla:widthFiniteLanguagesUpper} (\ref{claAss:widthFiniteLanguagesUpperNonSigmaNNonsafety}),
	for the width of
	non-trivial minimal linear non-safety \symADFA{}s which reject $\sigma^\symLinLenVar$ for all $\sigma \in \Sigma$,
	holds.
\end{proof}

\subsubsection{Towards Claim \ref{cla:widthFiniteLanguagesUpper} (\ref{claAss:widthFiniteLanguagesUpperNonSigmaNCEP}) -- Linear \symADFA{}s with the \symCEPShort}
\label{subsec:widthFiniteLanguagesUpperNonSigmaNCEPProofs}
To conclude the proof of \cref{cla:widthFiniteLanguagesUpper}, we now prove \cref{cla:widthFiniteLanguagesUpper} (\ref{claAss:widthFiniteLanguagesUpperNonSigmaNCEP}).
That is, we prove that, if the non-trivial minimal \symADFA{} $\mathcal{A}$ accepts no word $\sigma^\symLinLenVar$ and has the \symCEPLong{} (\symCEPShort), then $\mathcal{A}$ is composite with
$\opWidth{\mathcal{A}} \leq \opSize{\mathcal{A}} + \min\{\opSize{\mathcal{A}},|\Sigma|\} + 1$.
Here, the \symCEPShort{} is a property for \symADFA{}s similar to the \symPPShort{} for $\symADFAp$s. We will introduce the \symCEPShort{} further below.

\paragraph*{Introduction}
The compositionality of non-trivial minimal \symADFA{}s rejecting all words $\sigma^\symLinLenVar$ and possessing the \symCEPShort{} was proven in \cite[Claim 3.2 (d)]{spenner2023decomposing}.
However, similar to the proof of \cite[Claim 3.2 (c)]{spenner2023decomposing}, the proof of \cite[Claim 3.2 (d)]{spenner2023decomposing} employs the DFA construction $\mathcal{A}_{\underline{i}}$, which contributes exponentially many DFAs to the decomposition.
Additionally, the DFA construction $\mathcal{A}_{i,l}$ contributes quadratically many DFAs to the decomposition.

\begin{figure}[t] 
	\centering
	\begin{tikzpicture}[node distance=1.875cm]
		\tiny
		\node[state, initial, accepting] 					(q0) 			{$q_0$};
		\node[state, right of=q0, accepting]				(q1)			{$q_1$};
		\node[state, right of=q1, draw=none]				(empty-node1) 	{};
		\node[state, right of=empty-node1, accepting] 		(qj'-2) 		{$q_{j_\sigma'-2}$};
		\node[state, right of=qj'-2, accepting] 			(qj'-1) 		{$q_{j_\sigma'-1}$};
		\node[state, right of=qj'-1, accepting] 			(qj') 			{$q_{j_\sigma'}$};
		\node[state, right of=qj', draw=none]				(empty-node2) 	{};
		\node[state, right of=empty-node2, accepting] 		(qj-2)			{$q_{j-2}$};
		\node[state, below of=qj'-1, accepting] 			(qj)			{$q_j$};
		\node[state, right of=qj, accepting] 				(qj+1)			{$q_{j+1}$};
		\node[state, right of=qj+1, draw=none]				(empty-node3) 	{};
		\node[state, right of=empty-node3, accepting] 		(qn-1)			{$q_{\symLinLenVar-1}$};
		\node[state, below of=qj, accepting] 				(qn)			{$q_{\symLinLenVar}$};
		\node[state, below of=q0, draw=none]				(empty-node4) 	{};
		\node[state, below of=empty-node4] 					(qn+1)			{$q_{\symLinLenVar+1}$};
		
		\draw	(q0)	edge[above]							node{$\Sigma_{0,1}$}								(q1);
		\draw	(q0)	edge[above, bend left=30]			node{$\Sigma_{0,j_\sigma'-2}$}						(qj'-2);
		\draw	(q0)	edge[above, bend left=45]			node{$\Sigma_{0,j_\sigma'-1},\Sigma_{0,j-1}$}		(qj'-1);
		\draw	(q0)	edge[above, bend left=60]			node{$\Sigma_{0,j_\sigma'}$}						(qj');
		\draw	(q0)	edge[above, bend left=75]			node{$\Sigma_{0,j-2}$}								(qj-2);
		\draw	(q0)	edge[below, bend right=15]			node{$\Sigma_{0,j}$}								(qj);
		\draw	(q0)	edge[below]							node{$\Sigma_{0,j+1}$}								(qj+1);
		\draw	(q0)	edge[above]							node{$\Sigma_{0,\symLinLenVar-1}$}								(qn-1);
		\draw	(q0)	edge[below, bend right=15]			node{$\Sigma_{0,\symLinLenVar}$}								(qn);
		\draw	(q0)	edge[right]							node{$\Sigma_{0,\symLinLenVar+1}$}								(qn+1);
		
		\draw	(q1)	edge[dashed]						node{}												(qj'-2);
		
		\draw	(qj'-2)	edge[]								node{}												(qj'-1);
		
		\draw	(qj'-1)	edge[above]							node{$\opComplement{\Sigma_\sigma'}$}				(qj');
		\draw	(qj'-1)	edge[right, pos=0.25]				node{$\Sigma_\sigma'$}								(qj);
		
		\draw	(qj')	edge[above, dashed]					node{$\Sigma$}										(qj-2);
		
		\draw	(qj-2)	edge[above, bend right=45]			node{$\Sigma$}										(qj'-1);
		
		\draw	(qj)	edge[below]							node{$\Sigma$}										(qj+1);
		
		\draw	(qj+1)	edge[below, dashed]					node{$\Sigma$}										(qn-1);
		
		\draw	(qn-1)	edge[below]							node{$\Sigma$}										(qn);
		
		\draw	(qn)	edge[above]							node{$\Sigma$}										(qn+1);
		
		\draw	(qn+1)	edge[loop below]					node{$\Sigma$}										(qn+1);
	\end{tikzpicture}
	\caption{DFA $\ddot{\mathcal{A}}_\sigma$ for $\sigma \in \Sigma$. The out-$q_0$-transitions are given. For $i \in \{1,\dots,j_\sigma'-2\}$, the out-$q_i$-transitions are omitted to improve readability.}
	\label{fig:fl_Asigma}
\end{figure}
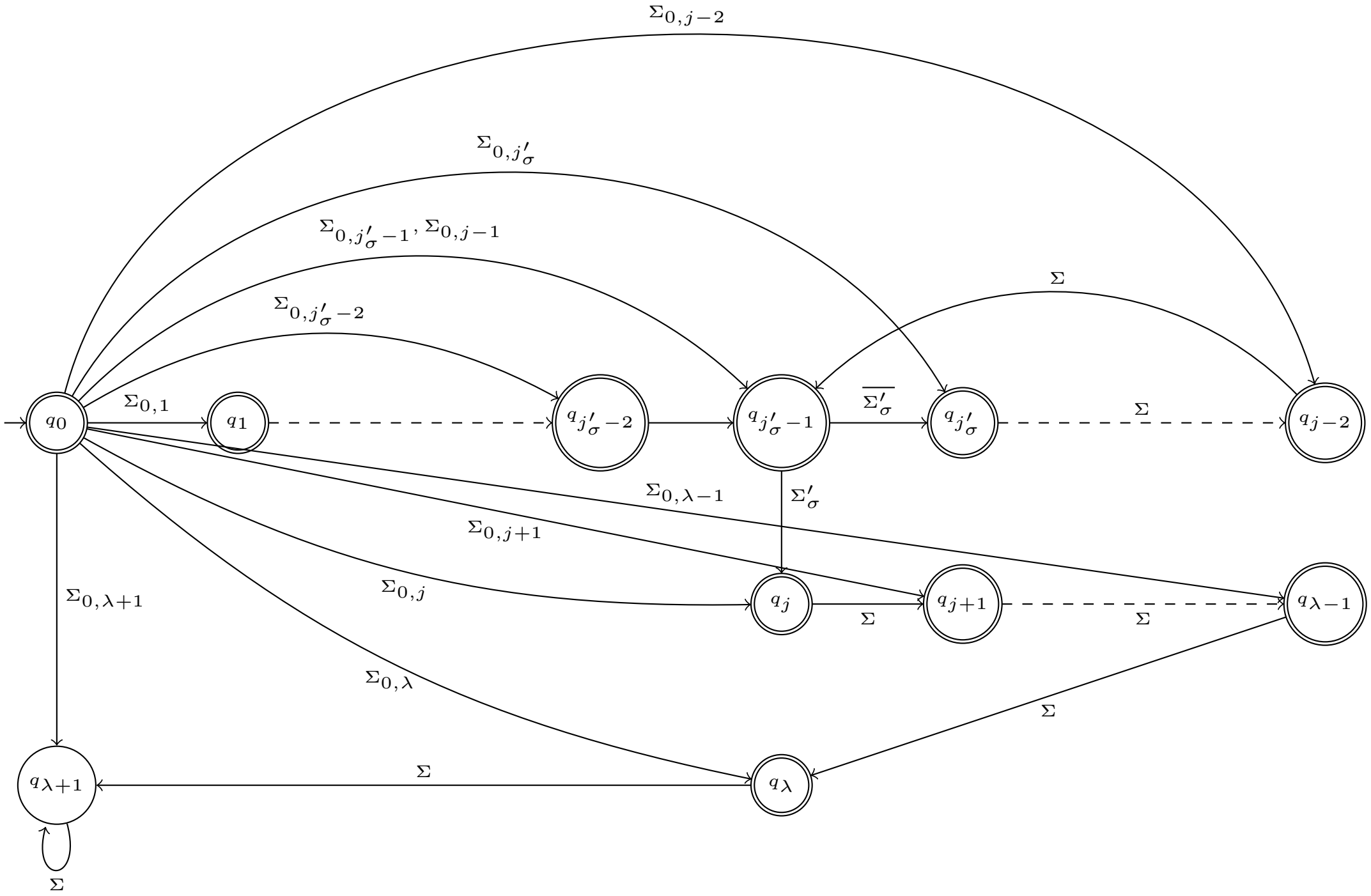

By using the DFA construction $\dot{\mathcal{A}}_i$, introduced above in \cref{subsec:widthFiniteLanguagesUpperNonSigmaNNonsafetyProofs}, we avoid the usage of $\mathcal{A}_{\underline{i}}$ and thereby of exponentially many DFAs.
Further, we introduce a new characterization of the \symCEPShort{} (\cref{lem:CEP}), which allows us to replace the DFA construction $\mathcal{A}_{i,l}$ with the newly introduced DFA construction $\ddot{\mathcal{A}}_\sigma$ (\cref{def:Asigma}, \cref{fig:fl_Asigma}, and \cref{lem:Asigma}), thereby achieving a linear upper bound for the width.

Thus, our main contributions are, again, the use of the DFA construction $\dot{\mathcal{A}}_i$, and the new characterization of the \symCEPShort, based on which we introduce the new DFA construction $\ddot{\mathcal{A}}_\sigma$ with which we achieve the linear upper bound.

Additionally, we start by discussing the connection between the \symCEPShort{} for \symADFA{}s and the \symPPShort{} for $\symADFAp$s. It turns out that the \symCEPShort{} is essentially equivalent to the \symPPShort{} (\cref{lem:comparisonCEPAndPP}).

\paragraph*{The \symCEPShort{} and its Connection to the \symPPShort}
Before we come to the actual proof of \cref{cla:widthFiniteLanguagesUpper} (\ref{claAss:widthFiniteLanguagesUpperNonSigmaNCEP}), we introduce the \symCEPShort{} as it was defined in \cite[Section 2]{spenner2023decomposing} and discuss its connection to the \symPPShort.

Let $\Pi$ be an alphabet.
Consider a word $w = \sigma_1 \dots \sigma_n \in \Pi^n$.
Recall that, as defined in \cref{sec:preliminaries}, a word $wv$ with $v \in \Pi^+$ is an \highlightDef{extension} of $w$.
Now we define that, for $i, j \in \{1,\dots,n\}, i < j$, the word $\opPump{w}{i,j;0} = \sigma_1\dots\sigma_{i-1}\sigma_{j}\dots\sigma_n$ is a \highlightDef{compression} of $w$. That is, a compression of $w$ is a down-pumping of $w$ which does not delete the last letter $\sigma_n$.

Following \cite[Section 2]{spenner2023decomposing}, we define:

\begin{definitionRoman}[{\cite[Section 2]{spenner2023decomposing}}] 
	\label{def:cEP}
	Consider a non-trivial minimal linear \symADFA{} $\mathcal{B} = (S,\Pi,s_I,\eta,G)$.
	Let $\xi = \opLinLen{\mathcal{B}}$.
	We say that $\mathcal{B}$ has the \highlightDef{\symCEPLong} (\highlightDef{\symCEPShort}) if,
	for every $w \in \opLang{\mathcal{B}}$ of length $\xi$,
	there exists a compression $w'$ of $w$ such that every extension of $w'$ is rejected by $\mathcal{B}$. \lipicsEnd
\end{definitionRoman}

Translating this definition into the $\opPump{w}{i,j;l}$-notation from \cref{sec:preliminaries}, we get:
$\mathcal{B}$ over alphabet $\Pi$ has the \symCEPShort{} if,
for every $w = \sigma_1 \dots \sigma_\xi \in \opLang{\mathcal{B}}$ of length $\xi$,
there are $i,j \in \{1, \dots, \xi\}$ with $i<j$ so that $\opPump{w}{i,j;0} v \notin \opLang{\mathcal{B}}$ holds for every $v \in \Pi^+$.

The \symCEPShort{} looks similar to the \symPPShort, which was first introduced in \cite[Definition 3.7 and Lemma 3.8]{spenner2026deciding} and which we defined in \cref{def:pP,lem:pP}. However, there appear to be some differences between the two properties:
\begin{enumerate}
	\item
	The \symCEPShort{}
	considers the longest accepted words,
	while the \symPPShort{} considers the max-visiting words,
	that is, extensions by one letter of the longest accepted words.
	\item
	Connected to the first point, the \symCEPShort{} considers only the indices $i,j \in \{1, \dots, \xi\}$ with $i<j$ for the pumping of $w$, meaning that the last letter of the accepted word is not included in the pumping. And for this pumping, the \symCEPShort{} then considers all extensions.
	The \symPPShort{} considers the indices $i,j \in \{1, \dots, \xi+1\}$ with $i<j$, meaning that the last letter of the accepted word is included in the pumping and only the additional letter extending the accepted word is not.
	\item
	The \symCEPShort{} only considers down-pumpings, while the \symPPShort{} considers all pumpings.
\end{enumerate}

We will now argue that these seeming differences between the two properties are not meaningful. Indeed, with \cref{lem:comparisonCEPAndPP}, we prove that the \symCEPShort{} is equivalent to what is essentially the \symPPShort{} for non-trivial minimal linear \symADFA{}s (instead of minimal linear safety $\symADFAp$s).

Towards \cref{lem:comparisonCEPAndPP}, we extend \cref{def:difficultWords}, the definition of the set of max-visiting words, to non-trivial minimal linear \symADFA{}s: For a non-trivial minimal linear \symADFA{} $\mathcal{B}$ over an alphabet $\Pi$ with $\xi = \opLinLen{\mathcal{B}}$, let $\opDiffWords{\mathcal{B}} = \{v \sigma \mid v \in \Pi^\xi \wedge \sigma \in \Pi \wedge v \in \opLang{\mathcal{B}}\}$.
Note here that, contrary to \cref{def:difficultWords}, we do not need to demand $v \sigma \notin \opLang{\mathcal{B}}$ because the \symADFA{} $\mathcal{B}$ has only a rejecting sink and no accepting sink.
Therefore, every such extension $v \sigma$ of a word $v \in \opLang{\mathcal{B}}$ of length $\xi$ is necessarily rejected by $\mathcal{B}$, as it enters its rejecting sink on reading the last letter.

With this definition in hand, we introduce the alternative formulation of the \symCEPShort:

\begin{lemma} 
	\label{lem:comparisonCEPAndPP}
	Let $\mathcal{B} = (S,\Pi,s_I,\eta,G)$ be a non-trivial minimal linear \symADFA.
	Let $s_-$ denote the rejecting sink of $\mathcal{B}$.
	Then $\mathcal{B}$ has the \symCEPShort{} if and only if,
	for every $w \in \opDiffWords{\mathcal{B}}$,
	there are $x,y,z \in \Pi^*$ with $w = xyz$ and $|y|,|z|>0$ so that $\eta(s_I, xy^lz) = s_-$ holds for every $l \in \symNatNum$. \lipicsEnd
\end{lemma}

Again, translating this into the $\opPump{w}{i,j;l}$-notation, we get:
$\mathcal{B}$ has the \symCEPShort{} if and only if, for every $w \in \opDiffWords{\mathcal{B}}$, there are $i,j \in \{1,\dots,\xi+1\}$ with $i<j$ so that $\eta(s_I,\opPump{w}{i,j;l}) = s_-$ holds for every $l \in \symNatNum$.

\begin{proof}[Proof of \cref{lem:comparisonCEPAndPP}]
	Let $\mathcal{B} = (S,\Pi,s_I,\eta,G)$ be a non-trivial minimal linear \symADFA.
	Let $\xi = \opLinLen{\mathcal{B}}$.
	Let $s_-$ denote the rejecting sink of $\mathcal{B}$.
	
	We prove that \cref{lem:comparisonCEPAndPP} offers an alternative formulation of the \symCEPShort. To do so, we prove that the condition from \cref{def:cEP} holding for $\mathcal{B}$ (that is, $\mathcal{B}$ having the \symCEPShort) is equivalent to the condition from \cref{lem:comparisonCEPAndPP} holding for $\mathcal{B}$. We prove the two directions of the equivalence separately.

	To simplify the proof, we use the $\opPump{w}{i,j;l}$-notation for the conditions from \cref{def:cEP,lem:comparisonCEPAndPP}.
	
	We begin with the first direction of the equivalence.
	We assume that the condition from \cref{def:cEP} holds for $\mathcal{B}$.
	That is, we assume that,
	for every $w = \sigma_1 \dots \sigma_\xi \in \opLang{\mathcal{B}}$ of length $\xi$,
	there are $i,j \in \{1, \dots, \xi\}$ with $i<j$ so that $\opPump{w}{i,j;0} v \notin \opLang{\mathcal{B}}$ for every $v \in \Pi^+$.
	We prove that this implies that the condition from \cref{lem:comparisonCEPAndPP} holds for $\mathcal{B}$,
	meaning it implies that,
	for every $w \in \opDiffWords{\mathcal{B}}$,
	there are $i,j \in \{1,\dots,\xi+1\}$ with $i<j$ so that $\eta(s_I,\opPump{w}{i,j;l}) = s_-$ holds for every $l \in \symNatNum$.
	
	Let $w = \sigma_1 \dots \sigma_{\xi+1} \in \opDiffWords{\mathcal{B}}$. Let $u = \sigma_1 \dots \sigma_\xi$. By definition of $\opDiffWords{\mathcal{B}}$, we have $u \in \opLang{\mathcal{B}}$. And because the condition from \cref{def:cEP} holds, there are $i,j \in \{1,\dots,\xi\}, i<j$ so that $\opPump{u}{i,j;0}v \notin \opLang{\mathcal{B}}$ holds for every $v \in \Pi^+$. Clearly, because $\mathcal{B}$ is minimal, this means $\eta(s_I,\opPump{u}{i,j;0}v) = s_-$ for every $v \in \Pi^+$. And in particular, this implies $\eta(s_I,\opPump{u}{i,j;0}\sigma_{\xi+1}) = s_-$. With $\opPump{u}{i,j;0}\sigma_{\xi+1} = \opPump{w}{i,j;0}$ and $i,j, \in \{1,\dots,\xi\} \subseteq \{1,\dots,\xi+1\}, i<j$, we have found fitting $i,j$ with $\eta(s_I,\opPump{w}{i,j;0}) = s_-$.
	And clearly, because $|\opPump{w}{i,j;l}| \geq \xi+1 > \xi$ for every $l \in \symNatNumGeq{1}$, we have $\eta(s_I,\opPump{w}{i,j;l}) = s_-$ for every $l \in \symNatNumGeq{1}$.
	Thus, we have found fitting $i,j$ with $\eta(s_I,\opPump{w}{i,j;l}) = s_-$ for every $l \in \symNatNum$.
	
	We have proven that there are fitting $i,j$ for the selected $w \in \opDiffWords{\mathcal{B}}$ with respect to the condition from \cref{lem:comparisonCEPAndPP}. In total, this means that the condition from \cref{lem:comparisonCEPAndPP} holds for $\mathcal{B}$.
	
	We have proven that the condition from \cref{def:cEP} implies the condition from \cref{lem:comparisonCEPAndPP}. Thus, we have proven the first direction of the equivalence.
	
	Next, we prove the second direction of the equivalence.
	We assume that the condition from \cref{lem:comparisonCEPAndPP} holds for $\mathcal{B}$.
	That is, we assume that,
	for every $w \in \opDiffWords{\mathcal{B}}$,
	there are $i,j \in \{1,\dots,\xi+1\}$ with $i<j$ so that $\eta(s_I,\opPump{w}{i,j;l}) = s_-$ holds for every $l \in \symNatNum$.
	We prove that this implies that the condition from \cref{def:cEP} holds for $\mathcal{B}$,
	meaning it implies that,
	for every $w = \sigma_1 \dots \sigma_\xi \in \opLang{\mathcal{B}}$ of length $\xi$,
	there are $i,j \in \{1, \dots, \xi\}$ with $i<j$ so that $\opPump{w}{i,j;0} v \notin \opLang{\mathcal{B}}$ for every $v \in \Pi^+$.
	
	Let $w = \sigma_1 \dots \sigma_\xi \in \opLang{\mathcal{B}}$. We define $\sigma_{\xi+1} = \sigma_\xi$ and consider $u = w \sigma_{\xi+1}$. Clearly, we have $u \in \opDiffWords{\mathcal{B}}$. And because the condition from \cref{lem:comparisonCEPAndPP} holds, there are $i,j \in \{1,\dots,\xi+1\},i<j$ so that $\eta(s_I,\opPump{u}{i,j;0}) = s_-$. (Indeed, the trivial fact that we also have $\eta(s_I,\opPump{u}{i,j;l}) = s_-$ for every $l \in \symNatNumGeq{1}$ is irrelevant).
	
	Using these values $i,j$, we prove that there are $i',j' \in \{1,\dots,\xi\}, i'<j'$ with $\opPump{w}{i',j';0} v \notin \opLang{\mathcal{B}}$ for every $v \in \Pi^+$. To do so, we employ a case distinction over $j$:
	\begin{description}
		\item[Case 1: \normalfont{$j=\xi+1$.}]
		Then we have $\opPump{u}{i,j;0} = \sigma_1 \dots \sigma_{i-1} \sigma_{\xi+1} \notin \opLang{\mathcal{B}}$, where $i < \xi+1$.
		Note that, with $\sigma_{\xi+1} = \sigma_\xi$, we have $\opPump{u}{i,j;0} = \sigma_1 \dots \sigma_{i-1} \sigma_{\xi+1} = \sigma_1 \dots \sigma_{i-1} \sigma_\xi$.
		And note further that $w = \sigma_1 \dots \sigma_\xi \in \opLang{\mathcal{B}}$ holds by selection.
		Thus, we have $i \neq \xi$, implying $i < \xi$.
		
		But $i < \xi$ means that $\opPump{u}{i,j;0} = \opPump{w}{i,j-1;0}$, where $i \in \{1,\dots,\xi-1\}$ and $j = \xi+1$. Thus, with $i' = i$ and $j' = j-1 = \xi$, we have found $i',j' \in \{1,\dots,\xi\}, i'<j'$ with $\eta(s_I,\opPump{w}{i',j';0}) = \eta(s_I,\opPump{u}{i,j;0}) = s_-$, which obviously also means $\eta(s_I,\opPump{w}{i',j';0}v) = s_-$ for all $v \in \Pi^+$. We are done with Case 1.
		\item[Case 2: \normalfont{$j<\xi+1$.}]
		Then we have $i,j \in \{1,\dots,\xi\}, i<j$ and $\opPump{w}{i,j;0} \sigma_{\xi+1} = \sigma_1 \dots \sigma_{i-1} \sigma_j \dots \sigma_\xi \sigma_{\xi+1} = \opPump{u}{i,j;0} \notin \opLang{\mathcal{B}}$.
		
		We make a further case distinction, this time over the state $\eta(s_I, \opPump{w}{i,j;0})$:
		\begin{description}
			\item[Case 2.1: \normalfont{$\eta(s_I, \opPump{w}{i,j;0}) = s_-$.}]
			Selecting $i'=i, j'=j$, we obviously have $\eta(s_I,\opPump{w}{i',j';0}v) = \eta(s_I,\opPump{w}{i,j;0}v) = s_-$ for all $v \in \Pi^+$. We are done with Case 2.1.
			\item[Case 2.2: \normalfont{$\eta(s_I, \opPump{w}{i,j;0}) = \eta(s_I, w)$.}]
			Because $|w| = \xi$, we have $\eta(s_I, wv) = s_-$ for every $v \in \Pi^+$.
			Selecting $i'=i, j'=j$, we then have $\eta(s_I, \opPump{w}{i',j';0}v) = \eta(s_I, \opPump{w}{i,j;0}v) = s_-$ for every $v \in \Pi^+$. We are done with Case 2.2.
			\item[Case 2.3: \normalfont{$\eta(s_I, \opPump{w}{i,j;0}) \notin \{s_-,\eta(s_I, w)$\}.}]
			Note that, with $\sigma_{\xi+1} = \sigma_\xi$, we have
			$\sigma_1 \dots \sigma_{\xi-1} \sigma_{\xi+1} = \sigma_1 \dots \sigma_{\xi-1} \sigma_\xi = w$.
			Note further that we have $w \in \opLang{\mathcal{B}}$ and $\opPump{w}{i,j;0} \sigma_{\xi+1} = \opPump{u}{i,j;0} \notin \opLang{\mathcal{B}}$.
			Thus, we have $\eta(s_I, \opPump{w}{i,j;0}) \neq \eta(s_I, \sigma_1 \dots \sigma_{\xi-1})$. 
			Together with $\eta(s_I, \opPump{w}{i,j;0}) \notin \{s_-,\eta(s_I, w)\}$, which holds by assumption in Case 2.3, we have $\eta(s_I, \opPump{w}{i,j;0}) \notin \{s_-,\eta(s_I, w),\eta(s_I, \sigma_1 \dots \sigma_{\xi-1})\}$.
			This means that there is an $r \in \{0,\dots,\xi-2\}$ with $\eta(s_I, \opPump{w}{i,j;0}) = \eta(s_I, \sigma_1\dots\sigma_r)$.
			Then we have
			$	\eta(s_I, \opPump{w}{r+1,\xi;0})
			=	\eta(s_I, \sigma_1\dots\sigma_r\sigma_\xi)
			=	\eta(s_I, \sigma_1\dots\sigma_r\sigma_{\xi+1})
			=	\eta(s_I, \opPump{w}{i,j;0}\sigma_{\xi+1})
			=	\eta(s_I,\opPump{u}{i,j;0}) = s_-$.
			With $i' = r+1 \in \{1,\dots,\xi-1\}$ and $j' = \xi$, we then have found values $i',j' \in \{1,\dots,\xi\},i'<j'$ with $\eta(s_I, \opPump{w}{i',j';0}) = s_-$, which clearly implies $\eta(s_I, \opPump{w}{i',j';0}v) = s_-$ for all $v \in \Pi^+$. We are done with Case 2.3.
		\end{description}
		With Cases 2.1--2.3, we are done with Case 2.
	\end{description}
	With Cases 1 and 2, we have proven that there are $i',j' \in \{1, \dots, \xi\}$ with $i'<j'$ so that $\opPump{w}{i',j';0} v \notin \opLang{\mathcal{B}}$ for every $v \in \Pi^+$. In total, this means that the condition from \cref{def:cEP} holds for $\mathcal{B}$.
	
	We have proven that the condition from \cref{lem:comparisonCEPAndPP} implies the condition from \cref{def:cEP}. Thus, we have proven the second direction of the equivalence.
	
	In total, we have proven both directions of the equivalence, that is, we have proven that the conditions from \cref{def:cEP,lem:comparisonCEPAndPP} are equivalent. The proof is complete.
\end{proof}

With \cref{lem:comparisonCEPAndPP}, we can see that the \symCEPShort{} for \symADFA{}s, originally introduced in \cite[Section 2]{spenner2023decomposing} in the form presented in \cref{def:cEP}, is essentially equivalent to the \symPPShort{} for $\symADFAp$s, originally introduced in \cite[Definition 3.7]{spenner2026deciding}.

\paragraph*{A New Characterization of the \symCEPShort}
After introducing the \symCEPShort{} as it was first defined in \cite[Section 2]{spenner2023decomposing} and discussing its connection to the \symPPShort, we now provide a new characterization of the \symCEPShort. As mentioned, we use this new characterization to achieve the linear upper bound for the width specified in \cref{cla:widthFiniteLanguagesUpper} (\ref{claAss:widthFiniteLanguagesUpperNonSigmaNCEP}).

\begin{lemma} 
	\label{lem:CEP}
	Let $\mathcal{B} = (S,\Pi,s_0,\eta,G)$ be a non-trivial minimal linear \symADFA.
	Let $\xi = \opLinLen{\mathcal{B}}$.
	Let $S = \{s_0,\dots,s_{\xi+1}\}$ and let, for all $i,j \in \{0,\dots,\xi+1\}, i<j$, the state $s_j$ be reachable from the state $s_i$, with $\Pi_{i,j} = \{\sigma\in\Pi \mid \eta(s_i,\sigma)=s_j\}$.
	Then $\mathcal{B}$ has the \symCEPShort{} if and only if the following condition holds:
	\begin{align*}
		&\exists j \in \{2,\dots,\xi\}.\\
		&\hspace{7.5mm}\forall \sigma \in \Pi_{j-1,j}.\\
		&\hspace{15mm}\exists j' \in \{1,\dots,j-1\}.\exists k \in \{j,\dots,\xi+1\}.\\
		&\hspace{22.5mm}\sigma \in \Pi_{j'-1,k}. \tag*{\lipicsEnd}
	\end{align*}
\end{lemma}

\begin{proof}[Proof of \cref{lem:CEP}]
	Let $\mathcal{B},\xi$ be as required. We prove the equivalence of the \symCEPShort{} and the outlined condition. We prove the two directions of the equivalence separately. We use the characterization of the \symCEPShort{} from \cref{def:cEP}.
	
	First, we prove that the condition implies the \symCEPShort{}. Towards this, we assume that the condition holds for $\mathcal{B}$. Let $j \in \{2,\dots,\xi\}$ be a value witnessing this.
	
	Let $w = \sigma_1\dots\sigma_\xi \in \opLang{\mathcal{B}}$. We consider $\sigma_j$. Clearly, we have $\sigma_j \in \Pi_{j-1,j}$. Since the outlined condition holds for $\mathcal{B}$, there are $j' \in \{1,\dots,j-1\}, k \in \{j,\dots,\xi+1\}$ with $\sigma_j \in \Pi_{j'-1,k}$. Then we clearly have $\eta(s_0,\sigma_1\dots\sigma_{j'-1}\sigma_j\dots\sigma_\xi) = \eta(s_{j'-1},\sigma_j\dots\sigma_\xi) = \eta(s_k,\sigma_{j+1}\dots\sigma_\xi) \in \{s_\xi,s_{\xi+1}\}$. Thus, $\sigma_1\dots\sigma_{j'-1}\sigma_j\dots\sigma_\xi$ is a compression of $w$ for which every extension is rejected by $\mathcal{B}$.
	
	We have shown that, for every word $w \in \opLang{\mathcal{B}}$ with $|w|=\xi$, there is a compression for which every extension is rejected by $\mathcal{B}$. Thus, $\mathcal{B}$ has the \symCEPShort{}. This proves the first direction of the equivalence.
	
	Second, we prove that the \symCEPShort{} implies the outlined condition. Towards a proof by contraposition, we assume that the outlined condition does not hold for $\mathcal{B}$. Then, for every $j \in \{2,\dots,\xi\}$, there is a letter $\sigma_j \in \Pi_{j-1,j}$ so that:
	\begin{align*}
		&\forall j' \in \{1,\dots,j-1\}.\forall k \in \{j,\dots,\xi+1\}.\\
		&\hspace{7.5mm}\sigma_j \notin \Pi_{j'-1,k}.
	\end{align*}
	Thus, we have:
	\begin{align*}
		&\forall j' \in \{1,\dots,j-1\}.\exists k \in \{j',\dots,j-1\}.\\
		&\hspace{7.5mm}\sigma_j \in \Pi_{j'-1,k}.
	\end{align*}
	Let $\sigma_1 \in \Pi_{0,1}$. We consider $w = \sigma_1\dots\sigma_\xi$ and prove that this word breaks the \symCEPShort{}. That is, we show that, for every compression of $w$, there is an extension accepted by $\mathcal{B}$.
	
	We arbitrarily choose a compression $w'$ of $w$.
	To do so,
	let $i \in \{0,\dots,\xi-2\},l \in \{2,\dots,\xi-i\}$. We consider $w' = \sigma_1\dots\sigma_i\sigma_{i+l}\dots\sigma_\xi$.
	It is sufficient to prove $\eta(s_0,w') \notin \{s_\xi,s_{\xi+1}\}$.
	
	Clearly, we have $\eta(s_0,\sigma_1\dots\sigma_i) = s_i$. We prove by induction:
	\begin{align*}
		\forall r \in \{i+l,\dots,\xi\}. \opIndex{\eta(s_i,\sigma_{i+l}\dots\sigma_r)} < r.
	\end{align*}
	
	We begin with the base case $r=i+l$. In the above terminology, we have $j=i+l,j'=i+1$. By selection of $\sigma_{i+l}$, we then have $\sigma_{i+l} = \sigma_j \in \Pi_{j'-1,k} = \Pi_{i,k}$ for some $k \in \{j',\dots,j-1\} = \{i+1,\dots,i+l-1\}$. Thus, we have $\opIndex{\eta(s_i,\sigma_{i+l})} = k < i+l$. We are done with the base case.
	
	For the induction step, let $r \in \{i+l,\dots,\xi-1\}$ arbitrary but fixed. We assume that $\opIndex{\eta(s_i,\sigma_{i+l}\dots\sigma_r)} = r' < r$ holds. We prove that $\opIndex{\eta(s_i,\sigma_{i+l}\dots\sigma_{r+1})} < r+1$ holds.
	
	We can apply the same reasoning as before. In the above terminology, we have $j=r+1,j'=r'+1$. By selection of $\sigma_{r+1}$, we then have $\sigma_{r+1} = \sigma_j \in \Pi_{j'-1,k} = \Pi_{r',k}$ for some $k \in \{j',\dots,j-1\} = \{r'+1,\dots,r\}$. Thus, we have $\opIndex{\eta(s_i,\sigma_{i+l}\dots\sigma_{r+1})} = k < r+1$. We are done with the induction step. The induction is complete.
	
	With the condition just proven by induction, we have $\opIndex{\eta(s_i,\sigma_{i+l}\dots\sigma_\xi)} < \xi$ and therefore $\eta(s_0,w') \notin \{s_\xi,s_{\xi+1}\}$. Consequently, $w$ breaks the \symCEPShort{}, which means that $\mathcal{B}$ does not have the \symCEPShort{}. This proves the second direction of the equivalence by contraposition.
	
	We have proven both directions of the equivalence. The proof is complete.
\end{proof}

With this new characterization of the \symCEPShort{} in hand, we can now turn to the actual proof of \cref{cla:widthFiniteLanguagesUpper} (\ref{claAss:widthFiniteLanguagesUpperNonSigmaNCEP}).

\paragraph*{DFA Construction $\ddot{\mathcal{A}}_\sigma$}
As mentioned at the end of \cref{subsec:widthFiniteLanguagesUpperNonlinearProofs}, we assume that the non-trivial minimal \symADFA{} $\mathcal{A}$ is linear with $\sigma^\symLinLenVar \notin L$ for all $\sigma \in \Sigma$. This implies $\opSize{\mathcal{A}} = \symLinLenVar + 2$ and $\symLinLenVar > 1$.

For the remainder of \cref{subsec:widthFiniteLanguagesUpperNonSigmaNNonsafetyProofs}, we additionally assume that $\mathcal{A}$ has the \symCEPShort. However, we make no assumptions about the set of accepting states. In particular, $\mathcal{A}$ can be a safety DFA.

With \cref{lem:fl_characterization_non-sigmaN+CEP}, we provide an efficient decomposition of $\mathcal{A}$ into sufficiently small DFAs. This proves \cref{cla:widthFiniteLanguagesUpper} (\ref{claAss:widthFiniteLanguagesUpperNonSigmaNCEP}).
We reuse the DFA constructions $\hat{\mathcal{A}}$ and $\dot{\mathcal{A}}_i$ from Definitions \ref{def:hatA} and \ref{def:dotAi}.
As in \cref{subsec:widthFiniteLanguagesUpperNonSigmaNNonsafetyProofs}, by using these two DFA constructions, we only have to consider words $w \notin L$ with $\symLinLenVar < |w| \leq \symLinLenVar+(\symLinLenVar-2)$ for which every subsequence of length $\symLinLenVar$ is in $L$. In particular, these words are extensions of words $u$ with $|u|=\symLinLenVar, u \in L$. In contrast to \cref{subsec:widthFiniteLanguagesUpperNonSigmaNNonsafetyProofs}, we can not use further DFA constructions that circle back to a rejecting non-sink because $\mathcal{A}$ might be a safety DFA. However, we can exploit that $\mathcal{A}$ has the \symCEPShort{} to define the DFA construction $\ddot{\mathcal{A}}_\sigma$ to handle such words.

We introduce the DFA construction $\ddot{\mathcal{A}}_\sigma$.
This DFA construction is an improvement upon the DFA construction $\mathcal{A}_{i,l}$ from \cite[Appendix A.3]{spenner2023decomposing}, on which it is partly based.
Crucial for this improvement is the new characterization of the \symCEPShort, introduced above in \cref{lem:CEP}.

By assumption, $\mathcal{A}$ has the \symCEPShort. For the remainder of \cref{subsec:widthFiniteLanguagesUpperNonSigmaNCEPProofs}, let $j \in \{2,\dots,\symLinLenVar\}$ such that the condition of \cref{lem:CEP} holds for this $j$. For a letter $\sigma \in \Sigma$, let $j_\sigma' \in \{1,\dots,j-1\}$ such that $\sigma \in \Sigma_{j_\sigma'-1,k_\sigma}$ for some $k_\sigma \in \{j,\dots,\symLinLenVar+1\}$. Further, let $\Sigma_\sigma' = \bigcup_{x=j}^{\symLinLenVar+1}\Sigma_{j_\sigma'-1,x}$. With this, we define the DFA construction $\ddot{\mathcal{A}}_\sigma$. The construction is outlined in \cref{fig:fl_Asigma}.

\begin{definitionRoman}[Partly based on DFA construction $\mathcal{A}_{i,l}$ from {\cite[Section A.3]{spenner2023decomposing}}] 
	\label{def:Asigma}
	Let $\sigma \in \Sigma$. We define $\ddot{\mathcal{A}}_\sigma = (\ddot{Q}_\sigma,\Sigma,q_0,\ddot{\delta}_\sigma,\ddot{F}_\sigma)$ where:
	\begin{align*}
		\ddot{Q}_\sigma 		&= Q \setminus \{q_{j-1}\}, \\
		\ddot{F}_\sigma			&= \ddot{Q}_\sigma \setminus \{q_{\symLinLenVar+1}\}, \\
		\ddot{\delta}_\sigma(q_i,\hat{\sigma})&=\begin{cases}
			\delta(q_i,\hat{\sigma})			&\text{ if $i < j_\sigma'-1$ and $\delta(q_i,\hat{\sigma}) \neq q_{j-1}$} \\
			q_{j_\sigma'-1}						&\text{ if $i < j_\sigma'-1$ and $\delta(q_i,\hat{\sigma}) = q_{j-1}$} \\
			q_{j_\sigma'}						&\text{ if $i = j_\sigma'-1$ and $\hat{\sigma} \notin \Sigma_\sigma'$} \\
			q_j									&\text{ if $i = j_\sigma'-1$ and $\hat{\sigma} \in \Sigma_\sigma'$} \\
			q_{i+1}								&\text{ if $j_\sigma'-1 < i < j-2$} \\
			q_{j_\sigma'-1}						&\text{ if $i = j-2$} \\
			q_{i+1}								&\text{ if $j \leq i < \symLinLenVar+1$} \\
			q_{\symLinLenVar+1}					&\text{ else, thus if $i = \symLinLenVar+1$}
		\end{cases}.
	\end{align*}
	\lipicsEnd
\end{definitionRoman}

The DFA $\ddot{\mathcal{A}}_\sigma$ is constructed out of $\mathcal{A}$ be removing $q_{j-1}$, redirecting all in-$q_{j-1}$-transitions into $q_{j_\sigma'-1}$, and making all states except the sink $q_{\symLinLenVar+1}$ accepting.
For states $q_0,\dots,q_{j_\sigma'-2}$, the DFA $\ddot{\mathcal{A}}_\sigma$ simulates the behavior of $\mathcal{A}$.
For states $q_j,\dots,q_\symLinLenVar$, the DFA $\ddot{\mathcal{A}}_\sigma$ advances exactly one state for each letter towards the rejecting sink.
For states $q_{j_\sigma'},\dots,q_{j-2}$, the DFA $\ddot{\mathcal{A}}_\sigma$ also advances exactly one state for each letter, but $q_{j-2}$ is left for $q_{j_\sigma'-1}$.
Thus, states $q_{j_\sigma'},\dots,q_{j-2}$ can be understood as waiting states. These waiting states are entered from $q_{j_\sigma'-1}$ if $\ddot{\mathcal{A}}_\sigma$ reads a letter $\hat{\sigma} \notin \Sigma_\sigma'$, so a letter for which $\mathcal{A}$ would not jump from $q_{j_\sigma'-1}$ to at least $q_j$. The state $q_{j_\sigma'-1}$ is left for $q_j$ if a letter $\hat{\sigma} \in \Sigma_\sigma'$ is read. Here, $\ddot{\mathcal{A}}_\sigma$ essentially does the smallest possible jump that $\mathcal{A}$ would make on a letter from $\Sigma_\sigma'$. This construction assures that $\ddot{\mathcal{A}}_\sigma$ accepts every word that $\mathcal{A}$ accepts.

Note the similarities between the DFA constructions $\ddot{\mathcal{A}}_\sigma$ and $\dot{\mathcal{A}}_i$. Both employ basically the same idea, but $\dot{\mathcal{A}}_i$ has no additional waiting states because it jumps only over one state, namely, from $q_{i-1}$ over $q_i$ directly to $q_{i+1}$.

The use of $\ddot{\mathcal{A}}_\sigma$ is to reject all words which are extensions of words $u$ with $|u|=\symLinLenVar,u \in L$ and which have $\sigma$ as their $j$-th letter, so words $w = \sigma_1\dots\sigma_m \notin L$ with $m > \symLinLenVar,\sigma_1\dots\sigma_\symLinLenVar \in L,\sigma_j=\sigma$. On such words, $\ddot{\mathcal{A}}_\sigma$ advances exactly one state for each letter, goes through the waiting states once, and goes from $q_{j_\sigma'-1}$ to $q_j$ for the $j$-th letter. All relevant properties of $\ddot{\mathcal{A}}_\sigma$ are stated in \cref{lem:Asigma}.

\begin{lemma}[Partly based on {\cite[Lemma A.6]{spenner2023decomposing}}]
	\label{lem:Asigma}
	The following assertions hold:
	\begin{romanenumerate}
		\item $\ddot{\mathcal{A}}_\sigma \in \opDecompSet{\mathcal{A}}$ for all $\sigma \in \Sigma$.
		\item Let $w \notin L$ so that $w$ is an extension of a word $u$ with $|u|=\symLinLenVar,u \in L$. Then $w \notin \bigcap_{\sigma \in \Sigma} \opLang{\ddot{\mathcal{A}}_\sigma}$ holds. \lipicsEnd
	\end{romanenumerate}
\end{lemma}

\begin{proof}[Proof of \cref{lem:Asigma}]
	Unsurprisingly, given the mentioned similarities between the DFA constructions $\ddot{\mathcal{A}}_\sigma$ and $\dot{\mathcal{A}}_i$, the proof of \cref{lem:Asigma} is similar to the proof of \cref{lem:dotAi}.
	
	We begin with Assertion (i). Let $\sigma \in \Sigma$. We argue for the auxiliary observation that we have $\opIndex{\ddot{\delta}_\sigma(q_0,w)} \leq \opIndex{\delta(q_0,w)}$ for all $w \in \Sigma^*$. Because $q_{\symLinLenVar+1}$ is the only rejecting state of $\ddot{\mathcal{A}}_\sigma$, this implies that $\ddot{\mathcal{A}}_\sigma$ only rejects words on which $\mathcal{A}$ reaches the rejecting sink. Thus, we have $L \subseteq \opLang{\ddot{\mathcal{A}}_\sigma}$.
	
	Let $w = \sigma_1\dots\sigma_m \in \Sigma^m$. A rigorous proof of the auxiliary observation can be done by proving $\opIndex{\ddot{\delta}_\sigma(q_0,\sigma_1\dots\sigma_i)} \leq \opIndex{\delta(q_0,\sigma_1\dots\sigma_i)}$ for all $i \in \{0,\dots,m\}$ via induction. We omit this and instead give an intuition for the key insight.
	
	The key insight is that $\opIndex{\ddot{\delta}_\sigma(q_0,\sigma_1\dots\sigma_i)} = j_\sigma'-1$ only if $\opIndex{\delta(q_0,\sigma_1\dots\sigma_i)} \in \{j_\sigma'-1\} \cup \{j-1,\dots,\symLinLenVar+1\}$.
	This holds because $\ddot{\mathcal{A}}_\sigma$ simulates the behavior of $\mathcal{A}$ for states $q_0,\dots,q_{j_\sigma'-2}$
	and advances exactly one state for each letter for the waiting states $q_{j_\sigma'},\dots,q_{j-2}$.
	Therefore, we have $\opIndex{\ddot{\delta}_\sigma(q_0,\sigma_1\dots\sigma_i)} = j_\sigma'-1$ only if $\opIndex{\delta(q_0,\sigma_1\dots\sigma_i)} = j_\sigma'-1$ and $\ddot{\mathcal{A}}_\sigma$ has not passed through the waiting states, or $\opIndex{\delta(q_0,\sigma_1\dots\sigma_i)} \geq j-1$ and $\ddot{\mathcal{A}}_\sigma$ has passed through the waiting states at least once.
	
	Combining this insight with the definition of $\Sigma_\sigma'$, we have $\opIndex{\ddot{\delta}_\sigma(q_0,\sigma_1\dots\sigma_i)} = j$ only if $\opIndex{\delta(q_0,\sigma_1\dots\sigma_i)} \geq j$. From this, the auxiliary observation follows immediately.
	
	As argued, our auxiliary observation implies $L \subseteq \opLang{\ddot{\mathcal{A}}_\sigma}$. Additionally, we have $\opSize{\ddot{\mathcal{A}}_\sigma} = \opSize{\mathcal{A}}-1 < \opSize{\mathcal{A}}$. Thus, we have $\ddot{\mathcal{A}}_\sigma \in \opDecompSet{\mathcal{A}}$. The proof of Assertion (i) is complete.
	
	Next, we turn to Assertion (ii). We consider a word $w=\sigma_1\dots\sigma_m \notin L$ with $m > \symLinLenVar, \sigma_1\dots\sigma_\symLinLenVar \in L$. We argue that $w \notin \opLang{\ddot{\mathcal{A}}_{\sigma_j}}$.
	
	Clearly, we have $\ddot{\delta}_{\sigma_j}(q_0,\sigma_1\dots\sigma_{j'_{\sigma_j}-1}) = q_{j'_{\sigma_j}-1}$. Further, we have $\sigma_{j_{\sigma_j}'} \in \Sigma_{j_{\sigma_j}'-1,j_{\sigma_j}'}$, implying $\ddot{\delta}_{\sigma_j}(q_0,\sigma_1\dots\sigma_{j'_{\sigma_j}}) = q_{j'_{\sigma_j}}$. Then $\ddot{\mathcal{A}}_{\sigma_j}$ advances one state for each letter until it reaches $q_{j'_{\sigma_j}-1}$ again. Thus, we have $\ddot{\delta}_{\sigma_j}(q_0,\sigma_1\dots\sigma_{j-1}) = q_{j'_{\sigma_j}-1}$. With $\sigma_j \in \Sigma_{j-1,j}$, we then have $\ddot{\delta}_{\sigma_j}(q_0,\sigma_1\dots\sigma_j) = q_j$. From here on, $\ddot{\mathcal{A}}_{\sigma_j}$ advances one state for each letter until it reaches $q_{\symLinLenVar+1}$, meaning $\ddot{\delta}_{\sigma_j}(q_0,\sigma_1\dots\sigma_{\symLinLenVar+1}) = q_{\symLinLenVar+1}$ and thus also $\ddot{\delta}_{\sigma_j}(q_0,\sigma_1\dots\sigma_m) = q_{\symLinLenVar+1}$. Therefore, we have $w \notin \opLang{\ddot{\mathcal{A}}_{\sigma_j}}$, implying $w \notin \bigcap_{\sigma \in \Sigma}\opLang{\ddot{\mathcal{A}}_{\sigma}}$. The proof of Assertion (ii) is complete.
	
	We have proven Assertions (i) and (ii). The proof is complete.
\end{proof}

\paragraph*{Conclusion}
With the DFA constructions from Definitions \ref{def:hatA}, \ref{def:dotAi}, and \ref{def:Asigma} in hand, we can now give a decomposition of $\mathcal{A}$.

\begin{lemma} 
	\label{lem:fl_characterization_non-sigmaN+CEP}
	The following condition holds:
	\begin{align*}
		L = \opLang{\hat{\mathcal{A}}} \cap \bigcap_{i=1}^\symLinLenVar \opLang{\dot{\mathcal{A}}_i} \cap \bigcap_{\sigma \in \Sigma} \opLang{\ddot{\mathcal{A}}_\sigma}.
	\end{align*}
	Thus, $\mathcal{A}$ is composite. \lipicsEnd
\end{lemma}

\begin{proof}[Proof of \cref{lem:fl_characterization_non-sigmaN+CEP}]
	We denote the language created by the intersections on the right hand side by $L_\cap$. With \cref{lem:hatA,lem:dotAi,lem:Asigma}, all DFAs used to create $L_\cap$ are in $\opDecompSet{\mathcal{A}}$. Therefore, they are sufficiently small and $L \subseteq L_\cap$ holds. We only have to prove $L_\cap \subseteq L$.
	
	To prove $L_\cap \subseteq L$, let $w \notin L$. We show $w \notin L_\cap$. If $w \notin \opLang{\hat{\mathcal{A}}} \cap \bigcap_{i=1}^\symLinLenVar \opLang{\dot{\mathcal{A}}_i}$, this holds trivially. Therefore, we assume $w \in \opLang{\hat{\mathcal{A}}} \cap \bigcap_{i=1}^\symLinLenVar \opLang{\dot{\mathcal{A}}_i}$. As we also argued in \cref{subsec:widthFiniteLanguagesUpperNonSigmaNNonsafetyProofs}, with \cref{lem:hatA,lem:dotAi}, we have that $w$ is an extension of a word $u$ with $|u|=\symLinLenVar, u \notin L$. And with \cref{lem:Asigma}, we then have $w \notin \bigcap_{\sigma \in \Sigma} \opLang{\ddot{\mathcal{A}}_\sigma}$, implying $w \notin L_\cap$. Thus, we have $L_\cap \subseteq L$.
	
	We have proven $L_\cap \subseteq L$. We already argued that $L \subseteq L_\cap$ holds. Additionally, we argued that the DFAs used to create $L_\cap$ are sufficiently small. Thus, we have proven the compositionality of $\mathcal{A}$. The proof is complete.
\end{proof}

\cref{lem:fl_characterization_non-sigmaN+CEP} implies \cref{cla:widthFiniteLanguagesUpper} (\ref{claAss:widthFiniteLanguagesUpperNonSigmaNCEP}).

\begin{proof}[Proof of \cref{cla:widthFiniteLanguagesUpper} (\ref{claAss:widthFiniteLanguagesUpperNonSigmaNCEP})]
	\cref{lem:fl_characterization_non-sigmaN+CEP} specifies a decomposition of the non-trivial minimal linear \symADFA{} $\mathcal{A}$ for which $\sigma^\symLinLenVar \notin L$ holds for all $\sigma \in \Sigma$ and which has the \symCEPShort. The decomposition uses the DFA construction $\ddot{\mathcal{A}}_\sigma$. Therefore, the width of this decomposition appears to depend on $|\Sigma|$.
	
	However, an inspection of the DFA construction $\ddot{\mathcal{A}}_\sigma$, which is provided in \cref{def:Asigma}, reveals that, for two letters $\sigma,\sigma'$ with $j_\sigma' = j_{\sigma'}'$, the DFAs $\ddot{\mathcal{A}}_\sigma$ and $\ddot{\mathcal{A}}_{\sigma'}$ are identical. Therefore, there are at most $\min\{\opSize{\mathcal{A}},|\Sigma|\}$ different DFAs based on the DFA construction $\ddot{\mathcal{A}}_\sigma$.
	
	In addition to the DFA construction $\ddot{\mathcal{A}}_\sigma$, only the DFA construction $\dot{\mathcal{A}}_i$, based on which there are at most $\opSize{\mathcal{A}}$ different DFAs, and the DFA $\hat{\mathcal{A}}$ are used in the decomposition provided in \cref{lem:fl_characterization_non-sigmaN+CEP}.
	
	In total, $\mathcal{A}$ is composite with
	$\opWidth{\mathcal{A}} \leq
	\opSize{\mathcal{A}} +
	\min\{\opSize{\mathcal{A}},|\Sigma|\} +
	1$.
	
	This proves that the upper bound, stated in
	\cref{cla:widthFiniteLanguagesUpper} (\ref{claAss:widthFiniteLanguagesUpperNonSigmaNCEP}),
	for the width of
	non-trivial minimal linear \symADFA{}s which reject $\sigma^\symLinLenVar$ for all $\sigma \in \Sigma$ and which have the \symCEPShort,
	holds.
\end{proof}

\subsubsection{Summary}
\label{subsec:widthFiniteLanguagesUpperConclusionProofs}
We have proven
\cref{cla:widthFiniteLanguagesUpper} (\ref{claAss:widthFiniteLanguagesUpperNonlinear}) in \cref{subsec:widthFiniteLanguagesUpperNonlinearProofs},
\cref{cla:widthFiniteLanguagesUpper} (\ref{claAss:widthFiniteLanguagesUpperNonSigmaNNonsafety}) in \cref{subsec:widthFiniteLanguagesUpperNonSigmaNNonsafetyProofs},
and
\cref{cla:widthFiniteLanguagesUpper} (\ref{claAss:widthFiniteLanguagesUpperNonSigmaNCEP}) in \cref{subsec:widthFiniteLanguagesUpperNonSigmaNCEPProofs}.
In total, we have proven \cref{cla:widthFiniteLanguagesUpper}, which immediately implies \cref{the:widthFiniteLanguagesUpper}. Thus, we have proven \cref{the:widthFiniteLanguagesUpper}.

The general upper bound for the width of composite finite languages stated in \cref{the:widthFiniteLanguagesUpper} results from \cref{cla:widthFiniteLanguagesUpper} (\ref{claAss:widthFiniteLanguagesUpperNonSigmaNNonsafety}).
Indeed, in the decompositions of the three categories of \symADFA{}s analyzed in \cref{cla:widthFiniteLanguagesUpper}, only the four DFA constructions $\mathcal{A}_w',\mathcal{A}_w'',\mathcal{A}_w''',\mathcal{A}_w''''$, used to prove \cref{cla:widthFiniteLanguagesUpper} (\ref{claAss:widthFiniteLanguagesUpperNonSigmaNNonsafety}), contribute more than linearly many DFAs.
Thus, for a further improvement of the upper bound towards the linear lower bound shown in \cref{the:widthFiniteLanguagesLower}, these four DFA constructions would have to be improved or replaced.

\subsection{Proofs for Section \ref{subsec:widthFiniteLanguagesLower}}
\label{sec:widthFiniteLanguagesLowerProofs}
In \cref{subsec:widthFiniteLanguagesLower}, we outlined the main ideas behind the proof of the existence of a family of composite finite languages with linear width. Here, we present the full argument with complete formal proofs.

As in \cref{subsec:widthFiniteLanguagesLower}, the goal is to prove:

\thewidthFiniteLanguagesLower*

For the remainder of \cref{sec:widthFiniteLanguagesLowerProofs}, let $m \in \symNatNum$ and $\Sigma = \{a,b\}$.
The DFA $\opBreveInd{\mathcal{A}}{m} = (\breve{Q}_m, \Sigma,q_0, \breve{\delta}_m, \breve{F}_m)$ is outlined in \cref{fig:breveAm} and formally defined as follows:

\begin{definitionRoman} 
	\label{def:breveAm}
	We define the DFA $\opBreveInd{\mathcal{A}}{m} = (\breve{Q}_m, \Sigma,q_0, \breve{\delta}_m, \breve{F}_m)$ as:
	\begin{align*}
		\breve{Q}_m				&= \{q_0,q_1,q_{m+1,0}\} \cup \{q_{i,0},q_{i,1},q_{i,2},q_{i,3} \mid i \in \{0,\dots,m\}\}, \\
		\breve{F}_m				&=	\breve{Q}_m \setminus \{q_{m+1,0}\}, \\
		\breve{\delta}_m(q_i,\sigma) &=
		\begin{cases}
			q_{0,0}				&\text{ if $i=0$ and $\sigma=a$} \\
			q_1					&\text{ if $i=0$ and $\sigma=b$} \\
			q_{0,0}				&\text{ if $i=1$ and $\sigma=a$} \\
			q_{0,1}				&\text{ if $i=1$ and $\sigma=b$}
		\end{cases}, \\
		\breve{\delta}_m(q_{i,j},\sigma) &=
		\begin{cases}
			q_{i,j+1}			&\text{ if $i \in \{0,\dots,m\}, j \in \{0,1,2\}$ and $\sigma=a$} \\
			q_{i+1,0}			&\text{ if $i \in \{0,\dots,m\}, j = 3$ and $\sigma=a$} \\
			q_{i+1,0}			&\text{ if $i \in \{0,\dots,m\}, j = 0$ and $\sigma=b$} \\
			q_{i,j+1}			&\text{ if $i \in \{0,\dots,m\}, j \in \{1,2\}$ and $\sigma=b$} \\
			q_{i+1,0}			&\text{ if $i \in \{0,\dots,m\}, j = 3$ and $\sigma=b$} \\
			q_{m+1,0}		&\text{ else, thus if $i = m+1, j = 0$}
		\end{cases}.
	\end{align*}
	\lipicsEnd
\end{definitionRoman}

As in \cref{subsec:widthFiniteLanguagesLower}, we define $\opBreveInd{L}{m} = \opLang{\opBreveInd{\mathcal{A}}{m}}$.

As noted in \cref{subsec:widthFiniteLanguagesLower}, it is straightforward to verify that $\opBreveInd{\mathcal{A}}{m}$ is a non-trivial minimal \symADFA{} with $\opSize{\opBreveInd{\mathcal{A}}{m}} = 4m+7$.
It was further remarked there that $\opBreveInd{\mathcal{A}}{m}$ is composite, which we formalize as:

\begin{lemma} 
	\label{lem:breveAm_compositionality}
	The minimal \symADFA{} $\opBreveInd{\mathcal{A}}{m}$ is composite. \lipicsEnd
\end{lemma}

\begin{proof}[Proof of \cref{lem:breveAm_compositionality}]
	We have already remarked that $\opBreveInd{\mathcal{A}}{m}$ is a non-trivial minimal \symADFA{} with $\opSize{\opBreveInd{\mathcal{A}}{m}} = 4m+7$.
	
	It can also be easily verified that $\opLinLen{\opBreveInd{\mathcal{A}}{m}} = 4m+5$ holds, which is witnessed by exactly the words in $\opLang{ba(a(a+b)^3)^{m+1}}$. For these words, the states of $\opBreveInd{\mathcal{A}}{m}$ are traversed in the order $q_0,q_1,q_{0,0},q_{0,1},q_{0,2},q_{0,3},\dots,q_{m,0},q_{m,1},q_{m,2},q_{m,3},q_{m+1,0}$.
	With \cref{lem:aDFASizeAndLinearity}, we then have that $\opBreveInd{\mathcal{A}}{m}$ is linear.
	
	Additionally, we clearly have $a^{\opLinLen{\opBreveInd{\mathcal{A}}{m}}},b^{\opLinLen{\opBreveInd{\mathcal{A}}{m}}} \notin \opBreveInd{L}{m}$.
	
	And lastly, $\opBreveInd{\mathcal{A}}{m}$ has the \symCEPLong{} (\symCEPShort), which is a property for \symADFA{}s similar to the \symPPShort{} for $\symADFAp$s, defined above in \cref{def:cEP,lem:comparisonCEPAndPP,lem:comparisonCEPAndPP}.
	In the terminology of \cref{lem:CEP}, we have $\Sigma_{1,2} = \{a\}$ and $a \in \Sigma_{0,2}$, which means that the value $j = 2$ with the values $j'=1,k=2$ for the sole letter $a \in \Sigma_{1,2} = \{a\}$ witnesses that $\opBreveInd{\mathcal{A}}{m}$ has the \symCEPShort.
	
	In total, $\opBreveInd{\mathcal{A}}{m}$ is a non-trivial minimal linear \symADFA{} with $a^{\opLinLen{\opBreveInd{\mathcal{A}}{m}}},b^{\opLinLen{\opBreveInd{\mathcal{A}}{m}}} \notin \opBreveInd{L}{m}$ which possesses the \symCEPShort.
	Together with \cref{cla:widthFiniteLanguagesUpper} (\ref{claAss:widthFiniteLanguagesUpperNonSigmaNCEP}), this implies that $\opBreveInd{\mathcal{A}}{m}$ is composite. The proof is complete.
\end{proof}

We restate the definition of the $m+1$ words we use to prove the lower bound:

\defbrevewmi*

In \cref{subsec:widthFiniteLanguagesLower}, we made two easily verifiable but important observations regarding these words. We formalize them in the following lemma, turning the second observation into two separate assertions which explicitly state the respective relevant pumping.

\begin{restatable}{lemma}{lembrevewmiobsSimple}
	\label{lem:brevewmi_obsSimple}\RestateRemark
	Let $i \in \{0,\dots,m\}$. Then the following assertions hold:
	\begin{romanenumerate}
		\item $\opBreveInd{w}{m,i} \notin \opBreveInd{L}{m}$.
		\item $\opPump{\opBreveInd{w}{m,i}}{1,2;2} = b \opBreveInd{w}{m,i} \in \opBreveInd{L}{m}$.
		\item $\opPump{\opBreveInd{w}{m,i}}{r,s;0} \in \opBreveInd{L}{m}$ for all $r,s \in \{1,\dots,4m+4\}, r < s$ with $r \neq 1$ or $s \neq 2$. \lipicsEnd
	\end{romanenumerate}
\end{restatable}

We omit a proof of this lemma since the three assertions can be easily verified by inspecting \cref{def:breveAm,fig:breveAm}.

With \cref{lem:brevewmi_obsSimple} in hand, we prove \cref{lem:brevewmi_obsRun}, which states a further observation, this time regarding the initial runs of the DFAs in $\opDecompSet{\opBreveInd{\mathcal{A}}{m}}$ on $\opBreveInd{w}{m,0},\dots,\opBreveInd{w}{m,m}$.

\lembrevewmiobsRun*

\begin{proof}[Proof of \cref{lem:brevewmi_obsRun}]
	Let $i \in \{0,\dots,m\}$.
	Let $\mathcal{B} = (S,\Sigma,s_I,\eta,G) \in \opDecompSet{\opBreveInd{\mathcal{A}}{m}}$.
	Let $\sigma_1\dots\sigma_{4m+4} = \opBreveInd{w}{m,i}$.
	Towards a proof by contraposition, let $r,s \in \{0,\dots,|\opBreveInd{w}{m,i}|\}, r < s$ with $\eta(s_I,\sigma_1\dots\sigma_r) = \eta(s_I,\sigma_1\dots\sigma_s)$. We prove that $\opBreveInd{w}{m,i} \in \opLang{\mathcal{B}}$ holds.
	
	With $\eta(s_I,\sigma_1\dots\sigma_r) = \eta(s_I,\sigma_1\dots\sigma_s)$, we have $\eta(s_I,\opBreveInd{w}{m,i}) = \eta(s_I,\opPump{\opBreveInd{w}{m,i}}{r+1,s+1;l})$ for all $l \in \symNatNum$.
	Let $\hat{r} = r+1, \hat{s} = s+1$. Then we have $\hat{r}, \hat{s} \in \{1,\dots,|\opBreveInd{w}{m,i}|+1\}, \hat{r} < \hat{s}$ with $\eta(s_I,\opBreveInd{w}{m,i}) = \eta(s_I,\opPump{\opBreveInd{w}{m,i}}{\hat{r},\hat{s};l})$ for all $l \in \symNatNum$.
	We make a case distinction based on the values of $\hat{r},\hat{s}$. We prove $\opBreveInd{w}{m,i} \in \opLang{\mathcal{B}}$ for each case.
	\begin{description}
		\item[Case 1: \normalfont{$\hat{r}=1$ and $\hat{s}=2$.}] 
		Then we have $\eta(s_I,\opBreveInd{w}{m,i}) = \eta(s_I,\opPump{\opBreveInd{w}{m,i}}{1,2;l})$ for all $l \in \symNatNum$.
		In particular, we have $\eta(s_I,\opBreveInd{w}{m,i}) = \eta(s_I,\opPump{\opBreveInd{w}{m,i}}{1,2;2})$.
		With \cref{lem:brevewmi_obsSimple} Assertion (ii), we have $\opPump{\opBreveInd{w}{m,i}}{1,2;2} \in \opBreveInd{L}{m}$.
		Therefore, we have $\eta(s_I,\opBreveInd{w}{m,i}) = \eta(s_I,\opPump{\opBreveInd{w}{m,i}}{1,2;2}) \in G$ and thus $\opBreveInd{w}{m,i} \in \opLang{\mathcal{B}}$.
		We are done with Case 1.
		\item[Case 2: \normalfont{$\hat{r} \neq 1$ or $\hat{s} \neq 2$}.]
		Then we have $\eta(s_I,\opBreveInd{w}{m,i}) = \eta(s_I,\opPump{\opBreveInd{w}{m,i}}{\hat{r},\hat{s};l})$ for all $l \in \symNatNum$, where $\hat{r} \neq 1$ or $\hat{s} \neq 2$.
		In particular, we have $\eta(s_I,\opBreveInd{w}{m,i}) = \eta(s_I,\opPump{\opBreveInd{w}{m,i}}{\hat{r},\hat{s};0})$.
		With \cref{lem:brevewmi_obsSimple} Assertion (iii), we have $\opPump{\opBreveInd{w}{m,i}}{\hat{r},\hat{s};0} \in \opBreveInd{L}{m}$.
		Therefore, we have $\eta(s_I,\opBreveInd{w}{m,i}) = \eta(s_I,\opPump{\opBreveInd{w}{m,i}}{\hat{r},\hat{s};0}) \in G$ and thus $\opBreveInd{w}{m,i} \in \opLang{\mathcal{B}}$.
		We are done with Case 2.
	\end{description}
	With Cases 1 and 2, we have shown that $\eta(s_I,\sigma_1\dots\sigma_r) = \eta(s_I,\sigma_1\dots\sigma_s)$ for some $r,s \in \{0,\dots,|\opBreveInd{w}{m,i}|\}, r < s$ implies $\opBreveInd{w}{m,i} \in \opLang{\mathcal{B}}$.
	
	To summarize, if a state is visited more than once in the initial run of $\mathcal{B}$ on $\opBreveInd{w}{m,i}$, then $\opBreveInd{w}{m,i} \in \opLang{\mathcal{B}}$.
	The proof by contraposition is complete.
\end{proof}

With this property about the initial runs of DFAs in $\opDecompSet{\mathcal{B}}$ on $\opBreveInd{w}{m,0},\dots,\opBreveInd{w}{m,m}$ established, we can turn to \cref{lem:brevewmiBrevewmj}, which is the main result concerning these words.

\lembrevewmiBrevewmj*

\begin{proof}[Proof of \cref{lem:brevewmiBrevewmj}]
	Let $\mathcal{B}=(S,\Sigma,s_I,\eta,G)$ be a DFA.
	Towards a proof by contraposition, assume that there are $i,j \in \{0,\dots,m\}, i < j$ with $\opBreveInd{w}{m,i} \notin \opLang{\mathcal{B}}$ and $\opBreveInd{w}{m,j} \notin \opLang{\mathcal{B}}$.
	We prove $\mathcal{B} \notin \opDecompSet{\opBreveInd{\mathcal{A}}{m}}$.
	
	First, assume that $\opSize{\mathcal{B}} \geq \opSize{\opBreveInd{\mathcal{A}}{m}}$. Then we immediately get $\mathcal{B} \notin \opDecompSet{\opBreveInd{\mathcal{A}}{m}}$. Therefore, for the remainder of the proof, we can assume that $\opSize{\mathcal{B}} < \opSize{\opBreveInd{\mathcal{A}}{m}}$.
	
	And second, assume that at least one state appears more than once in the initial run of $\mathcal{B}$ on $\opBreveInd{w}{m,i}$ or in the initial run of $\mathcal{B}$ on $\opBreveInd{w}{m,j}$. Then, with the contraposition of \cref{lem:brevewmi_obsRun}, we immediately get $\mathcal{B} \notin \opDecompSet{\opBreveInd{\mathcal{A}}{m}}$. Therefore, for the remainder of the proof, we can assume that no state appears more than once in the initial run of $\mathcal{B}$ on $\opBreveInd{w}{m,i}$ and in the initial run of $\mathcal{B}$ on $\opBreveInd{w}{m,j}$.
	
	To summarize, we consider a DFA $\mathcal{B}$ and two values $i,j \in \{0,\dots,m\}, i < j$.
	We assume $\opBreveInd{w}{m,i} \notin \opLang{\mathcal{B}}$ and $\opBreveInd{w}{m,j} \notin \opLang{\mathcal{B}}$. With the first point made above, we additionally assume $\opSize{\mathcal{B}} < \opSize{\opBreveInd{\mathcal{A}}{m}}$. And with the second point made above, we further assume that no state appears more than once in the initial run of $\mathcal{B}$ on $\opBreveInd{w}{m,i}$ and in the initial run of $\mathcal{B}$ on $\opBreveInd{w}{m,j}$. Under these assumptions, we want to prove $\opBreveInd{L}{m} \not\subseteq \opLang{\mathcal{B}}$, which immediately implies $\mathcal{B} \notin \opDecompSet{\opBreveInd{\mathcal{A}}{m}}$.
	
	Let $Q_i$ be the set of states appearing in the initial run of $\mathcal{B}$ on  $\opBreveInd{w}{m,i}$.
	By assumption, no state is visited more than once in the initial run of $\mathcal{B}$ on $\opBreveInd{w}{m,i}$.
	Because $|\opBreveInd{w}{m,i}| = 4m+3$, this means $|Q_i| = 4m+4$.
	Also by assumption, we have $\opSize{\mathcal{B}} < \opSize{\opBreveInd{\mathcal{A}}{m}} = 4m+7$.
	Together, $|Q_i| = 4m+4$ and $\opSize{\mathcal{B}} < \opSize{\opBreveInd{\mathcal{A}}{m}} = 4m+7$ imply $|S \setminus Q_i| \leq 2$.
	
	Note that, with $i < j$, the words $\opBreveInd{w}{m,i}, \opBreveInd{w}{m,j}$ share the prefix $baa^{4i}$, then diverge with $baa^{4i}b$ for $\opBreveInd{w}{m,i}$ and $baa^{4i}a$ for $\opBreveInd{w}{m,j}$.
	
	Because, by assumption, no state is visited more than once in the initial run of $\mathcal{B}$ on $\opBreveInd{w}{m,j}$, we have $|\{\eta(s_I,baa^{4i}a^{1}),\eta(s_I,baa^{4i}a^{2}),\eta(s_I,baa^{4i}a^{3})\}| = 3$.
	With $|S \setminus Q_i| \leq 2$, we then have $\eta(s_I,baa^{4i}a^{x}) \in Q_i$ for at least one $x \in \{1,2,3\}$.
	Let $x \in \{1,2,3\}$ with $\eta(s_I,baa^{4i}a^{x}) \in Q_i$.
	
	Again because, by assumption, no state is visited more than once in the initial run of $\mathcal{B}$ on $\opBreveInd{w}{m,i}$ and in the initial run of $\mathcal{B}$ on $\opBreveInd{w}{m,j}$, and because $\opBreveInd{w}{m,i}$ and $\opBreveInd{w}{m,j}$ share the prefix $baa^{4i}$,
	there is a $y \in \{0,\dots,4(m-i)\}$ with $\eta(s_I,baa^{4i}a^{x}) = \eta(s_I,baa^{4i}ba^{y})$.
	Let $y \in \{0,\dots,4(m-i)\}$ with $\eta(s_I,baa^{4i}a^{x}) = \eta(s_I,baa^{4i}ba^{y})$.
	
	With $\eta(s_I,baa^{4i}a^{x}) = \eta(s_I,baa^{4i}ba^{y})$, we have:
	\begin{align*}
				&\eta(s_I,\opBreveInd{w}{m,i})\\
		=		&\eta(s_I,baa^{4i}ba^{4(m-i)})\\
		=		&\eta(
					\eta(s_I,baa^{4i}ba^{y}), a^{4(m-i) - y}
				)\\
		=		&\eta(
					\eta(s_I,baa^{4i}a^{x}), a^{4(m-i) - y}
				)\\
		=		&\eta(s_I,baa^{4i}a^{x}a^{4(m-i) - y})\\
		=		&\eta(s_I,baa^{4i + x + 4m - 4i - y})\\
		=		&\eta(s_I,baa^{4m + x - y}).
	\end{align*}
	Thus, we have $baa^{4m + x - y} \notin \opLang{\mathcal{B}}$.
	
	Note that, with $x \in \{1,2,3\}$ and $y \in \{0,\dots,4(m-i)\}$, we have $4m+x-y \leq 4m+3-0 = 4m+3$.
	By inspecting \cref{def:breveAm,fig:breveAm}, it is easy to confirm that $baa^{4m + x - y} \in \opBreveInd{L}{m}$.
	
	We have argued that $baa^{4m + x - y} \in \opBreveInd{L}{m} \setminus \opLang{\mathcal{B}}$ holds. Thus, $baa^{4m + x - y}$ witnesses $\opBreveInd{L}{m} \not\subseteq \opLang{\mathcal{B}}$, which immediately implies $\mathcal{B} \notin \opDecompSet{\opBreveInd{\mathcal{A}}{m}}$. The proof by contraposition is complete.
\end{proof}

At the end of \cref{subsec:widthFiniteLanguagesLower}, we have explained how to use the results shown so far to arrive at \cref{the:widthFiniteLanguagesLower}. Here, we offer the brief formal proof.

\begin{proof}[Proof of \cref{the:widthFiniteLanguagesLower}]
	We prove the properties outlined in \cref{the:widthFiniteLanguagesLower} for $\opBreveInd{L}{m}$, thereby proving that the family $(\opBreveInd{L}{m})_{m \in \symNatNum}$ witnesses \cref{the:widthFiniteLanguagesLower}.
	
	First, $\opBreveInd{\mathcal{A}}{m}$, and thereby $\opBreveInd{L}{m}$, is defined over the alphabet $\Sigma = \{a,b\}$, that is, over an alphabet of size two.
	Second, as observed above, $\opBreveInd{\mathcal{A}}{m}$ is a non-trivial minimal \symADFA{} with $\opSize{\opBreveInd{\mathcal{A}}{m}} = 4m+7$, meaning $\opBreveInd{L}{m}$ is a finite language with $\opInd{\opBreveInd{L}{m}} = 4m+7$.
	And third, with \cref{lem:breveAm_compositionality}, the DFA $\opBreveInd{\mathcal{A}}{m}$, and thereby $\opBreveInd{L}{m}$, is composite.
	
	And lastly, fourth, with \cref{lem:brevewmi_obsSimple} Assertion (i), each of the $m+1$ words $\opBreveInd{w}{m,0},\dots,\opBreveInd{w}{m,m}$ is rejected by $\opBreveInd{\mathcal{A}}{m}$. And with \cref{lem:brevewmiBrevewmj}, in every decomposition of $\opBreveInd{\mathcal{A}}{m}$, each of these words has to be rejected by a different DFA. Thus, we have $\opWidth{\opBreveInd{L}{m}} = \opWidth{\opBreveInd{\mathcal{A}}{m}} \geq m+1$.
	
	We have proven all properties outlined in \cref{the:widthFiniteLanguagesLower} for $\opBreveInd{L}{m}$, thereby proving that the family $(\opBreveInd{L}{m})_{m \in \symNatNum}$ witnesses \cref{the:widthFiniteLanguagesLower}. The proof is complete.
\end{proof}

With \cref{the:widthFiniteLanguagesLower}, we have proven the existence of a family of composite finite languages, defined over an alphabet of size two, whose width is linear in their index. Thus, we have established a linear lower bound for the width of composite finite languages.

\end{document}